%% file: main.tex
\documentclass[12pt, twoside, a4paper]{report}

\title{Primordial black holes and stars in ultra-faint dwarf galaxies}
\author{Nicolas Esser}
\date{May 2026}

\usepackage{silence}
\usepackage[english]{babel} %
\usepackage{graphicx}
\usepackage[dvipsnames,table]{xcolor}

\definecolor{blue1}{HTML}{BBDDF1}
\definecolor{blue2}{HTML}{78BCE3}
\definecolor{blue3}{HTML}{349AD5}

\definecolor{red1}{HTML}{F6B6C8}
\definecolor{red2}{HTML}{EE6D91}
\definecolor{red3}{HTML}{E5245B}

\definecolor{green1}{HTML}{C2EADC}
\definecolor{green2}{HTML}{85D5B8}
\definecolor{green3}{HTML}{49C195}

\definecolor{yellow1}{HTML}{FFEBAD}
\definecolor{yellow2}{HTML}{FFD65C}
\definecolor{yellow3}{HTML}{FFC20A}

\definecolor{grey1}{HTML}{D2D9DA}
\definecolor{grey2}{HTML}{A5B3B6}
\definecolor{grey3}{HTML}{788D91}

\definecolor{mywhite}{named}{white}

\definecolor{bluegrey}{rgb}{0.2, 0.5, 0.66} %

\usepackage{amsmath} %
\usepackage{amssymb} %
\numberwithin{equation}{chapter} %

\usepackage[full]{textcomp} %
\usepackage{hyperref} %
\hypersetup{
    colorlinks=true,
    linkcolor=black,
    citecolor=black,
    filecolor=magenta,      
    urlcolor=cyan,
    pdftitle={PhD Thesis - Nicolas Esser},
    pdfauthor={Nicolas Esser},
    }
\usepackage{csquotes} %
\usepackage[section]{placeins} %
\usepackage{wrapfig} %
\usepackage{float} %
\floatstyle{plaintop}
\usepackage[tableposition=top,justification=centering]{caption} %
\usepackage{subcaption}%
\usepackage[pages=some]{background} %

\usepackage[
  backend=biber,
  style=numeric-comp,
  sorting=none,
  giveninits=true,
  maxnames=1,
  minnames=1,
  maxbibnames=3,
  minbibnames=1,
  doi=true,
  url=false,
  eprint=false
]{biblatex}

\usepackage{hyperref}

\AtEveryBibitem{%
  \ifboolexpr{
    test {\ifentrytype{book}}
    or
    test {\ifentrytype{online}}
  }
    {}
    {\clearfield{title}}%

  \clearfield{month}%
  \clearfield{day}%
  \clearfield{note}%

  \ifentrytype{preprint}
    {}
    {\clearfield{eprint}}%

  \clearlist{language}%
}

\renewbibmacro{in:}{}

\DeclareFieldFormat{pages}{#1}

\DefineBibliographyStrings{english}{
  page  = {},
  pages = {}
}

\DeclareFieldFormat{journaltitle}{%
  \mkbibemph{%
    \iffieldundef{doi}
      {\iffieldundef{url}
        {\iffieldundef{adsurl}
          {#1}
          {\href{\thefield{adsurl}}{#1}}}
        {\href{\thefield{url}}{#1}}}
      {\href{https://doi.org/\thefield{doi}}{#1}}%
  }%
}

\DeclareBibliographyDriver{article}{%
  \printnames{author}%
  \setunit{\addcomma\space}%
  \printfield{journaltitle}%
  \setunit{\addspace}%
  \printfield[bold]{volume}%
  \iffieldundef{number}
  {}
  {(\printfield{number})}%
  \setunit{\addcomma\space}%
  \printfield{pages}%
  \setunit{\addspace}%
  \printtext[parens]{\printfield{year}}%
  \finentry%
}

\DeclareBibliographyDriver{book}{%
  \printnames{author}%
  \setunit{\addcomma\space}%
  \printfield{title}%
  \setunit{\addspace}%
  \printtext[parens]{\printfield{year}}%
  \finentry
}

\DeclareBibliographyDriver{inbook}{%
  \printnames{author}%
  \setunit{\addcomma\space}%
  \printtext{in\space}%
  \printfield{booktitle}%
  \setunit{\addcomma\space}%
  \printfield{pages}%
  \setunit{\addspace}%
  \printtext{(%
    \printfield{year}%
  )}%
  \finentry
}

\DeclareBibliographyDriver{online}{%
  \printnames{author}%
  \setunit{\addcomma\space}%
  \href{\thefield{url}}{%
    \printfield{title}%
  }%
  \setunit{\space}%
\iffieldundef{year}
  {}
  {\printtext{(\printfield{year})}}
  \finentry
}

\DeclareSourcemap{
  \maps[datatype=bibtex]{
    \map{
      \step[fieldsource=eprint, final]
    }
  }
}

\DeclareDatamodelEntrytypes{preprint}
\DeclareDatamodelFields[type=field, entrytypes=preprint]{eprint}

\DeclareFieldFormat{eprint}{%
  \href{https://arxiv.org/abs/#1}{arXiv:#1}%
}

\DeclareBibliographyDriver{preprint}{%
  \printnames{author}%
  \addcomma\space
  \printfield{eprint}%
  \addspace
  \printtext{(\printfield{year})}%
  \finentry
}

\DeclareBibliographyDriver{inproceedings}{%
  \printnames{author}%
  \setunit{\addcomma\space}%
  \printtext{in\space}%
  \printfield{booktitle}%
  \setunit{\addcomma\space}%
  \printfield{series}%
  \setunit{\space}%
  \printfield{volume}%
  \setunit{\addcomma\space}%
  \printfield{pages}%
  \setunit{\space}%
  \iffieldundef{year}
    {}
    {\printtext{(\printfield{year})}}%
  \finentry
}

\usepackage[top=80pt,bottom=80pt,inner=72pt,outer=57.6pt]{geometry} %

\usepackage{fancyhdr, lastpage} %
\renewcommand{\chaptermark}[1]{\markboth{PART~\MakeUppercase{\thechapter}~-~\MakeUppercase{#1}}{}} %
\usepackage{braket}%
\usepackage{systeme}%
\usepackage{tikz} %
\usetikzlibrary{quantikz2} %
\usetikzlibrary{decorations.pathmorphing,patterns} %
\usetikzlibrary{angles, quotes} %
\usepackage{tcolorbox} %
\tcbuselibrary{skins} %
\usepackage{tensor} %
\usepackage{bbold} %
\usepackage{enumitem} %
\usepackage{cancel} %
\usepackage{indentfirst} %
\graphicspath{ {Figures/} }%
\usepackage{siunitx} %
\usepackage{setspace} %
\usepackage{adjustbox} %
\usepackage{pdfpages} %
\usepackage[utf8]{inputenc} %

\usepackage[T1]{fontenc}   %
\usepackage{stix2}
\usepackage{bm}%

\usepackage{emptypage} %

\usepackage{hhline} %

\usepackage{minitoc} %
\dominitoc

\usepackage{array}
\usepackage{titlesec}

\newcommand{\chapterbox}[1]{%
  \fbox{%
    \parbox{0.9\textwidth}{%
      \centering\MakeUppercase{#1}%
    }%
  }%
}

\newcommand{\chapterboxnum}[1]{%
\fbox{%
  \parbox{0.9\textwidth}{%
    \centering
    \begin{tabular}{@{}>{\centering\arraybackslash}m{0.18\textwidth}%
                    @{\hspace{1em}}%
                    >{\centering\arraybackslash}m{0.68\textwidth}@{}}
      
      {\shortstack{
        {\fontsize{24pt}{28pt}\selectfont Chapter}\\[6pt]
        {\fontsize{120pt}{126pt}\selectfont\bfseries\thechapter}
      }}
      &
      {\fontsize{30pt}{36pt}\selectfont\MakeUppercase{#1}}
      
    \end{tabular}
  }%
}%
}

\titleformat{\chapter}[display]
  {\fontsize{30pt}{36pt}\selectfont}
  {}
  {0pt}
  {\chapterboxnum}

\titleformat{name=\chapter,numberless}[display]
  {\fontsize{30pt}{36pt}\selectfont}
  {}
  {0pt}
  {\chapterbox}

\titlespacing*{\chapter}
  {0pt}
  {-40pt}   %
  {30pt}

\newcommand{\sectionwithline}[3][2.8em]{%
\tikz[baseline=(title.base)]{

\node[
    draw,
    line width=1.2pt,
    minimum width=3.5em,   %
    minimum height=3em,  %
    inner sep=0pt,
    align=center,
    font=\Huge\bfseries
] (num) {#2};

    \node[right=1em of num, anchor=base west, font=\Huge] (title) {#3};

    \draw[line width=1.2pt]
    (title.south west) -- ++(0.881\textwidth,0);
}
}

\titleformat{\section}[block]
{}                                %
{}                                %
{0pt}                             %
{\sectionwithline{\thesection}} %
\titlespacing*{\section}  %
{0pt}                   %
{2em}                   %
{1em}                 %

\titleformat{\subsection}[block]
{\LARGE}  
{\thesubsection}         
{1em}
{}
\usepackage{braket}
\usepackage{cases} %

\usepackage{float}    %
\usepackage{graphicx} %

\hypersetup{ 
  colorlinks=true,
  citecolor=blue3,
  linkcolor=green3,
  urlcolor=blue3
} %

\newenvironment{framedfigure}
{\begin{figure}[h!]
\begin{tcolorbox}[
  boxrule=1pt,
  arc=4mm,
  width=\linewidth,
  left=1mm,
  right=2mm,
  top=2mm,
  bottom=2mm]} %
{\end{tcolorbox}
\end{figure}}

\newenvironment{framedfigureSide}
{\begin{figure}[h!]
\begin{tcolorbox}[
  boxrule=1pt,
  arc=4mm,
  width=\linewidth,
  enhanced,
  sidebyside,
  sidebyside align=center,
  lefthand width=0.55\linewidth,
  righthand width=0.44\linewidth,
  segmentation engine=empty,
  left=1mm,
  right=2mm,
  top=2mm,
  bottom=2mm,
  boxsep=1mm,
  sidebyside gap=2mm
]
} %
{\end{tcolorbox}
\end{figure}}

\counterwithout{footnote}{chapter}

\begin{document}
\dominitoc

\includepdf[
  pages=1,
  scale=1]{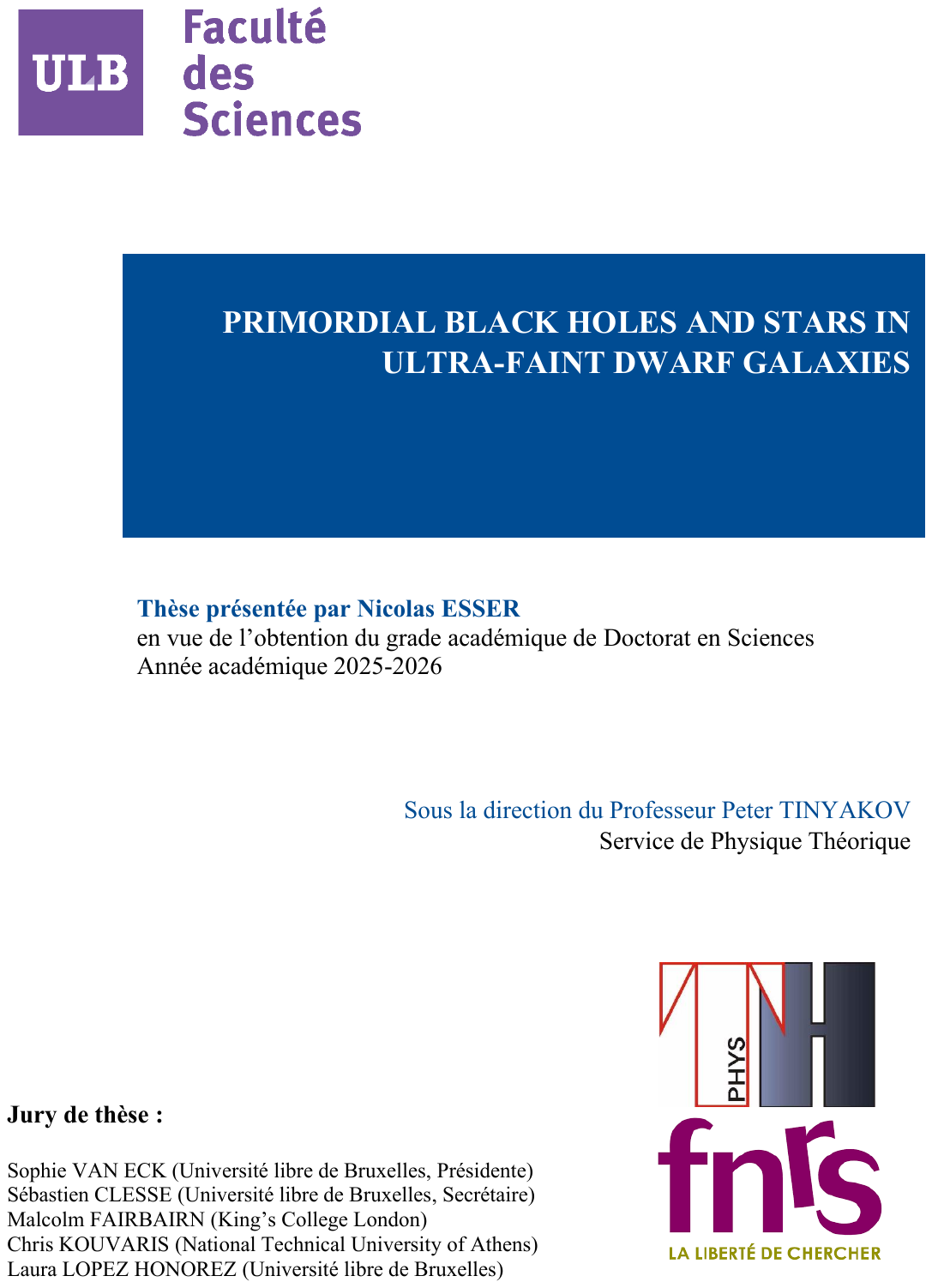}

\include{abstract}

\include{acknowledgements}

\include{notations}

\renewcommand{\chaptername}{Part}
\renewcommand{\contentsname}{Table of Contents}
\setcounter{tocdepth}{1} %

\cleardoublepage
\begingroup %
\hypersetup{linkcolor=black}
\tableofcontents
\endgroup

\setcounter{minitocdepth}{2}

\include{preface}

\include{introduction}

\include{capture}

\include{accretion}

\include{UFDs}

\include{conclusions}

\include{appendix}

\cleardoublepage
\printbibliography[heading=bibintoc,title={Bibliography}]
\clearpage
\let\clearpage\relax
\let\cleardoublepage\relax

\end{document}

%% file: abstract.tex
\cleardoublepage
\chapter*{Abstract}
\markboth{ABSTRACT}{}

The nature of dark matter (DM) is one of the most important open questions in modern physics. Despite decades of experimental and theoretical investigations, its fundamental composition is still unknown. Among the many proposed candidates, primordial black holes (PBHs) constitute a particularly intriguing possibility. While these hypothetical black holes from the early Universe have been excluded from constituting the entirety of the DM over most mass ranges, there remains a window in the asteroid-mass regime, spanning approximately $\sim10^{17}\text{ g}$ to $\sim10^{23}\text{ g}$, in which they could still account for all of it. In this thesis, we develop a new approach to constrain primordial black holes in this window, based on their capture by main-sequence stars and the subsequent destruction of those stars, with the aim of definitively excluding (or, with some luck, discovering) this dark matter candidate.

The first chapter is dedicated to the study of PBH capture by stars. We consider two mechanisms: capture via adiabatic contraction during star formation, and direct capture, in which initially unbound PBHs lose energy as they pass through a star and become bound. We then investigate how captured PBHs continue to lose energy and eventually settle inside stellar objects, primarily due to dynamical friction. The role of external gravitational perturbers in this process is also discussed. Applying these results to main-sequence stars, we find that the probability of PBH capture can approach unity in DM–dominated environments with low velocity dispersions, such as ultra-faint dwarf galaxies.

In the second chapter of this thesis, we study the growth of black holes trapped inside main-sequence stars. Starting from the Bondi accretion framework, we examine the microphysics of the plasma, including nuclear energy generation and energy transport within the accretion flow. We also discuss the role of stellar rotation. Importantly, we consider scenarios in which the black holes orbit within the star rather than remaining fixed at its center. We find that the Bondi solution provides an accurate description for black holes with masses between $\sim10^{21}\text{ g}$ and $\sim10^{29}\text{ g}$. We conclude that black holes with masses $\gtrsim10^{21}\text{ g}$ will either accrete their host stars on timescales much shorter than the age of the Universe or produce sufficient luminosity to leave observable signatures. The case of lighter black holes requires incorporating energy diffusion and convection within the accretion flow, and is left for future work.

In the third and final chapter, we assume that all asteroid-mass PBHs destroy their host stars in a finite time. Based on the observation that more massive stars are more likely to capture PBHs, and are therefore more likely to be destroyed, we investigate how this process modifies the stellar mass function of ultra-faint dwarf galaxies, making it more bottom-heavy. Specifically, we use Hubble Space Telescope data from three such galaxies and compare their color–magnitude diagrams with model stellar populations that account for stellar destruction by PBHs. From this comparative analysis, and given the absence of the predicted signature, we exclude PBHs with masses around $10^{19}\text{ g}$ from constituting more than $\sim 78\%$ of the DM at the $3\sigma$ level. Future dedicated work on PBH capture in binary systems will allow these constraints to be extended to higher masses.

This thesis lays the groundwork for a new approach to constraining primordial black holes. Future theoretical and observational developments will further refine this method and ultimately help close the asteroid-mass window.

\noindent\textbf{Keywords} : dark matter, primordial black holes, main-sequence stars, accretion, ultra-faint dwarf galaxies.

\bigskip
\begin{center}
    \noindent\textcolor{lightgray}{\rule{10cm}{3pt}}
\end{center}
\bigskip

Le problème de la matière noire constitue l’une des questions ouvertes les plus importantes de la physique moderne. Malgré des décennies de recherche, sa nature demeure inconnue. Parmi les différents candidats proposés, les trous noirs primordiaux représentent une possibilité particulièrement intéressante. Bien que ces objets hypothétiques, formés dans l’Univers primordial, aient été exclus comme constituant l’intégralité de la matière noire dans la plupart des gammes de masses, il subsiste une fenêtre dans le régime des masses astéroïdales, s’étendant approximativement de $\sim10^{17}\,\text{g}$ à $\sim10^{23}\,\text{g}$, dans laquelle ils pourraient encore en constituer l'entièreté. Dans cette thèse, nous étudions une nouvelle approche permettant de contraindre les trous noirs primordiaux de masse astéroïdale, basée sur leur capture par des étoiles de la séquence principale, et la destruction de ces étoiles qui en résulte. Notre objectif étant d'exclure définitivement (ou, avec de la chance, de découvrir) les trous noirs primordiaux en tant que candidats à la matière noire.

Le premier chapitre est consacré à l’étude de la capture des trous noirs primordiaux par les étoiles. Nous considérons deux mécanismes : la capture via contraction adiabatique durant la formation stellaire, et la capture directe, dans laquelle des trous noirs initialement non liés perdent de l’énergie lors de leur passage à travers une étoile jusqu’à devenir gravitationnellement liés à celle-ci. Nous étudions ensuite la manière dont les trous noirs capturés continuent à perdre de l’énergie et finissent par plonger au sein des objets stellaires, principalement sous l’effet de la friction dynamique. Le rôle des perturbateurs gravitationnels externes dans ce processus est également discuté. En appliquant ces résultats aux étoiles de la séquence principale, nous démontrons que la probabilité de capture peut atteindre une valeur proche de un dans des environnements dominés par la matière noire et à faible dispersion de vitesses, tels que les galaxies naines ultra-sombres.

Dans le deuxième chapitre de cette thèse, nous étudions la croissance de trous noirs piégés au sein d’étoiles de la séquence principale. En partant du cadre de l’accrétion de Bondi, nous examinons la microphysique du plasma ainsi que la production et le transport d’énergie au sein de la sphère d’accrétion. Nous discutons également du rôle de la rotation stellaire. De manière importante, nous considérons des scénarios dans lesquels les trous noirs orbitent à l’intérieur de l’étoile plutôt que de rester fixés en son centre. Nous montrons que la solution de Bondi fournit une description précise pour des trous noirs de masses comprises entre $\sim10^{21}\,\text{g}$ et $\sim10^{29}\,\text{g}$. Nous concluons que les trous noirs de masse $\gtrsim10^{21}\,\text{g}$ vont soit accréter leur étoile hôte en une échelle de temps très inférieure à l’âge de l’Univers, soit produiront une luminosité suffisante pour laisser une trace observationnelle. Le cas des trous noirs plus légers nécessite d’inclure la diffusion et convection d'énergie au sein du flot d’accrétion, et est laissé pour de futures études.

Dans le troisième et dernier chapitre, nous supposons que tous les trous noirs primordiaux de masse astéroïdale détruisent leurs étoiles hôtes en un temps fini. Sur base du fait que les étoiles les plus massives sont plus susceptibles de capturer des trous noirs primordiaux, et donc d’être détruites, nous étudions comment ce processus modifie la fonction de masse stellaire des galaxies naines ultra-sombres, en les rendant plus pauvres en étoiles de masses élevées. Plus précisément, nous utilisons des données du télescope spatial Hubble portant sur trois de ces galaxies, que nous comparons à des populations stellaires simulées prenant en compte le processus de destruction induit par les trous noirs primordiaux. À partir de cette analyse comparative, et en l’absence de la signature attendue, nous excluons les trous noirs primordiaux de masse $\sim10^{19}\,\text{g}$ comme constituant plus de $\sim 78\%$ de la matière noire à un niveau de confiance de $3\sigma$. De futurs travaux dédiés à la capture des trous noirs primordiaux dans les systèmes binaires permettront d’étendre ces contraintes à des masses plus élevées.

Bien que des travaux théoriques et observationnels supplémentaires soient nécessaires afin d’affiner et d’étendre ces contraintes, cette thèse jette les bases d’une nouvelle approche permettant de contraindre les trous noirs primordiaux de masses astéroïdales.

\noindent\textbf{Mots-clefs} : matière noire, trous noirs primordiaux, étoiles de la séquence principale, accrétion, galaxies naines ultra-sombres.

%% file: acknowledgements.tex
\cleardoublepage
\chapter*{Acknowledgements}
\markboth{ACKNOWLEDGEMENTS}{}

These four years of my PhD have been an incredible journey, and I would like to thank the people who shared it with me.

It is no surprise that my first thanks go to Professor Peter Tinyakov. Peter, thank you for guiding me when I was lost, for your patience when I lacked it, and for your encouragement when I needed it most. Thank you for giving me the opportunity to pursue my dream and for your constant support along the way. You gave me the freedom to explore my own ideas (in particular when I drifted strongly toward astro' topics), while always being available for discussion whenever needed. Thank you for making this journey so enjoyable, filled with jokes and anecdotes. Learning with someone as passionate as you has been a privilege. You have made this PhD a truly remarkable experience. You helped shape the physicist I am today; I cannot thank you enough for that.

Next, I would like to thank my (inter)national collaborators and colleagues: Sven, Raphaël, Carrie, Thibault, Earl, Andy, and many others, too numerous to name individually. Thank you for the valuable discussions and for helping me learn and improve. I am also grateful to all the wonderful people I met at conferences and schools, who showed me just how welcoming the physics community can be. A special thanks goes to Dominic. Thank you for being such a great conference buddy, always open to professional and personal discussions. I hope our paths will cross again soon.

I would also like to thank all the past and present members of the PhysTH group for providing such a friendly and stimulating work environment, enriched by many diverse and interesting personalities. Parmi les permanents, Sébastien mérite des remerciements tout particuliers, pour sa positivité, son dévouement à la cause des PBHs, et d’être un excellent professeur Cosmo avec qui j’ai eu le plaisir de partager la scène.

Bien sûr, parmi les membres du groupe, les personnes avec qui j’ai partagé mon bureau occupent une place particulière. Merci à Eleni et Quentin de m’avoir accueilli si chaleureusement lorsque j’ai initialement rejoint le groupe. Merci aussi à Simon, notamment pour m’avoir évité la solitude avant 10h au bureau. Merci aussi à Virgile, même si l'on a pas partagé de bureau, c'est tout comme.

Jean mérite des remerciements tout particuliers. Merci d’avoir été un super partenaire de bureau pendant plus de deux ans, et d’avoir si souvent supporté mon manque de conversation au profit de toujours plus de travail. Merci aussi d’avoir partagé toutes ces chouettes expériences de vulgarisation scientifique avec moi (et les séances de soudure qui vont avec). Et pas merci pour Mario Kart, tu gagnes trop souvent.

Bien entendu, merci aussi à $\braket{\text{Dark}|\text{Nico}^2}$ de partager cette aventure depuis presque 8 ans. Des labos de bac2 à la thèse dans le service, jusqu'au partage de bureau cette année, ce fût un véritable plaisir d'échanger et de grandir (et occasionellement de boire des coups) avec toi toutes ces années. La superposition d'états qui nous est attribuée est une belle preuve que tu as énormément contribué à mon parcours, merci pour tout.

Viennent ensuite les personnes qui m’ont accompagné avant la thèse. Je pense en particulier à Jules, Pierre et Merlin, avec qui j’ai débuté ces études. Sans oublier Louise, bien sûr, merci d’avoir rendu ces quelques années d'apprentissage si plaisantes. Parmi les autres personnes que j’ai croisées dans mon parcours à l’ULB, la team du NO6 mérite aussi un big up pour les quelques bons moments passés ensemble.

À mes amis scouts, d’hier et d’aujourd’hui, trop nombreux pour tous vous citer, merci d’avoir fait de moi un être social, merci pour les nombreux souvenirs d’enfance (et pas que), et plus généralement de réussir à me faire penser à autre chose que la physique quand j'en ai besoin. Gros bisous à Sami et Laura en particulier, vous croiser me fait toujours tant plaisir.

À mes colocataires, Clément et Kélian, cinq ans sous le même toit. Quelle aventure. Merci d’avoir animé ces dernières années. Merci de m’avoir laissé faire des calculs bien trop souvent, d’avoir supporté mes nombreux retours du bureau l’esprit ailleurs, et d’avoir égayé mes soirées et mes week-ends. Merci d’être mes meilleurs amis.

À mes grands-mères, vous représentez pour moi des havres de paix. Merci de m’avoir accueilli à de nombreuses reprises au cours de ces longues études, ainsi que pour votre infinie gentillesse et bienveillance.

À mes frères, merci d’avoir occupé l’enfant trop vite ennuyé que j’étais, et de m’avoir chacun transmis un peu de vous pour faire de moi ce que je suis aujourd’hui. A mes parents, c'est avant tout l'enfant de 10 ans, des étoiles pleins les yeux et qui rêvait d'étudier l'Univers, qui vous remercie. Merci de m'avoir tant soutenu toutes ces années.

Marine, merci d’être ma complice dans les moments de bonheur, et à mes côtés face à toutes les difficultés. Merci pour ta lumière, qui illumine chaque chose quand je suis auprès de toi.

\begin{center}
    \noindent\textcolor{lightgray}{\rule{10cm}{3pt}}
\end{center}
\noindent \textit{The author acknowledges the support of the Fonds de la Recherche Scientifique – FNRS through a FRIA grant over the period 2022-2026.}
\begin{center}
    \noindent\textcolor{lightgray}{\rule{10cm}{3pt}}
\end{center}

%% file: notations.tex
\cleardoublepage
\chapter*{Constants, parameters and acronyms}
\markboth{ACRONYMS}{}

\begin{flushleft}
{\renewcommand{\arraystretch}{1.2}\begin{tabular}{l r|l}
\multicolumn{3}{l}{{\LARGE\textbf{Constants and parameters}}} \\[10pt]
Gravitational constant & $G$ & $6.67\times10^{-11}\text{ m}^3\text{ kg}^{-1}\text{ s}^{-2}$ \\
Speed of light & $c$ & $3\times10^8\text{ m}\text{ s}^{-1}$ \\
Boltzmann constant & $k_B$ & $1.38\times10^{-23}\text{ m}^2\text{ kg}\text{ s}^{-2}\text{ K}^{-1}$ \\
Planck constant & $h$ & $6.63\times10^{-34}\text{ m}^2\text{ kg}\text{ s}^{-1}$ \\
Reduced Planck constant & $\hbar$ & $h/2\pi=1.05\times10^{-34}\text{ m}^2\text{ kg}\text{ s}^{-1}$ \\
Stefan--Boltzmann constant & $\sigma_B$ & $\pi^2k_B^4/60c^2\hbar^3=5.67\times10^{-8}\text{ kg}\text{ s}^{-3}\text{ K}^{-4}$ \\
Vacuum permittivity & $\epsilon_0$ & $8.85\times10^{-12}\text{ m}^{-3}\text{ kg}^{-1}\text{ s}^{2}\text{ C}^2$ \\
Proton mass & $m_p$ & $1.67\times10^{-27}\text{ kg}$ \\
Electron mass & $m_e$ & $9.11\times10^{-31}\text{ kg}$ \\
Elementary charge & $q$ & $1.6\times10^{-19}\text{ C}$ \\
Thomson cross-section & $\sigma_T$ & $8\pi\left(q^2/4\pi\epsilon_0 m_e c^2\right)^2/3=6.65\times10^{-29}\text{ m}^2$ \\
Sun radius & $R_\odot$ & $6.95\times10^8\text{ m}$ \\
Sun mass & $M_\odot$ & $2\times10^{30}\text{ kg}$ \\
Sun luminosity & $L_\odot$ & $3.8\times 10^{33}\text{ erg}\text{ s}^{-1}$\\
Astronomical unit & $\text{AU}$ & $1.5\times10^{11}\text{ m}$ \\
Parsec & $\text{pc}$ & $3.09\times10^{16}\text{ m}$ \\
Erg & $\text{erg}$ & $10^{-7}\text{ J}$ \\
Gigaelectronvolt & $\text{GeV}$ & $1.6\times10^{-10}\text{ J}$ \\
\end{tabular}}
\end{flushleft}
\clearpage

\begin{flushleft}
{\renewcommand{\arraystretch}{1.2}\begin{tabular}{l|l}
\multicolumn{2}{l}{{\LARGE\textbf{Acronyms}}} \\[10pt]
\textbf{ABC} & Approximate Bayesian Computation \\
\textbf{ACS} & Advanced Camera for Surveys \\
\textbf{BH} & Black Hole \\
\textbf{BPL} & Broken Power-Law \\
\textbf{CMB} & Cosmic Microwave Background \\
\textbf{CMD} & Color-Magnitude Diagram \\
\textbf{DM} & Dark Matter \\
\textbf{EoS} & Equation of State \\
\textbf{GW} & Gravitational Wave \\
\textbf{HRD} & Hertzsprung--Russell Diagram \\
\textbf{HST} & Hubble Space Telescope \\
\textbf{IMF} & Initial Mass Function \\
\textbf{LN} & Log-Normal \\
\textbf{LoS} & Line of Sight \\
\textbf{MS} & Main Sequence \\
\textbf{MW} & Milky Way \\
\textbf{NS} & Neutron Star \\
\textbf{NSE} & Nuclear Statistical Equilibrium \\
\textbf{PBH} & Primordial Black Hole \\
\textbf{PDMF} & Present-Day Mass Function \\
\textbf{QCD} & Quantum ChromoDynamics \\
\textbf{SMC} & Sequential Monte Carlo \\
\textbf{UFD} & Ultra-Faint Dwarf galaxy \\
\textbf{WD} & White Dwarf \\
\end{tabular}}
\end{flushleft}

%% file: preface.tex
\cleardoublepage
\chapter*{Preface: the dark matter problem}
\markboth{PREFACE}{}
\addcontentsline{toc}{chapter}{Preface}
\mtcaddchapter

The first appearance of the term “dark matter” dates back to 1933. In that year, Zwicky studied the dynamics of galaxies in the Coma Cluster \cite{Zwicky}. Using the virial theorem, he inferred the cluster’s total mass from measurements of the individual radial velocities of several of its constituent galaxies. The value he obtained was far larger than what could be accounted for by the luminous matter observed in the system. He therefore suggested that the Coma Cluster must contain a dominant component of invisible -- or dark -- matter.

In the following century, evidence for the existence of dark matter became ubiquitous across a wide range of cosmological scales and epochs \cite{Bertone_2016}. Although alternative theories exist, such as modified gravity \cite{Mond}, the central role of dark matter in the standard $\Lambda$CDM cosmological model \cite{Kolb_and_Turner}, together with its necessity for explaining key observations such as the Bullet Cluster \cite{Clowe_2006}, quickly established it as an essential component of our understanding of the Universe, where it constitutes roughly $\sim27\%$ of the total energy budget \cite{Planck_2020}.

Unfortunately, after decades of research, the nature of dark matter is still unknown. Although dozens of candidates have been proposed -- most of them arising from extensions of the Standard Model of particle physics -- no convincing evidence for any of them has yet been found \cite{Bertone_2004}. Today, nearly a century after the first indirect indications of its existence, uncovering the true nature of this mysterious substance remains one of the most fundamental open problems in modern physics.

This ongoing challenge has prompted researchers to consider other avenues. Among these is the hypothesis that dark matter may consist of primordial black holes \cite{Carr}: a population of black holes that would have formed in the early Universe, shortly after the Big Bang, and that could still populate space today. These black holes, because they naturally exhibit the key properties of cold dark matter -- stability, non-relativistic velocities, and purely gravitational interactions -- make compelling candidates for this elusive component of the Universe.

This thesis focuses on primordial black holes as a dark matter candidate and aims to advance our understanding of their viability as a solution to this longstanding cosmological puzzle.

%% file: introduction.tex
\cleardoublepage
\chapter*{Introduction}
\markboth{INTRODUCTION}{}
\thispagestyle{fancy}
\pagestyle{fancy}

\renewcommand{\thechapter}{I}
\addcontentsline{toc}{chapter}{Introduction}
\mtcaddchapter 
\vfill
\begingroup %
\hypersetup{linkcolor=black}
\minitoc
\endgroup
\clearpage

\setcounter{figure}{0}
\renewcommand{\thefigure}{\thechapter.\arabic{figure}}

\section{Primordial black hole formation}
The idea of primordial black holes (PBHs) dates back to the late 1960's. Zel'dovich and Novikov \cite{zeldovich} proposed that density fluctuations in the early Universe could collapse to form black holes. They initially concluded that such objects were unlikely, arguing that they would rapidly accrete their surroundings and grow to unrealistically large masses. However, their calculation neglected the effect of cosmic expansion. In the early 1970's, Hawking \cite{Hawking71} and Carr \cite{Carr_1974} revisited the problem in an expanding Universe and showed that primordial black holes would, in fact, experience very limited growth, thereby making their existence a credible possibility.

In the most basic scenario, PBHs are formed from the collapse of density fluctuations in the early Universe. A black hole forms when a mass $M$ is compressed into a radius equal to its Schwarzschild radius $R_s=2GM/c^2$. This corresponds to a density threshold for collapse equal to $\rho\sim c^6/(G^3M^2)$. After the Big Bang, the Universe expands and the cosmological density decreases with time roughly as $\rho\sim 1/(Gt^2)$. Therefore, assuming fluctuations of $\mathcal{O}(1)$, the mass of a black hole formed from the collapse of an overdense region is obtained by matching these two densities \cite{Carr_2022},
\begin{equation}
    M\sim\frac{c^3 t}{G}\sim10^{15}\left(\frac{t}{10^{-23}\text{ s}}\right)\text{ g}.
\end{equation}
Thus, the mass of a primordial black hole formed at cosmic time $t$ is naturally set by the horizon mass at that time and scales linearly with time. In particular, density fluctuations collapsing at the Planck epoch would produce black holes of Planck mass, $M \sim M_\text{pl} \simeq 10^{-5}\ \text{g}$. Regions collapsing during the electroweak phase of the Universe would form black holes with masses around $10^{20}\ \text{g}$, while those formed at the QCD phase transition would have masses on the order of a solar mass. This is illustrated on a timeline in Fig.~\ref{fig:timeline}.
\begin{framedfigure}
	\includegraphics[width=\linewidth]{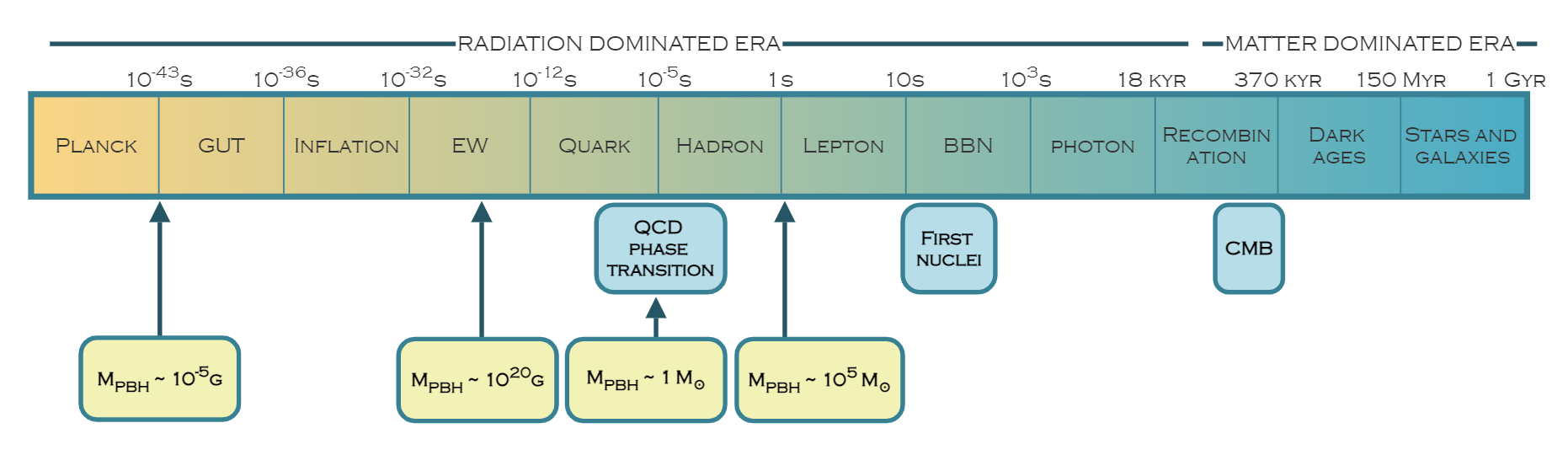}
	\caption{Timeline of the early Universe, indicating the typical mass of primordial black holes formed during selected cosmological epochs.}
    \label{fig:timeline}
\end{framedfigure}

The standard scenario of PBH formation, however, faces an important challenge. A density fluctuation, characterized by the overdensity $\delta \equiv (\rho - \bar{\rho}) / \bar{\rho}$, where $\rho$ is the density of the overdense region and $\bar{\rho}$ is the average density of the Universe, must have a total mass exceeding the Jeans mass for gravity to overcome pressure and trigger the contraction of the region. Analytical and numerical studies indicate that the overdensity required to form a black hole must exceed a threshold of $\delta_c \simeq 0.4$ (see e.g. \cite{Carr} and references therein). However, while we have no direct measurements of density fluctuations prior to the recombination epoch, observations show that fluctuations at the CMB scale are of order $\delta \sim 10^{-5}$. In the standard inflationary model, these fluctuations are generated by the power spectrum of curvature perturbations, which must therefore be significantly enhanced at smaller scales to produce primordial black holes. 

To address or circumvent this problem, one must either rely on strong fine-tuning or invoke new physics beyond the standard model. In this regard, numerous ideas have been introduced in recent years, and primordial black hole formation scenarios have become highly diverse (see e.g. \cite{Escriva_2024} and references therein for a non-exhaustive list). From a theoretical perspective, their existence is therefore far from ruled out, thereby motivating complementary phenomenological studies of their potential effects on the observable Universe.

\section{Constraints on primordial black holes}

Over the past 50 years, the possibility that PBHs constitute (part of) the dark matter (DM) has been extensively tested. Unfortunately, no decisive detection has yet been made, leading instead to increasingly stringent constraints on their allowed abundance (see, however, the “positivist perspective” review \cite{PBH_positivist}, which discusses the current positive indications for the existence of PBHs).

In the most commonly studied scenarios, primordial black holes are expected to possess negligible electric charge \cite{Araya_2023} and spin \cite{Mirbabayi_2020,Luca_2019}, so that they are fully characterized by a single parameter: their mass. Consequently, existing constraints are typically presented in terms of the allowed PBH fraction of the total DM abundance, $f_\text{PBH}=\Omega_\text{PBH}/\Omega_\text{DM}$, plotted as a function of their mass. An overview of the principal constraints is provided in Fig.~\ref{fig:multiconstraints}.
\begin{framedfigure}
            \includegraphics[width=\linewidth]{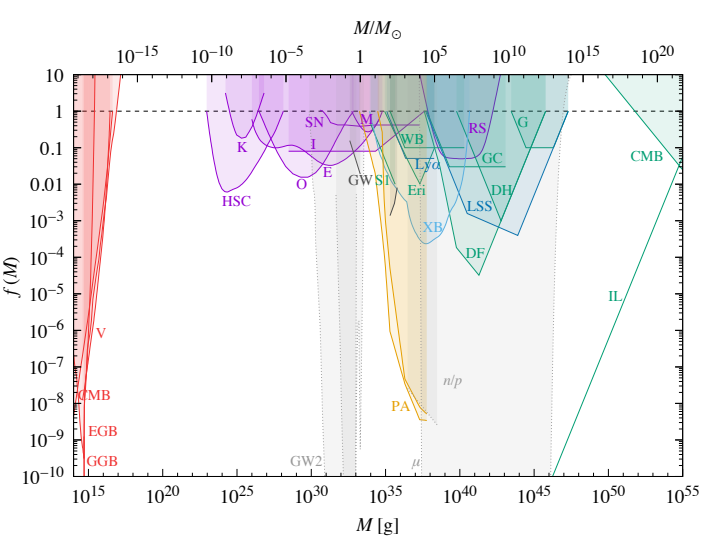}
            \caption{Existing constraints on the PBH abundance, with $f(M)\equiv\Omega_\text{PBH}/\Omega_\text{DM}$ the fraction of the DM in PBHs. Constraints arising from evaporation ({\textcolor{red}{red}}), lensing ({\textcolor{Mulberry}{magenta}}), dynamical effects ({\textcolor{PineGreen}{green}}), gravitational waves ({\textcolor{darkgray}{black}}), present-day accretion ({\textcolor{cyan}{light blue}}), CMB distortions ({\textcolor{Dandelion}{orange}}), large-scale structure ({\textcolor{MidnightBlue}{dark blue}}) and background effects ({\textcolor{lightgray}{gray}}). Figure taken from \cite{Carr}.}
            \label{fig:multiconstraints}
\end{framedfigure}

Let us briefly review the main constraints on primordial black holes. Details can be found in e.g. \cite{Carr} and references therein. This list is not exhaustive but reflects the current status of widely accepted constraints within the scientific community.

In \textcolor{red}{red} are shown the evaporation constraints on PBHs. According to the Hawking evaporation process, black holes evaporate at a rate scaling as $dM/dt\propto M^{-2}$ \cite{Hawking_evapo}. Consequently, evaporation is negligible for massive black holes but extremely efficient for light ones. The lightest PBHs would have fully evaporated before today and therefore cannot account for the dark matter observed in nearby systems. For somewhat heavier PBHs, evaporation proceeds more slowly but remains strong enough to produce high-energy particles, some of which should be detected on Earth. This leads to stringent constraints up to masses of a few $\times$ $10^{17}\text{ g}$, above which evaporation rapidly becomes irrelevant.

Interestingly, recent work has suggested that Hawking evaporation may cease once a black hole has lost at most half of its initial mass, due to the so-called "memory burden" effect \cite{Dvali_2020}. If correct, this mechanism could reopen viable parameter space for very low-mass PBHs as dark matter candidates \cite{Thoss_2024}.

Lensing constraints on PBHs are shown in \textcolor{Mulberry}{magenta}.
Unlike most DM candidates, primordial black holes are macroscopic compact objects. As a result, their passage in front of bright sources, such as (but not limited to) stars, produces gravitational lensing effects. In particular, microlensing events, which induce characteristic fluctuations in the photometric light curves of these sources, should have been detected by time-domain surveys such as the pioneering OGLE \cite{Niikura_2019} and MACHO \cite{Alcock_2001}, which monitored the Milky Way (MW) and its surroundings. These surveys have indeed observed microlensing events, but not in the numbers required for PBHs to constitute the entirety of the dark matter in the corresponding mass range. Lensing constraints become effective at masses around $\sim 10^{23}\,\text{g}$ and extend up to black holes far heavier than the Sun, typically limiting PBHs to at most $\sim 1$–$10\%$ of the DM across this interval. See \cite{Green_2026} for a recent review on stellar microlensing by PBHs. 

Constraints arising from the dynamical effects of PBHs are displayed in \textcolor{PineGreen}{green}. If primordial black holes exist and are sufficiently massive, they would inject energy into various bound gravitational systems during close passages or while orbiting within them. Such systems include wide binaries, the Galactic disk, globular clusters, and others. This energy injection would induce significant morphological changes, or even disrupt these systems entirely, thereby placing limits on the allowed PBH abundance. These dynamical arguments typically constrain PBHs with masses above roughly a solar mass. A particularly strong bound, reaching $f_\text{PBH} \lesssim 10^{-4}$ around $10^8\,M_\odot$, arises from dynamical friction \cite{Carr_1999}: PBHs this massive, if present in the Galactic halo, would exchange energy with stars and gradually sink toward the Galactic center.

The gravitational-wave constraints on PBHs are shown in \textcolor{darkgray}{black}. The advent of gravitational-wave (GW) astronomy, beginning with the first detection in 2015 of a binary black hole merger by the LIGO-Virgo collaboration \cite{Abbott_2016}, renewed scientific interest in primordial black holes. Since then, tens of confirmed GW events have been observed, with hundreds more expected in the coming years \cite{Abbott_2020_prospects}. The rate of these events can be used to constrain the abundance of PBHs. However, such constraints are subject to significant astrophysical uncertainties, including assumptions about the initial clustering of primordial black holes, their subsequent binary formation (and disruption) channels, and the details of their mass function \cite{Raidal_2024_book}.

At the same time, gravitational-wave astronomy offers probably the most promising avenue for the direct detection of primordial black holes: namely, the observation of mergers involving subsolar-mass compact objects, which cannot form through standard stellar evolution and would therefore likely be of primordial origin. Although candidate subsolar events have already been reported (se e.g. \cite{Morras_2023,Prunier_2023}), their significance is not yet sufficient for a firm detection. The next generation of gravitational-wave detectors, such as the Einstein telescope \cite{Punturo_2010}, will be able to probe deeply into the subsolar-mass regime and dramatically improve sensitivity to PBH mergers.

Constraints arising from accretion onto primordial black holes are shown in \textcolor{cyan}{light blue} and \textcolor{Dandelion}{orange}. The former corresponds to constraints from accretion at the present epoch: PBHs moving through the interstellar medium would accrete ambient gas and, in doing so, emit high-energy X-ray photons that could be detected on Earth \cite{Inoue_2017}. The latter corresponds to PBHs accreting much earlier in cosmic history, between recombination and reionization. Accreting PBHs during this epoch would heat the surrounding gas, altering the local ionization fraction and therefore the optical depth of cosmic microwave background (CMB) photons, which would in turn reach us with additional distortions. These effects lead to extremely strong constraints, excluding PBHs from contributing more than $f_\text{PBH} \simeq 10^{-8}$ around $1000\,M_\odot$. However, both types of accretion constraints typically rely on simplified Bondi-like accretion prescriptions (see Sec.~\ref{sec:Bondi}), which are certainly idealized. Recent analyses incorporating more realistic accretion physics tend to relax the CMB-based constraints \cite{Facchinetti_2022,Agius_2024}.

Constraints arising from the formation of large-scale structures are shown in \textcolor{MidnightBlue}{dark blue}. In the standard picture, such structures form from density fluctuations in the early Universe. However, if heavy primordial black holes exist, they would also contribute to the seeding of large-scale structures (e.g. galaxies and galaxy clusters). Requiring that these structures do not form earlier than expected in standard $\Lambda\text{CDM}$ cosmology and in agreement with high-redshift observations places bounds on the on the fraction of heavy PBHs that can form \cite{Carr_2018}, excluding them from making the entirety of the DM up to a mass of $10^{14}\,M_\odot$.

It is important to note that most existing constraints on primordial black holes assume a monochromatic mass function and that PBHs do not cluster into dense pockets. In reality, however, PBHs may exhibit both of these characteristics \cite{Carr_1975,Clesse_2016}, which can significantly affect the derived constraints \cite{Garcia-Bellido_2017,Carr_2017,Bellomo_2018}. More generally, any constraint on PBHs relies on various assumptions, which can be revisited and refined as new ideas and observations emerge, and should not be considered absolute.

There are two regions in which primordial black holes could, in principle, be as abundant as all of the dark matter: a very-high mass range around $10^{15}\,M_\odot$, and a lower mass range between $\sim 10^{-16}\,M_\odot$ ($2\times10^{17}\,\text{g}$) and $\sim 10^{-10}\,M_\odot$ ($2\times 10^{23}\,\text{g}$). The former range is not relevant for the dark matter problem, as PBHs in this regime would be heavier than entire galaxies, where dark matter is regularly inferred. Therefore, only the lower mass range remains viable for PBHs as a DM candidate.

\section{The open asteroid-mass window}
The remaining open window between $\sim 10^{17}\text{ g}$ and $\sim10^{23}\text{ g}$ has been called the “asteroid-mass” range, although actual asteroids typically occupy only the lower end of this mass interval \cite{Carry_2012}. Unlike these macroscopic objects, primordial black holes in this range would be extremely compact, as indicated by their tiny Schwarzschild radius,
\begin{equation}
    R_s=\frac{2GM}{c^2}\simeq1.5\times 10^{-10}\text{ m}\left(\frac{M}{10^{20}\text{ g}}\right).
\end{equation}
Consequently, individual PBHs of these masses are very difficult to probe and, unlike their even lighter cousins, are not expected to undergo significant evaporation. Constraining asteroid-mass primordial black holes is therefore particularly challenging. As a result, they have attracted considerable interest within the scientific community, both from a phenomenological perspective and with respect to their formation (see e.g. \cite{Franciolini_2022}).

\subsection{Status of the window}

A first, general approach to constrain asteroid-mass PBHs is to relax the monochromatic assumption. PBHs are expected to be produced with an extended mass distribution (see e.g. \cite{Carr_1975,Niemeyer_1998,Kannike_2017,Gow_2022}). Depending on the shape of this distribution, constraints derived under the monochromatic assumption broaden accordingly \cite{Carr_2017,Bellomo_2018}. In particular, if the mass function is sufficiently extended, asteroid-mass PBHs will be accompanied by either evaporating PBHs or planetary-mass PBHs. If the mass function is known, constraints on one of these populations can therefore be translated into bounds on PBHs in the asteroid-mass range. However, significant uncertainty remains regarding the true PBH mass function, and this uncertainty propagates into the resulting constraints. Nonetheless, even when allowing for extended mass functions, current results suggest that for realistic PBH mass distributions, part of the asteroid-mass window remains viable \cite{Gorton_2024}.

It has also been attempted to extend existing evaporation constraints to higher masses \cite{Laha_2020,Coogan_2021}, for example through more detailed theoretical calculations of Hawking evaporation from asteroid-mass PBHs \cite{Koivu_2024}. Observational predictions have likewise been made for future gamma-ray telescopes \cite{Ray_2021}, which could exclude PBHs via evaporation up to masses of $\sim7\times10^{17}\text{ g}$. Similarly, lensing constraints could in principle be extended to lower masses \cite{Tamta_2024}, although the absence of dedicated observations currently prevents these bounds from being applied. It has also been proposed that gamma-ray bursts could serve as sources, with their lensing by asteroid-mass PBHs producing interference patterns in the energy spectrum (i.e. femtolensing) \cite{Barnacka_2012}. However, it was later argued that the finite size of gamma-ray bursts would, in most cases, cause decoherence in these patterns, thereby preventing their non-observation from constraining PBHs \cite{Katz_2018}. Nevertheless, alternative observational strategies could still be pursued in the future; for example, measuring the gravitational lensing parallax of these gamma-ray bursts \cite{Fedderke_2025}.

Recently, it has also been proposed to search for the passage of asteroid-mass PBHs through the Solar System via the gravitational perturbations they would induce on the precisely measured ephemerides of planetary bodies \cite{Tran_2024,Thoss_2024_grav}. However, these ideas are still in their infancy, and substantial theoretical and experimental work is required before robust conclusions can be drawn.

Finally, another potential avenue for constraining asteroid-mass PBHs involves their capture by, or passage through, stars and stellar remnants.

\subsection{Primordial black holes and stars}
Stars are extremely abundant, with around a hundred billion in the Milky Way alone. They are also, for the most part, well understood and extensively observed. As a result, they have long been used to probe a variety of dark matter candidates, among which primordial black holes are no exception.

In fact, in his original paper on primordial black holes \cite{Hawking71}, Hawking already suggested that light PBHs could reside at the center of stars such as the Sun. This idea resurfaced multiple times over the following decades. Indeed, models of stars containing central black holes have been explored for over fifty years \cite{Osti_1975,Markovic_rotation,Markovic_convection,Begelman_2008,Bellinger_2023,Caplan_2023}, most notably in the context of the solar neutrino problem, which was later resolved through the discovery of neutrino oscillations \cite{Fukuda_1998}. 

On the other hand, the idea of using stars as detectors for PBHs emerged in the 2000's. Early work \cite{zhilyaev_2007} suggested that PBH–star collisions could produce detectable gamma-ray bursts. It was also proposed \cite{roncadelli_2009} that most stars in the Milky Way disk should capture light primordial black holes, if they exist, and subsequently be destroyed, thereby imposing constraints on all PBHs below a certain mass threshold. However, a more rigorous analysis \cite{Abramowicz_2008} later ruled out the conclusions of both studies.

In 2012, Capela, Pshirkov, and Tinyakov proposed that neutron stars (NSs) and white dwarfs (WDs) could capture primordial black holes, which would then rapidly accrete the stellar material, ultimately converting the stars into black holes  \cite{Tyniakov2013SF,Tinyakov2013NS,Tyniakov2014SF}. They further argued that the very existence of NS and WD in globular clusters -- some of which were thought to be DM-dense at the time -- could therefore be used to place constraints on PBHs as a dark matter candidate. These constraints are displayed in Fig.~\ref{fig:constraints_capela}.
\begin{framedfigure}
    \begin{minipage}{0.49\linewidth}
        \includegraphics[width=\linewidth]{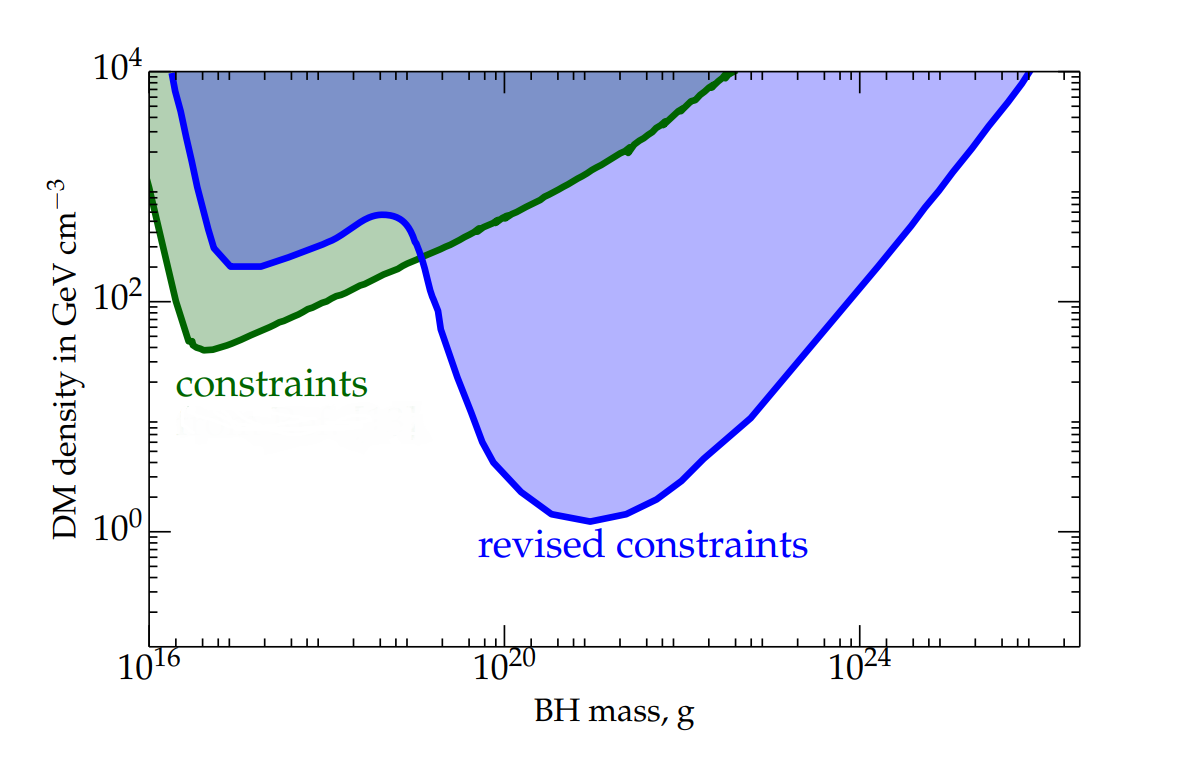}
    \end{minipage}
    \hfill
    \begin{minipage}{0.49\linewidth}
        \includegraphics[width=\linewidth]{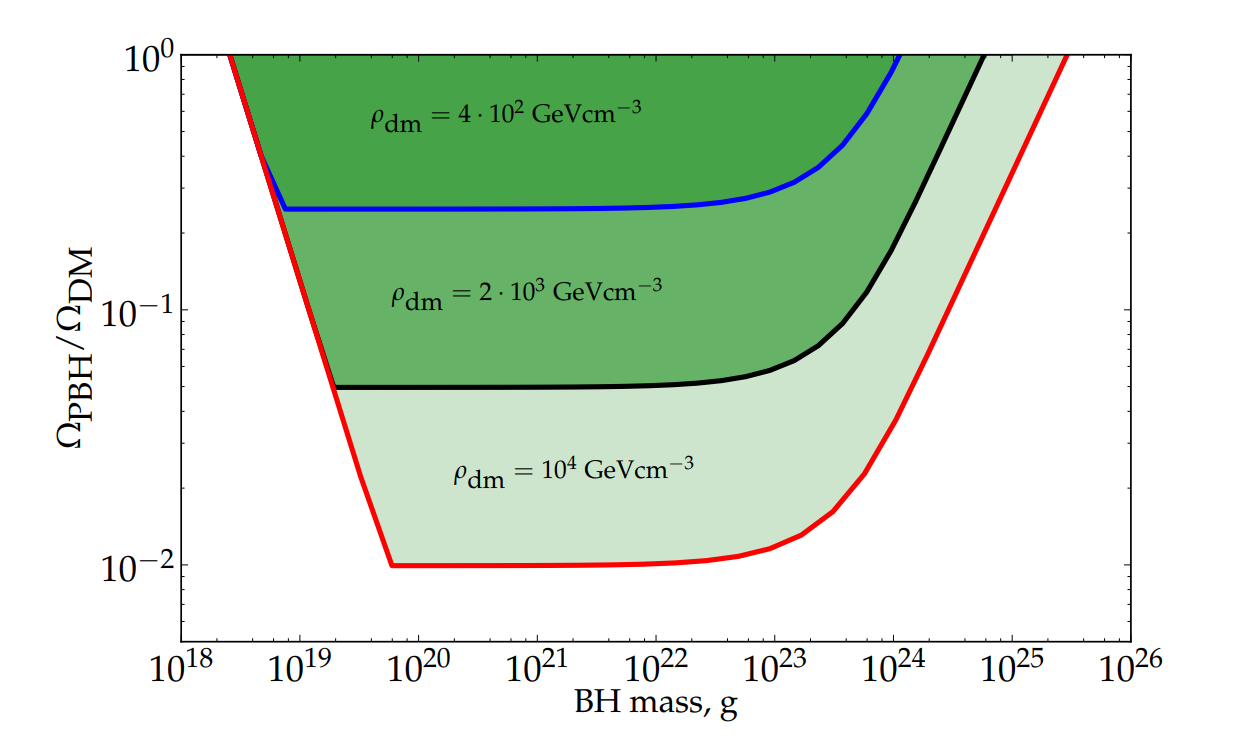}
    \end{minipage}
    \caption{Constraints on PBH abundance from capture by NS and WD, from \cite{Tyniakov2013SF,Tinyakov2013NS,Tyniakov2014SF}. In the left panel, the constraints are presented under the assumption that PBHs constitute all of the DM, and are therefore shown as a function of the total DM density. In the right panel, the constraints assume fixed values of the DM density and are displayed as a function of the fraction of DM in the form of PBHs. See the original papers for details.}
    \label{fig:constraints_capela}
\end{framedfigure}

However, it was later shown that globular clusters do not contain significant amounts of dark matter, thereby invalidating the limits derived in those studies. More importantly, these constraints rely on the observation of white dwarfs or neutron stars in DM-dominated environments with low velocity dispersion. In practice, however, such faint stellar remnants can only be observed in the solar neighborhood (with the exception of pulsars near the Galactic center), where the capture rate is too low to yield meaningful constraints on PBHs.

On the theoretical side, the calculations underlying neutron star capture and destruction by PBHs -- and the resulting constraints -- have been improved and revised multiple times (see e.g. \cite{Genolini_2020,Holst_2025}). However, in the absence of a direct observation, these constraints remain purely hypothetical. Other stellar-based constraints on the asteroid-mass range have also been proposed, including the $r$-process enrichment of galaxies resulting from the destruction of their neutron stars by PBHs \cite{Fuller_2017}, supernovae triggered by PBHs passing through white dwarfs \cite{Graham_2015}, transient radio bursts from PBHs traversing neutron stars \cite{Abramowicz_2018}, and gamma-ray bursts or microquasars from compact objects converted into black holes by PBHs \cite{Takhistov_2018,Takhistov_2019}. Unfortunately, due to the not-yet fully understood astrophysical mechanisms on which these constraints rely, they remain tentative at present \cite{Montero_Camacho_2019}.

\section{Contents of this thesis}
While most recent studies on asteroid-mass primordial black holes interacting with stars have focused on stellar remnants, very little work has explored their potential interactions with main-sequence (MS) stars. Yet MS stars offer two key advantages over compact objects: they are far more abundant, and they can be observed at much greater distances, with some individual stars resolved even in environments as distant as the Milky Way's satellite galaxies, located tens to hundreds of kiloparsecs from us. This constitutes the primary motivation for this thesis, whose main objective is to investigate the use of main-sequence stars as detectors of primordial black holes. The research conducted during this PhD is organized into three main parts, corresponding to the three chapters of the thesis.

In Chapter \ref{chap:capture}, we build upon the work of Capela et al. \cite{Tyniakov2013SF,Tinyakov2013NS,Tyniakov2014SF} and revisit the mechanisms of primordial black hole capture by stars. We study two scenarios for forming bound PBH-star systems: direct capture and capture during star formation. We then analyze the subsequent energy loss -- through dynamical friction and gravitational-wave emission -- of PBHs on bound orbits around stars. We also consider the effects of external perturbers on the PBHs orbits. These calculations are then applied to the specific case of PBH capture by main-sequence stars.

In Chapter \ref{chap:accretion}, we study the accretion of stars infected by small black holes. We carefully describe the Bondi accretion scheme and examine the underlying assumptions, including the microphysics of the stellar plasma, energy transport via diffusion, and nuclear reactions near the growing black hole. From these, we determine the regime in which Bondi accretion applies. We also analyze the effect of black hole motion on the accretion process and discuss the future directions to be pursued in this domain.

In Chapter \ref{chap:constraints}, we study ultra-faint dwarf galaxies (UFDs) as probes of asteroid-mass PBHs. Building on the results of the previous chapters, we investigate how PBH capture, and the subsequent destruction of stars, affect these systems. Using the stellar mass dependence of PBH capture, we construct a new observable based on changes in the stellar mass function of UFDs. We apply it to Hubble Space Telescope (HST) observations of three ultra-faint dwarf galaxies, and derive constraints on asteroid-mass primordial black holes.

\begin{center}
    \noindent\textcolor{lightgray}{\rule{10cm}{3pt}}
\end{center}

The content of this thesis is based on the following publications:
\begin{enumerate}
    \item \textbf{Esser, Nicolas}; Tinyakov, Peter.
    \textit{``Constraints on primordial black holes from observation of stars in dwarf galaxies''.}\\ \href{https://doi.org/10.1103/PhysRevD.107.103052}{\color{bluegrey} {\textit{Physical Review D}}}, Volume 107, May 2023, 103052,  arXiv:2207.07412
    
    \item \textbf{Esser, Nicolas}; De Rijcke, Sven; Tinyakov, Peter. \textit{''The impact of primordial black holes on the stellar mass function of ultra-faint dwarf galaxies''.}\\ \href{https://doi.org/10.1093/mnras/stae147}{\color{bluegrey} {\textit{Monthly notices of the Royal Astronomical Society}}}, Volume 529, Issue 1, March 2024, Pages 32–40, arXiv:2311.12658
    
    \item \textbf{Esser, Nicolas}; Filion, Carrie; De Rijcke, Sven; Kallivayalil, Nitya; Richstein, Hannah; Tinyakov, Peter; Wyse, Rosemary F.G.  \textit{``Constraints on asteroid-mass primordial black holes in dwarf galaxies using Hubble Space Telescope photometry''.} \\ \href{https://doi.org/10.1051/0004-6361/202554687}{\color{bluegrey} {\textit{Astronomy \& Astrophysics}}}, Volume 698, May 2025, A290, arXiv:2503.03352 

    \item \textbf{Esser, Nicolas}; García-Bellido, Juan; Tinyakov, Peter. \textit{``Gravitational waves from primordial black holes passing by neutron stars: Observational prospects for the Galactic center''.}\\ \href{https://journals.aps.org/prd/abstract/10.1103/cmq2-j3q7}{\color{bluegrey} {\textit{Physical Review D}}}, Volume 113, June 2026, 123053,  arXiv:2602.23429

    \item \textbf{Esser, Nicolas}; Tinyakov, Peter.
    \textit{``Disk formation and the lifetime of stars hosting small black holes''.}\\ \href{https://arxiv.org/abs/2612.13834}{\color{bluegrey} {\textit{Arxiv preprint}}}, arXiv:2612.13834
\end{enumerate}

The following projects were also undertaken alongside this thesis but are not part of its central content:
\begin{enumerate}[start=6]
    \item \textbf{Esser, Nicolas}. \textit{``Primordial black hole-star binaries via dynamical friction''.}\\ \href{https://doi.org/10.1103/p98j-1jjz}{\color{bluegrey} {\textit{Physical Review D}}}, Volume 112, August 2025, 043021,  arXiv:2505.05564

    \item \textbf{Esser, Nicolas}. \textit{`Dynamical friction on binary stars in dark matter dominated environments''.}\\ \href{https://arxiv.org/abs/2602.20245}{\color{bluegrey} {\textit{Arxiv preprint}}}, arXiv:2602.20245

    \item Errani, Raphaël; \textbf{Esser, Nicolas}; Peñarrubia, Jorge; Walker, Matthew G. \textit{`Collisional Dynamics of Stars and Dark Matter in Ultra-Faint Galaxies''.}\\ \href{https://iopscience.iop.org/article/10.3847/1538-4357/ae819c}{\color{bluegrey} {\textit{The Astrophysical Journal}}}, Volume 1007, August 2026, Article 42,  arXiv:2604.06304

\end{enumerate}

\begin{center}
    \noindent\textcolor{lightgray}{\rule{10cm}{3pt}}
\end{center}

\renewcommand{\thechapter}{\arabic{chapter}}

%% file: capture.tex
\cleardoublepage
\chapter{Primordial black hole capture by stars}
\label{chap:capture}
\chaptermark{PBH capture by stars}
\vfill
\begingroup %
\hypersetup{linkcolor=black}
\minitoc
\endgroup
\clearpage

This chapter focuses on the capture of asteroid-mass primordial black holes by stars \cite{Esser_2022,Esser_2026_GW}. In practice, this process unfolds in two stages. In the first stage, which we refer to as initial capture, PBHs lose energy -- either during star formation or through direct encounter with the star -- and become gravitationally bound to the star. Among these bound PBHs, some may lose additional energy if their orbits pass close to or through the stellar interior. Over time, this can lead to a gradual inspiral, until the PBH orbit becomes fully embedded within the star; we refer to this second stage as trapping. The first section of this chapter is devoted to the initial capture stage, the second to the subsequent energy loss mechanisms and the associated inspiral timescale, and the third to the impact of external perturbers on the trapping process. The results of these sections are general and apply to all types of stars, compact or not. Finally, we specialize them to the case of PBH trapping by main-sequence stars.

Note that we will in this chapter frequently make use of standard relations from the Kepler problem, which are rederived in Appendix \ref{app:kepler}.

\section{Initial capture}
\label{sec:initial_capture}
\subsection{Capture during star formation}
\label{sec:star_forma}
When a protostellar cloud contracts to form a star, the deepening gravitational potential generated by the baryonic matter drags along the surrounding dark matter, which in our case takes the form of PBHs. The timescale of the contraction is typically much longer than the dynamical free-fall timescale of the cloud, and the local DM density is negligible compared to the baryonic density throughout the process. As a result, the gravitational potential in which the DM is embedded can be treated as external, and experiences a slow, adiabatic transformation. PBHs evolving in this potential experience a gradual shrinkage of their orbits as the cloud contracts, leading to an enhanced population on tightly bound trajectories by the end of the contraction. Formally, the consequence of this adiabatic contraction is that the phase space of \textit{bound} PBHs becomes filled up to its maximum allowed value.

We assume that, prior to star formation, the PBHs are uniformly distributed in space with density $n_\bullet$ and follow a Maxwellian distribution of velocities with dispersion $\bar v$ with respect to the cloud. The adiabatic contraction then results in a phase-space density\footnote{Strictly speaking, the phase-space density is defined as the number of PBHs per unit volume in position space and per unit volume in \textit{momentum} space. By slight abuse of notation, we instead express it per unit volume in \textit{velocity} space, which differs from the standard definition by a factor of the PBH mass cubed.} \cite{Tyniakov2013SF,Tyniakov2014SF,Oncins_2022}
\begin{equation}
	\mathcal{Q}=\left(\frac{3}{2\pi}\right)^{3/2}\frac{n_{\bullet}}{\bar v^3}.
    \label{eq:phase_space_max}
\end{equation}
A detailed explanation of the adiabatic contraction and a derivation of the above result are provided in Appendix \ref{app:adiab_contra} (see also e.g. \cite{Gondolo_1999}).

The number of PBHs in an infinitesimal phase-space volume follows as
\begin{equation}
	dN=\mathcal{Q}\,d^3x\,d^3v=8\pi^2\mathcal{Q}r^2v_\phi\,dr\,dv_r\,dv_\phi
\end{equation}
where, in the second equality, we assumed spherical symmetry in position space. The coordinates in velocity space were written in terms of the radial velocity $v_r$ and the tangential velocity $v_\phi$ (i.e. the velocities perpendicular and parallel to the surface of the sphere in spherical coordinates), and we also assumed circular symmetry along tangential velocities. Importantly, $v_r$ can be both positive and negative, while $v_\phi$ is a strictly positive number.

Exchanging $v_r$ and $v_\phi$ in favor of specific energy $E$ and angular momentum squared $L^2$ can be done by recalling the standard relations
\begin{align}
	\begin{dcases}
		E=\frac{1}{2}\left(v_r^2+v_\phi^2\right)-\frac{GM}{r}\\[5pt]
		L^2=\left(rv_\phi\right)^2
	\end{dcases}\Longleftrightarrow
	\begin{dcases}
		v_r=\pm\sqrt{\frac{2GM}{r}+2E-\frac{L^2}{r^2}}\\[5pt]
		v_\phi=\sqrt{\frac{L^2}{r^2}},
	\end{dcases}
\end{align}
where $M$ is the mass of the star, generating a point-mass potential. The associated Jacobian is
\begin{equation}
	dv_r\,dv_\phi=\frac{1}{2r^2v_\phi |v_r|}\,dL^2\,dE,
\end{equation}
which leads to
\begin{equation}
	dN=8\pi^2\mathcal{Q}\left(\frac{2GM}{r}+2E-\frac{L^2}{r^2}\right)^{-1/2}\,dr\,dL^2\,dE.
	\label{eq:dNofEL}
\end{equation}
An additional factor of $2$ was added because the change of variables is not injective: both signs of $v_r$ correspond to the same energy.

We can now use the relations between the Keplerian periastron and apastron $(r_\text{min},r_\text{max})$ and the orbital parameters $(E,L^2)$ to change variables once more. For bound elliptic orbits around the star, we have (see Eq.~\eqref{eq:E_and_L_of_rmin_and_rmax})
\begin{align}
\begin{dcases}
		E=-\frac{GM}{r_\text{min}+r_\text{max}}\\[5pt]
		L^2=\frac{2GMr_\text{min}r_\text{max}}{r_\text{min}+r_\text{max}}.
    \label{eq:EandLofrminrmax}
\end{dcases}
\end{align}
The associated Jacobian can be computed as
\begin{equation}
	dL^2\,dE=\frac{2G^2M^2(r_\text{max}-r_\text{min})}{(r_\text{max}+r_\text{min})^3}\,dr_\text{min}\,dr_\text{max}.
	\label{eq:jacobian}
\end{equation}
We can therefore rewrite the number of PBHs as
\begin{align}
\begin{split}
	dN&=8\sqrt{2}\pi^2\mathcal{Q}(GM)^{3/2}\frac{(r_\text{max}-r_\text{min})}{(r_\text{max}+r_\text{min})^3}\\[5pt]&\times\sqrt{\frac{r^2(r_\text{max}+r_\text{min})}{(r_\text{max}-r)(r-r_\text{min})}}\,dr\,dr_\text{min}\,dr_\text{max},
\end{split}
\end{align}
and by integrating over all possible $r\in[r_\text{min},r_\text{max}]$, we find
\begin{equation}
dN=4\sqrt{2}\pi^3(GM)^{3/2}\mathcal{Q}\frac{(r_\text{max}-r_\text{min})}{(r_\text{max}+r_\text{min})^{3/2}}\,dr_\text{min}\,dr_\text{max}
    \label{eq:dN_bound_starforma}
\end{equation}
which represents the number of PBHs bound to the newly-formed star with periastron $\in[r_\text{min},r_\text{min}+dr_\text{min}]$ and apastron $\in[r_\text{max},r_\text{max}+dr_\text{max}]$. Integrating this result over all possible periastra and apastra will yield the total number of bound PBHs. Note that this number diverges as $r_\text{max} \rightarrow \infty$. However, in realistic conditions, a PBH at a too large distance from the star cannot remain bound to it due to the presence of external gravitational potentials (see Sec.~\ref{sec:deviation}). 

PBHs that may ultimately become trapped inside the star are those that have star-crossing orbits, i.e. with $r_\text{min} < R$, allowing them to lose additional energy. Their apastron must also remain below a critical radius $r_c$, to be determined later, above which trapping becomes unrealistic. Integrating Eq.~\eqref{eq:dN_bound_starforma} within these bounds yields
\begin{equation}
N_\text{trap} = \frac{n_\bullet}{\bar v^3}\left(6\pi GM\right)^{3/2} R \sqrt{2r_c},
\label{eq:N_trap_starforma}
\end{equation}
where we have substituted the expression for $\mathcal{Q}$ \eqref{eq:phase_space_max} and assumed $R \ll r_c$. This result is consistent with Refs.~\cite{Oncins_2022,Tinyakov_2024}.

To verify the results of the adiabatic contraction, and following the approach of Refs.~\cite{Tyniakov2013SF,Tyniakov2014SF}, we numerically evolved randomly generated PBH trajectories in the time-dependent gravitational field of a contracting baryonic cloud. Since the DM potential is negligible in our framework, the PBH trajectories were evolved one at a time, greatly simplifying the computation. Initial conditions were generated efficiently by sampling the region of phase space corresponding to PBHs in the low-energy tail of the Maxwell–Boltzmann distribution, i.e. those with negative total energy. We further restricted the sample to PBHs with low angular momentum, such that their periastron lies within the final stellar radius. We generated $4$ million PBHs in this way, evolved their trajectories individually, and accurately recovered the distribution \eqref{eq:dN_bound_starforma} after the contraction. As expected, we found that within the adiabatic approximation the specific contraction history is irrelevant: only the initial and final configurations matter, provided the contraction proceeds sufficiently slowly compared to the free-fall timescale (in practice, a factor of a few is sufficient \cite{Tyniakov2013SF}). The reader is referred to Ref.~\cite{Esser_2022} for further details.

\subsection{Direct capture}
\label{sec:direct_capture}
A more straightforward way for stars to capture primordial black holes is through the so-called direct capture mechanism. As a star and a PBH move randomly within their environment, the PBH can pass close-by the star, or even collide with it. During the encounter, the PBH may lose energy via various mechanisms, such as dynamical friction or gravitational-wave emission; if the energy loss is sufficiently large, the PBH becomes gravitationally bound and settles into an orbit around the star.

Computing the number of PBHs that a star may capture through this process requires two key ingredients: the total flux of PBHs onto the star, and the energy loss experienced by the PBHs during the interaction. The latter, which will be discussed in Sec.~\ref{sec:energy_loss}, determines which PBHs from the incident flux are ultimately captured, thereby setting the capture rate. We now turn to the flux.

We closely follow the original derivation from Ref.~\cite{Press-Spergel}. We suppose that PBHs, far away from any gravitational potential, are uniformly distributed in space with density $n_\bullet$ and have an isotropic velocity distribution $f_\bullet(\bm{v})$, normalised to $1$, such that $f_\bullet(\bm{v})\equiv f_\bullet(v)\equiv f_\bullet(E)$, with $\bm{v}$ their velocity and $E$ their (specific) energy.
The flux (number per unit time per unit area) of PBHs entering a surface element of a sphere with $\bm{v}\in[\bm{v},\bm{v}+d\bm{v}]$ is $dF=n_\bullet f_\bullet(v)\,\bm{v}\cdot\bm{u}_r\,d^3v$, where $\bm{u}_r$ is the unit vector perpendicular to the surface element and $d^3v=v^2\sin\theta\,d\theta\,d\phi\,dv$ is the velocity volume element. The geometry is depicted in Fig.~\ref{fig:geometry_capture}.
\begin{framedfigureSide}
\centering
    \begin{tikzpicture}
    
    \draw[green3] (8,8) arc(0:360:2cm and 2cm);
    \draw[green3,dotted] (8,8) arc(0:360:2cm and 0.5cm);
    \draw[blue3] (4,2.5)--(4,4.3);
    \draw[blue3] (4,2.5)--(3.1,1.69);
    \draw[blue3] (4,2.5)--(5.8,2.5);
    \draw[dashed,red3] (4,2.5)--(6,1.5);
    \draw[->,red3] (4,2.5)--(6,6);
    \draw[dashed,red3] (6,5.8)--(6,1.5);
    \draw[blue3,->] (6,6)--(6,5);
    \node[circle,fill=black,scale=0.3] (a) at (4,2.5) {};
    \node (b) at (4,5.5) {};
    \node (c) at (6,6) {};
    \node (d) at (3,1.6) {};
    \node (e) at (6,1.5) {};
    \draw pic["$\theta$", draw=black, <-, angle eccentricity=1.2, angle radius=1cm] {angle=c--a--b};
    \draw pic["$\phi$", draw=black, ->, angle eccentricity=1.2, angle radius=1cm] {angle=d--a--e};
    \node[above] at (5.2,5) {$\boldsymbol{v}$};
    \node[left] at (4,4) {$z$};
    \node[above] at (3,1.7) {$x$};
    \node[above] at (5.5,2.5) {$y$};
    \node[right] at (6,5.5) {$\bm{u}_r$};
    \draw (6,8)--(7,7.55);
    \node[circle,fill=yellow3,scale=0.8] (a) at (6,8) {};
    \node[above] at (6.7,7.65) {$\mathcal{R}$};

    \end{tikzpicture}
    \tcblower
    \caption{Geometry of the flux of inward-going particles entering an area element of the sphere of radius $\mathcal{R}$. The star is located at the center of the sphere, and has a radius $\ll\mathcal{R}$.}
    \label{fig:geometry_capture}
\end{framedfigureSide}

Considering for simplicity $\bm{u}_r = -\bm{u}_z$, we have $\bm{v}\cdot\bm{u}_r = -v\cos\theta$. Inward-going PBHs correspond to $\theta \in [0,\pi/2]$ and $\phi \in [0,2\pi]$. The total flux is therefore
\begin{equation}
    F=n_\bullet \pi\iint f_\bullet (v)v^3\,d(\cos^2\theta)\,dv,
    \label{eq:flux_initial_variables}
\end{equation}
where we have already integrated over $\phi$ and performed the change of variable $\theta \rightarrow \cos^2\theta$. In the above calculation, we considered the south pole of the sphere as the PBH entry point for convenience. However, due to the isotropy of the velocity distribution, the inward flux is the same at every point on the sphere. The total rate of particles entering the sphere of radius $\mathcal{R}$ is therefore given by $dN/dt=4\pi \mathcal{R}^2F$. 

Let us now place the center of the sphere so that it coincides with the center of the star, and take the sphere to have a very large radius, so that the gravitational attraction of the star on the PBHs can be neglected at the radius $\mathcal{R}$. One can conveniently trade the variables $v$ and $\cos^2\theta$ for the specific energy $E$ and squared angular momentum $L^2$ as follows,
\begin{align}
    \begin{dcases}
    E=\frac{1}{2}v^2\\[5pt]
    L^2=\left(v\mathcal{R}\sin\theta\right)^2
    \end{dcases}\Longleftrightarrow
    \begin{dcases}
    v=\sqrt{2E}\\[5pt]
    \cos^2\theta=1-\frac{L^2}{2E\mathcal{R}^2}.
    \end{dcases}
\end{align}
The associated jacobian is
\begin{equation}
    d(\cos^2\theta)\,dv%
    =\frac{1}{2\sqrt{2}E^{3/2}\mathcal{R}^2}\,dL^2\,dE,
\end{equation}
and the rate of PBHs entering the sphere can be rewritten
\begin{equation}
    \frac{dN}{dt}=4\pi^2n_\bullet \iint f_\bullet (E)\,dL^2\,dE,
\end{equation}
in agreement with Ref.~\cite{Press-Spergel}, up to a factor of 2 that was omitted in their original calculation, as pointed out in \cite{Gould_1987}.

We are interested in the capture rate of PBHs by the star. Following their encounters, such captured PBHs must have a negative total energy, and therefore a well-defined apastron $r_\text{max}$. Their post-capture orbit can be fully described by $r_\text{max}$, combined with their periastron $r_\text{min}$. For simplicity, we only consider the case of very eccentric orbits with $r_\text{max}\gg r_\text{min}$, for which there is a one-to-one relation between angular momentum and periastron (see Eq.~\eqref{eq:L_of_rm_rM}). As will be discussed in Sec.~\ref{sec:useful_props}, for such orbits the encounter with the star does not affect the angular momentum (and periastron) of the PBH, which remains approximately constant. Moreover, in this regime the energy loss of the PBH only depends on its angular momentum, and not on the value of the energy itself before the collision, i.e. $\Delta E\equiv\Delta E(L)\equiv \Delta E(r_\text{min})$. 

The post-encounter energy of a PBH is simply the difference between its initial energy $E$ and the energy loss $\Delta E$ (defined positive), while its angular momentum is constant. One can therefore change variables, by trading the angular momentum and pre-collision energy for the periastron and post-collision apastron, as
\begin{subnumcases}{\label{eq:jacobian2}}
		E=\Delta E(r_\text{min})-\frac{GM}{r_\text{max}}\label{eq:E_ini_positive}\\[5pt]
		L^2=2GMr_\text{min}
\end{subnumcases}
with Jacobian
\begin{equation}
	dL^2\,dE=\frac{2G^2M^2}{r_\text{max}^2}dr_\text{min}\,dr_\text{max}.
\end{equation}
The capture rate can therefore be written
\begin{equation}
	\frac{dN_\text{cap}}{dt}=8\pi^2n_\bullet G^2M^2\iint\frac{f_\bullet(r_\text{min},r_\text{max})}{r_\text{max}^2}\,dr_\text{min}\,dr_\text{max}
\end{equation}
where $f_\bullet(E)$ is now expressed in terms of the periastron and the apastron using Eq.~\eqref{eq:jacobian2}.

If the velocity distribution is Maxwellian with dispersion $\bar v$, the above equation becomes
\begin{equation}
	\frac{dN_\text{cap}}{dt}=6\sqrt{6\pi}\frac{n_\bullet}{\bar v^3} G^2M^2\iint\frac{1}{r_\text{max}^2}\exp\left(\frac{-3E}{\bar v^2}\right)\,dr_\text{min}\,dr_\text{max},
    \label{eq:dN_dt_direccap}
\end{equation}
where $E$ is again the specific energy prior to capture, related to the periastron and apastron through Eq.~\eqref{eq:jacobian2}. Importantly, the capture rate does not diverge for $r_\text{max}\rightarrow\infty$, and is dominated by PBHs with small apastron distances. However, by construction, $E$ must be positive, which imposes the condition $r_\text{max} > GM/\Delta E(r_\text{min})$ on the integration bounds, thereby preventing the divergence at small apastron distances. The initial size of the post-collision PBH orbit is limited by the finite amount of energy lost during the initial encounter: if PBHs lose only a small amount of energy when crossing the star, they will, following capture, start on very wide orbits.

We will later focus on PBHs that may become trapped inside the star, which requires their periastron $r_{\min}$ to be smaller than the stellar radius $R$. Together with the lower bound $r_\text{max} > GM/\Delta E(r_\text{min})$, which dominates the integrand in that variable, Eq.~\eqref{eq:dN_dt_direccap} can in principle be integrated once a functional form for $\Delta E(r_\text{min})$ is specified. However, as will be shown in Eqs.~\eqref{eq:Eloss_fric} and \eqref{eq:Eloss_GW}, in the regime of interest we have $\Delta E \ll \bar v^2$, so that the exponential term can be neglected. Assuming for simplicity that $\Delta E$ is constant and independent of $r_\text{min}$, we then obtain
\begin{equation}
\frac{dN_\text{trap}}{dt}
= 6\sqrt{6\pi}\frac{n_\bullet}{\bar v^3} G^2M^2
\int_{GM/\Delta E}^{\infty}\int_0^R  \frac{1}{r_\text{max}^2}\,dr_\text{min}\,dr_\text{max}
= 6\sqrt{6\pi}\,\frac{n_\bullet}{\bar{v}^3} GMR\,\Delta E,
\end{equation}
in agreement with Refs.~\cite{Tinyakov2013NS, Tinyakov_2024}. The total number of trapped PBHs over a given time interval is obtained by multiplying this result by the relevant timescale. In the case of capture by compact objects such as neutron stars, the above equation must be corrected by a relativistic factor of $1/(1-2GM/Rc^2)$ \cite{Kouvaris}. Importantly, all contributing apastron distances must satisfy $r_\text{max} > GM/\Delta E(r_\text{min})$. As will be discussed later, this condition plays a crucial role when considering trapping by main-sequence stars.

\section{Energy loss and inspiral}
\label{sec:energy_loss}

The rate at which PBHs are captured onto bound orbits around stars via the direct capture mechanism depends on the energy they lose during their initial encounter with the star. We consider two mechanisms for energy loss: dynamical friction from the stellar material, which is the dominant mechanism when PBHs pass through the star, and gravitational-wave emission, which is relevant for PBH capture by compact objects such as neutron stars and can dominate for PBHs that graze such objects without penetrating them. These energy losses, beyond their role in the initial capture, also govern the subsequent orbital evolution of PBHs, and thus their inspiral and possible trapping.

\subsection{Two useful properties}
\label{sec:useful_props}
Let us first derive two useful properties of the orbital evolution of PBHs. We consider a highly eccentric elliptic orbit, for which the periastron $r_\text{min}$ is much smaller than the apastron $r_\text{max}$. In that case, periastron and angular momentum are related by $L=\sqrt{2GMr_\text{min}}$, while the apastron is connected to the energy via $E=-GM/r_\text{max}$ (see Eq.~\eqref{eq:E_and_L_of_rmin_and_rmax}). Imagine that there is a dissipative force which affects the PBH only close to its periastron. In that case, it is easy to show that the associated change of the orbital parameters will only depend on $r_\text{min}$ (or equivalently on $L$), and that the relative change in $L$ due to this friction will be negligible compared to that of $E$. In summary,
\begin{align}
\begin{split}
	\textit{i})&\text{ }\Delta E\equiv\Delta E(r_\text{min}) \hspace{0.3cm}\text{ and }\hspace{0.3cm} \Delta L\equiv\Delta L(r_\text{min})\\[5pt]
	\textit{ii})&\text{ }	\frac{\Delta L}{L}\ll\frac{\Delta E}{E}.
\end{split}
\end{align}
The situation is schematized in Fig.~\ref{fig:eloss_inva}.
\begin{framedfigure}
	\includegraphics[width=\linewidth]{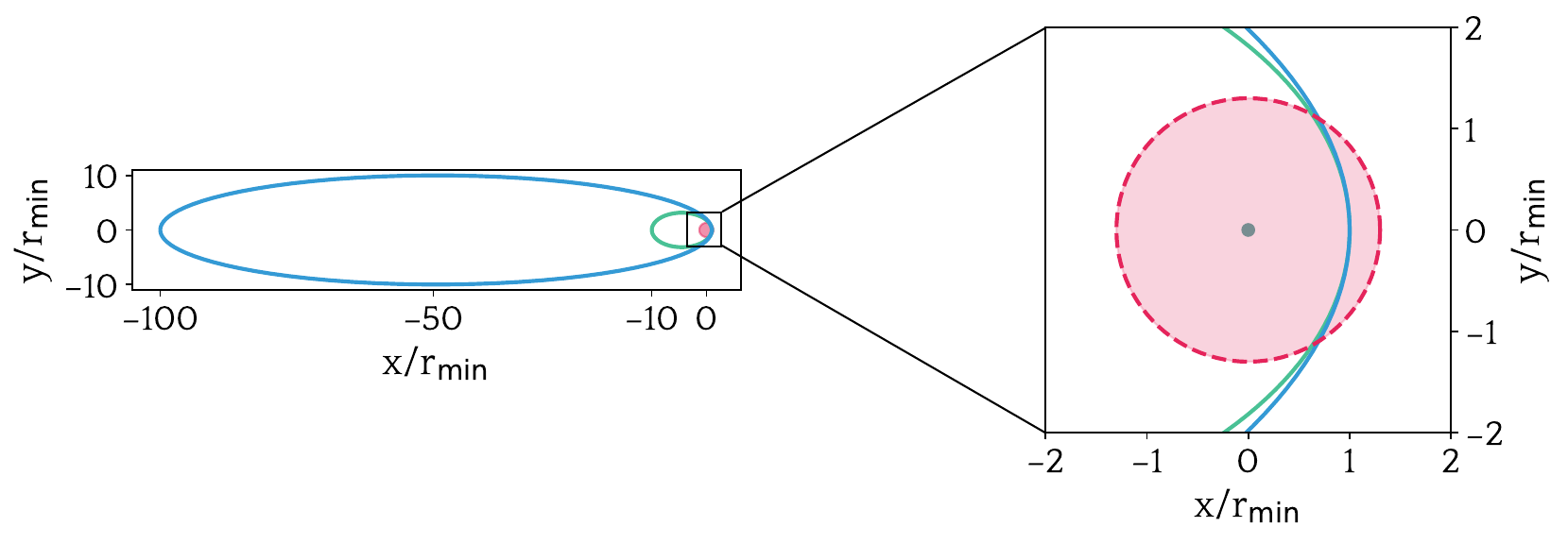}
	\caption{Two orbital motions, one with $r_\text{max}=10\,r_\text{min}$ (green) and another with $r_\text{max}=100\,r_\text{min}$ (blue). A dissipative force acts on the orbiting body close to its periastron, in the red circle. In this region, both the blue and green orbits coincide.}
	\label{fig:eloss_inva}
\end{framedfigure}

As is clear from this figure, any orbit with $r_\text{max}\gg r_\text{min}$ will have the same trajectory within the dissipative region. Furthermore, the velocity of the PBH in this region is derived from the vis-viva equation (see Eq.~\eqref{eq::visviva}) and given by $v\simeq\sqrt{2GM/r_\text{min}}$, which is valid in the eccentric limit. The motion in the dissipative area is therefore completely independent of $r_\text{max}$, such that the induced changes in orbital parameters due to the dissipation cannot depend on the apastron. This proves the first property.

The dissipative force $F$ acts only in a small portion $\Delta \theta$ of the orbital trajectory around the periastron. The energy and angular momentum losses in that portion due to $F$ are respectively given by
\begin{equation}
	\Delta E\sim Fv\Delta t \hspace{0.5cm}\text{ and }\hspace{0.5cm} \Delta L\sim r_\text{min}F\Delta t,
\end{equation}
where $\Delta t$ is the time taken by the PBH to sweep the angle $\Delta \theta$.
Now using the relations between $(E,L)$ and $(r_\text{min},r_\text{max})$ (see Eq.~\eqref{eq:E_and_L_of_rmin_and_rmax}), we find
\begin{equation}
	\frac{\Delta E}{E}\sim\sqrt{\frac{2}{GMr_\text{min}}}r_\text{max}F\Delta t\hspace{0.5cm}\text{ and }\hspace{0.5cm}\frac{\Delta L}{L}\sim\frac{r_\text{min}}{\sqrt{2GMr_\text{min}}}F\Delta t
\end{equation}
such that
\begin{equation}
	\frac{\Delta L}{L}\sim\frac{1}{2}\frac{r_\text{min}}{r_\text{max}}\frac{\Delta E}{E}\ll\frac{\Delta E}{E}.
\end{equation}
By the same relations used above, this also implies that $r_\text{min}$ stays constant relative to $r_\text{max}$, which diminishes, i.e. $\Delta r_\text{min}/r_\text{min}\ll\Delta r_\text{max}/r_\text{max}$. This proves the second property.

Importantly, these results hold in the limit $r_\text{min} \ll r_\text{max}$, i.e. for eccentricities $e \to 1^-$ (see Eq.~\eqref{eq:rmin_+_rmax_defs}). By continuity, they also extend to unbound trajectories in the limit $e \to 1^+$. In the direct capture scenario, PBHs are captured when their initial energy $E$ is smaller than the energy loss $\Delta E$. Such events arise from the population with $e \to 1^+$ provided that (see Eq.~\eqref{eq:E_and_L_of_rmin_and_rmax})
\begin{equation}
\Delta E \ll \frac{GM}{r_\text{min}} \simeq 2\times 10^{5}\text{ km}^2/\text{s}^2 \left(\frac{M}{M_\odot}\right)\left(\frac{R_\odot}{r_\text{min}}\right).
\label{eq:assumption_deltaE}
\end{equation}
If energy losses remain below this scale, the $e \to 1$ approximation is justified, and the assumptions made in Sec.~\ref{sec:direct_capture} also remain valid. We now turn to the physical mechanisms that can drive energy loss.

\subsection{Dynamical friction energy loss}
\subsubsection{The dynamical friction force}
The dynamical friction mechanism, initially introduced by Chandrasekhar \cite{Chandrasekhar}, describes the gravitational drag experienced by a massive body moving through a much larger host system \cite{BinneyTremaine}, which consists of many light particles. A simple physical interpretation is as follows. As the subject body moves, it gravitationally attracts the surrounding particles toward itself. However, by the time these particles respond and reach the body's previous position, the body has already advanced. This results in a wake, i.e. an overdensity of particles trailing behind the body. These trailing particles then gravitationally pull on the body, slowing its motion and effectively dragging it. Overall, momentum is transferred from the body to the particles in the host system. The situation is illustrated in Fig.~\ref{fig:dynafric}.
\begin{framedfigure}
	\includegraphics[width=\linewidth]{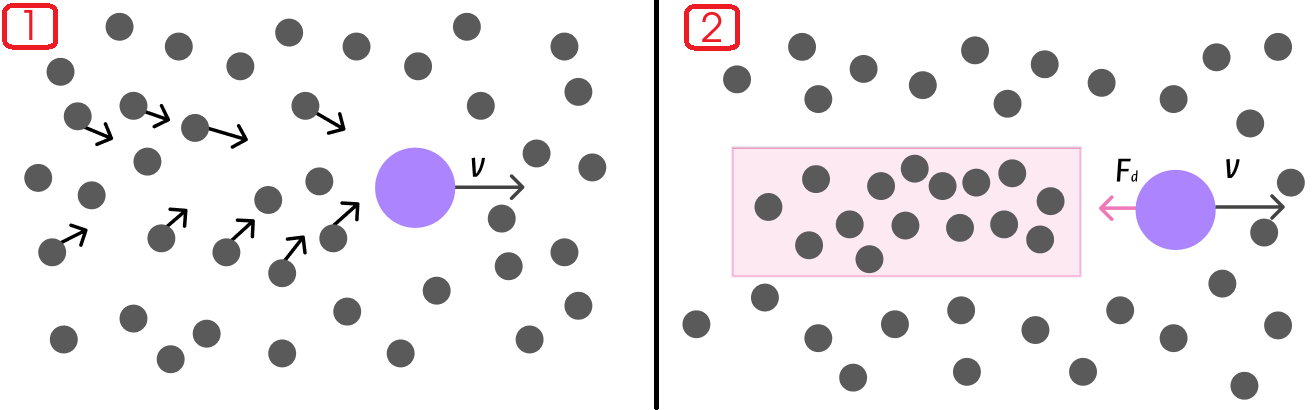}
	\caption{Physical interpretation of dynamical friction. First (step 1), the massive body gravitationally attracts surrounding particles as it moves forward. Then (step 2), these particles gravitationally attract the massive body. Because the particle density becomes enhanced behind the body during step 1, the resulting net force acts opposite to the velocity of the body, thereby producing a drag force. Figure adapted from \cite{cely_dynamical_friction_figma}.}
	\label{fig:dynafric}
\end{framedfigure}

In the context of PBH capture by a star, the subject body corresponds to the PBH of mass $m$ and velocity $\bm{v}$, while the background particles are the constituents of the stellar medium with density $\rho_\ast$ and velocity dispersion $\sigma$. The Chandrasekhar dynamical friction acceleration is given by \cite{BinneyTremaine}
\begin{equation}
\bm{a}_\text{df}=-4\pi G^2m\rho_\ast \ln\Lambda\, \mathcal{A}\left(\frac{v}{\sqrt{2}\sigma}\right)\frac{\bm{v}}{v^3},
\end{equation}
where $\ln\Lambda$ is the so-called Coulomb logarithm, discussed below, and 
\begin{equation}
\mathcal{A}\left(X\right)=\text{erf}\left(X\right)-\frac{2X}{\sqrt{\pi}}\exp\left(-X^2\right).
\end{equation}
The lower and upper limits of this function are $\mathcal{A}(X\rightarrow0)=4X^3/(3\sqrt{\pi})$ and $\mathcal{A}(X\rightarrow\infty)=1$, such that the friction is $\propto v^{-2}$ when the velocity of the PBH is large compared to the typical velocity of individual star particles, and is $\propto v$ in the opposite case. Importantly, the deceleration experienced by the PBH is proportional to the mass of the wake. Since the wake mass grows linearly with the PBH mass, the deceleration is therefore also proportional to the PBH mass. Dynamical friction is a second-order gravitational effect, in which the perturbation generated by the subject body backreacts on it.

There are several assumptions underlying the above formula. The total mass of the host system must be much larger than that of the body, while the individual host particles must be much lighter. The body is approximated as a point mass moving through a medium of infinite extent, and the particles are assumed to be collisionless and to follow a Maxwellian velocity distribution with dispersion $\sigma$. The case of dynamical friction in gaseous (i.e. collisional) medium was studied later by Ostriker \cite{gaseousmedium}. Their results are well synthesised in Fig.~\ref{fig:dynafric_gas}.
\begin{framedfigureSide}
\includegraphics[width=\linewidth]{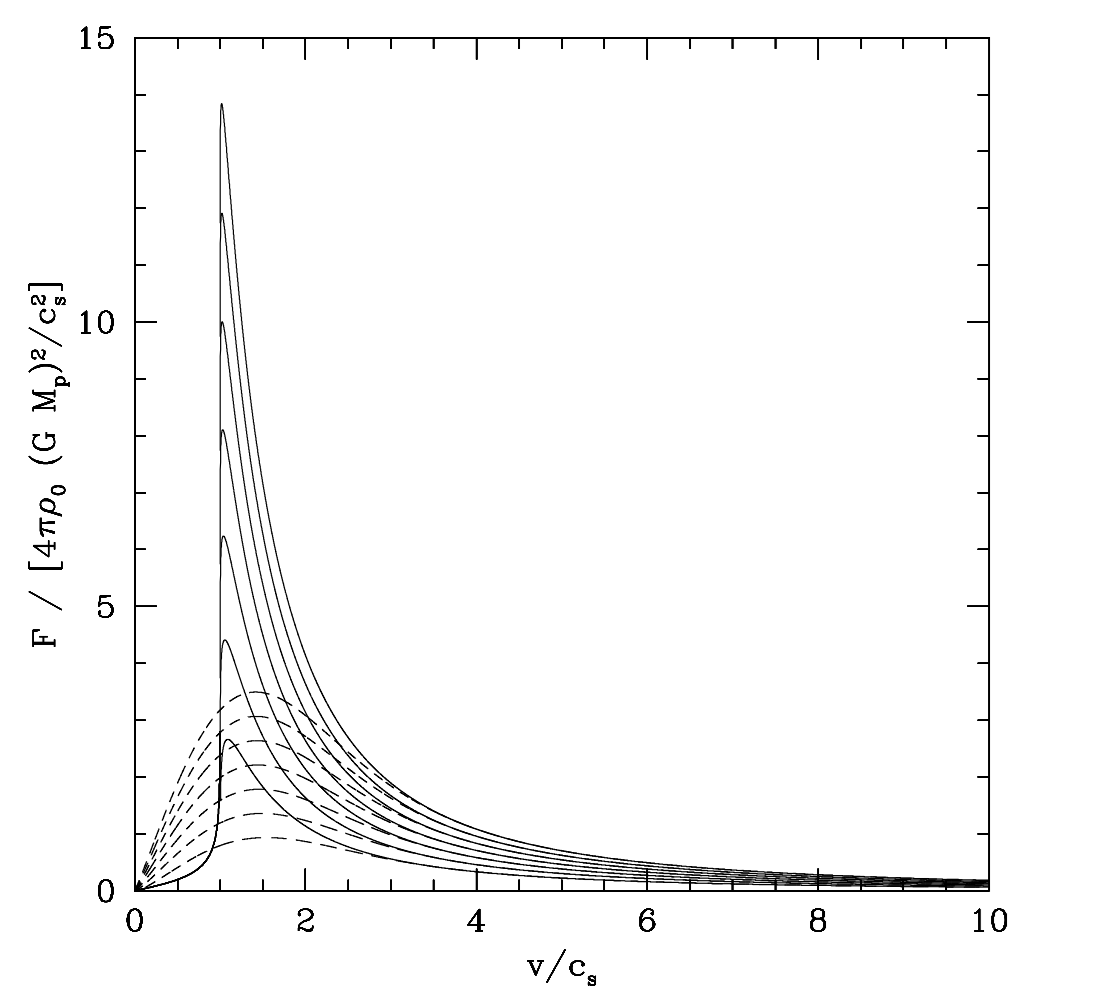}
\tcblower
\caption{Comparison between collisionless (dashed lines) and collisional (solid lines) dynamical friction forces as a function of the Mach number. Each line corresponds to a different value of the ratio between the medium’s sound speed and the effective size of the body ($b_\mathrm{min}$); larger ratios correspond to stronger friction. Collisional dynamical friction is suppressed at subsonic velocities compared to the collisionless case, whereas the opposite occurs at slightly supersonic speeds. In the strongly supersonic limit, both models coincide. Figure adapted from \cite{gaseousmedium}, to which the reader is referred for a detailed discussion.}
\label{fig:dynafric_gas}
\end{framedfigureSide}

We are interested in the friction experienced by PBHs on star-crossing orbits, whose apastron is typically much larger than the stellar radius. Such PBHs traverse the star at velocities close to the local escape speed. As a representative example of a main-sequence star, we adopt the solar model of Ref.~\cite{Siessmodel}. Figure~\ref{fig:siess_model} shows the escape velocity and sound speed in the Sun as functions of the distance from its center.
\begin{framedfigureSide}
\includegraphics[width=\linewidth]{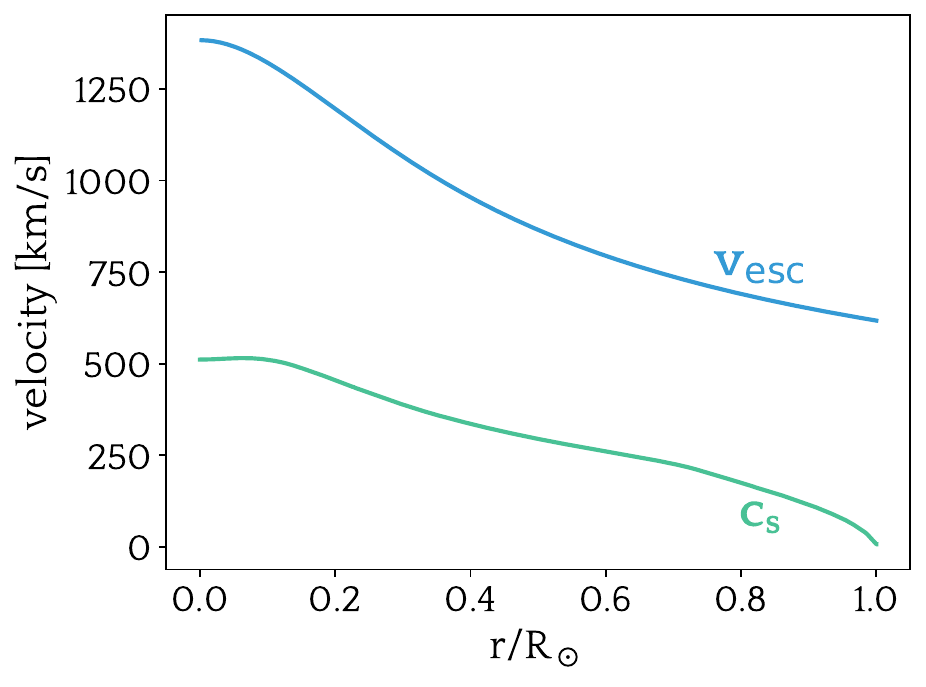}
\tcblower
	\caption{Local escape velocity $v_\text{esc}$ and sound speed $c_s$ in the Sun, according to the model \cite{Siessmodel}, as a function of radius. The sound speed in the Sun core is $511\text{ km}/\text{s}$, and the escape velocity from the Sun surface is $618\text{ km}/\text{s}$.}
	\label{fig:siess_model}
\end{framedfigureSide}

As shown in Fig.~\ref{fig:siess_model}, the escape velocity dominates over the sound speed throughout the Sun and is always more than twice as large. Consequently, since collisional effects influence dynamical friction only for PBH velocities close to or below the local sound speed (see Fig.~\ref{fig:dynafric_gas}), we expect little deviation from the Chandrasekhar results. Furthermore, the thermal velocity of particles in the Sun is typically comparable to the sound speed; assuming a Maxwellian distribution for these particles, the associated velocity dispersion must also be approximately equal to the sound speed. By the same reasoning, because the typical velocity of PBHs in the Sun greatly exceeds the sound speed, we can therefore work in the limit where $v\gg\sigma$, and therefore $\mathcal{A}(X\rightarrow\infty)=1$, so that the dynamical friction acceleration can be expressed more simply as
\begin{equation}
	\bm{a}_\text{df}=-4\pi G^2m\rho_\ast \ln\Lambda\frac{\bm{v}}{v^3}.
	\label{eq:friction}
\end{equation}
In compact objects such as neutron stars, the escape velocity is typically also a few times larger than the sound speed, so that the same simplification applies \cite{Altiparmak_2022,Tinyakov2013NS}. In general, one should expect corrections to this friction for PBHs once their orbital size becomes comparable to that of their host star, i.e. once they are fully trapped inside.

We now turn to the Coulomb logarithm. It is defined as $\ln\Lambda=\ln\left(b_\text{max}/b_\text{min}\right)$, where $b_\text{min}$ and $b_\text{max}$ are the minimum and maximum impact parameters of particles contributing to dynamical friction on the PBH. The exact value of this parameter has been widely discussed in the literature (see e.g.~\cite{Kavanagh_2024}). Given the degree of accuracy of our calculations, we follow the simple estimate from \cite{BinneyTremaine}. We set $b_\text{min}\simeq b_{90}\equiv Gm/v^2$, which corresponds to the impact parameter for which an incoming particle undergoes a deflection of $90^\circ$, and $b_\text{max}\simeq R$, i.e. the size of the star, which is the host system. Given that, up to an $\mathcal{O}(1)$ correction, the PBH moves with the escape velocity $\sim\sqrt{GM/R}$, the Coulomb logarithm simplifies to $\ln\Lambda\simeq\ln\left(M/m\right)\simeq30$ for an asteroid-mass PBH in a solar-mass star. Owing to its logarithmic dependence, this coefficient varies only weakly and remains effectively stable, and we will use this value throughout the rest of this thesis.

\subsubsection{Simple analytical estimate}
Let us first derive an approximate, analytical and easy-to-use expression for the average energy loss due to dynamical friction when PBHs traverse stars. Assuming that a PBH crosses the star along a straight path, its specific energy loss is simply $\Delta E=\int_0^L a_\text{df}\, dl$, with $L$ the distance traveled by the PBH through the star. For a population of PBHs, the average energy loss is obtained by integrating over the two-dimensional circular cross-section corresponding to all possible star-crossing trajectories, i.e.
\begin{equation}
\left\langle \Delta E\right\rangle=\frac{1}{\pi R^2}\int_0^{2\pi}\int_0^R\int_0^L a_\text{df}\, dl\,r\,dr\,d\phi
\end{equation}
where $r$ and $\phi$ are polar coordinates in the plane perpendicular to the PBH velocity. In these coordinates, one has $L = 2\sqrt{R^2 - r^2}$, and the triple integral can be recognized as the volume integral over the sphere expressed in cylindrical coordinates. Using Eq.~\eqref{eq:friction} for $a_\text{df}$, we obtain
\begin{equation}
\left\langle \Delta E\right\rangle=\frac{4G^2m}{R^2}\int_V\frac{\rho_\ast\ln\Lambda}{v^2}dV.
\end{equation}
where we defined $\Delta E$ as a positive quantity and accordingly removed the minus sign.

Using the simple expression for the Coulomb logarithm introduced in the previous subsection, and assuming as a first-order approximation that the PBH velocity is constant throughout the stellar crossing and equal to the escape velocity from the surface of the star, $v=\sqrt{2GM/R}$, these factors can be removed from the integral, which simply becomes $\int_V\rho_\ast\,dV\equiv M$. The average energy loss becomes in this case independent of the density profile of the star. We then find
\begin{equation}
\left\langle \Delta E\right\rangle=\frac{2Gm}{R}\ln\Lambda\simeq6\times 10^{-7}\text{ km}^2/\text{s}^2\left(\frac{m}{10^{20}\text{ g}}\right)\left(\frac{R_\odot}{R}\right),
\label{eq:Eloss_fric}
\end{equation}
which is valid for both main-sequence stars and stellar remnants.

We can now check some of the assumptions made earlier. In Sec.~\ref{sec:direct_capture}, we assumed that $\Delta E \ll \bar v^2$, where $\bar v$ is the typical velocity dispersion of the environment under consideration. The expression above confirms this condition. It is largely satisfied for main-sequence stars in systems with velocity dispersions of order $\sim\text{km}/\text{s}$ or larger, such as the dwarf galaxies considered later in this thesis (see Table \ref{tab:data1}). Even for neutron stars, whose radii are $\sim 10^5$ times smaller and for which the friction energy loss is correspondingly larger, this approximation remains valid. The second assumption, namely that of orbital eccentricity $e \to 1$ following initial direct capture, is also well justified, as can be seen by comparing Eqs.~\eqref{eq:assumption_deltaE} and \eqref{eq:Eloss_fric}.

\subsubsection{Numerical calculation}
\label{sec:Eloss_fric_num}
To verify the accuracy of the result obtained under the assumptions of linear trajectories and constant velocity, we perform numerical integrations of the PBH equations of motion inside a Sun-like star to compute the energy loss when these assumptions are relaxed.

We use the solar model from Ref.~\cite{Siessmodel}, which provides us with a tabulated version of the density profile of the Sun $\rho_\ast(r)$. We numerically solve the equation of motion of a PBH under the effect of gravitational pull and dynamical friction inside the star, i.e
\begin{equation}
	\ddot{\bm{r}}=-GM_\text{in}(r)\frac{\bm{r}}{r^3}-4\pi G^2m\rho_\ast(r) \ln\Lambda\frac{\dot{\bm{r}}}{|\dot{\bm{r}}|^3},
	\label{eq:Eos_in_star}
\end{equation}
where $\bm{r}$ is the position vector of the PBH in the reference frame centered on the star, and $M_\text{in}(r)=4\pi\int_0^r\rho_\ast(r)r^2\,dr$.
The PBH motion is two-dimensional and restricted to a plane. Without loss of generality, we set the entry point of the PBH inside the star at $(x,y)=(R,0)$. The initial velocity of the PBH, separated into a tangential and a radial component, is set by the two orbital parameters of the Keplerian motion assumed outside of the star. A convenient choice is to pick a periastron $r_\text{min}$ and apastron $r_\text{max}$ for the PBH orbit\footnote{Note that the Keplerian periastron is the minimum distance that the PBH would have with the star if the latter was a point mass. In reality, because the star is a body of finite size, the equation of motion inside it is not Keplerian (see Eq.~\eqref{eq:Eos_in_star}), and the actual periastron of the PBH with the center of the star is different.}, which can be related to the velocity at the star radius through standard equations of the Kepler motion (see Appendix \ref{app:kepler}).

We compute the changes in energy and angular momentum between the PBH entry and exit points from the star, for initial conditions corresponding to a range of Keplerian periastra and apastra. As expected from Sec.~\ref{sec:useful_props}, we find that the relative change in angular momentum is small compared to that of the energy. Furthermore, we find that for $r_\text{max}\gg R$, the energy loss is independent of the apastron and depends only on the Keplerian periastron, i.e. on how deeply the PBH penetrates the star. The energy loss is therefore identical for an eccentric elliptic orbit and for an unbound hyperbolic orbit. For such orbits, we display the energy loss as a function of $r_\text{min}$ and compare it with the analytical prediction \eqref{eq:Eloss_fric} in Fig.~\ref{fig:ana_vs_num_eloss}.
\begin{framedfigureSide}
	\includegraphics[width=\linewidth]{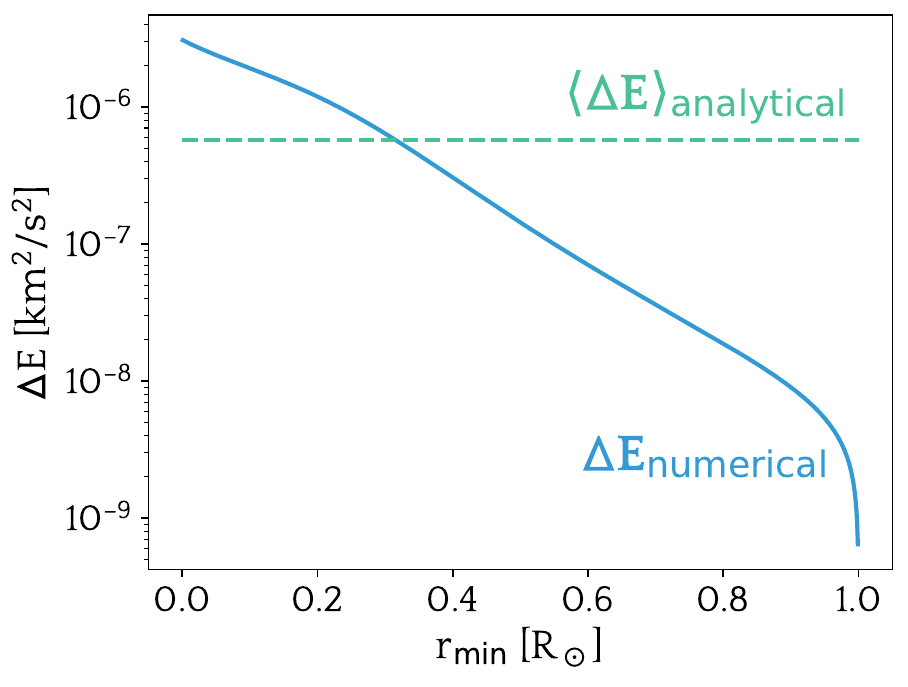}
    \tcblower
	\caption{Specific energy loss due to dynamical friction for a $m=10^{20}\text{ g}$ PBH passing through a Sun-like star, as a function of the keplerian periastron. The result is independent of $r_\text{max}$ provided that $r_\text{max} \gg R$. PBHs that penetrate deeply into the star lose more energy than predicted by the averaged analytical estimate, while those that only traverse the outer layers lose less.}
	\label{fig:ana_vs_num_eloss}
\end{framedfigureSide}

\noindent PBHs passing close-by the center of the star lose more energy than predicted by the analytic average, while PBHs with $r_\text{min}\gtrsim 0.3\,R_\odot$ lose less.

\subsection{Gravitational-wave energy loss}
When considering capture by compact stars, such as neutron stars, PBHs may also lose a significant amount of energy even without crossing them, but simply by passing nearby. Indeed, neutron stars have radii of only about $\sim 3\times$ their Schwarzschild radius ($\sim \mathcal{O}(10)\text{ km}$), making them extremely compact and therefore relativistic objects, while PBHs are relativistic by their very nature.

The average energy loss rate (per unit reduced mass) for two point masses $m_1$ and $m_2$ on an elliptic orbit, due to gravitational-wave emission, was first computed in \cite{Peters_1964}. It reads
\begin{equation*}
	\left\langle \frac{dE}{dt} \right\rangle=-\frac{32}{5}\frac{G^4m_1m_2(m_1+m_2)^2}{c^5a^5(1-e^2)^{7/2}}\left(1+\frac{73}{24}e^2+\frac{37}{96}e^4\right)
\end{equation*}
where $a$ and $e$ are the semi-major axis and eccentricity of the pair.

The energy lost per orbit is simply obtained as the product between the above equation and the orbital period $T=2\pi a^{3/2}/\sqrt{G(m_1+m_2)}$. Using $r_\text{min}=a(1-e)$ and $r_\text{max}=a(1+e)$ (see Eq.~\eqref{eq:rmin_+_rmax_defs}) and working in the limit $e\rightarrow 1^-$ for highly eccentric orbits, the energy loss per orbit can be written as
\begin{equation}
	\Delta E=\frac{85\sqrt{2}\pi}{24}\frac{1}{c^5}\frac{G^{7/2}M^{5/2}m}{r_\text{min}^{7/2}}\simeq 10^{-4}\text{ km}^2/\text{s}^2\left(\frac{m}{10^{20}\text{ g}}\right)\left(\frac{M}{M_\odot}\right)^{5/2}\left(\frac{10\text{ km}}{r_\text{min}}\right)^{7/2},
    \label{eq:Eloss_GW}
\end{equation}
where we replaced the masses by those of the PBH and of the star, and assumed $M\gg m$. Most of the energy is in fact lost when the PBH passes close-by the star, such that the above formula is equivalent to the energy loss per passage near the star. As expected from the discussion in Sec.~\ref{sec:useful_props}, this result only depends on $r_\text{min}$, and by analytical continuation must also be valid for unbound orbits with $e\rightarrow 1^+$.

One may again verify that, for the relevant values of this energy loss, the assumptions made in the previous sections remain applicable. This expression holds only as long as the PBH remains outside the neutron star; however, detailed analyses have evaluated the corresponding energy loss inside neutron stars \cite{Genolini_2020,Baumgarte_2024}, finding it to be of the same order of magnitude. Comparing the dynamical friction energy loss in Eq.~\eqref{eq:Eloss_fric}, rescaled to NS conditions, with the gravitational-wave contribution in Eq.~\eqref{eq:Eloss_GW}, shows that the latter is always subdominant. It is therefore only relevant for PBHs that graze neutron stars without penetrating them.

\subsection{Inspiral time}
\label{sec:inspiral_time}
We studied in Sec.~\ref{sec:initial_capture} the initial capture of PBHs onto bound orbits around stars. Once bound, some of these PBHs will repeatedly cross the stellar interior and lose additional energy through dynamical friction (or gravitational-wave emission), ultimately leading to their trapping within the star. In the case where the original apastron is way larger than the associated periastron, each passage by the star will result in a diminution of $r_\text{max}$ while $r_\text{min}$ will stay roughly constant (see discussion in Sec.~\ref{sec:useful_props}). Because $r_\text{min}$ does not change, the energy lost $\Delta E$ at each passage is always the same, and the energy after $n$ passages may be written $E_n=E_0-n\Delta E$, where $E_0<0$ is the energy of the original bound orbit. The period of the $n^\text{th}$ orbit is straightforwardly obtained from Kepler's third law as
\begin{equation}
    T_n=\frac{\pi}{\sqrt{2GM}}\left(\frac{GM}{n\Delta E-E_0}\right)^{3/2}.
\end{equation}

The total time taken by the PBH to lose its energy and end up trapped inside the star is
\begin{equation}
    t_\text{ins}=\sum_{n=0}^\infty T_n = \frac{\pi}{\sqrt{2}} \frac{GM}{\Delta E^ {3/2}}\zeta\left(\frac{3}{2},\frac{-E_0}{\Delta E}\right),
\label{eq:merger_time}
\end{equation}
in agreement with \cite{Holst_2025}. The upper limit of the series is formally taken to be infinity, but this choice is inconsequential, as the total sinking time is dominated by the first few orbits. Here, $\zeta$ is the Hurwitz zeta function with asymptotics
\begin{equation}
    \zeta\left(\frac{3}{2},X\right) \simeq \left\{
    \begin{array}{cc}
      X^{-3/2}    &  \text{for $X\ll 1$}  \\ 
      2X^{-1/2}   & \text{for $X\gg 1$}.
    \end{array}
    \right.
\end{equation}

For trapping to occur, the sinking time must be shorter than a critical timescale $t_c$, typically set by the age of the star under consideration, which is around $10^{10}\text{ yr}$ in old stellar populations. One can then invert the above relation to determine the maximum initial energy $E_0$ for which this condition is satisfied. Expressing this in terms of the initial apastron $r_\text{max}$ of the bound orbit, we obtain
\begin{equation}
	r_\text{max}<r_c=\frac{t_c^2\Delta E^2}{\pi^2 2GM}\simeq100\text{ AU}\,\left(\frac{\Delta E}{6\times 10^{-7}\text{ km}^2/\text{s}^2}\right)^2\left(\frac{t_c}{10^{10}\text{ yr}}\right)^2\left(\frac{M_\odot}{M}\right)
    \label{eq:rc_mergertime}
\end{equation}
where we worked in the limit $\Delta E\ll-E_0$, i.e. $X\gg1$. Note that this regime is in opposition to the condition required for the direct capture mechanism, which by construction demands $\Delta E > -E_0$ (since PBHs must initially have positive energy before becoming gravitationally bound, see discussion below Eq.~\eqref{eq:dN_dt_direccap}). PBHs with initial orbits wider than $r_c$ will not have sufficient time to be captured by the star within the characteristic timescale $t_c$.

In the opposite limit of strong energy loss, one finds unsurprisingly that the inspiral time \eqref{eq:merger_time} reduces to the orbital period of the initial orbit. In this regime, most of the time is spent on the first orbit, while subsequent orbits are much smaller and contribute only subdominantly to the total inspiral time.

In the numerical estimate above, we used for later comparison the average energy loss associated with a $10^{20}\text{ g}$ PBH traversing a main-sequence star (see Eq.~\eqref{eq:Eloss_fric}), but the result can be easily rescaled to any energy loss. In particular, in NSs the dynamical friction energy loss is significantly stronger, leading to a less stringent constraint on $r_\text{max}$.

\section{Deviation by perturbers}
\label{sec:deviation}
We have so far worked in an idealised scenario, where PBHs conserve the same periastron while they slowly sink to the star. In reality, the PBH-star system is surrounded by other sources of gravitational potentials, such as nearby stars. We will now assess the effect of these external perturbers on the orbit of the PBH. In particular, we will compute how much the PBH periastron may vary between two subsequent passages close to the main star due to these perturbers. If this variation is too large, i.e. $\Delta r_\text{min}>r_\text{min}$, the PBH may never return to an orbit where it repeatedly passes close to the main star and loses energy.

We will consider two opposite regimes for the perturbers. First, the case of static perturbers, which are far away and effectively motionless while the PBH orbits its star rapidly. This situation would correspond, for example, to a PBH on a tight orbit around its main star, where the latter is a member of a wide binary system with a companion at a distance of thousands of AU. We will then move on to the opposite regime, where fast perturbers pass by the PBH–star system, which can be treated as static over the duration of each encounter. This scenario would correspond, for example, to neighboring stars passing by a relatively wide PBH–star system. For both regimes, we will derive the critical apastron radius $r_c$ above which perturbers prevent PBH trapping by the main star.

\subsection{Static perturber regime}

We suppose that the PBH orbits the main star of mass $M$ on a bound eccentric orbit, which we approximate as radial. Its distance to the main star at any given time is given by the vector $\bm{r}$. A perturber star of mass $\mathcal{M}$, located at a distance $d$ from the main star, affects the motion of both the main star and the PBH. The vector $\bm{d}$ makes an angle $\theta$ with the vector $\bm{r}$. We also assume $d\gg r$, and the perturber is considered static while the PBH orbits the star. In the approximation of radial PBH motion, the situation is two-dimensional, as illustrated in Fig.~\ref{fig:schemapertu}.

\begin{framedfigure}
\centering
\begin{tikzpicture}
\node[circle,draw=yellow!60,fill=yellow!30,inner sep=2.5mm] (a) at (0,0) {};
\node[circle,draw=gray!60,fill=gray!60,inner sep=2.5mm,scale=0.5] (c) at (2,1.5) {};
\node[circle,draw=yellow!60,fill=yellow!30,inner sep=2.5mm] (b) at (-10,0) {};
\node (d) at (2,0) {};
\node[below] at (-5, 0) {$\boldsymbol{d}$};
\node[above] at (0.72, 0.58) {$\boldsymbol{r}$};
\draw[->] (0,0)--(2,1.5);
\draw[->] (-10,0)--(0,0);
\draw[dashed] (0,0)--(3,-0);
\draw pic["$\theta$", draw=black, ->, angle eccentricity=1.2, angle radius=1.7cm] {angle=d--a--c};
\node[below] at (0,0) {$M$};
\node[right] at (2.1,1.5) {$m$};
\node[below] at (-10,0) {$\mathcal{M}$};
\end{tikzpicture}
\caption{A PBH-star system (masses $m$ and $M$), separated by the vector $\bm{r}$, is being perturbed by a distant perturber of mass $\mathcal{M}$ located at distance $d$. There is an angle $\theta$ between the vectors $\bm{d}$ and $\bm{r}$.}
\label{fig:schemapertu}
\end{framedfigure}

The internal acceleration of the PBH–star system induced by the perturber is given by the difference between the gravitational accelerations it exerts on each component, i.e.
\begin{equation}
\delta \bm a=-\frac{G\mathcal{M}\bm d}{d^3} +\frac{G\mathcal{M}(\bm d+\bm r)}{\left|\bm d+\bm r\right|^3}.
\end{equation}
Expanding this equation in the limit $d\gg r$, we find
\begin{equation}
    \delta \bm a=-3G\mathcal{M}\cos\theta\frac{r}{d^4}\bm d+G\mathcal{M}\frac{\bm r}{d^3}.
\end{equation}
The associated change in specific angular momentum of the pair is $\dot{\bm{L}}=\bm{r}\times\delta \bm a$. The angular momentum is oriented along the axis perpendicular to the plane generated by the three bodies. Using the identity $|\bm{A}\times\bm{B}|=AB\sin\alpha$, with $\alpha$ the angle between $\bm{A}$ and $\bm{B}$, we find
\begin{equation}
    \dot L=\frac{3}{2}G\mathcal M\sin(2\theta)\frac{r^2}{d^3}.
    \label{eq:amdot_pertu}
\end{equation}

Making use of the vis-viva equation applied to the case of a purely radial motion, the velocity of the PBH with respect to its star can be written (see Eq.~\eqref{eq::visviva})
\begin{equation}
\dot r=\pm\sqrt{2GM\left(\frac{1}{r}-\frac{1}{r_\text{max}}\right)},
\label{eq:rdot_radial}
\end{equation}
which takes a $+$ sign when the PBH moves away from the star, and $-$ when it comes back toward it. The total change of angular momentum imparted by the perturber during one PBH orbit may be computed as $\Delta L=\int_0^T\dot L \,dt$. Trading variables for the velocity $\dot r$, one finds
\begin{equation}
    \Delta L=2\int_0^{r_\text{max}}\frac{\dot L}{\dot r}\,dr
\end{equation}
where the factor of 2 comes from the fact that the PBH first gets away from the star, then comes back to it.

Plugging in Eqs.~\eqref{eq:amdot_pertu} and \eqref{eq:rdot_radial}, we compute the integral and find the change in squared angular momentum as
\begin{equation}
    \Delta L^2=\frac{225}{512}\pi^2G\frac{\mathcal{M}^2}{M}(\sin 2\theta)^2\frac{r_\text{max}^7}{d^6}.
\end{equation}
Given the one-to-one relation between angular momentum and periastron $r_\text{min}$ in the eccentric limit (see Eq.~\eqref{eq:L_of_rm_rM}), the associated increase in periastron of the PBH is $\Delta r_\text{min}=\Delta L^2/2GM$.

Picking conservatively $\sin 2\theta=1$ and assuming for simplicity that the perturber and main stars have the same masses, i.e. $\mathcal{M}=M$, we find by requiring $\Delta r_\text{min}<r_\text{min}$:
\begin{equation}
	r_\text{max}<r_c=\left(\frac{1024}{225\pi^2}d^6 r_\text{min}\right)^{1/7}\simeq3\times 10^4\text{ AU}\left(\frac{d}{2.5\text{ pc}}\right)^{6/7}\left(\frac{r_\text{min}}{R_ \odot}\right)^{1/7}.
    \label{eq:rc_devi_static}
\end{equation}
If the PBH has an orbit with apastron larger than $r_c$, its periastron can be significantly increased by the external perturbation, preventing it from crossing the star on subsequent passages. Note the very weak dependence of $r_c$ on the periastron $r_\text{min}$. The value $r_c \simeq 10^4\text{ AU}$ was obtained for a perturber located at a distance $d = 2.5\text{ pc}$, a value typical of interstellar separations in dwarf galaxies with stellar number density $n_\ast\simeq0.01\text{ pc}^{-3}$ \cite{Esser_2022}. Comparing with Eq.~\eqref{eq:rc_mergertime}, we find that for PBHs orbiting MS stars, the condition that they are not deflected away from their host star becomes more stringent than the finite-time inspiral condition for masses above $\sim 10^{21}\text{ g}$.

One might argue that the angular momentum imparted to the PBH by the static perturber should accumulate over multiple PBH orbits. However, this is not the case: after each passage through the star, the PBH settles onto a new orbit with a different orientation, so that subsequent perturbations can impart kicks in different, and potentially opposite, directions. This prevents a coherent buildup of angular momentum.

\subsection{Impulsive regime}
In some cases, the static perturber approximation may not be suited to the physical situation. Indeed, consider for example a PBH orbiting a star with an orbital distance of $\sim 1000\text{ AU}$. The PBH velocity with respect to that star is then of $\mathcal{O}(1)\text{ km}/\text{s}$. In dwarf galaxies, stars have a typical velocity dispersion that may reach around $\sim10\text{ km/s}$ (see Table \ref{tab:data1}). A perturber passing close-by the PBH-star system with such velocity can certainly not be considered static. Let us instead consider the opposite case, where the perturber passes by the PBH-star system verify fast, while the latter is static.  We can therefore work in the impulse approximation \cite{BinneyTremaine}.

In such a situation, we expect only a small deviation of the perturber from a linear trajectory of constant velocity. For simplicity, let us only consider the effect from the perturber on one of the bodies, say the PBH. The situation is depicted in Fig.~\ref{fig:schemapertu_impulse}.

\begin{framedfigure}
\centering
	\begin{tikzpicture}
		\node[circle,draw=gray!60,fill=gray!60,inner sep=2.5mm,scale=0.5] (c) at (0,2) {};
		\node[circle,draw=yellow!60,fill=yellow!30,inner sep=2.5mm] (b) at (-5,0) {};
		\node (d) at (2,0) {};
		\node[right] at (0, 1) {$b$};
		\draw[-] (0,0)--(0,2);
		\draw[->] (-5,0)--(3,0);
		\draw[->] (-5,0)--(-3,0);
		\draw[dashed] (0,0)--(3,-0);
		\node[above] at (-4,0) {$\bar{\bm{v}}$};
		\node[right] at (0.1,2) {$m$};
		\node[below] at (-5,0) {$\mathcal{M}$};
	\end{tikzpicture}
	\caption{A perturbing star of mass $\mathcal{M}$ passes rapidly close-by the PBH of mass $m$. The star goes at a velocity $\bar{\bm{v}}$ and is very fast, such that its trajectory stays linear. The impact parameter between the perturbing star and the PBH is $b$.}
	\label{fig:schemapertu_impulse}
\end{framedfigure}

So long as the stellar velocity is sufficiently large, both its magnitude and direction remain effectively constant and equal to the asymptotic value. For simplicity, we take this velocity to be equal to the local velocity dispersion $\bar{v}$, although in reality perturbers exhibit a distribution of velocities around this characteristic scale. The distance between the perturber and the (static) PBH at any time $t$ is then described by $r(t) = \sqrt{b^2 + (\bar v t)^2}$, where $t=0$ corresponds to the point of closest approach of the perturber. The velocity gained by the PBH due to the gravitational force of the perturber is then of order
\begin{equation}
	\Delta v\sim\int_{-\infty}^{+\infty}\frac{G\mathcal{M}}{r(t)^2}\,dt=\frac{\pi G \mathcal{M}}{b\bar v},
\end{equation}
while the changes in specific energy and angular momentum (with respect to the main star around which the PBH orbits) are given by $\Delta E\sim\Delta v^2/2$ and $\Delta L\sim r_\text{max}\Delta v$, respectively.

Over time, many perturbers pass by with various impact parameters. Let us assume that all perturbers have the same velocity $\bar v$ and mass $\mathcal{M}$. The number of perturbers passing within an impact parameter $b$ during the PBH's orbit of period $T$ is given by $N(b)=\pi b^2 n_\ast\bar vT$. Requiring $N<1$ fixes the critical impact parameter $b_\text{min}$, below which there is less than one encounter per orbit. On the other hand, perturbers with a typical interaction time $t_\text{int}\sim b/\bar v > T$ experience an interaction with the PBH that lasts longer than the orbital period of the latter around its host star, thereby breaking the impulse approximation. This gives a maximum value of the impact parameter $b_\text{max}$ above which we do not take into account the effect of perturbers. The total energy imparted by perturbers to the PBH during one orbit is then obtained by summing the contributions of all perturbers as follows:
\begin{align}
	\begin{split}
		\Delta E_\text{tot}&\sim\int_{b_\text{min}}^{b_\text{max}}\frac{dN}{db}\Delta Edb\\[5pt]
		&=\frac{\pi^3n_\ast T G^2 \mathcal{M}^2}{\bar v}\ln\left(\frac{b_\text{max}}{b_\text{min}}\right)
	\end{split}
\end{align}
where $T$ is related to $r_\text{max}$ through Kepler's third law.

The total angular momentum transferred by perturbers is not computed in the same way as the total energy, since individual angular momentum contributions can be either positive or negative. For a population of PBH-star binaries, the net angular momentum imparted by perturbers averages to zero. However, this population will acquire a nonzero dispersion in angular momentum, characterized by
\begin{align}
	\begin{split}
		\sigma_L&\sim\left[\int_{b_\text{min}}^{b_\text{max}}\frac{dN}{db}\Delta L^2db\right]^{1/2}\\[5pt]
		&=G\mathcal{M}r_\text{max}\left[\frac{2\pi^3n_\ast T}{\bar v}\ln\left(\frac{b_\text{max}}{b_\text{min}}\right)\right]^{1/2}.
	\end{split}
\end{align}
For simplicity, we adopt this dispersion as the effective total angular momentum imparted to a PBH-star system, i.e. $\Delta L_\text{tot}^2=\sigma_L^2$. Note the weak logarithmic dependence of the critical impact parameters on the injected energy and angular momentum. This implies that the results are not significantly altered by using other values for $b_\text{min}$ and $b_\text{max}$.

In the eccentric limit, the growth of $r_\text{min}$ due to the angular momentum increase is obtained as $\Delta r_\text{min}=\Delta L_\text{tot}^2/2GM$, and is independent of $\Delta E_\text{tot}$. Requiring $\Delta r_\text{min}<r_\text{min}$ for the initial, widest PBH orbit sets the maximum apastron above which perturbers may prevent final trapping,
\begin{equation}
	r_\text{max}<r_c=\left[\frac{r_\text{min}D^{5/2}}{W\left(r_\text{min}D^{5/2}/\mathcal{L}^{7/2}\right)}\right]^{2/7}
\end{equation}
where $W(X)$ is the Lambert $W$ function or product logarithm \cite{lambertW}, $D=\left(9\pi^8 GMn_\ast^2/392\bar v^2\right)^{-1/5}$ and 
\begin{equation}
    \mathcal{L}=\left(\frac{2GM}{\pi^{8/3}n_\ast^{2/3}\bar v^2}\right)^{1/3}\simeq 10^4\text{ AU}\,\left(\frac{M}{M_\odot}\right)^{1/3}\left(\frac{0.01\text{ pc}^{-3}}{n_\ast}\right)^{2/9}\left(\frac{7\text{ km}/\text{s}}{\bar v}\right)^{2/3}.
    \label{eq:rc_devi_impulse_limit}
\end{equation}
For simplicity, we assumed that the mass of the host star and that of the perturbers are identical. In the limit $X \to 0$, the product logarithm satisfies $W(X) \simeq X$, so that for $r_\text{min} D^{5/2} \ll \mathcal{L}^{7/2}$, one obtains $r_c = \mathcal{L}$. The dependence of $r_c$ on $r_\text{min}$ is shown in Fig.~\ref{fig:rc_devi_impulse}.
\begin{framedfigureSide}
\includegraphics[width=\linewidth]{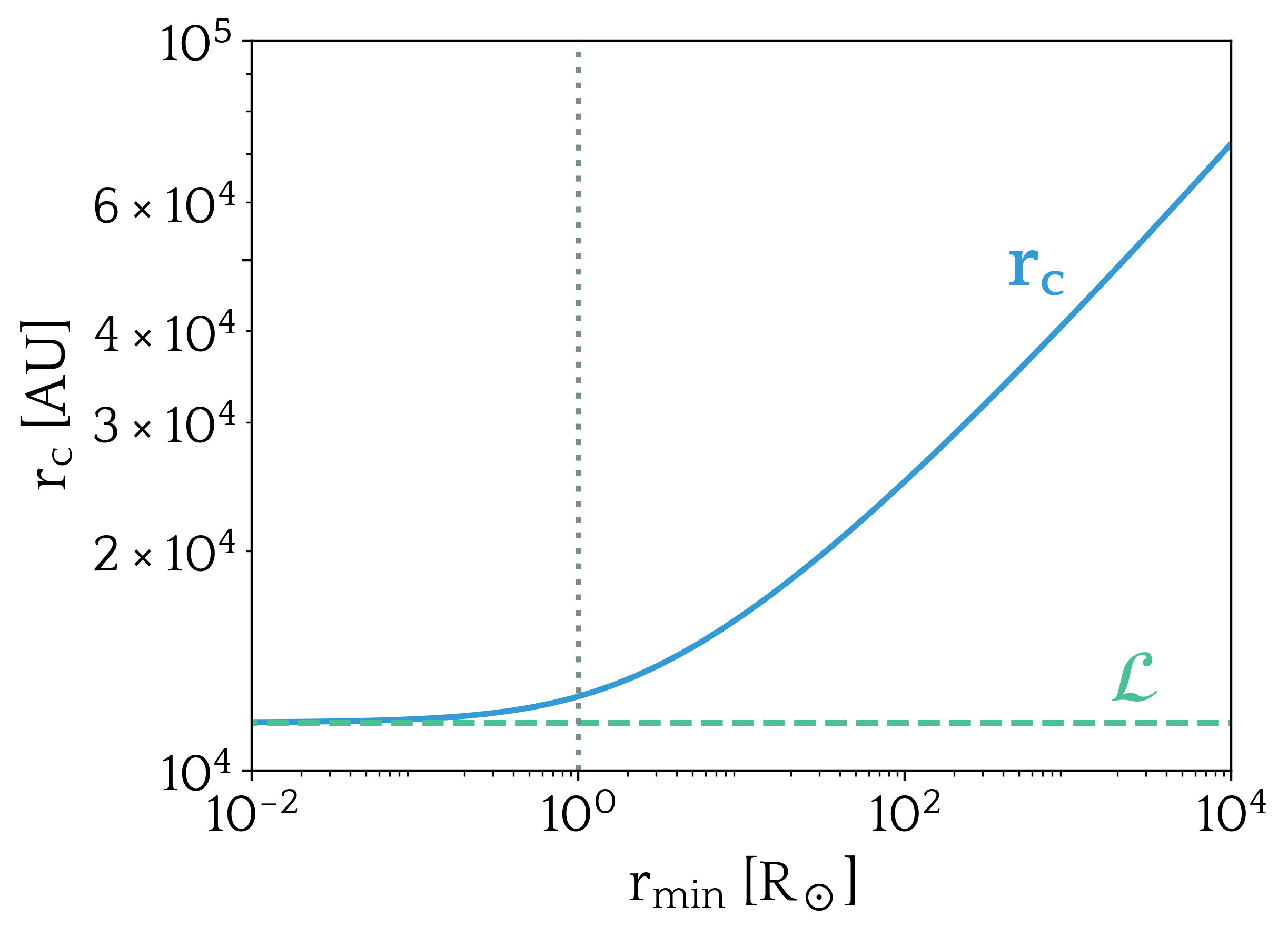}
\tcblower
\caption{Critical apastron radius $r_c$ above which impulsive perturbers may prevent PBH trapping. For sufficiently small $r_\text{min}$, this critical radius is constant and equal to $\mathcal{L}$. Chosen parameters are $\mathcal{M}=M=M_\odot$, $n_\ast=0.01\text{ pc}^{-3}$ and $\bar v=7\text{ km}/\text{s}$.}
\label{fig:rc_devi_impulse}
\end{framedfigureSide}

\noindent For relevant choices of $M$, $n_\ast$, and $\bar{v}$, we find that $r_c \simeq \mathcal{L}$ for all $r_\text{min} \lesssim R_\odot$. In the context of PBH trapping, which always requires the periastron to be smaller than this value, it justifies adopting this limit in our estimates.

By comparing Eqs.~\eqref{eq:rc_devi_static} and \eqref{eq:rc_devi_impulse_limit}, we find that both the static and impulse approximations yield similar values for the maximum $r_c$, of order $\sim 10^4\text{ AU}$, in systems with low velocity dispersion such as dwarf galaxies. Notably, in both limits $r_c$ is independent of the PBH mass and depends at most weakly on $r_\text{min}$. Since these two opposite regimes lead to comparable results, we expect intermediate cases, where neither approximation strictly applies, to yield similar values as well. Finally, note that typical constraints on the disruption of wide binaries in galactic environments imply a maximum separation of around $\sim 10^5\text{ AU}$ \cite{Raghavan_2010}. Our condition –- more stringent, since it does not require unbinding of the PBH but merely that the perturber-induced change in periastron remains small –- is also consistent with this constraint.

\section[Application: PBH capture by main-sequence stars]{Application: PBH capture by MS stars}

In the previous sections, we derived the distribution of bound PBHs orbiting stars following capture via the direct capture and star formation mechanisms. We then analyzed their subsequent energy loss and determined the critical apastron $r_c$ above which PBHs do not have sufficient time to inspiral and become trapped within the star. Finally, we examined the effect of perturbers and derived the corresponding critical value of $r_c$ -- in both the static and impulsive regimes -- above which perturbations prevent trapping.

We now gather these results to assess the viability of PBH capture by stars. We assume that PBHs constitute a fraction of the dark matter, so that their number density is given by $n_\bullet = f_\text{PBH}\,\rho_\text{DM}/m$, and focus on capture by main-sequence stars. For such stars, GW energy loss is irrelevant and we shall use the dynamical friction energy loss only. The interested reader is referred to \cite{Esser_2026_GW} for an example of the use of GW energy loss in the context of PBHs interacting with neutron stars. Capture by stars in their giant phases is expected to be inefficient because of their low densities and short lifetimes compared to those of MS stars and NSs; consequently, we do not consider giant stars here.

\subsection{Direct capture mechanism}

By construction, following direct capture the initial apastron of a PBH must have (see Eq.~\eqref{eq:E_ini_positive})
\begin{equation}
    r_\text{max}>\frac{GM}{\Delta E}=\frac{1}{2\ln\Lambda}\frac{M}{m}R\simeq1.5\times 10^9\text{ AU}\left(\frac{10^{20}\text{ g}}{m}\right)\left(\frac{M}{M_\odot}\right)\left(\frac{R}{R_\odot}\right)
\end{equation}
where we replaced $\Delta E$ by the average value of the dynamical friction energy loss from Eq.~\eqref{eq:Eloss_fric}. It is obvious from the above equation that direct capture cannot result in PBH trapping in MS stars. Indeed, such PBHs must start with unrealistically wide orbits, well beyond the limit above which perturbers will modify their trajectory (see Eqs.~\eqref{eq:rc_devi_static} and \eqref{eq:rc_devi_impulse_limit}). In fact, the number found above corresponds to $\sim10\text{ kpc}$, close to the size of the entire Milky Way. 

However, note that the direct capture still works in the case of neutron stars; rescaling the above value with the neutron star radius yields $r_\text{max}\gtrsim10^4\text{ AU}$, a value comparable to the limit set by perturbers. For PBH masses in the upper asteroid-mass range, their effect should therefore not be important, while they may affect the direct capture in the lower part of the asteroid-mass window -- in very good agreement with the results of \cite{Holst_2025}. Note that the effect of perturbers was not taken into account in the original work on direct capture of PBHs by NSs \cite{Tinyakov2013NS}.

\subsection{Star formation mechanism}
\subsubsection{Analytical results}
Following the star formation mechanism, as opposed to the direct capture case, many PBHs have orbits with relatively small apastron, for which the effect of external perturbers can be neglected. In fact, for small enough PBH masses, the inspiral time condition \eqref{eq:rc_mergertime} is more stringent than that of deviation \eqref{eq:rc_devi_static}. Therefore, one may plug the critical radius $r_c$ from the former condition in the predicted number of trapped PBHs from star formation \eqref{eq:N_trap_starforma} to find
\begin{equation}
N_\text{trap} =6\sqrt{6\pi} \frac{f_\text{PBH}\rho_\text{DM}}{\bar v^3}GMRt_c\frac{\Delta E}{m}.
\end{equation}

Using the analytic average for the dynamical friction energy loss \eqref{eq:Eloss_fric}, the above equation becomes
\begin{align}
\begin{split}
    N_\text{trap} &= 12\sqrt{6\pi}\ln\Lambda\frac{f_\text{PBH}\rho_\text{DM}}{\bar v^3}G^2Mt_c\\[5pt]&\simeq2.3\left(\frac{f_\text{PBH}}{1}\right)\left(\frac{\rho_\text{DM}}{100\text{ GeV}/\text{cm}^3}\right)\left(\frac{7\text{ km}/\text{s}}{\bar v}\right)^3\left(\frac{M}{M_\odot}\right)\left(\frac{t_c}{10^{10}\text{ yr}}\right).
    \label{eq:Ncap_starforma}
\end{split}
\end{align}
In old, DM-dominated environments with low velocity dispersion, this number is actually of order one. PBH capture is therefore viable in such systems. Note that the number of trapped PBHs is independent of the PBH mass: while lighter PBHs are more numerous at fixed $\rho_\text{DM}$, they experience less dynamical friction when colliding with the star and, thus, only those that begin with smaller orbits end up being captured. Because the above result is derived assuming that the PBH orbits are limited by the inspiral time condition, it is only valid up to the point where this condition become less stringent than that of deviation, around $m\simeq 10^{21}\text{ g}$. At that point, the number of captured PBHs is given by Eq.~\eqref{eq:N_trap_starforma}, with $r_c\simeq 10^4\text{ AU}$, i.e.
\begin{equation}
N_\text{trap} = 12\sqrt{3}\pi^{3/2}\frac{f_\text{PBH}\rho_\text{DM}}{m\bar v^3}\left(GM\right)^{3/2} R \sqrt{r_c}\simeq0.25\left(\frac{10^{22}\text{ g}}{m}\right)\left(\frac{r_c}{10^4\text{ AU}}\right)^{1/2},
\label{eq:N_trap_starforma_DEVI}
\end{equation}
where standard values were adopted for the remaining parameters in the numerical estimate. This number decreases linearly with the PBH mass. As expected, at $m \simeq 10^{21}\text{ g}$, the values given by Eqs.~\eqref{eq:Ncap_starforma} and \eqref{eq:N_trap_starforma_DEVI} coincide, marking the transition between the two regimes.

Another important observation is that, in all cases, the number of captured PBHs increases with the stellar mass. This dependence lies at the very basis of the analysis we will perform in Chapter~\ref{chap:constraints}.

\subsubsection{Numerical simulations}
\label{sec:captured_number_PBHs_numerical_sims}
While the analytic result \eqref{eq:Ncap_starforma} provides a simple estimate of the number of captured PBHs, it relies on several assumptions. In particular, it assumes that all PBHs lose the same average energy due to dynamical friction, whereas in reality the energy loss depends on the depth of penetration into the star (see Fig.~\ref{fig:ana_vs_num_eloss}). Moreover, the derivation assumes the regime where the critical apastron radius $r_c$ is typically way larger than the stellar radius R.

To relax these assumptions, we performed numerical simulations to determine the number of trapped PBHs as a function of stellar mass. The setup is as follows. We first evolved $4\times10^6$ test particles (each representing a PBH) in the external potential of a contracting baryonic cloud, as described at the end of Sec.~\ref{sec:star_forma}. For each PBH, we extracted the post-contraction periastron and apastron, finding good agreement with the distribution in Eq.~\eqref{eq:dN_bound_starforma}.

We then selected PBHs on star-crossing orbits and discarded those with $r_\text{max}$ too large to survive perturbations from nearby stars. Using the $r_\text{min}$-dependent dynamical friction energy loss computed in Sec.~\ref{sec:Eloss_fric_num} with a realistic solar density profile, we evaluated the inspiral time for the remaining PBHs via Eq.~\eqref{eq:merger_time}. Those with inspiral times exceeding $10^{10}\text{ yr}$ were discarded, and the remaining ones were classified as successful captures.

Finally, knowing the total number of PBHs in the sampled phase-space volume, we multiplied this number by the fraction of successful test particles to obtain the expected number of PBHs captured by the star.

We repeated this procedure for a range of PBH masses. The corresponding number of trapped PBHs is shown in Fig.~\ref{fig:cap_number_differentPBH}.
\begin{framedfigureSide}
\includegraphics[width=\linewidth]{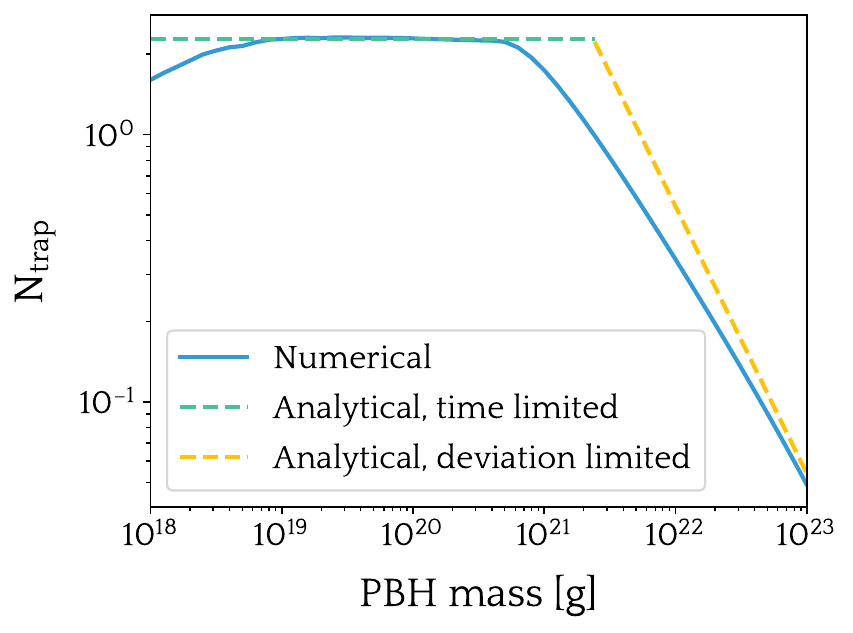}
\tcblower
\caption{Number of PBHs trapped in a solar-like star within $10^{10}\text{ yr}$ following its formation, as a function of the PBH mass. The plain blue curve shows the numerical results from simulations, while the yellow and green dashed lines correspond to analytical predictions. Low-mass PBHs are limited by the inspiral-time condition, whereas high-mass PBHs are limited by external perturbations.}
\label{fig:cap_number_differentPBH}
\end{framedfigureSide}
Note that, to select PBHs that survive deflection, we adopted the static perturber regime and thus made use of Eq.~\eqref{eq:rc_devi_static}, normalized such that $r_c = 4.5\times 10^{4}\text{ AU}$ at $r_\text{min} = R_\odot$, corresponding to a nearest-neighbor star at a distance of $\sim 3.5\text{ pc}$. Varying this distance by a factor of order unity, or adopting instead the impulsive perturber regime of Eq.~\eqref{eq:rc_devi_impulse_limit}, does not significantly affect our results, as it modifies only by an $\mathcal{O}(1)$ factor the transition mass at which the number of captured PBHs begins to decrease.

As can be seen, in the central mass range $10^{19}\text{ g} \lesssim m \lesssim 10^{21}\text{ g}$, the numerical calculation is in excellent agreement with the analytical prediction from Eq.~\eqref{eq:Ncap_starforma}. However, this agreement is somewhat accidental: the analytical estimate relies on an average energy loss, which assumes a uniform distribution of star-crossing trajectories. As shown in Eq.~\eqref{eq:dN_bound_starforma}, this is in reality not the case, and the analytical result could, for the same reason, differ from the numerical one by a factor of order unity. In this mass regime, the number of trapped PBHs is found to be constant because, as mentioned previously, lighter PBHs are more numerous but experience less dynamical friction, and therefore may only be captured if they start from smaller orbits than heavier PBHs, these two effects exactly compensating each other.

As their mass increases, PBHs must be captured from wider and wider orbits in order to sustain this constant value. However, around $\gtrsim10^{21}\text{ g}$, the effect of perturbers kicks in, and start preventing some PBHs to be ultimately trapped. At masses approaching $\sim 10^{23}\text{ g}$, most PBH captures are now prevented by external perturbers. Beyond this point, independently of the PBH mass, all those whose initial orbit has $r_\text{max}\leq 4.5\times10^4\text{ AU}$ are captured, while those with larger apastron are not, such that the number of captured PBHs starts decreasing linearly with the PBH mass, as predicted from Eq.~\eqref{eq:N_trap_starforma_DEVI}.

At very low PBH masses $m\lesssim 10^{19}\text{ g}$, we observe a deviation of the numerical result from the analytical, constant prediction. That is because we are entering the regime where a sizable fraction of the PBHs that get ultimately trapped must start with very small orbits, with apastrons close to the star radius. Consequently, the approximation of apastrons way larger than the star radius used to derive our analytical predictions become invalid.

As a final remark, all the results of this chapter assume that PBHs are distributed randomly according to the inferred DM background density. However, PBHs may in fact form small, dense pockets or subhalos \cite{Carr_1977,Chisholm_2006}. Such PBH clustering may affect the capture processes discussed here and represents an interesting direction for future work.

\section{Chapter summary and results}
In this chapter, we have studied the capture of PBHs by stars. This process occurs in two stages. The first stage, referred to as initial capture, corresponds to the formation of a bound population of PBHs around a star. We investigated two mechanisms responsible for generating such populations: star formation and direct capture. The star formation mechanism relies on the adiabatic contraction of a baryonic cloud as it collapses into a star. Using phase-space arguments, we derived analytically the resulting PBH distribution, improving upon the original work of Refs.~\cite{Tyniakov2013SF,Tyniakov2014SF}, which relied on numerical simulations. We further validated our results by performing comparable simulations. The direct capture mechanism is more straightforward, and we also derived the rate at which PBHs are placed onto bound orbits through this process.

The second stage of the capture process is trapping: once bound, PBHs must lose additional energy in order to settle onto orbits fully embedded within the host star. We considered energy losses due to both gravitational-wave emission -- relevant in the case of PBH capture by neutron stars -- and dynamical friction. For the latter, we derived an average analytical estimate and complemented it with numerical calculations based on a realistic solar density profile, allowing us to determine the energy loss as a function of the penetration depth. Finally, we computed the inspiral time, i.e. the time required for a PBH to dissipate its energy and become fully trapped within the star.

Another effect that may influence bound PBHs prior to their trapping is the perturbation induced by external bodies. We analyzed the impact of such perturbers on PBH orbits in two opposite regimes: a static, distant perturber, and a population of fast perturbers interacting in the impulsive regime. Analytical expressions were derived in both cases. The results are largely independent of the PBH periastron. In both regimes, for environments typical of Milky Way dwarf galaxies, we find that perturbers can prevent trapping when the PBH apastron exceeds $\sim 10^4\text{ AU}$.

Finally, we applied the general results above to the specific case of PBH capture by main-sequence stars. We found that the direct capture mechanism is inefficient in this context, as it typically produces bound orbits with unrealistically large orbital radii. In contrast, the star formation mechanism can result in $\mathcal{O}(1)$ PBHs being trapped within the star. This number is independent of the PBH mass below $\sim 10^{21}\text{ g}$, where trapping is limited by the inspiral timescale. At higher masses, it starts decreasing linearly with the PBH mass, as trapping becomes limited by the effect of external perturbers.

In the following chapter, we will study the fate of main-sequence stars that have successfully trapped an asteroid-mass PBH, through a detailed analysis of the accretion process. In the subsequent chapter, we will combine the results of these two studies to constrain PBHs via their impact on stellar populations in selected Milky Way dwarf galaxies.

%% file: accretion.tex
\cleardoublepage
\chapter{Accretion of stars by small black holes}
\label{chap:accretion}
\chaptermark{Accretion of stars by BHs}
\vfill
\begingroup %
\hypersetup{linkcolor=black}
\minitoc
\endgroup
\clearpage

This chapter focuses on the accretion of stars by small black holes \cite{EsserTinyakov2026}. We first consider a central black hole and rederive the Bondi accretion scheme. We then study the applicability of the Bondi regime to the case of a black hole inside a star by studying the microphysics of the plasma, as well as energy transport and generation within the flow. We then discuss possible extensions of the Bondi solution and the expected fate of stars hosting black holes. Finally, we study the case of moving black holes that are not fixed at the stellar center. For concreteness, we focus throughout this chapter on Sun-like main-sequence stars; however, our results can be readily rescaled to other main-sequence stars by appropriately adjusting the core properties.

\section{The simple picture: Bondi accretion}
\label{sec:Bondi}
\subsection{Set of equations}
\label{sec:Bondi_set_of_eqs}

A very straightforward picture of the accretion of matter onto a black hole was introduced by Bondi in the 1950s \cite{Bondi}. In this scenario, the accretion is assumed to be stationary (steady flow) and spherically symmetric. We closely follow the derivation of Ref.~\cite{Shapiro_Teukolsky}. In the present case, the fluid equations for mass and momentum conservation can be written as (see also \cite{Landau_Lifshitz_fluid})
\begin{subnumcases}{\label{eq:mass+momentum_conserv}}
		\frac{d}{dr}(r^2\rho v)=0\label{eq:mass_conserv_differential}\\[5pt]
		v\frac{dv}{dr}+\frac{Gm}{r^2}+\frac{1}{\rho}\frac{dP}{dr}=0, \label{eq:momentum_conserv}
\end{subnumcases}
where $\rho$, $v$ and $P$ are the fluid density, velocity and pressure, which are all functions of the distance $r$ to the central black hole of mass $m$. General relativistic effects and the self-gravity of the fluid, which may affect the equations at small and large radii respectively, are neglected. 

In general, the equation of state (EoS) of a fluid depends on both its density $\rho$ and temperature $T$, i.e. $P \equiv P(\rho, T)$. In such cases, a third equation -- namely, the energy conservation equation along the flow -- is required to close the system and solve the accretion problem. In the Bondi case, however, the fluid is assumed to obey a polytropic EoS,
\begin{equation}
	P=K\rho^\Gamma,%
	\label{eq:polytrope}
\end{equation}
where $K$ is a constant and $\Gamma$ is the polytropic exponent. Under this assumption, the pressure is solely a function of density, and the system is already closed; hence, it is not necessary to introduce the energy equation explicitly. Examples of fluids described by a polytropic EoS include an isothermal ideal gas ($\Gamma = 1$), an adiabatic ideal gas ($\Gamma = 1 + 2/f$, where $f$ is the number of degrees of freedom per particle; for a monoatomic gas $\Gamma = 5/3$), and an adiabatic ultrarelativistic gas (e.g. a gas of photons; $\Gamma = 4/3$) \cite{Landau_Lifshitz_stats_1}.

Introducing the sound speed $a\equiv(dP\,/\,d\rho)^{1/2}=(\Gamma P/\rho)^{1/2}$, it follows that $(a^2)'=(\Gamma-1)P'/\rho$, where we have introduced the notation $X'\equiv dX\,/\,dr$. Eq.~\eqref{eq:mass+momentum_conserv} can then be integrated to yield
\begin{subnumcases}{\label{eq:mdot+E_conserv}}
	4\pi r^2 \rho v = \dot m \label{eq:mdot} \\[5pt]
	\frac{v^2}{2} - \frac{Gm}{r} + \frac{a^2}{\Gamma - 1} = E = \frac{a_\infty^2}{\Gamma - 1} \label{eq:E_conserv}
\end{subnumcases}
where the subscript '$\infty$' denotes the asymptotic value of a quantity far from the black hole. $\dot m$ and $E$ are, respectively, the accretion rate of the BH and the total energy per unit mass of the fluid. These quantities are constants that do not depend on $r$ and are conserved along streamlines. The second equation is in fact Bernoulli's equation, and the total energy $E$ includes kinetic energy, gravitational potential energy, and specific enthalpy (which accounts for internal energy plus the work exerted on the fluid elements by the surrounding pressure). The energy conservation equation was obtained naturally by integrating the momentum equation, a consequence of the fluid being polytropic. In fact, Eq.~\eqref{eq:mdot+E_conserv} already provides a solution to the Bondi problem. However, this solution depends on the a priori unknown accretion rate $\dot m$.

To determine this quantity, we return to the differential equations \eqref{eq:mass+momentum_conserv}. The pressure gradient in the second equation can be rewritten using $P'=dP\,/\,d\rho\times \rho'=a^2\rho'$. The system can then be solved for $v'$ and $\rho'$ to obtain
\begin{align}
\begin{dcases}
	v'=\frac{D_1}{D}\\[5pt]
	\rho'=-\frac{D_2}{D}
    \label{eq:Bondi_num}
\end{dcases}
\end{align}
with
\begin{align}
	\begin{split}
		D_1&=(2a^2/r-Gm/r^2)/\rho\\[5pt]
		D_2&=(2v^2/r-Gm/r^2)/v\\[5pt]
		D&=(v^2-a^2)/(\rho v),
	\end{split}
\end{align}
where, using the polytropic EoS and the definition of the sound speed, one can write
\begin{equation}
\left(\frac{a}{a_\infty}\right)^2=\left(\frac{\rho}{\rho_\infty}\right)^{\Gamma-1}.
\label{eq:a_and_rho_relation}
\end{equation}
Given the black hole mass $m$, polytropic exponent $\Gamma$ and the asymptotic values $a_\infty$ and $\rho_\infty$, the system is fully determined by the local density $\rho$ and velocity $v$.
\subsection{Solution}
\label{sec:Bondi_solution}
We seek a steady accretion solution for which the velocity monotonically increases as $r$ decreases, and for which the flow remains free of singularities. This is only possible if, when $D=0$, $D_1$ and $D_2$ simultaneously vanish. The point at which $D=D_1=D_2=0$ is called the critical point of the flow and corresponds to the transonic radius $r_t$, at which $a^2|_{r_t}=v^2|_{r_t}=Gm/2r_t$; that is, the velocity and the sound speed are equal. Now evaluating Eq.~\eqref{eq:E_conserv} at this radius, one may write
\begin{equation}
 r_t=\left(\frac{5-3\Gamma}{4}\right)\frac{Gm}{a_\infty^2}=\left(\frac{5-3\Gamma}{4}\right)r_B,
\end{equation}
where we have introduced the characteristic Bondi radius $r_B\equiv Gm/a_\infty^2$. Using Eq.~\eqref{eq:a_and_rho_relation}, the accretion rate \eqref{eq:mdot} can be evaluated at the transonic radius to yield
\begin{equation}
	\dot m = 4\pi\lambda r_B^2\rho_\infty a_\infty,
	\label{eq:Mdot_Bondi}
\end{equation} 
with
\begin{equation}
	\lambda=\left[\left(\frac{1}{2}\right)^{\Gamma+1}\left(\frac{5-3\Gamma}{4}\right)^{-(5-3\Gamma)}\right]^{1/[2(\Gamma-1)]}
\end{equation}
a dimensionless constant.

It is important to observe that the Bondi accretion rate scales as $\dot m\propto m^2$. Also note that the above derivation is valid only for $\Gamma \in [1, 5/3]$. Within this range, the dimensionless accretion parameter $\lambda$ decreases from $1.12$ to $0.25$, while the transition radius $r_t$ ranges from $r_B/2$ to $0$. Classically, the transonic radius vanishes for $\Gamma = 5/3$; however, in the general relativistic version of Bondi accretion, it becomes $r_t = 3 r_B a_\infty / 4 c$, while remaining unchanged for other polytropic indices \cite{Shapiro_Teukolsky}.

Although there is no fully analytical solution for the fluid properties as a function of $r$, their asymptotic behaviors can be straightforwardly derived. The cases $1\leq\Gamma<5/3$ and $\Gamma=5/3$ must be treated separately, as the latter presents a slightly different behavior. Details are given in Appendix \ref{app:Bondi_asymptotics} (see also \cite{Shapiro_Teukolsky}). In all cases, at large distances $r\gg  r_B$ from the black hole, its gravitational influence is negligible, so that $\rho \simeq \rho_\infty$ and $a \simeq a_\infty$, and the scaling $v\propto r^{-2}$ is then directly obtained from Eq.~\eqref{eq:mdot}. At small distances $r\ll r_B$, the gravitational force dominates, and the velocity approaches the free-fall limit, such that $v \propto r^{-1/2}$; the density then grows as $\rho\propto r^{-3/2}$.

In practice, we obtain numerical solutions for the Bondi accretion by solving the set of differential equations \eqref{eq:Bondi_num}, where we replace the sound speed by the density using Eq.~\eqref{eq:a_and_rho_relation}. This yields a system of two first-order differential equations for $v$ and $\rho$. The system is solved iteratively using a modified Henyey method, described in detail in \cite{Henyey}, and which we implemented in \texttt{Python}. This approach is essentially a relaxation method: starting from an initial guess for $v(r)$ and $\rho(r)$ discretized on a spatial grid, the algorithm evaluates the deviations from the true solution at each grid point and applies successive corrections, progressively converging toward the exact solution. The method is specifically designed to handle critical points, where the equations pass through singularities. Critical point conditions are treated in the same way as boundary conditions. Thus, to solve the system of first-order differential equations for $\left(\rho(r), v(r)\right)$, only one boundary condition, $\rho(\infty)=\rho_\infty$, is specified (in addition to the quantities $m$, $\Gamma$ and $a_\infty$), while the second imposed condition is that the solution must be continuous when the fluid velocity equals the sound speed.

As an example, we display in Fig.~\ref{fig:Bondi_sol} the solutions for the normalised density $\rho/\rho_\infty$, velocity $v/a_\infty$ and sound speed $a/a_\infty$ as a function of the normalised radius $r/r_B$ in the range $[0.01,10]$ for the cases $\Gamma=4/3$ and $\Gamma=5/3$.
\begin{framedfigure}
	\includegraphics[width=\linewidth]{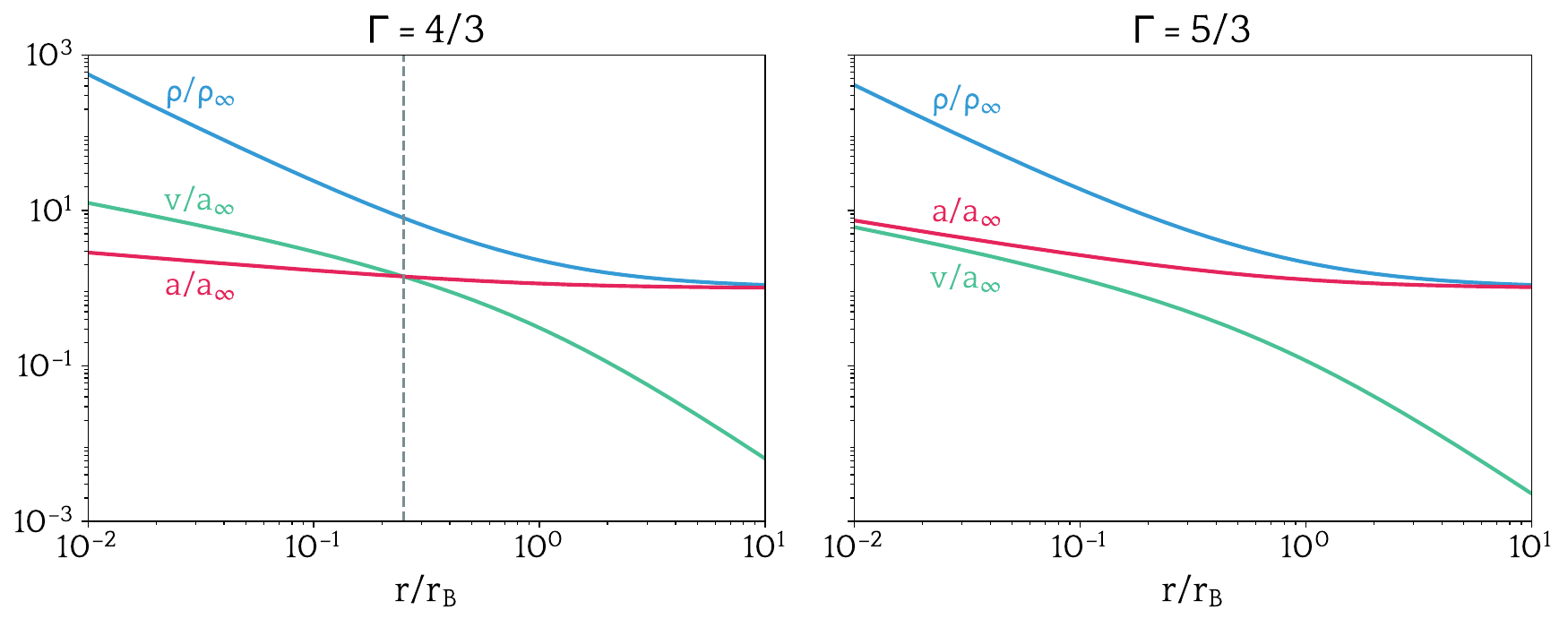}
	\caption{Bondi solutions for $\Gamma=4/3$ (left) and $\Gamma=5/3$ (right). The former solution passes through a (critical) transonic point at $r_t=0.25\,r_B$, indicated by the dashed line. All quantities are dimensionless; the physical solutions can be obtained by specifying $\rho_\infty$, $a_\infty$ and $m$.}
	\label{fig:Bondi_sol}
\end{framedfigure}

\subsection{Black hole growth}
Assuming that the black hole is embedded in an infinite background reservoir with constant density and sound speed, Eq.~\eqref{eq:Mdot_Bondi} for the BH mass growth can be readily integrated from an initial mass $m_0$, yielding
\begin{equation}
	m(t)=\frac{m_0}{1-t/\tau_\text{acc}},
    \label{eq:mass_of_t_Bondi}
\end{equation}
where
 \begin{equation}
	\tau_\text{acc}=\frac{a_\infty^3}{4\pi\lambda G^2\rho_\infty m_0}\simeq5\times 10^6\text{ yr}\left(\frac{1}{\lambda}\right)\left(\frac{10^{20}\text{ g}}{m_0}\right)\left(\frac{150\text{ g}/\text{cm}^3}{\rho_\infty}\right)\left(\frac{a_\infty}{500\text{ km}/\text{s}}\right)^3.
    \label{eq:tau_acc_Bondi}
\end{equation}
$\tau_\text{acc}$ is the total accretion time, which scales as $\propto m_0^{-1}$ and is therefore dominated by the early stages of growth, when the mass remains close to $m_0$. Thus, in the context of the accretion of a star by a black hole at its core, the relevant parameters are the central sound speed and density of the star, which we took as $\rho_\infty=150\text{ g}/\text{cm}^3$ and $a_\infty= 500\text{ km}/\text{s}$ for a typical Sun-like star \cite{Vinyoles_2017}. As can be seen from the above equation, accretion is relatively fast (compared to typical lifetimes of low-mass main-sequence stars), even for BHs in the asteroid-mass range. If the black hole is instead accreting a neutron star, whose density is typically $\gtrsim 10$ orders of magnitude higher than that found in the core of main-sequence stars \cite{Lattimer_2007}, the accretion proceeds extremely rapidly. Note that this solution remains consistent with the stationary flow assumption as long as the accretion timescale exceeds the dynamical timescale within the flow, $\tau_\text{dyn}\sim\sqrt{r_B^3/Gm}$. For the chosen parameters above, this condition is only violated once $m\gtrsim0.1M_\odot$.

Finally, for later comparison, let us express the Schwarzschild radius $r_S\equiv2Gm/c^2$ of the central black hole in terms of the Bondi radius,
\begin{equation}
		\frac{r_S}{r_B}=\frac{2a_\infty^2}{c^2}\simeq5\times10^{-6}\left(\frac{a_\infty}{500\text{ km}/\text{s}}\right)^2.
        \label{eq:schwarzschild_rad}
\end{equation}
For a $10^\text{20}$g black hole, the Bondi radius is of about $\sim 10^{-5}\text{ m}$ while the Schwarzschild radius is around $\sim 10^{-10}\text{m}$. Both quantities scale linearly with the black hole mass.

\subsection{Some comments}
\label{sec:comments_Bondi}

We make a few important remarks on the Bondi solution. First, the appearance of a critical point at $a^2|_{r_t} = v^2|_{r_t} = GM / 2 r_t$ is not specific to the Bondi case; it arises naturally when seeking a transonic solution to the fluid equations for mass and momentum conservation, regardless of the form of the energy conservation equation. Other mathematical solutions to these equations exist, but in those cases the velocity cannot approach free-fall at small radii, where the black hole's gravity dominates, and at the same time remain near zero at large radii, where the gravitational influence is weak. Consequently, such solutions do not correspond to physically viable accretion flows.

Also note that in the Bondi solution, the transonic radius varies between $0$ (for $\Gamma = 5/3$) and $r_B/2$ (for $\Gamma = 1$), and is therefore always smaller than the Bondi radius. The accretion rate scales with the square of the Bondi radius, with its only dependence on the transonic radius entering through the dimensionless factor $\lambda$, which ranges from $\sim 1.12$ to $0.25$ for $\Gamma \in [1, 5/3]$. Apart from this $\mathcal{O}(1)$ factor, the accretion rate remains essentially the same, depending only on the physical conditions (density and sound speed) at large distances from the black hole.

Now consider a situation in which the energy equation -- and consequently the local polytropic exponent $\Gamma$ -- is strongly modified below the Bondi radius, but remains unchanged at $r \sim r_B$ and above. Since the Bondi accretion solution is set by the boundary conditions at large distances from the BH, the flow at $r \gtrsim r_B$ cannot be altered. As a result, the accretion rate, aside from the $\mathcal{O}(1)$ factor $\lambda$, remains essentially the same. Below $r_B$, the transonic radius may shift, but it will still lie beneath $r_B$ for $\Gamma \in [1, 5/3]$, ensuring that $\lambda$ retains its order-one value. We thus conclude that the accretion rate is a robust quantity, largely insensitive to changes in the physics occurring below the Bondi radius, except in extreme cases where $\Gamma$ exceeds its limiting values.

While the Bondi picture yields remarkably simple results, it relies on many strong conditions, such as spherical symmetry and a polytropic equation of state. We will discuss these assumptions in the context of the accretion of a main-sequence star by a small central black hole next. In Sec.~\ref{sec:microphysics}, we will verify that the fluid can be described by either the ideal gas law or the Stefan-Boltzmann law. In Sec.~\ref{sec:transport}, we will study whether or not the flow can be considered adiabatic. Together, these two sections aim to justify the use of the polytropic equation of state in the Bondi solution.

\section{Microphysics in the Bondi flow}
\label{sec:microphysics}
It is assumed in the Bondi model that the fluid follows a polytropic equation of state with fixed exponent $\Gamma$. In particular, the values of $\Gamma=4/3$ and $\Gamma=5/3$ arise naturally for an adiabatic fluid that can respectively be described using the Stefan-Boltzmann law or the ideal gas law (see e.g. \cite{Landau_Lifshitz_stats_1}). However, these laws are valid only if the fluid is in local thermal equilibrium throughout the flow. This section is devoted to examining these laws and the conditions under which LTE holds within the Bondi flow.
\subsection{Matter or radiation?} 
\label{sec:matter_or_rad}
The plasma inside a star consists of a matter component, composed (mainly) of free protons and electrons, and a radiation component, made of photons that are continuously emitted, absorbed, and scattered by the matter. Under such equilibrium, the pressure contributed by each component is
\begin{subnumcases}{\label{eq:EoS_ideal+stefan}}
P_\text{mat}=\frac{\rho k_b T}{\mu m_p}\simeq 4\times10^{16}\frac{\text{kg}}{\text{ms}^2}\left(\frac{\rho}{150\text{ g}/\text{cm}^3}\right)\left(\frac{T}{1.5\times10^7\text{ K}}\right)\label{eq:P_mat}\\[5pt]
P_\text{rad}=\frac{4\sigma_B T^4}{3c}\simeq10^{13}\frac{\text{kg}}{\text{ms}^2}\left(\frac{T}{1.5\times10^7\text{ K}}\right)^4,\label{eq:P_rad}
\end{subnumcases}
with $\mu$ the mean molecular weight, equal to $1/2$ for ionized hydrogen (i.e. free protons and electrons). The associated energy densities are $u_\text{mat}=3P_\text{mat}/2$ and $u_\text{rad}=3P_\text{rad}$, i.e. in general $u=P/(\Gamma-1)$. In typical stellar core conditions $\rho\sim150\text{ g}/\text{cm}^3$ and $T\sim1.5\times10^7\text{ K}$, the fluid is matter-dominated. In this regime, the appropriate adiabatic equation of state has exponent $\Gamma = 5/3$. The sound speed is then directly related to the temperature as 
\begin{equation}
    a=\sqrt{\Gamma \frac{P_\text{mat}}{\rho}}=\sqrt{\frac{5k_bT}{3\mu m_p}}\simeq640\text{ km}/\text{s }\left(\frac{T}{1.5\times10^7\text{ K}}\right)^{1/2},
    \label{eq:soundspeed_for_idealgas}
\end{equation}
which is comparable to typical values found in stellar structure models \cite{Vinyoles_2017}.

However, conditions are modified when a black hole sits in the center of the star and a steady Bondi flow develops. In such case, the density and temperature increase inside the Bondi radius as $\rho\propto r^{-3/2}$ and $T\propto r^{-1}$. The radiation pressure then increases as $P_\text{rad}\propto r^{-4}$, more steeply than the matter pressure which scales as $P_\text{mat}\propto r^{-5/2}$, such that ultimately radiation may dominate in the inner region of the flow, and change the local polytropic exponent $\Gamma$. Using the asymptotic behavior of the Bondi solution at $r\ll r_B$ for $\Gamma=5/3$ (see Eq.~\eqref{eq:sol_5/3_inner}), one can determine the radius $r_\text{rad}$ below which radiation pressure exceeds matter pressure. Expressed in terms of the asymptotic density and temperature (i.e. the values far from the BH, where the Sun's structure is unperturbed and corresponds to standard solar core conditions), it reads
\begin{equation}
	\frac{r_\text{rad}}{r_B}=\frac{1}{2}\left(\frac{P_{\text{rad},\infty}}{P_{\text{mat},\infty}}\right)^{2/3}\simeq 2\times10^{-3}\left(\frac{150\text{ g}/\text{cm}^3}{\rho_\infty}\right)^{2/3}\left(\frac{T_\infty}{1.5\times10^7\text{ K}}\right)^2.
\end{equation}
This radius is $\sim 500$ times larger than the Schwarzschild radius \eqref{eq:schwarzschild_rad}. An accurate description of the flow would therefore involve a Bondi solution with a radially varying polytropic exponent, starting at $\Gamma=5/3$ and transitioning to $\Gamma=4/3$ below $r_\text{rad}$. However, since the solutions for different $\Gamma$ are similar in terms of scaling and accretion rates, we neglect this variation and adopt $\Gamma = 5/3$ throughout the flow in what follows. It is also worth noting that electrons become relativistic once the temperature exceeds their rest mass, corresponding to
\begin{equation}
\frac{r}{r_B}=\frac{1}{2}\frac{k_bT_\infty}{m_ec^2}\simeq10^{-3}\left(\frac{T_\infty}{1.5\times10^7\text{ K}}\right)
\end{equation}
which, for the parameters considered here, occurs roughly at the same radius. Even in the absence of radiation, $\Gamma$ should be modified below this point.

\subsection{Local thermal equilibrium}
\label{sec:LTE}
The use of the ideal gas and Stefan-Boltzmann laws, and the corresponding values of $\Gamma$ for an adiabatic flow, is valid only if all species remain in local thermal equilibrium throughout the flow. This condition is not guaranteed: LTE holds only if particles interact frequently enough to establish equilibrium. These interactions must satisfy two criteria:
\begin{itemize}
\item[\textit{(i)}] the equilibration timescale is shorter than the local dynamical timescale, defined as
\begin{equation}
\tau_\text{dyn}\equiv r/v=2\left(\frac{r}{r_B}\right)^{3/2}\frac{Gm}{a_\infty^3}\simeq5\times 10^{-11}\text{ s}\left(\frac{r}{r_B}\right)^{3/2}\left(\frac{m}{10^{20}\text{ g}}\right)\left(\frac{1.5\times10^7\text{ K}}{T_\infty}\right)^{3/2}
    \label{eq:tau_dyn_value}
\end{equation}
where we used the solution for the velocity at $r\ll r_B$ in the $\Gamma=5/3$ case (see Eq.~\eqref{eq:sol_5/3_inner}). An equilibration timescale shorter than $\tau_\text{dyn}$ ensures that the temperature has time to settle at each point in the flow. 
\item[\textit{(ii)}] the particle mean free paths are much smaller than the local radius $r$, so that the temperature is well-defined locally with negligible exchange between layers (this condition is often referred to as the diffusion approximation, see e.g. \cite{Flammang_3}). 
\end{itemize}
Only under these conditions can a meaningful local temperature be assigned at every point in the flow. Let us first consider the matter component, followed by the radiation component. Although the latter is subdominant in the outer regions of the flow, we must ensure that the photons still follow a thermal distribution, as we will use this distribution for subsequent calculations of the energy they transport.

\subsubsection{Matter component}
Electrons and protons interact mainly through Coulomb scatterings, i.e. electromagnetic attractions or repulsions when charged particles approach each other. Particles interact strongly if the electrostatic potential energy between them exceeds their kinetic energy. For an electron interacting with another electron, this corresponds to
\begin{equation}
	\frac{1}{2}m_ev^2_e\sim k_b T_e\lesssim \frac{q^2}{4\pi \epsilon_0 b_{ee}},
\end{equation}
where $b_{ee}$ is the distance between the electrons and $v_e\sim\sqrt{2k_b T_e/m_e}$ is the electron thermal velocity. Isolating $b_{ee}$ in this inequality gives the critical distance below which electrons interact noticeably. The mean free path of electrons between successive interactions with other electrons can then be estimated as
\begin{equation}
	l_{e}\sim\frac{1}{n_e\pi b_{ee}^2}\sim \frac{(4\pi\epsilon_0)^2k_b^2T_e^2}{\pi q^4 n_e}
    \label{eq:mfp_e}
\end{equation}
and the typical time between two collisions of a given electron with the rest of the electron bath is $\tau_{ee}\sim l_{e}/v_e$. Given that electrons typically exchange a fraction of $\mathcal{O}(1)$ of their kinetic energy at each collision, this timescale is equivalent to the equilibration timescale among the electron population. A more accurate calculation was performed in e.g. \cite{Landau_Lifshitz_10}. They found the same scaling for $\tau_{ee}$, with an additional factor $\ln\Lambda_{ee}\sim\mathcal{O}(1)$ in the denominator which accounts for the many weak, long-range Coulomb collisions that do also contribute to equilibration. We conservatively set this factor to $1$ in the following estimates.

In the ideal fluid we consider, there is only one temperature $T$ at a given $r$, and there are as many electrons as protons, such that $n_e=n_p\simeq\rho/m_p$. Then
\begin{equation}
	\tau_{ee}\sim \frac{(4\pi\epsilon_0)^2m_p\sqrt{m_e}(k_bT)^{3/2}}{\pi q^4 \rho\ln\Lambda_{ee}}\simeq2\times10^{-16}\text{ s}\left(\frac{150\text{ g}/\text{cm}^3}{\rho_\infty}\right)\left(\frac{T_\infty}{1.5\times10^7\text{K}}\right)^{3/2}
\end{equation}
is the electron-electron equilibration timescale which, in the Bondi flow, should depend on $r$ through $T$ and $\rho$. However, because in the $\Gamma=5/3$ Bondi solution, $\rho\propto r^{-3/2}$ and $T \propto r^{-1}$ (see Eq.~\eqref{eq:sol_5/3_inner}), these $r-$dependences cancel and the equilibration timescale is in fact independent of radius.

The proton equilibration timescale is derived in exactly the same manner. Since their (relative) thermal velocity is suppressed by a factor of $\sqrt{m_e/m_p}$ with respect to that of electrons, their equilibration timescale is increased by the same factor, such that $\tau_{pp}\sim\sqrt{m_p/m_e}\times\tau_{ee}\simeq43\,\tau_{ee}$.
Finally, equilibrium between protons and electrons must also be maintained. They equally interact through the Coulomb force, and with the same frequency as electron-electron collisions. This is because the relative velocity between the two species is dominated by the velocity of electrons, which symmetrizes the problem. However, momentum conservation implies that the velocity change imparted to a proton by an electron is $\Delta v_p\sim\Delta v_e\times m_e/m_p$. Consequently, the energy transferred to the proton is $\Delta E_p\sim m_p\Delta v_p^2 \sim m_e/m_p\times \Delta E_e$, which is suppressed by the electron-to-proton mass ratio. This results in an increase of the equilibration timescale, giving $\tau_{pe}\sim m_p/m_e\times\tau_{ee}\simeq1800\,\tau_{ee}$.

We now proceed to compare these quantities with criteria \textit{(i)} and \textit{(ii)} introduced at the beginning of Sec.~\ref{sec:LTE}. Inside the Bondi radius, the first criterion is $\tau_{ee},\tau_{pp},\tau_{pe}\lesssim\tau_\text{dyn}$, while the second criterion requires $l \lesssim r$, whith $l$ the particle mean free path and $r$ the position in the flow. Note that protons and electrons have the same mean free path $l\equiv l_e=l_p$, set by Eq.~\eqref{eq:mfp_e}.

The equilibration timescales for electrons and protons, as well as the dynamical timescale, are shown as a function of radius in the left panel of Fig.~\ref{fig:gas_equilibration}. The proton and electron mean free path as a function of radius is displayed on the right panel. We take $\Gamma=5/3$, $m=10^{20}\text{ g}$ and assume standard values $\rho_\infty=150\text{ g}/\text{cm}^3$ and $T_\infty=1.5\times10^7\text{ K}$ for the ambient density and temperature.
\begin{framedfigure}
	\includegraphics[width=\linewidth]{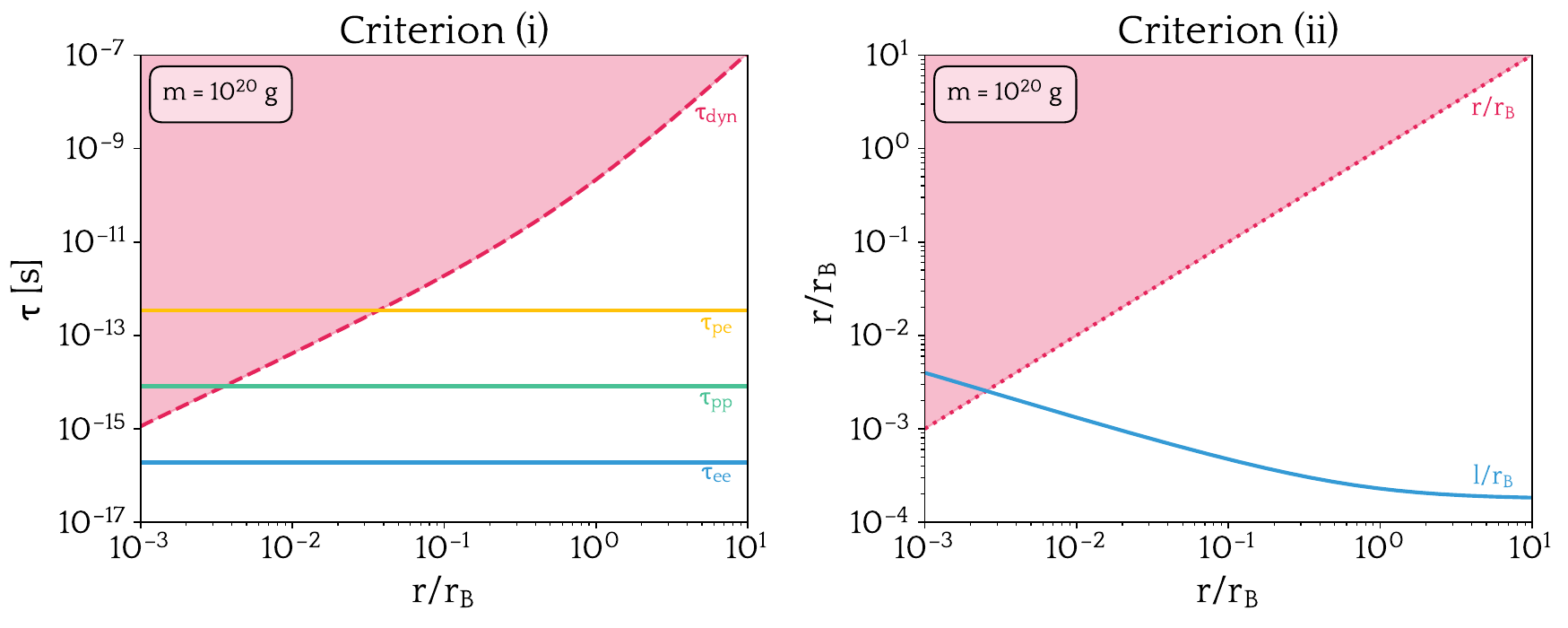}
	\caption{Left: equilibration timescales for electrons (blue), protons (green), and electron–proton interactions (yellow) as a function of radius. Also shown is the dynamical timescale of the flow. Right: adimensional mean free path $l/r_B$ as a function of radius. The chosen polytropic exponent is $\Gamma=5/3$ and black hole mass is $m=10^{20}\text{ g}$; at higher masses, the dynamical timescale increases, while the equilibration timescales remain constant and $l/r_B$ diminishes.}
	\label{fig:gas_equilibration}
\end{framedfigure}

At $r\ll r_B$, requiring $l\lesssim r$ %
leads to the condition
\begin{equation}
    \frac{r}{r_B}\gtrsim2\times10^{-3}\left(\frac{10^{20}\text{g}}{m}\right)^{2/3}\left(\frac{150\text{ g}/\text{cm}^3}{\rho_\infty}\right)^{2/3}\left(\frac{T_\infty}{1.5\times10^{7}\text{ K}}\right)^2.
    \label{eq:tauee_smaller_taudyn}
\end{equation} %
The condition $\tau_{ee} \lesssim \tau_\text{dyn}$ in fact leads to the same requirement, albeit weaker by a factor $(10 m_e / 3 m_p)^{1/3} \simeq 10$. The conditions $\tau_{pp} \lesssim \tau_\text{dyn}$ and $\tau_{pe} \lesssim \tau_\text{dyn}$ exhibit the same basic scalings, differing only by factors involving powers of the proton-to-electron mass ratio.

We find that electrons will be equilibrated down to the Schwarzschild radius $r_S\simeq10^{-5}r_B$ for $m\gtrsim10^{22}\text{ g}$. The condition $l<r$ is more stringent, requiring $m\gtrsim 3\times 10^{23}\text{ g}$ to be valid down to $r_S$. Equilibration of the proton population all the way to $r_S$ requires $m\gtrsim6\times 10^{23}\text{ g}$, while equilibration between protons and electrons is the most difficult to achieve and is only satisfied for $m\gtrsim2\times10^{25}\text{ g}$. Below this mass, the Bondi solution is no longer fully self-consistent in the inner part of the flow. For black holes in the asteroid-mass range ($10^{18}\text{ g}\lesssim m\lesssim10^{23}\text{ g}$), the Bondi solution may incur small corrections in the inner region, with the magnitude of these corrections increasing as the BH mass decreases. Yet, we do not expect a strong modification of the accretion rate in this mass range, see discussion in Sec.~\ref{sec:comments_Bondi}. Once the mass falls below $m\sim10^{17}\text{ g}$ however, self-consistency breaks down even outside the Bondi radius, and the Bondi solution can receive large corrections, strongly altering the accretion rate.

\subsubsection{Radiation component}
\label{sec:LTE_rad_compo}
Photons do not interact directly with one another; instead, they interact with matter particles, which absorb, emit, and scatter them. In our case, there are two relevant processes by which photons are emitted: bremsstrahlung (i.e. free-free emission) and double Compton scattering. While the latter process is subdominant in an environment typical of the Sun core, it may become important at higher densities and temperatures inside the Bondi sphere.

Let us imagine a situation where photons have not yet been emitted while the matter component is already at equilibrium. The emissivity (i.e. energy emitted per unit time and volume) of thermal bremsstrahlung radiation in non-relativistic hydrogen plasma is \cite{Rybicki} %
\begin{equation}
	\epsilon_{\text{ff}}\simeq1.4\times10^{-27}g_B\frac{\text{erg}}{\text{s}\text{ cm}^3} \left(\frac{T}{K}\right)^{1/2}\left(\frac{n_e}{\text{cm}^{-3}}\right)\left(\frac{n_p}{\text{cm}^{-3}}\right)
    \label{eq:emissivity_brem}
\end{equation}
where $g_B$ is a Gaunt factor of order one. Enough photons must be emitted to produce the Stefan-Boltzmann distribution of energy density $u_\text{rad}$ (see Sec.~\ref{sec:matter_or_rad}). This will be the case after the time $\tau_\text{prod}\sim u_\text{rad}/\epsilon_\text{ff}$. Combining Eqs.~\eqref{eq:P_rad} and \eqref{eq:emissivity_brem} with $n_e=n_p\simeq\rho/m_p$ yields
\begin{equation}
     \tau_\text{brem}\simeq6\times10^{-15}\text{ s}\left(\frac{r}{r_B}\right)^{-1/2}\left(\frac{150\text{ g}/\text{cm}^3}{\rho_\infty}\right)^2\left(\frac{T_\infty}{1.5\times10^7\text{ K}}\right)^{7/2},
\end{equation}
where we made use again of the Bondi solution in the region $r\ll r_B$. The exact calculation, involving Boltzmann-like equations for the photon population \cite{Kompaneet_1957}, gives the same result, up to a small $\mathcal{O}(1)$ correction \cite{Lightman_1981}. Within the Bondi flow, the bremsstrahlung photon production timescale increases toward smaller radii. Note that, near thermal equilibrium, photon absorption occurs at the same rate as emission, so the absorption timescale is effectively equal to the production timescale. A similar calculation may be performed for double Compton emission of photons, which gives the timescale \cite{Lightman_1981}
\begin{equation}
    \tau_\text{DC}\simeq10^{-5}\text{ s}\left(\frac{r}{r_B}\right)^{7/2}\left(\frac{150\text{ g}/\text{cm}^3}{\rho_\infty}\right)\left(\frac{1.5\times10^7\text{ K}}{T_\infty}\right)^2.
\end{equation}
It represents the time required to produce a thermal distribution of photons through double compton scatterings. The double Compton timescale decreases strongly at small radii.

Once produced, photons repeatedly scatter off the non-relativistic particles via Thomson scattering (i.e. the low-energy limit of single Compton scattering), they also get absorbed (and later reemitted) via free-free absorption (i.e. inverse bremsstrahlung). Together, these mechanisms regulate the mean free path of photons by generating the opacity $\kappa=\kappa_{T}+\kappa_\text{ff}$, with \cite{Kippenhahn_2013}
\begin{equation}
    \kappa_T=\sigma_T/m_p\simeq0.4\text{ cm}^2/\text{g}\hspace{0.3cm}\text{ and }\hspace{0.3cm}\kappa_\text{ff}\simeq0.87\text{ cm}^2/\text{g}\left(\frac{\rho}{150\text{g}/\text{cm}^3}\right)\left(\frac{1.5\times10^7\text{ K}}{T}\right)^{7/2}.
    \label{eq:opacity}
\end{equation} 
The contribution of free-free absorption to the opacity, although $\sim$ twice as large as that of Thomson scattering in the Sun core, rapidly decreases inside the Bondi radius.
Photons can also Thomson scatter off protons, but the cross section is suppressed by a factor of $(m_e/m_p)^2$ relative to electrons and is therefore negligible. The photon mean free path follows as $l_\gamma=1/(\rho\kappa)$.

Let us now compare these quantities in light of the LTE criteria. The first condition implies that either $\tau_\text{brem}$ or $\tau_\text{DC}$ is smaller than the dynamical timescale (Eq.~\eqref{eq:tau_dyn_value}). The second condition is $l_\gamma<r$. %
The equilibration timescale for photons is compared with the dynamical timescale in the left panel of Fig.~\ref{fig:rad_equilibration}. The photon mean free path as a function of radius is displayed on the right panel. We take $\Gamma=5/3$, $m=10^{20}\text{ g}$ and assume standard values $\rho_\infty=150\text{ g}/\text{cm}^3$ and $T_\infty=1.5\times10^7\text{ K}$ for the ambient density and temperature.
\begin{framedfigure}
	\includegraphics[width=\linewidth]{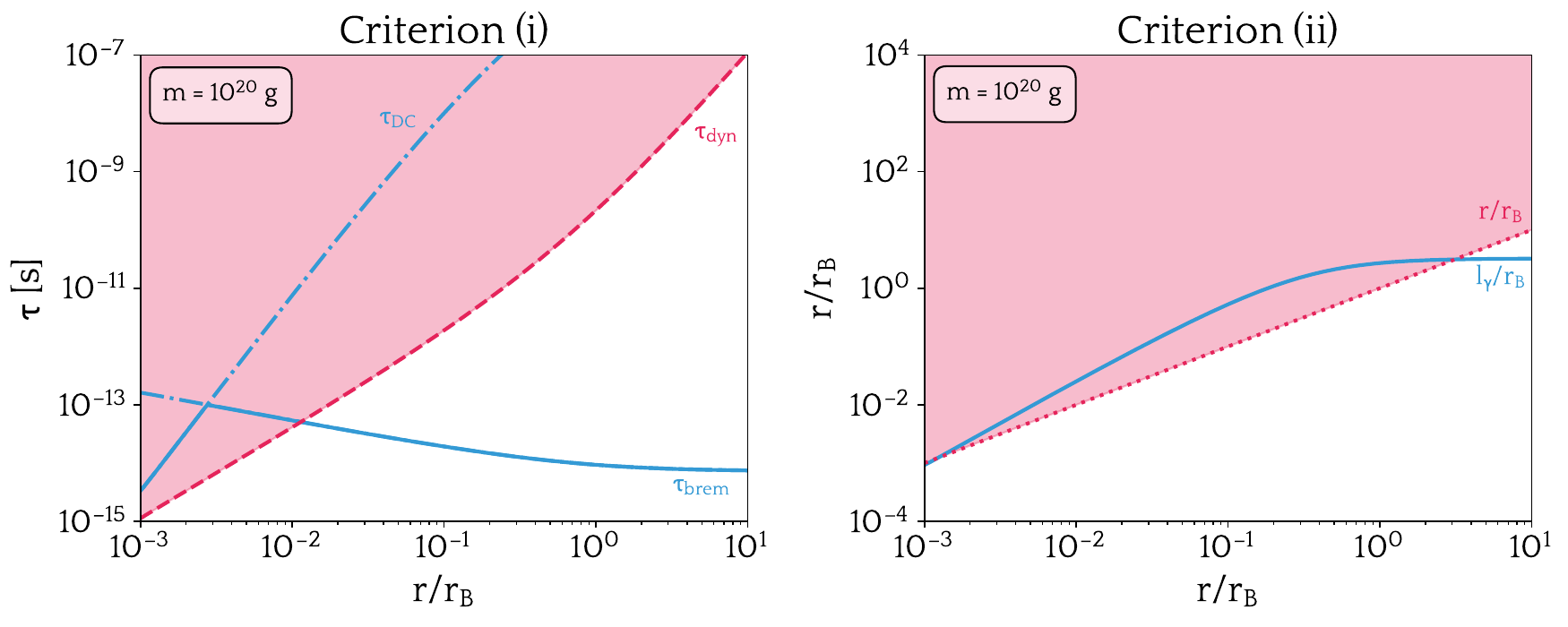}
	\caption{Left: equilibration timescale for photons, as a function of radius. This timescale is defined as  $\min(\tau_\text{brem},\tau_\text{DC})$. Also shown is the dynamical timescale of the flow. Right: adimensional photon mean free path $l_\gamma/r_B$ as a function of radius. The chosen polytropic exponent is $\Gamma=5/3$ and black hole mass is $m=10^{20}\text{ g}$; at higher masses, the dynamical timescale increases, while the equilibration timescales remain constant and $l_\gamma/r_B$ diminishes.}
	\label{fig:rad_equilibration}
\end{framedfigure}

As shown in the figure, for a $10^{20}\,\mathrm{g}$ black hole, photons have sufficient time to equilibrate over nearly the entire flow, owing to bremsstrahlung at large radii and double Compton scattering at small radii. There exists, however, a narrow region between $10^{-3} \,r_B$ and $10^{-2}\,r_B$ where the equilibration timescale exceeds the dynamical timescale. For $m \gtrsim 10^{21}\,\mathrm{g}$, equilibration proceeds faster than the dynamical timescale throughout the entire flow.

The photon mean free path is slightly larger than the local radius in the region $r/r_B \gtrsim 10^{-3}$ for $m = 10^{20}\,\mathrm{g}$. Once the black hole mass reaches $10^{21}\,\mathrm{g}$, this condition is satisfied everywhere. We therefore conclude that, for BH masses in the lower part of the asteroid-mass range, photons cannot be consistently described within the Bondi sphere using the Stefan-Boltzmann law. This does not, however, affect our results, as they arise from a matter-dominated flow. It is thus merely a technical complication, which is only relevant if one is interested in the radiation physics at low black hole masses.

Note that in Ref.~\cite{Shapiro_Teukolsky}, bremsstrahlung is treated as an energy generation mechanism within a Bondi flow. Their setup, however, differs from ours: they consider an optically thin fluid, in which emitted photons escape the accretion region and contribute to the luminosity at large radii. In our case, the fluid is optically thick, and processes such as bremsstrahlung serve only to maintain thermal equilibrium within the flow. Emitted photons are rapidly reabsorbed -- that is, photons form part of the fluid and continuously exchange energy with matter -- and bremsstrahlung is therefore not treated as an independent energy generation mechanism.

\section{Energy transport in the Bondi flow}
\label{sec:transport}
Although the flow can be described by the ideal gas law over most of the relevant range of masses and radii, we have not yet verified that it is adiabatic, an essential requirement for the polytropic equation of state used in the Bondi solution. We now turn to this question.

In general, the continuity equation for energy, i.e. the balance equation for the energy of a volume element of an ideal fluid, writes (see e.g. \cite{Landau_Lifshitz_fluid}):
\begin{equation}
	\frac{\partial e}{\partial t}+\bm{\nabla}\bm{F}=\epsilon
\end{equation}
where $\epsilon$ is the local energy generation rate per unit volume (which, in our case, will be sourced by nuclear reactions), $e$ is the local energy density, and $\bm{F}$ is the energy flux density, whose magnitude represents the amount of energy passing per unit time through a unit area perpendicular to the direction of the velocity. For a fluid in a gravitational potential $\Phi$, one has $e=\rho\left(v^2/2+\Phi\right)+u$; the total energy density is a combination of kinetic, gravitational and internal energy. The flux can be decomposed in two parts: $\bm{F}=\bm{F}_\text{bulk}+\bm{F}_\text{diff}$, where $\bm{F}_\text{bulk}=\bm{v}\rho \left(v^2/2+\Phi+h\right)$ is the energy flux associated with the bulk motion of the fluid and $h=(u+P)/\rho$ is the specific enthalpy of the fluid, which contains its internal energy plus a term corresponding to the work done by pressure forces on the fluid element. $\bm{F}_\text{diff}$ is the diffusive flux of energy, i.e. the energy transported via diffusion. We will come back to this contribution later.

Under steady flow and spherical symmetry assumptions, and in the dominant potential $\Phi=-Gm/r$ of a central BH the above equation becomes
\begin{equation}
	\frac{1}{r^2}\frac{d}{d r}\left(-r^2\rho v\left[\frac{v^2}{2}-\frac{Gm}{r}+\frac{u+P}{\rho}\right]+r^2F_\text{diff}\right)=\epsilon.
    \label{eq:eq_energy_general}
\end{equation}
Introducing $E$ to denote the bracketed expression and $\dot m=4\pi r^2\rho v$, we obtain
\begin{equation}
	\frac{d}{d r}\left(-\dot mE+4\pi r^2F_\text{diff}\right)=4\pi r^2\epsilon.
    \label{eq:eq_energy_semibondi}
\end{equation}
If one sets $F_\text{diff}$ and $\epsilon$ to zero, the above equation simply becomes $E=\text{const.}$, as expected in the adiabatic case. One may then further use the relation $u=P/(\Gamma-1)$ introduced in Sec.~\ref{sec:matter_or_rad}, together with $a^2=\Gamma P/\rho$ from Sec.~\ref{sec:Bondi_set_of_eqs}, such that the bracketed expression reduces to $E=v^2/2-Gm/r+a^2/(\Gamma-1)=\text{const.}$; the energy conservation (i.e. Bernoulli) equation \eqref{eq:E_conserv}, which was naturally obtained by integrating the momentum equation in the Bondi scenario, is recovered. 

In reality, neither $F_\text{diff}$ nor $\epsilon$ will be exactly zero, and the important question is: at what point do they begin to affect the Bondi solution? To address this, we may rewrite Eq.~\eqref{eq:eq_energy_semibondi} in the more transparent form
\begin{equation}
   \frac{d}{d r}\left(-L_\text{bulk}+L_\text{diff}\right)=\frac{d L_\text{source}}{d r},
    \label{eq:eq_luminosities_semibondi}
\end{equation}
where we have defined the luminosities $L_\text{bulk}=\dot m E=\dot m \left[v^2/2-Gm/r+(u+P)/\rho\right]$, $L_\text{diff}=4\pi r^2F_\text{diff}$ and $L_\text{source}=\int_0^r4\pi r^2\epsilon\,dr$, so that $L_\text{source}'\equiv d L_\text{source}/d r=4\pi r^2\epsilon$. In this form, the physical meaning is clear: the locally generated energy at radius $r$ must either be transported inward via bulk motion or outward via diffusion.

In order for the Bondi flow to be modified, it does not suffice that $L'_\text{diff}\gtrsim L'_\text{bulk}$ or $L'_\text{source}\gtrsim L'_\text{bulk}$. This condition is in fact trivially satisfied for any small deviation from the Bondi solution, since $L_\text{bulk}$ is constant in that regime and therefore has a vanishing derivative. In practice, one has $L'_\text{bulk}=\dot m[vv'+Gm/r^2+2aa'/(\Gamma-1)]=0$, which reflects a combination of kinetic, potential, and thermal terms whose radial evolution is finely tuned so that they always exactly cancel each other. However, these terms may be individually large, and the Bondi solution will be affected only when the contributions from the source or diffusion terms become comparable to, or exceed, these large underlying components.

By inserting Eqs.~\eqref{eq:sol_bondi_outer} and \eqref{eq:sol_5/3_inner} into the definition of $L'_\text{bulk}$, one can analyze its asymptotic behavior. For $r\gtrsim r_B$, the thermal and gravitational pieces cancel each other while the kinetic one is subdominant. In the inner region $r\lesssim r_B$, all contributions are of similar magnitude for $\Gamma=5/3$. Therefore, at any radius $r$, the solution will lose self-consistency once
\begin{equation}
    \left|L'_\text{diff,source}\right| \gtrsim \left|L'_\text{grav}\right|\equiv \left|\frac{Gm\dot m}{r^2}\right|\sim\left|\frac{2\dot m a a'}{\Gamma - 1}\right|.
    \label{eq:broken_Bondi}
\end{equation}
Physically, the flow is modified only when the additional luminosities generate forces comparable to those already present in the Bondi solution.
For simplicity, we have defined $L'_\text{grav} \equiv Gm\dot{m}/r^{2}$, which one may interpret as the radial variation of gravitational energy release, and we will compare this quantity with $L'_\text{source}$ and $L'_\text{diff}$.

We now turn to the diffusive and source luminosities themselves, and determine in which regimes each becomes large enough to modify the Bondi flow.
\subsection{Diffusion and photon trapping}
\label{sec:diff_and_trapping}
Let us first consider the diffusive energy flux $F_\text{diff}$. From Eq.~\eqref{eq:broken_Bondi}, in order to keep self-consistency we need to ensure that, within the Bondi solution,
\begin{equation}
    \left|L'_\text{diff}\right|=\left|(4\pi r^2F_\text{diff})'\right|\ll \left|\frac{Gm\dot m}{r^2}\right|=\left|L'_\text{grav}\right|.
    \label{eq:condition_conv_vs_diff}
\end{equation}
Energy may either diffuse via neighboring interactions between the charged matter particles (i.e. electron conductivity), or through the propagation of photons (i.e. radiation diffusion). In the plasma of the stellar core, electron conductivity is small and does not contribute to energy diffusion \cite{Kippenhahn_2013}. We therefore only consider radiative diffusion, and rename accordingly $F_\text{diff}\equiv F_\text{rad}$ and $L_\text{diff}\equiv L_\text{rad}$. In optically thick environments where photons constantly interact with electrons, radiation diffusion is usually characterized as
\begin{equation}
	\bm{F}_\text{rad}=-D\bm{\nabla} u_\text{rad}.
    \label{eq:F_rad_generic}
\end{equation}
Using the Stefan-Boltzmann law \eqref{eq:P_rad}, this leads to
\begin{equation}
	F_\text{rad}=-4P_\text{rad}\frac{T'}{T}l_\gamma c=-\frac{16}{3}\frac{\sigma_B}{\rho\kappa}T^3T'
    \label{eq:F_rad}
\end{equation}
where we used the diffusion coefficient $D=cl_\gamma/3$ (see e.g. \cite{Rybicki}), with $l_\gamma$ the photon mean-free path between successive scatterings or absorption by electrons, and $\kappa\equiv\kappa(\rho,T)$ the opacity, which takes into account both Thomson scatterings and free-free absorption, as defined in Eq.~\eqref{eq:opacity}. The above equation is only valid if photons are at equilibrium. As we checked in the previous section (see figure \ref{fig:rad_equilibration}), this is the case in parts of the flow for $m\gtrsim 10^{20}\text{ g}$, and everywhere at $m\gtrsim10^{21}\text{ g}.$

Using our numerical version of the Bondi solution, we evaluated $F_\text{rad}$ and $F_\text{rad}'$ throughout the flow for various black hole masses and checked the condition \eqref{eq:condition_conv_vs_diff} at all radii. The results are shown in Fig.~\ref{fig:rad_diffusion}.
\begin{framedfigureSide}
\includegraphics[width=\linewidth]{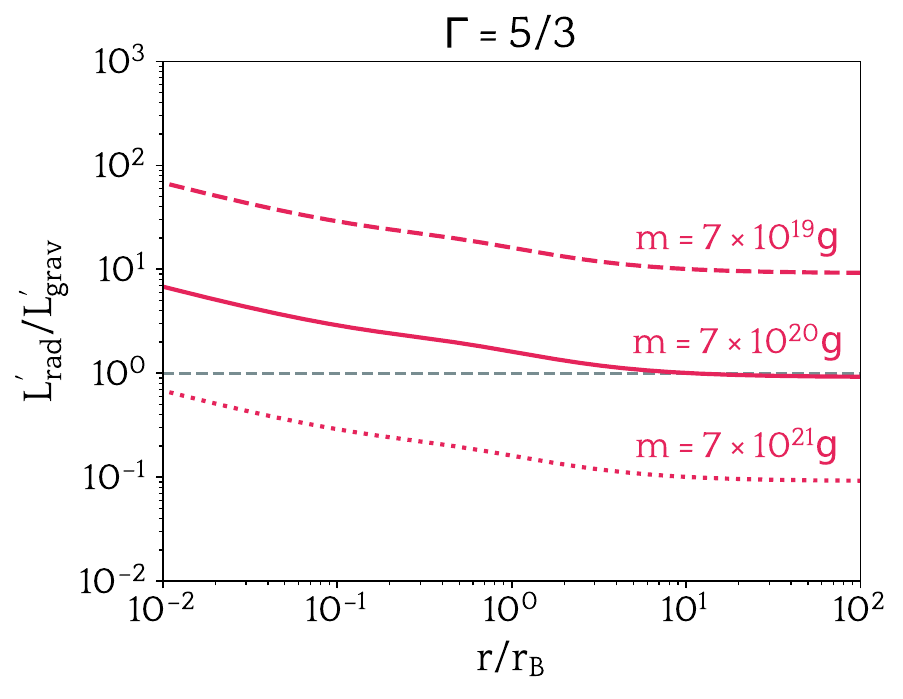}
\tcblower
\caption{Ratio of the radiative to gravitational luminosity gradients in the $\Gamma=5/3$ Bondi solution, for different black hole masses, as a function of radius. The standard values of asymptotic temperature and density were used.} %
\label{fig:rad_diffusion}
\end{framedfigureSide}

\noindent We find that the radiative luminosity gradient generally dominates over the gravitational luminosity gradient inside the Bondi radius for BHs in the asteroid-mass range. More importantly, we have $\left|L'_\text{grav}\right|<\left| L'_\text{rad}\right|$ above $r_B$ for $m \lesssim 10^{21}\text{ g}$.

It is possible to derive an analytical expression for this critical mass. The scaling of $\rho'$, $T'$ and $T''$ at large radii follow directly from the first-order correction to the temperature and density in the Bondi solution (see Eq.~\eqref{eq:sol_bondi_outer}). Substituting this into Eq.~\eqref{eq:F_rad}, evaluated at $r \gg r_B$, and then applying the condition \eqref{eq:condition_conv_vs_diff} yields

\begin{equation}
    1\gg\left|\frac{L_\text{rad}'}{L_\text{grav}'}\right|=\frac{224}{15}\frac{P_{\text{rad},\infty}}{P_{\text{mat},\infty}}\frac{l_\gamma}{r_B}\frac{c}{a_\infty}\simeq\left(\frac{7\times10^{20}\text{ g}}{m}\right)\left(\frac{150\text{ g}/\text{cm}^3}{\rho_\infty}\right)^2\left(\frac{T_\infty}{1.5\times10^7\text{K}}\right)^{7/2}.
    \label{eq:photon_trapping}
\end{equation}
This sets the minimum black hole mass to $m\sim10^{21}\text{ g}$, below which radiative diffusion effects become important even outside the Bondi radius, in agreement with the numerical result shown in Fig.~\ref{fig:rad_diffusion}. This also agrees, up to an $\mathcal{O}(1)$ numerical factor, with Eq.~(5.12) of Ref.~\cite{Flammang_3}.

What are the implications of this? A dominant radiative flux inside the Bondi radius may locally modify the fluid properties such as density and temperature, but it can not significantly modify the accretion rate. At most, it can flatten the temperature profile within the Bondi sphere and drive the effective polytropic exponent toward $\Gamma \rightarrow 1$, corresponding to an isothermal flow. It cannot push the exponent below this value, since the radiative flux is proportional to the temperature gradient (see Eq.~\eqref{eq:F_rad}) and would therefore vanish in the isothermal limit. The Bondi solution remains well defined at $\Gamma = 1$, and the accretion rate is unchanged up to an $\mathcal{O}(1)$ correction in the parameter $\lambda$, consistent with our discussion in Sec.~\ref{sec:comments_Bondi}. However, the Bondi solution may receive significant modifications once radiative diffusion affects the flow beyond $r_B$. We do not attempt to model these effects here and simply conclude that our solution remains robust against such modifications for $m \gtrsim 10^{21}\text{ g}$. 

This phenomenon -- where radiative diffusion can be important inside the Bondi sphere but remains negligible compared to the bulk inflow at the Bondi radius and above -- is known in the literature as photon trapping. It was first described in the context of radiation-dominated spherical accretion by Begelman \cite{Begelman_1978}. There, photon trapping occurs when $\tau_\text{diff}\sim r_B^2/cl_\gamma\gtrsim r_B/a_\infty\sim \tau_\text{bulk}$, namely when the photon diffusion timescale exceeds the bulk motion timescale at $r_B$. In our case, however, the flow is matter-dominated, so this condition must be modified by the ratio of radiation to matter pressure, $P_{\text{rad},\infty}/P_{\text{mat},\infty}$, which represents the fraction of the total energy transported by radiation. Fast photon diffusion alone is therefore not sufficient to dominate energy transport: photons must also carry a significant fraction of the plasma's energy. Incorporating this additional requirement in the inequality above leads directly to our condition in Eq.~\eqref{eq:photon_trapping}. One may indeed note that, up to an $\mathcal{O}(1)$ numerical factor, our condition is equivalent to requiring $\left|L_\text{rad}\right|\lesssim \left|L_\text{bulk}\right|$ at $r\gtrsim r_B$.

In the context of stellar accretion onto a central black hole, Refs.~\cite{Bellinger_2023,Caplan_2023} applied the Begelman criterion to determine the mass above which Bondi accretion should occur, obtaining a threshold of $m\gtrsim 5\times10^{23}\text{ g}$. By incorporating the additional factor $P_{\text{rad},\infty}/P_{\text{mat},\infty}$, which accounts for the fraction of energy actually carried by radiation in a matter-dominated flow, we lower this threshold by roughly three orders of magnitude. As a result, we find that the regime in which Bondi-like accretion provides a valid description is extended to significantly smaller black hole masses.

In fact, during the final stages of writing this thesis, a series of papers were released as preprints \cite{Cantiello_2026,Gottlieb_2026}. In these works, state-of-the-art general-relativistic magnetohydrodynamics simulations are used to study the accretion of stars by black holes without relying on the Bondi solution. Their results are in close agreement with ours, identifying a similar critical mass of $\sim10^{21}\text{ g}$ below which diffusion effects begin to affect the accretion flow. Through their simulations, they were also able to investigate lower black hole masses and found that black holes as light as $\sim 10^{17}\text{ g}$ can accrete their host stars in a finite time, with only mild deviations from the Bondi accretion rate.

\subsection{Nuclear energy production}
\label{sec:nuclear}
We now turn to the energy generation rate per unit volume $\epsilon$. From Eq.~\eqref{eq:broken_Bondi}, we know that the Bondi solution will not be affected by local energy generation mechanisms if $\left|L_\text{grav}'\right|\gg \left|L_\text{source}'\right|$ at all relevant radii. In other words, we need to verify that, at all $r$, the locally generated energy $\epsilon$ is insignificant compared to the already present energy flow. In a star, energy is generated locally through nuclear reactions, and we rename accordingly $L_\text{source}\equiv L_\text{nuc}$, such that we require
\begin{equation}
   \left|L'_\text{nuc}\right|=\left|4\pi r^2\epsilon\right|\ll \left|\frac{Gm\dot m}{r^2}\right|=\left|L'_\text{grav}\right|.
    \label{eq:condition_enuc_bondi}
\end{equation}
where $\epsilon$ denotes the energy production rate per unit volume due to nuclear reactions. Note that this condition is equivalent to that of Ref.~\cite{Begelman_1978}.

There are two primary hydrogen-burning fusion chains in a main-sequence star: the proton–proton (pp) chain and the CNO cycle\footnote{Note that multiple variants of these processes exist; here we consider only the main branches.}, which are schematically illustrated in Fig.~\ref{fig:pp_and_CNO}. In a Sun-like star, the pp chain dominates, but both processes are highly sensitive to temperature. If the core temperature increases to a few times that of the Sun, the CNO cycle rapidly becomes the dominant energy source.  
In particular, if a black hole is present in the core, the resulting local heating of the plasma will enhance the contribution of the CNO cycle.
\begin{framedfigure}
	\centering
	\begin{minipage}{0.31\textwidth}
		\centering
		\includegraphics[width=\linewidth]{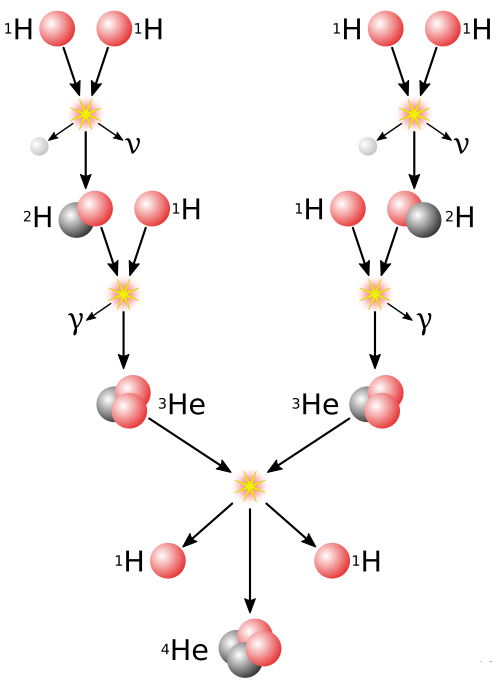}
	\end{minipage}
    \hspace{2cm}
	\begin{minipage}{0.47\textwidth}
		\centering
		\includegraphics[width=\linewidth]{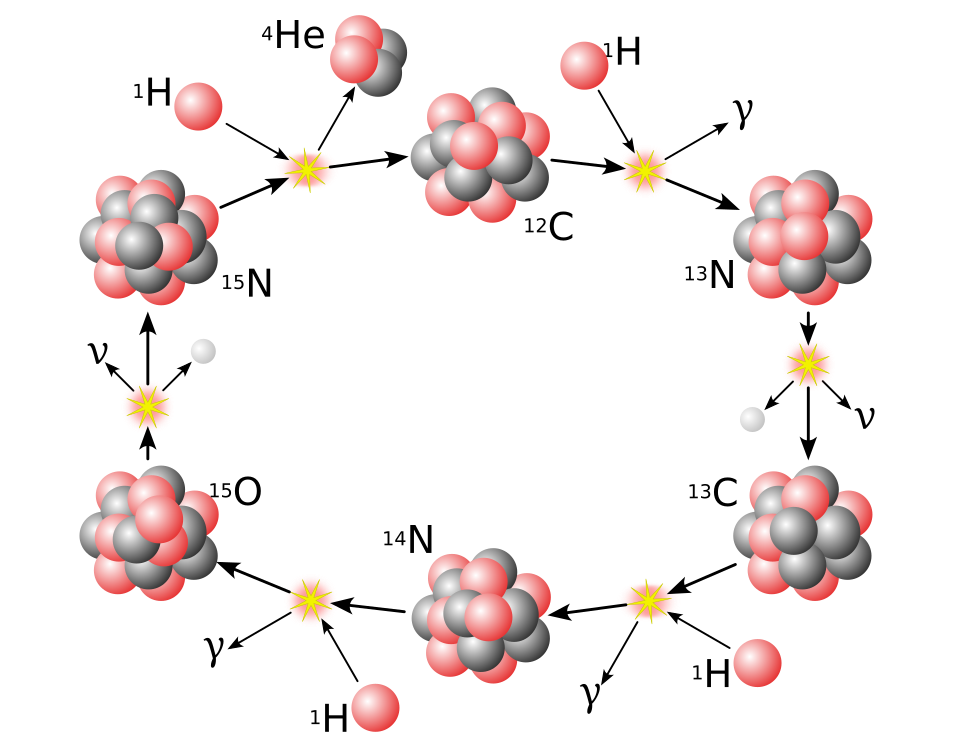}
	\end{minipage}
	\caption{pp chain (left) and CNO cycle (right). Protons are in red, neutrons in gray, positrons in white, neutrinos denoted by $\nu$ and photons by $\gamma$. The net result from both processes is the fusion of four hydrogen nuclei into one helium nucleus. Figure taken from \cite{wiki_nucleosynthesis}.}
	\label{fig:pp_and_CNO}
\end{framedfigure}

While the total energy released by a single reaction chain can be calculated directly from the mass difference between reactants and products, the rate of energy generation depends critically on the reaction rates. Fortunately, for both the pp chain and the CNO cycle, and for temperatures and densities typical of stellar cores, there exists a well-defined slowest reaction that controls the overall rate of each process. For the pp chain, this is the initial fusion of two protons $^1H$ into deuterium $^2D$, while for the CNO cycle it is the capture of a proton by $^{14}N$ to form $^{15}O$. The energy production rate per unit mass of these chains can thus be expressed as the product of the total energy released per unit mass of burned hydrogen $q_H$, and the reaction rate determined by the bottleneck reaction. For a plasma in equilibrium, this can be described as follows \cite{Pols}
\begin{equation}
    \varepsilon_{\text{nuc}}\simeq\psi q_HX_iX_j\frac{\rho}{m_p}\langle\sigma v\rangle_{ij},
    \label{eq:energy_nuc_per_mass}
\end{equation}
where $\psi$ is a factor of order unity, $X_i$ is the local mass fraction of the reacting element $i$ and $\langle\sigma v\rangle_{ij}$ is the thermally averaged cross-section of the bottleneck reaction between elements $i$ and $j$. For the pp chain, one has $X_i=X_j=X_H\simeq 1$, while for the CNO cycle $X_i=X_H\simeq1$ while $X_j=X_\text{CNO}\simeq0.01$ \cite{Kippenhahn_2013}. The total energy released by the fusion of four protons into helium is $Q_H=26.73\text{ MeV}$, corresponding to an energy per unit mass of hydrogen of $q_H\simeq Q_H/4m_p$. In practice, a fraction of this energy is carried away by neutrinos, which do not contribute to heating the local environment. For the pp chain, this reduces the energy deposited in the medium to $Q_{H,\text{pp}}=26.20\text{ MeV}$, while for the CNO cycle it is $Q_{H,\text{CNO}}=24.97\text{ MeV}$.

In order for proton captures to occur, nuclei must overcome the Coulomb barrier between them. At temperatures typical of stellar cores, most particles have energies too low to surpass this barrier. The reactions must proceed via quantum tunneling, whose probability increases with particle energy. At equilibrium, however, particle energies follow a Maxwell–Boltzmann distribution, so that only a small fraction of particles occupy the high-energy tail. As a result, the reaction cross-section exhibits a “sweet spot” in energy, known as the Gamow peak, where the tunneling probability and the particle energy distribution optimally overlap.  
The total thermally averaged reaction cross-section can then be expressed as \cite{Adelberger_2011}
\begin{equation}
    \langle\sigma v \rangle_{ij}=\sqrt{\frac{8}{\pi m}}(k_BT)^{-3/2}\int_0^\infty S_{ij}(E)\exp\left(-\frac{E}{k_BT}-\frac{b}{\sqrt{E}}\right)dE.
    \label{eq:gamow}
\end{equation}
The first term in the exponential arises from the Maxwell–Boltzmann distribution, while the second term reflects the tunneling probability, with
\begin{equation}
    b=2\pi Z_iZ_j\frac{q^2}{4\pi\varepsilon_0\hbar}\sqrt{\frac{\mu_{ij}}{2}},%
    \label{eq:b_factor}
\end{equation}
where $Z_i$ denotes the atomic number (i.e. number of protons) of species $i$, and $\mu_{ij}=m_im_j/(m_i+m_j)$ is the reduced mass of the two reacting species. $S_{ij}(E)$ is called the astrophysical S-factor, which encodes the nuclear physics of the specific reaction in play \cite{Sfactor}. For a given nuclear reaction, this factor can either be obtained from theoretical calculations or in laboratory measurements. In practice, it only varies by a factor of a few over orders of magnitude in energy, such that it can in a good approximation be taken as a constant, i.e. $S_{ij}(E)\simeq S_{ij}$. We adopt $S_{HH}=4.09 \times 10^{-22} \text{ keV}\cdot\text{barn}$ for the pp chain and $S_{HN}=1.68\text{ keV}\cdot\text{barn}$ for the CNO cycle \cite{Sfactor}, where $1\text{ barn}=10^{-28}\text{ m}^2$. Note that electron screening effects are neglected in the above cross section; however, their impact is expected to be negligible in stellar core environments, and even smaller within the Bondi sphere \cite{Pols}.

Close to the central black hole, at temperatures and densities exceeding those of typical stellar cores, the bottleneck reaction of the CNO cycle changes: proton captures become highly efficient, and the slowest reaction becomes the $\beta$-decay of $^{15}O$ into $^{15}N$. Since the rate of this decay is independent of the local temperature and density, the energy generation rate of the 'hot' CNO cycle is likewise insensitive to these parameters. At even higher temperatures and densities, reactions leading to the production of heavier elements can trigger a breakout from the hot CNO cycle, further enhancing the energy generation rate. Although such reactions are typically studied in the context of explosive accretion, we conservatively assume that they may also occur in the stationary Bondi accretion regime. The hot CNO cycle and its breakout reactions were investigated by e.g. Ref.~\cite{Wiescher_2000}. The corresponding energy generation rates cannot be expressed in the simple form of Eq.~\eqref{eq:energy_nuc_per_mass}; however, \cite{Wiescher_2000} provides convenient analytical fits for these rates as functions of temperature and density.

Another important effect must also be taken into account. As the temperature rises even further closer to the black hole, it may eventually become high enough for photons to carry sufficient energy to photodissociate atomic nuclei. In this regime, the energy produced and emitted in the form of photons through fusion is immediately absorbed again, when the photons break other nuclei apart. Eventually, fusion and photodissociation reactions reach a balance, and the fluid attains a state of nuclear statistical equilibrium (NSE) \cite{Iliadis}. The temperature at which NSE is established can be estimated by comparing the fusion reaction rate with the photodissociation rate; typically, NSE is reached in stellar environments around $T\gtrsim5\times 10^9\text{ K}$ \cite{Seitenzahl_2009}. Consequently, we only need to consider the energy produced by nuclear reactions in regions where the temperature remains below this threshold. For our usual choice of $T_\infty=1.5\times 10^7\text{ K}$, this corresponds to a radius of $r_\text{NSE}\simeq10^{-3}\,r_B$. 

By numerically integrating Eq.~\eqref{eq:gamow} and substituting the result into Eq.~\eqref{eq:energy_nuc_per_mass}, we computed the energy generation rates per unit mass of the pp chain and the CNO cycle as functions of $T$, assuming a fixed plasma density of $\rho = 150\text{ g}/\text{cm}^3$. For the CNO cycle at high temperatures, we additionally used the analytical fits from \cite{Wiescher_2000}, as described above, to characterize the departure from the standard proton capture-limited CNO cycle. The resulting energy generation rates are shown in Fig.~\ref{fig:energy_CNOandPP}. %
We express energies in $\text{erg}\equiv10^{-7}\text{ J}$ for easier comparison with the literature (see e.g. \cite{Pols}). Note the extreme dependence of both rates on the temperature. As seen in the figure, the pp chain dominates at the Sun core temperature, shown as a dashed gray line. However, just above this, the CNO cycle quickly becomes dominant.
\begin{framedfigureSide}
	\includegraphics[width=\linewidth]{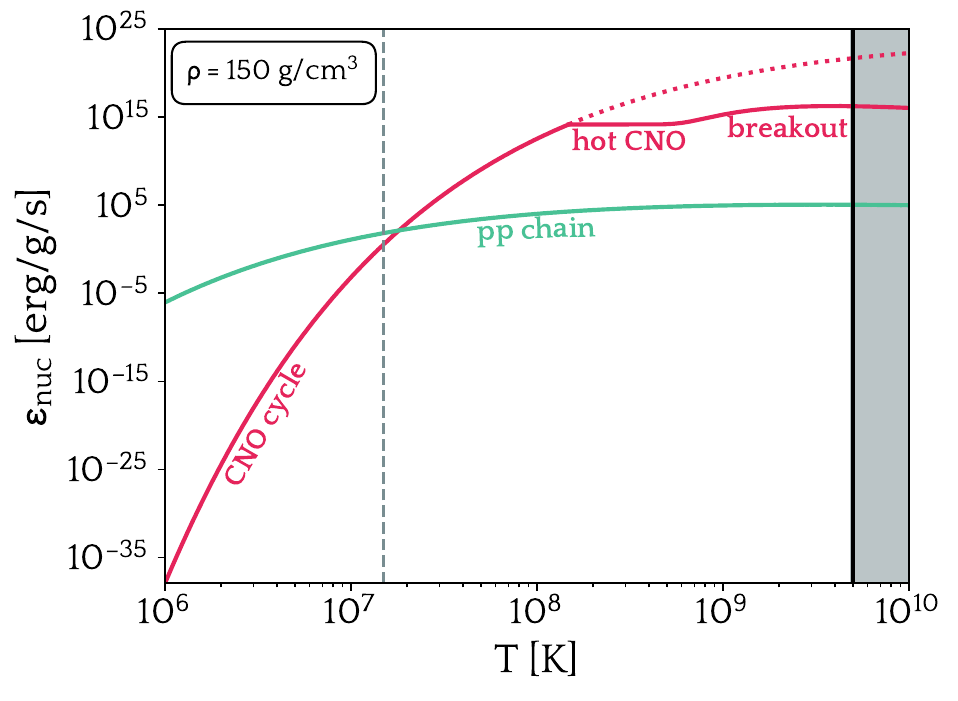}
    \tcblower
	\caption{Energy generated per second and per gram of burned hydrogen by the pp chain (plain green) and CNO cycle (plain red), as a function of the temperature. The dashed line corresponds to the Sun core temperature. The pp chain dominates over the CNO cycle there by $\sim1.5$ order of magnitude. At $T\gtrsim10^8$ K, the CNO energy production departs from the standard proton capture-limited rate (dotted line). The gray region corresponds to the place where NSE appears, and photodisintegration starts compensating fusion. Note the enormous dependence of both rates on $T$, as expressed by the $\sim 60$ orders of magnitude covered by the y-axis.}
    \label{fig:energy_CNOandPP}
\end{framedfigureSide}

In the context of Bondi accretion in the core of a star, we want to verify Eq.~\eqref{eq:condition_enuc_bondi}, i.e. $L'_\text{nuc}=4\pi r^2\epsilon\ll Gm\dot m/r^2=L'_\text{grav}$. The nuclear energy generated per unit mass $\varepsilon_\text{nuc}$ is related to the energy generated per unit volume via $\epsilon=\rho\varepsilon_\text{nuc}$. Using our numerically computed Bondi solution, we evaluate $L'_\text{nuc}$ as a function of radius for the CNO cycle and compare it with the gravitational luminosity gradient in Fig.~\ref{fig:nuc_energy_comparison} for different BH masses. We performed the same calculation for the pp chain and found, unsurprisingly, that its contribution is subdominant to that of the CNO cycle inside the Bondi sphere. We therefore do not display it.

\begin{framedfigureSide}
	\includegraphics[width=\linewidth]{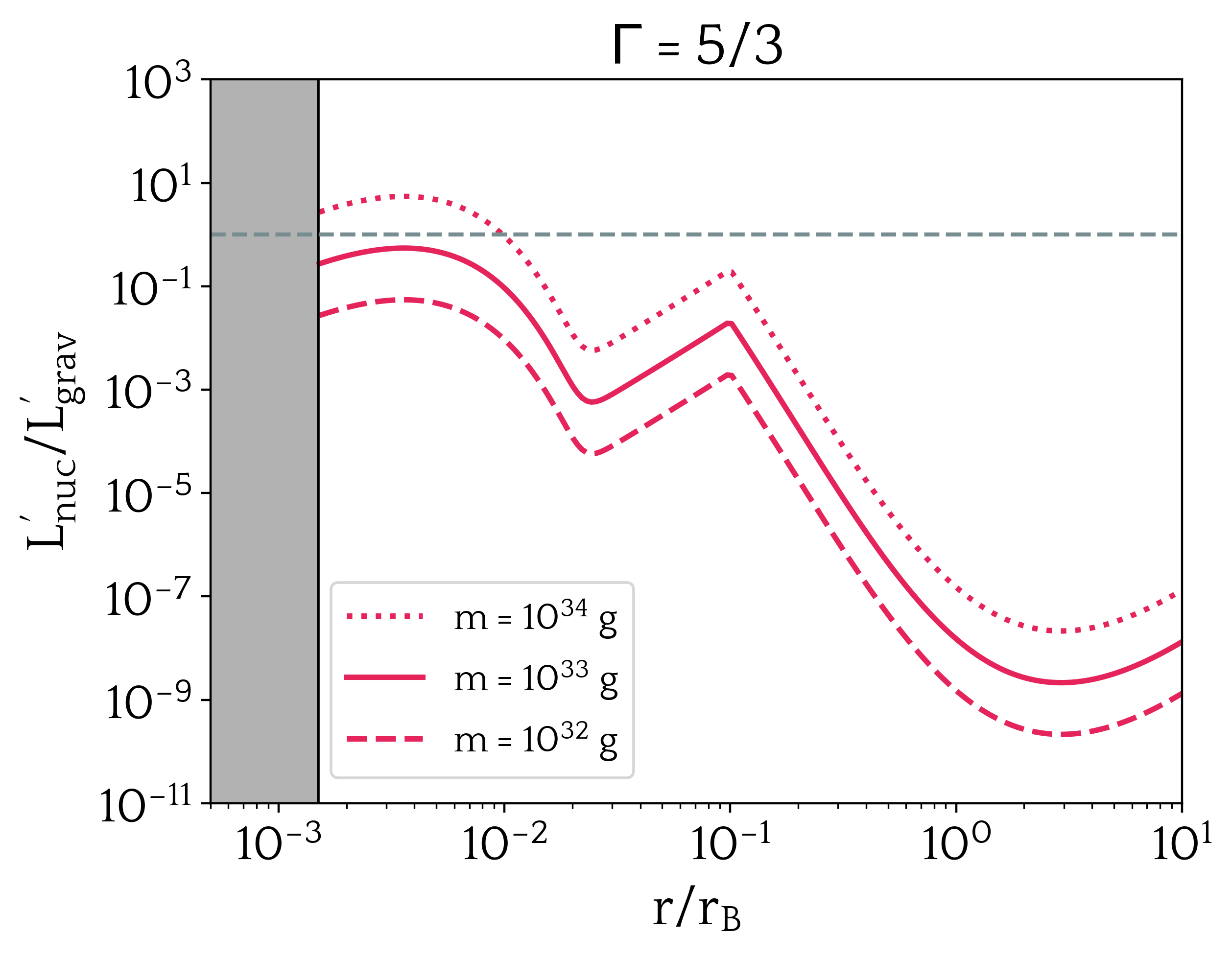}
    \tcblower
    \caption{Ratio of the nuclear (CNO) to gravitational luminosity gradients in the $\Gamma=5/3$ Bondi solution, for different black hole masses, as a function of radius. The standard values of asymptotic temperature and density were used.}
	\label{fig:nuc_energy_comparison}
\end{framedfigureSide}

We find that, due to the enormous dependence of nuclear processes on temperature, their luminosities are mostly generated at small radii. The two breaks visible in the figure correspond to the transition to the hot CNO cycle and the subsequent breakout from this cycle. For the black hole mass $m\simeq10^{33}\text{ g}$, we see that the CNO luminosity gradient becomes comparable to the gravitational luminosity gradient close to $r\sim10^{-3}\,r_B$, thereby indicating that the Bondi solution must suffer changes at such BH masses. We also observe a linear scaling of $L'_\text{nuc}/L'_\text{grav}$ with the mass. This is because, in dimensionless units of $r/r_B$, $L'_\text{grav}\propto m$ while $L'_\text{nuc}\propto m^2$. Given that the total stellar mass is $M_\odot=2\times10^{33}\text{ g}$, we conclude that, in the present case, nuclear energy generation will not significantly impede the Bondi flow.

We note, however, that in stars with higher metallicities (and therefore higher abundances of CNO elements), or in stars more massive than the Sun (and therefore with higher core temperatures), nuclear reactions may become important before the black hole has fully accreted its host. Indeed, owing to the strong temperature dependence of these reactions and the associated uncertainties, even modest departures from solar parameters may result in substantial changes in the energy production rate, thereby potentially reducing the critical mass above which nuclear reactions affect accretion. In such cases, the nuclear luminosity, in contrast to the radiative luminosity -- which is constrained by the isothermal limit ($\Gamma = 1$) due to its proportionality to the temperature gradient -- may strongly influence the flow through the additional energy injected into the fluid by nuclear reactions. We do not attempt to speculate further on its detailed impact here.

Finally, note that the analysis in this section assumes that the reacting nuclei are in equilibrium throughout the flow. As shown in Sec.~\ref{sec:LTE}, this condition holds down to the Schwarzschild radius for $m \gtrsim 6 \times 10^{23}\,\mathrm{g}$, thereby ensuring the self-consistency of our treatment.

\section{Beyond the Bondi solution}
As shown in the previous section, energy transport and generation constrain the applicability of the Bondi regime to the mass range $10^{21}\,\mathrm{g} \lesssim m \lesssim 10^{33}\,\mathrm{g}$ in a Sun-like star. We now discuss the expected behavior of stellar accretion onto a central black hole outside this range.

\subsection{High masses: Eddington limited accretion?}
\label{sec:eddington_accretion}
It is not impossible that, in some stars, nuclear reactions inside the Bondi sphere may still affect the accretion at high BH masses. While we shall not speculate on the exact effects of this energy source on the flow, we can still use some simple tools to constrain the possible scenarios.

Accretion flows deviate from free fall due to the internal pressure of the fluid, which counteracts the gravitational attraction of the central BH. In the limiting case where pressure exactly balances gravity and the fluid velocity vanishes, the momentum conservation equation~\eqref{eq:momentum_conserv} reduces to $Gm/r^2 = -P'/\rho$. If we further assume that the flow is entirely dominated by thermal radiation, the pressure gradient can be expressed in terms of the radiative flux (see Eq.~\eqref{eq:F_rad_generic}), such that the momentum equation becomes $Gm/r^2=\kappa F_\text{rad}/c$, where $\kappa$ is the radiative opacity defined in Eq.~\eqref{eq:opacity}. Integrating both sides over a spherical surface then yields the Eddington luminosity \cite{Eddington_1926},
\begin{equation}
    L_\text{Edd}=\frac{4\pi Gmc}{\kappa}\simeq L_\odot \left(\frac{0.4\text{ cm}^2/\text{g}}{\kappa}\right)\left(\frac{m}{6\times10^{28}\text{ g}}\right)
    \label{eq:Eddington_lum}
\end{equation}
where, for simplicity, we have used the Thomson opacity $\kappa_T=\sigma_T/m_p=0.4\text{ cm}^2/\text{g}$ in the numerical estimate.

This luminosity represents the maximum radiative output that can be sustained by a radiation-dominated flow without overcoming gravity and triggering outflows. Allowing for a nonzero inflow velocity that increases inward would only raise this limit, so the value above should be regarded as a conservative lower bound. The Eddington luminosity is therefore often used in astrophysics as a reference scale, owing to its general form and its weak dependence on the environment (entering only through $\kappa$).

It is customary to define the radiative efficiency as $\eta = L_{\text{rad},\infty} / \dot{m} c^2$, where $L_{\text{rad},\infty}$ is the asymptotic radiative luminosity emitted by an accretion flow with mass accretion rate $\dot{m}$. The value of $\eta$ depends on the environment and on the specific accretion regime; for instance, Bondi-like accretion is radiatively inefficient, producing essentially no luminosity and therefore $\eta\rightarrow0$. Assuming that an accreting source radiates at the Eddington limit, one has $\dot{m} c^2 \eta = 4 \pi G m c / \kappa$. Solving this equation yields the mass growth as a function of time,
\begin{equation}
    m(t) = m_0 \exp\left(\frac{4 \pi G}{\eta \kappa c} \, t\right),
\end{equation}
from which the corresponding accretion timescale is
\begin{equation}
    \tau_{\text{acc, Edd}} = \frac{\eta \kappa c}{4 \pi G} \ln\left(\frac{m}{m_0}\right)
    \simeq 5 \times 10^8\,\text{yr}\left(\frac{\eta}{0.1}\right)
    \left(\frac{\kappa}{0.4\,\mathrm{cm}^2\,\mathrm{g}^{-1}}\right)
    \ln\left(\frac{m/m_0}{10^5}\right).
    \label{eq:tau_acc_Edd}
\end{equation}
Note that $\eta > 1$ is impossible due to total energy conservation: the emitted energy cannot exceed the total rest-mass energy being advected by the central object.

In the case of a black hole accreting from the stellar medium, it is straightforward to compare the Bondi accretion rate \eqref{eq:Mdot_Bondi}, which scales as $\propto m^2$, with the Eddington accretion rate, which scales as $\propto m$. For our typical stellar core parameters, we find that the Bondi accretion rate exceeds the Eddington rate for $m \gtrsim 10^{20}\,\mathrm{g}$ (assuming $\eta \simeq 0.1$). Indeed, the Bondi accretion time \eqref{eq:tau_acc_Bondi} is shorter than the Eddington one \eqref{eq:tau_acc_Edd} for such masses.

In our situation, as the black hole grows according to the Bondi scheme, and approaches the stellar mass, there are two possible extremal scenarios.
\begin{itemize}
\item[\textit{(i)}] The black hole continues accreting at the Bondi rate (as predicted for the Sun in Sec.~\ref{sec:nuclear}), in which case the remaining accretion time is extremely short (see Eq.~\eqref{eq:tau_acc_Bondi}) and, because of the small radiative efficiency of the accretion, the process is non-luminous.
\item[\textit{(ii)}] The black hole accretion is stalled due to nuclear reactions (or due to rotational effects; see Sec.~\ref{sec:motion}). In this case, the accretion proceeds at its slowest rate, taking of order $10^8$-$10^9$\,yr (see Eq.~\eqref{eq:tau_acc_Edd}). As a result, a star that has recently captured a black hole may not yet have been destroyed. However, such a low accretion rate has an important counterpart: it is associated with a strong luminosity which, for e.g. a $10^{29}\,\mathrm{g}$ BH, is $L_\text{Edd} \simeq 1.6\,L_\odot$ (see Eq.~\eqref{eq:Eddington_lum}), and increases linearly with mass.
\end{itemize}
While the most realistic case may lie between these two scenarios, both lead to observable signatures: either the star is destroyed, or it becomes hyperluminous. In both cases, their (non-)observation can be used to constrain PBH capture by stars.

\subsection[Low masses: Flammang solution and convection]{Low masses: Flammang solution \& convection}
\label{sec:low_mass_acc}
We have seen in Sec.~\ref{sec:diff_and_trapping} that radiative diffusion effects become important for $m \lesssim 10^{21}\,\mathrm{g}$. Below this threshold, the flow is no longer adiabatic, even outside the Bondi sphere, and the polytropic equation of state used to derive the Bondi solution becomes invalid. Instead, one must solve the mass and momentum conservation equations~\eqref{eq:mass+momentum_conserv}, coupled with the energy transport equation~\eqref{eq:eq_energy_general} (where the source term is put to $0$), and close the system with an equation of state, e.g. that given by the Stefan--Boltzmann and/or ideal gas law~\eqref{eq:EoS_ideal+stefan}. This problem was studied in a general relativistic framework by Flammang \cite{Flammang_1,Flammang_2,Flammang_3}. An important difficulty arising in that situation is that there are two critical points in the flow. In order to go through both critical points, the flow must have a specific accretion rate but also a fixed asymptotic radiative luminosity.

In the Bondi regime, which is automatically recovered in the limit of very large opacity, the two critical points become degenerate. In this limit, Flammang found that the asymptotic radiative luminosity approaches \cite{Flammang_3}
\begin{equation}
    L_{\text{rad,}\infty} = \frac{8}{5}\frac{P_{\text{rad},\infty}}{P_{\text{mat},\infty}} L_\text{Edd}
    \simeq 5.5\times 10^{-4} L_\text{Edd}
    \left(\frac{150\,\mathrm{g\,cm^{-3}}}{\rho_\infty}\right)\left(\frac{T_\infty}{1.5\times 10^7\,\mathrm{K}}\right)^3,
    \label{eq:lum_flammang}
\end{equation}
for a matter-dominated fluid with $\Gamma = 5/3$. As expected, this luminosity is very small, reflecting the radiatively inefficient nature of the Bondi regime.

Using our \texttt{Python} implementation of the modified Henyey method \cite{Henyey} (see Sec.~\ref{sec:Bondi_solution}), we obtained a numerical solution of the Flammang equations in the regime relevant to our problem, namely matter-dominated, optically thick accretion. The result is shown in Fig.~\ref{fig:Flammang}, for a $m=10^{23}\text{ g}$ black hole.
\begin{framedfigureSide}
    \includegraphics[width=\linewidth]{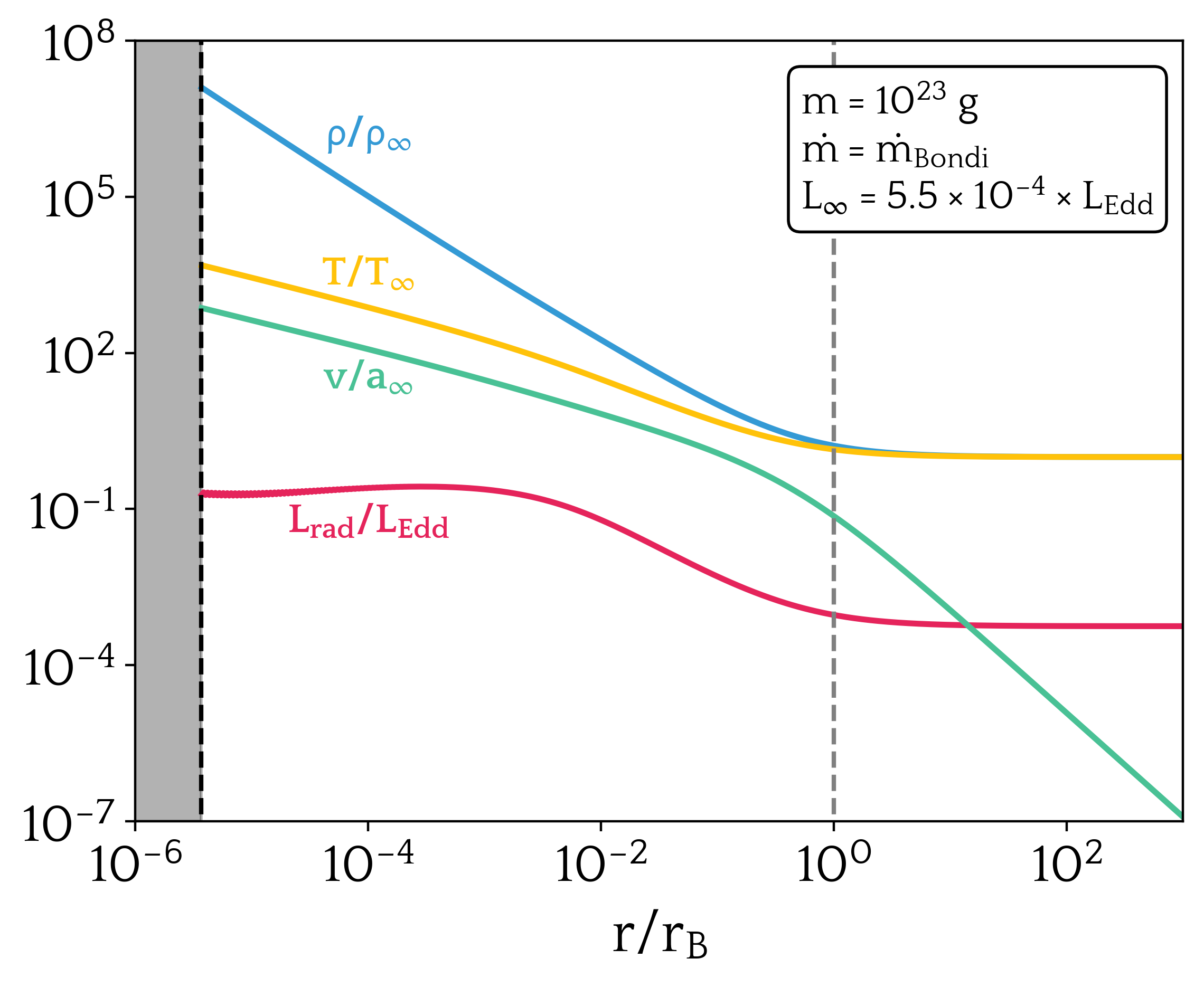}
    \tcblower
    \caption{Flammang solution to the accretion problem. The standard asymptotic values of $\rho_\infty$ and $T_\infty$ were used, with a mass of $m=10^{23}\text{ g}$. The gray region lies within the Schwarzschild radius of the black hole. The accretion rate and asymptotic luminosity are automatically determined (numerically) by imposing a non-singular transonic flow. In the present regime, the solution is equivalent to that of Bondi.}
    \label{fig:Flammang}
\end{framedfigureSide}

\noindent This solution is in fact equivalent to the $\Gamma = 5/3$ Bondi solution for $\rho$, $T$, and $v$, while also providing the (subdominant) radiative luminosity, whose asymptotic value was predicted in Eq.~\eqref{eq:lum_flammang}.

More importantly, as already pointed out by Flammang on analytical grounds, one may observe that the gradient of the radiative luminosity becomes negative for $r \gtrsim 10^{-3}\, r_B$. Since  $L_\text{rad}' \propto s'$, i.e. the gradient of the radiative luminosity is proportional to the gradient of the entropy per unit mass of the fluid\footnote{More precisely, $L_\text{rad}' = \dot{m} T s'$. This relation can be derived starting from Eq.~\eqref{eq:eq_energy_general} (with $\epsilon = 0$), by inserting the thermodynamic identity $dh = T\,ds + dP/\rho$ \cite{Landau_Lifshitz_stats_1} and using the momentum conservation equation \eqref{eq:momentum_conserv} to simplify the resulting expression.}, it follows that $s'<0$ in this outer region. 

This is equivalent to the Schwarzschild criterion for convective instability in a static medium \cite{Kippenhahn_2013}: when $s' < 0$, a fluid element that is adiabatically displaced to a higher layer becomes less dense than its surroundings. As a result, it continues to rise due to buoyancy forces. Energy is then transported by the motion of convective cells, which take over when diffusive transport becomes insufficient. 
In the case of a moving fluid, a comparable criterion for the onset of convective energy transport was introduced in \cite{Markovic_convection}. In this situation, individual underdense cells move upstream, transporting energy in the direction opposite to the bulk flow.

When diffusion is subdominant, as in the case presented in Fig.~\ref{fig:Flammang}, convective motions, just like radiative diffusion, cannot significantly affect the flow, which remains close to the Bondi solution. However, for masses below $\sim10^{21}\text{ g}$, convection must be taken into account. This was explored by Markovic \cite{Markovic_convection}, who extended the mixing-length theory of convective energy transport \cite{Kippenhahn_2013} to flows with bulk motion. They argued that convection is confined to the subsonic region and solved the fluid equations numerically in that regime, i.e. outside the Bondi sphere.

However, since their solutions are restricted to the outer region, they are not required to pass through the two critical points inherent to the non-adiabatic accretion problem. As a result, they obtained solutions for arbitrary values of $\dot{m}$ and $L_{\text{rad},\infty}$. Ensuring a regular flow in the inner region, however, should select a unique combination of these parameters, which was not determined in that work.

In conclusion, extending our analysis to lower masses would require combining the outer-region treatment of Markovic with the inner-region and critical-point analysis of Flammang, i.e. solving the accretion problem including both radiative and convective energy transport. Furthermore, as demonstrated in Sec.~\ref{sec:LTE_rad_compo}, for such low BH masses the radiation may not be in thermal equilibrium close to the black hole, further complicating the problem. This constitutes a formidable task that we leave for future work. However, we note that during the final stages of writing this thesis, this issue was investigated in Refs.~\cite{Cantiello_2026,Gottlieb_2026}.

\section{Accreting black hole in motion}
\label{sec:motion}
\subsection{The problem with a fixed central black hole}
In the Bondi picture considered so far, the black hole is assumed to remain fixed at the center of the star, accreting matter shell by shell in a spherically symmetric manner. In reality, however, stars rotate, and their matter therefore carries angular momentum. If one assumes that the Bondi picture still approximately holds, the angular momentum of the accreted material must be transferred to the BH spin.

For simplicity, we assume that the (central region of the) star has a uniform density $\rho$ and rotates with a constant angular velocity $\Omega$. We also neglect possible complications and deviations from spherical symmetry arising from the Kerr geometry of the rotating black hole. Once the black hole has accreted all matter within a radius $r$, its mass and spin are given by
\begin{align}
    &m=m_0+\frac{4}{3}\pi\rho r^3\\[5pt]
    &S=\frac{2}{5}(m-m_0)r^2\Omega
\end{align}
where $m_0$ is the initial BH mass. One may then express the spin as a function of the current mass as
\begin{equation}
    S = \frac{2}{5}(m - m_0)^{5/3}\left(\frac{3}{4\pi\rho}\right)^{2/3}\Omega.
    \label{eq:BH_spin}
\end{equation}

However, black holes possess a maximum spin $S_c = G m^2 / c$ \cite{MTW}. Equating this maximum spin with Eq.~\eqref{eq:BH_spin} yields an expression for the mass at which this threshold is reached. Beyond this point, the Bondi picture can no longer hold, as the accreting matter must get rid of its angular momentum before it can be absorbed by the black hole. In the limit $\Delta m \equiv m - m_0 \ll m_0$, the critical accreted mass at which this threshold is reached is
\begin{align}
\begin{split}
    \frac{\Delta m_\text{crit}}{m_0}&=\left(\frac{5}{2}\frac{G}{\Omega c}\right)^{3/5}\left(\frac{4\pi\rho}{3}\right)^{2/5}m_0^{1/5}\\[5pt]&\simeq10^{-2}\left(\frac{m_0}{10^{20}\text{ g}}\right)^{1/5}\left(\frac{3\times10^{-6}\text{ s}^{-1}}{\Omega}\right)^{3/5}\left(\frac{\rho}{150\text{ g}/\text{cm}^3}\right)^{2/5},
\end{split}
\end{align}
which remains self-consistent for initial masses up to $m_0 \lesssim 10^{25}\,\mathrm{g}$. In the numerical estimate, we have adopted a typical stellar angular velocity $\Omega$ \cite{McQuillan_2014}, close to the value measured at the solar surface. However, the actual rotation rate in stellar cores may range from $\sim 1$ to a few times this surface value, although it remains poorly constrained \cite{Garcia_2007,Fuller_2019}.

We conclude that, after accreting only a small fraction of its initial mass, a black hole initially in the asteroid-mass range would exceed its maximal spin, thereby invalidating the Bondi regime. However, if the BH is moving -- as expected in the case of dynamical capture by the star (see Chapter~\ref{chap:capture}) -- then the angular momentum of the accreted material may instead be transferred to the orbital motion of the black hole, potentially preventing this limit from being reached.

\subsection{Equation of motion}

To study the evolution of a black hole orbiting inside a star while accreting the latter, we consider a simple model of uniform-density star of mass $M$ and radius $R$, rotating about the $z-$axis with constant angular velocity $\bm{\Omega}\equiv\Omega\bm{u}_z$. We will discuss the validity of these assumptions later (see Sec.~\ref{sec:discu_approx}). A black hole, modeled as a point mass, orbits inside the star. The BH has a mass $m\equiv m(t)$ and accretes the surrounding stellar matter at a time-dependent rate $\dot m\equiv\dot m(t)$. Its equation of motion reads
\begin{equation}
	\ddot{\boldsymbol{r}}=-\frac{GM}{R^3}\boldsymbol{r}-\frac{\dot{m}}{m}\left(\dot{\boldsymbol{r}}-\boldsymbol{\Omega}\times\boldsymbol{r}\right),
    \label{eq:eom_bhinstar}
\end{equation}
where $\bm{r}$ is the position vector of the PBH in the reference frame centered on the star. The last term in Eq.~\eqref{eq:eom_bhinstar} accounts for the momentum input from the accreted material. We neglect the effect of dynamical friction, which we will also discuss later. Let us also define the characteristic (dynamical) frequency associated with the star’s gravitational potential,
\begin{equation}
    \omega=\sqrt{\frac{GM}{R^3}}\simeq6\times10^{-4}\text{ s}^{-1}\left(\frac{M}{M_\odot}\right)^{1/2}\left(\frac{R_\odot}{R}\right)^{3/2}.
    \label{eq:omega_sun}
\end{equation}
Eq.~\eqref{eq:eom_bhinstar} can then be decomposed in Cartesian coordinates,
\begin{align}
\begin{dcases}
        \ddot{x}=-\omega^2x-\frac{\dot{m}}{m}\left(\dot{x}+\Omega y\right)\\[5pt]
        \ddot{y}=-\omega^2y-\frac{\dot{m}}{m}\left(\dot{y}-\Omega x\right)\\[5pt]
        \ddot{z}=-\omega^2z-\frac{\dot{m}}{m}\dot{z},  
        \label{eq:projected_EoM_bhinstar}
\end{dcases}
\end{align}
which, unsurprisingly, has the form of coupled oscillatory equations with damping and driving terms arising from accretion. The equation for $z$ is decoupled from the two others. Defining $\xi= x+iy$, the system of two real equations for $x$ and $y$ becomes the single complex equation
\begin{equation}
    \ddot\xi=-\omega^2\xi-\frac{\dot m}{m}\left(\dot\xi-i\Omega\xi\right).
\end{equation}
We expect a damped oscillatory solution, and therefore introduce the ansatz $\xi(t)=Ce^{\lambda(t)}$, with $\lambda(t)$ an arbitrary complex function of time. The above equation becomes
\begin{equation}
    \ddot\lambda+\dot\lambda^2=-\omega^2-\frac{\dot m}{m}\dot\lambda+i\frac{\dot m}{m}\Omega.
\end{equation}
Writing $\lambda(t)=\alpha(t)+i\beta(t)$, the real and imaginary parts of this equation are, respectively
\begin{subnumcases}{\label{eq:a_and_b}}
        \ddot \alpha+\dot \alpha^2-\dot \beta^2=-\omega^2-\frac{\dot{m}}{m}\dot \alpha\label{eq:a_and_b_real}\\[5pt]
        \ddot \beta +2\dot \alpha\dot \beta=\frac{\dot{m}}{m}\left(\Omega-\dot \beta\right)\label{eq:a_and_b_imaginary}.
\end{subnumcases}
We assume that accretion proceeds slowly compared to the dynamical timescale of the star. The associated damping therefore remains small, and the frequency of the fast oscillations stays approximately constant, implying $\beta(t) \sim \omega t$. We therefore take $\ddot \beta = 0$. Equation~\eqref{eq:a_and_b_imaginary} then gives $\dot \alpha=\dot m/2m\times\left(\Omega/\dot \beta-1\right)$. As long as $\dot m/m\ll\omega$, this implies $\dot \alpha\sim \dot m/m\ll\dot \beta\sim\omega$ and $\ddot \alpha\ll \omega^2$, so that Eq.~\eqref{eq:a_and_b_real} reduces to $\dot \beta^2= \omega^2$ as expected. We then find the solution
\begin{align}
    \begin{dcases}
        \alpha=\int_0^t-\frac{1}{2}\frac{\dot m}{m}\left(1\mp\frac{\Omega}{\omega}\right)\,dt=-\frac{1}{2}\left(1\mp\frac{\Omega}{\omega}\right)\ln\left(\frac{m}{m_0}\right)\\[5pt]
        \beta=\pm\omega t,
    \end{dcases}
\end{align}
where we have traded variables $\dot m\,dt=dm$ in the equation for $\alpha$ in order to perform the integral. The general solution for $\xi$ is then
\begin{equation}
    \xi=C_1\left(\frac{m}{m_0}\right)^{-(1-\Omega/\omega)/2}\left(\cos\omega t+i\sin\omega t\right)+C_2\left(\frac{m}{m_0}\right)^{-(1+\Omega/\omega)/2}\left(\cos\omega t-i\sin\omega t\right)
\end{equation}
for $C_1$ and $C_2$ two complex constants.

The solution for $z$ is obtained in exactly the same manner as that for $\xi$, except that the term $\propto\Omega$ disappears, so that one finds
\begin{equation}
    z=\left(\frac{m}{m_0}\right)^{-1/2}\left(B_1\cos\omega t+B_2\sin\omega t\right)
\end{equation}
with $B_1$ and $B_2$ two real constants in this case. Reintroducing $x$ and $y$ and specifying the six initial conditions as $(x_0,y_0,z_0,\dot x_0,\dot y_0, \dot z_0)$, corresponding to the initial positions and velocities of the black hole along each axis, we obtain the solution for the BH motion as
\begin{align}
\begin{dcases}
		x=D_+F(x_0,y_0)+D_-F(x_0,-y_0)\\[5pt]
		y=D_+F(y_0,-x_0)+D_-F(y_0,x_0)\\[5pt]
		z=2D_0F(z_0,0)
\label{eq:EoM_accretion}
\end{dcases}
\end{align}
where
\begin{align}
	\begin{split}
         &F(x,y)=\frac{1}{2}\left[(x-\dot y/\omega)\cos \omega t+(\dot x/\omega + y)\sin \omega t\right],\\[5pt]
        &D_0=\left(\frac{m}{m_0}\right)^{-1/2}\text{, } D_-= \left(\frac{m}{m_0}\right)^{-\left(1-\Omega/\omega\right)/2}\text{ and } D_+=\left(\frac{m}{m_0}\right)^{-\left(1+\Omega/\omega\right)/2}.
	\end{split}
\end{align}
The black hole motion is therefore described by a combination of oscillatory functions $F$, modulated by the damping or driving functions $D$ (which depend on $t$ through $m$). The accreted matter carries angular momentum only in the $xy$-plane. Consequently, the motion along the $z$-axis is purely damped: as the BH gains mass, momentum conservation suppresses its vertical velocity. In contrast, the motion in the $x$ and $y$ directions is not only damped for the same reason, but also receives both corotating and counterrotating driving contributions because of momentum transfer.

For a star like the Sun, with $\Omega \simeq 3 \times 10^{-6}\,\mathrm{s}^{-1} \ll \omega$ (see Eq.~\eqref{eq:omega_sun}), rotation only mildly affects the motion; in the limit $\Omega / \omega \to 0$, the equations for $x$ and $y$ decouple and become equivalent to that for $z$, namely a simple harmonic oscillator damped by a factor $\sqrt{m_0 / m}$. However, many stars exhibit significantly larger angular velocities, which may reach a substantial fraction of $\omega$ \cite{McQuillan_2014}, in which case this approximation is no longer valid.

It is not quantitatively well understood how a moving black hole accretes. While the process is certainly environment-dependent, simulations have shown that Bondi accretion can often be reasonably extended to the case of moving black holes. In particular, replacing $a^3 \rightarrow (a^2 + v_{\text{rel}}^2)^{3/2}$ in the Bondi accretion rate \eqref{eq:Mdot_Bondi}, where $v_{\text{rel}}$ is the relative velocity between the BH and the surrounding medium, provides a good description in many cases (see e.g. \cite{Edgar_2004} and references therein). Therefore, in the regime where the black hole moves subsonically, we expect only small deviations from the standard Bondi accretion rate and will adopt this simplest description, in the absence of a more suitable analytical treatment. The validity of the subsonic motion assumption will be discussed in Sec.~\ref{sec:discu_approx}.

Let us therefore assume that the black hole accretes at the Bondi rate. Its mass growth is then given by Eq.~\eqref{eq:mass_of_t_Bondi}, such that
\begin{equation}
	\frac{\dot m}{m}=\frac{m}{m_0}\frac{1}{\tau_\text{acc}}=\frac{1}{\tau_\text{acc}-t}\text{ with }\tau_\text{acc}^{-1}=4\pi \lambda G^2 \rho m_0/a^3.
\end{equation}
The solution for the motion of the black hole derived here is only valid for slow damping, i.e.
\begin{equation}
    \frac{\dot m}{m}\ll\omega\Longrightarrow m\ll m_0 \omega\tau_\text{acc}=\frac{a^3}{3\lambda \omega G}\simeq8\times10^{30}\text{ g}\left(\frac{1}{\lambda}\right)\left(\frac{6\times10^{-4}\text{ s}^{-1}}{\omega}\right)\left(\frac{a}{100\text{ km}/\text{s}}\right)^{3}
    \label{eq:damping_valid}
\end{equation}
where we used $\rho=M/(4\pi R^3/3)$. Our numerical estimate shows that, as long as the BH mass is lower than roughly a thousandth of that of the Sun, the slow damping approximation remains valid. We used for this estimate a conservative value of the sound speed, which is lower than what is found within most of the Sun volume (see Fig.~\ref{fig:rho_and_circ_velo}).

We finally note, for later comparison, that the evolution of the orbital angular momentum of the black hole may be directly computed from the equation of motion \eqref{eq:eom_bhinstar} as
\begin{equation}
	\dot{\bm{L}}=\dot m\Omega(-xz,-yz,x^2+y^2).
    \label{eq:orbital_momentum_growth}
\end{equation}

\subsection{Black hole spin growth}

To estimate the spin growth of a moving black hole, we assume that, at any given time, all the matter contained within a sphere of radius $r_\text{acc}$ will eventually be accreted. For a given inflow velocity onto the black hole, we define this radius as the location at which the inflow velocity exceeds the relative velocity $v_\text{rel}$ between the BH and the surrounding stellar material. Matter within this radius is thus unable to escape the flow and is ultimately captured. If the black hole accretes according to the Bondi scheme while moving subsonically inside the star, the accretion radius is obtained from the asymptotic behavior of the inflow velocity at $r\gg r_B$ (see Eq.~\eqref{eq:sol_bondi_outer}) as
\begin{equation}
r_{\text{acc}}=\frac{Gm}{a^{3/2}}\sqrt{\frac{\lambda}{v_{\text{rel}}}}.
\label{eq:r_acc}
\end{equation}

For the spin growth, we adopt the phenomenological expression
\begin{equation}
	\dot S=\alpha\dot mr_{\text{acc}}^2\Omega,
    \label{eq:spin_growth}
\end{equation}
which can be motivated as follows. Assuming spherical accretion, a fluid element located at a distance $R$ from the stellar rotation axis carries an angular momentum $dm\, \Omega\, R^2$, which is transferred to the black hole upon accretion. Because the accretion occurs over a region of size $r_{\text{acc}}$, some elements contribute with lever arms $R=r + r_{\text{acc}}$, while others contribute with $R=r - r_{\text{acc}}$, where $r$ is  the distance of the BH to the stellar rotation axis. Although the contributions proportional to $r_{\text{acc}}$ cancel out when computing the net orbital angular momentum (see Eq.~\eqref{eq:orbital_momentum_growth}), their asymmetry generates a net spin for the black hole. This leads to the scaling given in Eq.~\eqref{eq:spin_growth}. The dimensionless prefactor $\alpha$ parametrizes deviations from spherical symmetry as well as possible angular momentum dissipation effects.

Combining Eqs.~\eqref{eq:r_acc} and \eqref{eq:spin_growth}, together with $\dot S = \dot m \, dS/dm$, yields
\begin{equation}
	\frac{dS}{dm}=\alpha\lambda\frac{(Gm)^2}{a^3}\frac{\Omega}{v_\text{rel}},
    \label{eq:ds_over_dm}
\end{equation} 
where the relative velocity is given by $v_\text{rel} = \left| \dot{\bm{r}} - \bm{\Omega} \times \bm{r} \right|$, with $\bm{r}$ and $\dot{\bm{r}}$ determined by Eq.~\eqref{eq:EoM_accretion} from the previous subsection. For an order-of-magnitude estimate, we neglect the effect of stellar rotation on this velocity. Without loss of generality, we can then take $x_0$ and $\dot{y}_0$ as the only non-zero initial position and velocity components of the black hole. In this case,
\begin{equation}
    v_\text{rel}=\left(\frac{m}{m_0}\right)^{-1/2}\sqrt{x_0^2\omega^2\sin^2\omega t+\dot y_0^2\cos^2\omega t},
\end{equation}
which combines slow damping with rapid oscillations. Since we are interested in the long-term growth of the spin, we average $\langle 1 / v_\text{rel} \rangle$ over one oscillation period, assuming the mass to remain approximately constant during this time. This yields
\begin{equation}
    \left\langle\frac{1}{v_\text{rel}}\right\rangle=\frac{1}{\pi}\left[\frac{\omega R}{\dot y_0}K\left(1-\frac{\omega^2x_0^2}{\dot y_0^2}\right)+\frac{R}{x_0}K\left(1-\frac{\dot y_0^2}{\omega^2x_0^2}\right)\right]\times\left(\frac{m}{m_0}\right)^{1/2}\frac{1}{\omega R}.
    \label{eq:velorel_average}
\end{equation}
where $K(X)$ is the complete elliptic integral of the first kind. The dimensionless prefactor is of order unity when both $x_0$ and $\dot{y}_0 / \omega$ are comparable to $R$, and we therefore set it to one for simplicity. This situation naturally arises when the black hole is dynamically captured and its trajectory within the star begins near the stellar surface. Using this averaged expression, we can now integrate Eq.~\eqref{eq:ds_over_dm} to obtain
\begin{equation}
	S(m)\simeq\frac{2}{7}\alpha\lambda\frac{G^2}{a^3R}\frac{\Omega}{\omega}\left(\frac{m^{7/2}-m_0^{7/2}}{m_0^{1/2}}\right),
    \label{eq:spin_of_m}
\end{equation}
which describes the spin of the BH as a function of its mass. Equating this expression to the maximal spin $S_c = G m^2 / c$ yields the critical mass $m_\text{crit}$ at which this limit is reached. In the regime $m_\text{crit} \gg m_0$, one obtains
\begin{align}
\begin{split}
m_\text{crit}&=\left(\frac{7}{2\alpha\lambda}\frac{1}{\Omega c}\right)^{2/3}\left(\frac{Mm_0}{GR}\right)^{1/3}a^2\\[5pt]&\simeq10^{29}\text{ g }\left(\frac{1}{\alpha\lambda}\right)^{2/3}\left(\frac{3\times10^{-6}\text{ s}^{-1}}{\Omega}\right)^{2/3}\left(\frac{m_0}{10^{20}\text{ g}}\right)^{1/3},
\label{eq:m_crit}
\end{split}
\end{align}
where we replaced $\omega$ by its definition \eqref{eq:omega_sun}, and assumed $M=M_\odot$, $R=R_\odot$ and $a=500\text{ km/s}$ for the numerical estimate.

We therefore find that, if the black hole is moving, it can grow in a Bondi-like manner over several orders of magnitude in mass before reaching its maximal spin. Around $m \sim 10^{29}\,\mathrm{g}$, the black hole can no longer continue accreting within the Bondi framework. However, at such large masses, the same argument discussed in Sec.~\ref{sec:eddington_accretion} applies: either the accretion rate remains high enough for stars to be rapidly destroyed, or, if the accretion is somehow regulated, the resulting luminosity would be sufficiently large to be observationally detectable.

Note that the critical mass obtained here lies within the regime where the equation of motion -- derived under the assumption of slow damping -- remains valid (see Eq.~\eqref{eq:damping_valid}), thereby ensuring the self-consistency of our calculation. Furthermore, in a scenario where accretion proceeds at a Bondi-like rate but spin growth is suppressed by dissipative effects, i.e.\ $\alpha \ll 1$, the critical mass would be correspondingly increased, thereby extending the range of validity of the Bondi regime. Finally, successful accretion without angular momentum shedding also requires that matter at $r_{\rm acc}$ satisfy $r_{\rm acc}^2\Omega < 4Gm/c$ \cite{MTW}, otherwise the centrifugal force would overcome gravity before the accreted particles reach the last stable orbit. Up to factors of order unity, this condition is in fact equivalent to Eq.~\eqref{eq:m_crit}.

\subsection{Discussion on the approximations}
\label{sec:discu_approx}
In the previous calculations, we modeled the star as a uniform sphere, assumed that the black hole moves subsonically, and neglected the effects of dynamical friction on its motion. These approximations are, however, rather crude. 

Indeed, using a realistic solar model from Ref.~\cite{Siessmodel} (see Fig.~\ref{fig:rho_and_circ_velo}), and assuming for simplicity that the BH follows a circular orbit within the star, we find that for $r \gtrsim 0.15\,R_\odot$, the motion is in fact supersonic. While dynamical friction in a gaseous medium is negligible in the subsonic regime (see Fig.~\ref{fig:dynafric_gas}), it becomes significant once the motion is supersonic. Moreover, as the black hole sinks toward the center of the star, the local density varies by several orders of magnitude, in clear contradiction with the uniform-density approximation.
\begin{framedfigure}
	\includegraphics[width=\linewidth]{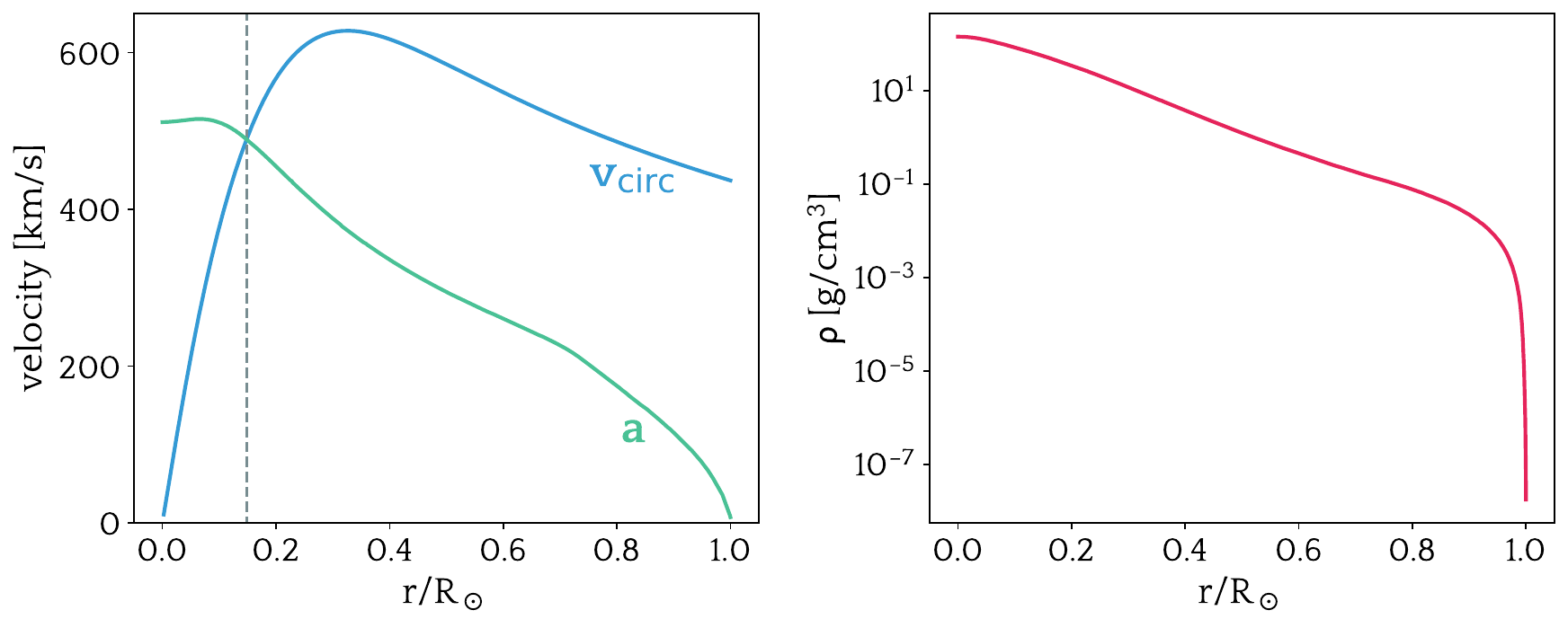}
	\caption{Left: local circular velocity $v_\text{circ}$ and sound speed $a$ in the Sun, according to the model \cite{Siessmodel}, as a function of radius. Below the dashed line at $r/R_\odot\simeq0.15$, the circular velocity is lower than the sound speed. Right: density of the Sun as a function of radius.}
	\label{fig:rho_and_circ_velo}
\end{framedfigure}

However, in the inner $15\%$ of the stellar radius, we find that the density varies only by a factor of $\sim 2.5$, between approximately $60$ and $150\,\mathrm{g\,cm^{-3}}$, and that this region contains approximately $20\%$ of the solar mass. In this region, the motion remains subsonic and dynamical friction can be neglected. Our approximations are therefore well justified in this inner core.

Let us now consider the following simplified scenario. We suppose that the black hole begins on an orbit of amplitude $R_\odot$, and we neglect the effect of friction also in the outer region. As it accretes stellar material, the BH orbital radius decreases due to its increasing mass. Neglecting stellar rotation, the BH orbital angular momentum is conserved, so that $L = m_i r_i v_i = m_f r_f v_f$. At the stellar surface, $v_\text{circ} \simeq 435\,\mathrm{km\,s^{-1}}$, while at $0.15 R_\odot$ we find $v_\text{circ} \simeq 490\,\mathrm{km\,s^{-1}}$. From angular momentum conservation, this implies $m_f \simeq 6 m_i$, i.e. the BH grows only by a factor of about 6 in order to reach the inner core.

However, from Eq.~\eqref{eq:spin_of_m}, we see that most of the black hole spin is accumulated during the late stages of mass growth, with only a mild square root dependence on the initial mass. Consequently, one may safely regard the spin evolution as effectively starting from this inner subsonic region without significantly affecting the results. Including dynamical friction in the outer region would only reduce this uncertainty by accelerating the inward migration of the black hole into the subsonic core.

Therefore, using Eq.~\eqref{eq:m_crit} with the parameters of the stellar core only, namely $M \simeq 0.2 M_\odot$, $R \simeq 0.15 R_\odot$, and $a \simeq 500\,\mathrm{km\,s^{-1}}$, should yield an accurate estimate for the critical mass. Note that this critical mass depends on the ratio $M/R$, which is comparable between the inner core and the star as a whole, so that the previously obtained value $m_\text{crit} \sim 10^{29}\,\mathrm{g}$ remains largely unchanged. In the inner core, the ratio $\Omega/\omega$ is also reduced, further justifying the neglect of stellar rotation made in several parts of the analysis.

\section{Chapter summary and results}
In this chapter, we have studied the accretion of main-sequence stars by small black holes. We first focused on the case of BHs fixed at the stellar center and rederived the Bondi solution for steady-state, spherically symmetric accretion. To go beyond the asymptotic limits, we developed a numerical \texttt{Python} code implementing a modified Henyey method to solve coupled differential equations with critical points, and used it to compute the full Bondi solution. We found that, as long as the polytropic exponent in the inner region of the flow remains within the range $\Gamma \in [1, 5/3]$, the accretion rate is preserved up to an $\mathcal{O}(1)$ factor. For typical stellar core parameters, Bondi accretion leads to the destruction of a star in $\sim 10^7$ years for a $10^{20}\,\mathrm{g}$ black hole, with this timescale scaling inversely with the BH mass.

We then examined the properties of the stellar plasma within the Bondi radius. We found that for $r \gtrsim 10^{-3} r_B$, the plasma is matter-dominated, justifying the use of a polytropic exponent $\Gamma = 5/3$ in the Bondi framework. We further verified that the plasma remains in local thermal equilibrium by analyzing the relevant microscopic interactions, thereby validating the use of the ideal gas and Stefan--Boltzmann laws.

To consistently adopt $\Gamma = 5/3$, the flow must not only be matter-dominated but also adiabatic. We therefore investigated energy transport via radiative diffusion and energy generation via nuclear reactions within the flow. We found that radiative diffusion becomes important for black hole masses $m \lesssim 10^{21}\,\mathrm{g}$, while nuclear reactions should not affect the flow. We caution, however, that at high black-hole masses, the large uncertainties and strong temperature dependence associated with these reactions may, in some cases (e.g. metal-rich or massive stars), allow them to have a non-negligible impact. Nevertheless, we conclude that the Bondi regime is valid for $m\gtrsim10^{21}\text{ g}$ in a Sun-like star.

We then discussed the behavior of accretion at high and low masses. For high-mass black holes, we considered Eddington-limited accretion and found two possible scenarios: if accretion proceeds rapidly, it leads to the prompt destruction of the star. If, on the other hand, it is somehow significantly slowed down, the required radiative output would exceed the stellar luminosity and produce a detectable signature. For low-mass BHs, one must go beyond the Bondi regime and take into account both radiative and convective energy transports, although a full treatment remains challenging. During the final stages of writing this thesis, however, a series of papers were released as preprints \cite{Cantiello_2026,Gottlieb_2026}. In these works, general-relativistic magnetohydrodynamics simulations are used to study the accretion of stars by black holes in this low-mass regime. These simulations indicate that black holes as light as $\sim 10^{17}\text{ g}$ can accrete their host stars within a finite time, with only mild deviations from the Bondi accretion rate.

Finally, we examined the impact of stellar rotation. We showed that the simple picture of Bondi accretion onto a static central black hole is not realistic, because stellar rotation would make the BH quickly reach its maximum spin. However, if the black hole is moving within the star, most of the accreted angular momentum can instead be transferred to its orbital motion. In this case, the critical mass at which the spin limit is reached is pushed to $m \gtrsim 10^{29}\,\mathrm{g}$, thereby confirming the validity of the Bondi picture over the range $\sim[10^{21},10^{29}]\text{ g}$.

In the following chapter, we will assume that asteroid-mass primordial black holes, captured by stars as discussed in Chapter~\ref{chap:capture}, lead to stellar destruction within a finite time. The present chapter establishes this result for $m \gtrsim 10^{21}\,\mathrm{g}$, while further work is required to extend it to lower masses (although see \cite{Cantiello_2026,Gottlieb_2026}, which suggest that this limit may be pushed down to $m \gtrsim 10^{17}\,\mathrm{g}$).

We also note that the next chapter focuses on MS stars in ultra-faint dwarf galaxies. Such stars typically have masses below that of the Sun and lower metallicities (see Table~\ref{tab:data3}). As a result, they generally possess denser and cooler cores \cite{Kippenhahn_2013}. The Bondi accretion timescale is inversely proportional to the core density, implying more rapid accretion in such environments. At the same time, the effects of nuclear energy generation and radiative transport are reduced at lower temperatures, while the lower abundance of CNO elements in metal-poor stars further suppresses nuclear burning. We therefore expect the results presented in this chapter to be conservative for the stellar populations considered in the next chapter.

%% file: UFDs.tex
\cleardoublepage
\chapter{Ultra-faint dwarf galaxies and constraints on primordial black holes}
\label{chap:constraints}
\chaptermark{UFDs and constraints on PBHs}
\vfill
\begingroup %
\hypersetup{linkcolor=black}
\minitoc
\endgroup
\clearpage

This chapter focuses on the impact of primordial black holes on the stellar populations of ultra-faint dwarf galaxies \cite{Esser_2023,Esser_2025}. The key idea is that PBH capture, followed by stellar destruction, is significantly more efficient in more massive stars; as a result, this process suppresses the stellar mass function at higher masses. We begin by introducing Milky Way dwarf galaxies and describing how their dark matter content can be inferred from observations. We then discuss the stellar mass function in these systems and how it is affected by PBHs. Next, we analyze observational data from three such galaxies. We adopt a forward-modeling approach, generating mock observations in the form of color–magnitude diagrams (CMDs) that incorporate the effects of PBHs and comparing them with the data. We then use a Bayesian framework to infer the posterior distribution of the PBH dark matter fraction. Because the predicted PBH-induced signature is not observed in the data, we derive constraints on asteroid-mass primordial black holes.

\section[Ultra-faint dwarf galaxies as dark matter laboratories]{UFDs as dark matter laboratories}
\subsection{The Milky Way satellite galaxies}
Besides the very bright Large and Small Magellanic Clouds, which have been known for centuries, Sculptor was the first Milky Way satellite galaxy to be discovered, found serendipitously in 1938. Over the following decades, photographic surveys led to the discovery of about a dozen additional satellite galaxies.

However, $\Lambda\text{CDM}$ cosmology predicted the existence of many more, much fainter Milky Way satellites, and this expectation was confirmed in 2005 with the advent of the Sloan Digital Sky Survey. The digital era enabled the discovery of dozens more Milky Way satellites, doubling the known population in only two years. Thanks to subsequent digital surveys, the number of faint galaxies has more than doubled again in the 2020's, and improving observational capabilities continue to push the limits, allowing us to probe increasingly fainter systems; we have now discovered more than 60 confirmed MW dwarf galaxies \cite{UFD}.

One of the observed properties of these systems is their luminosity, often characterized by the absolute V-band\footnote{The V band, part of the Johnson–Morgan UBV photometric system, is centered at a wavelength of approximately $550\text{ nm}$ and closely resembles the sensitivity of the human eye.} magnitude. This quantity can be related to the V-band luminosity $L_V$ through
\begin{equation}
\label{eq:magnitude_def}
M_V = M_{V,\odot} - 2.5 \log\left(\frac{L_V}{L_{V,\odot}}\right),
\end{equation}
where $M_{V,\odot} = 4.83$ is the V-band magnitude of the Sun and $L_{V,\odot}\simeq0.12L_\odot$ \cite{Ryden} is the V-band luminosity of the Sun, which represents approximately $12\%$ of its bolometric (total) luminosity $L_\odot = 3.8\times10^{33}\text{ erg}/\text{s}$. As can be seen from the above relation, $M_V$ decreases with increasing luminosity; the most luminous objects therefore have large negative magnitudes.

Confirmed Milky Way dwarf galaxies exhibit a wide diversity of morphologies and observational properties. Their luminosities span nearly six orders of magnitude, corresponding to a range of about $\sim 15$ in absolute magnitude. The most luminous systems contain $\gtrsim 10^7$ stars, while the faintest host only a few hundred. Their sizes vary accordingly, from a few kiloparsecs down to a few parsecs. Some are found near the very edge of the Milky Way halo (at distances of $\sim 20\ \text{kpc}$), while others lie much farther out, up to $\sim 400\ \text{kpc}$.

Among these galaxies, which exhibit a continuous distribution in sizes, some are classified as ultra-faint. They are typically defined as systems with $M_V \geq -7.7$, i.e. fainter than $\sim 10^5 L_\odot$. Thanks to spectroscopic and photometric follow-ups, combined with theoretical modeling, we now know several key characteristics of these ultra-faint dwarf galaxies. They are typically more extended than globular clusters, with sizes ranging from a few to $\sim 100$ parsecs. Their chemical content also differs from that of globular clusters, reflecting a more extended star formation history. Nevertheless, their stellar populations remain old and metal-poor, with many systems having been quenched of gas by reionization roughly $\sim 1$ billion years after the Big Bang. Consequently, their surviving main-sequence stars all have masses below the solar mass, as more massive stars have already evolved into compact remnants \cite{UFD}.

Most importantly, ultra-faint dwarf galaxies are, aside from the Galactic center, the most DM–dominated systems known. In $\Lambda\text{CDM}$, the smallest dark matter halos -- those in which UFD galaxies form -- are predicted to be among the first structures to collapse and therefore among the densest \cite{Ishiyama_2021}. This prediction has been confirmed through velocity dispersion measurements of individual stars in ultra-faint dwarf galaxies. Their observed kinematics can only be explained if these systems contain a large amount of dark matter. 

This fact, combined with the simple stellar populations of UFDs, makes them ideal laboratories for studying dark matter. They also exhibit relatively low velocity dispersions, on the order of a few km$/$s, several orders of magnitude below that of the Galactic center. This makes them prime targets for investigating dark matter effects that are enhanced at low velocities. One such example is the capture of primordial black holes by stars.

\subsection{Inferring the mass of UFDs}
\label{sec:ufd_mass}

Let us consider a gravitationally bound system of total mass $M$, size $R$, and average velocity dispersion $\sigma$. If the system is in equilibrium, its time-averaged total kinetic energy $\langle K\rangle$ and gravitational potential energy $\langle W\rangle$ are related by the virial theorem,
\begin{equation}
    2\langle K\rangle = -\langle W\rangle,
\end{equation}
with $\langle K\rangle \sim M\sigma^2$ and $-\langle W\rangle \sim GM^2/R$. It follows (from simple scaling arguments) that the enclosed dynamical mass within the characteristic scale radius $r_0$ can be written as
\begin{equation}
    M(<r_0) = \frac{\mu\, r_0 \sigma_\text{los}^2}{G},
\end{equation}
where $\mu$ is an $\mathcal{O}(1)$ numerical coefficient. A commonly used scale radius in the context of dwarf galaxies is the projected (two-dimensional) half-light radius $R_h$, which encloses half of the total luminosity of the galaxy. For many standard stellar distribution profiles, this quantity is related to the three-dimensional half-light radius as $r_h \simeq \frac{4}{3} R_h$ \cite{Wolf}. 
Finally, $\sigma_\text{los}$ is the average line-of-sight (LoS) velocity dispersion of the system. Assuming isotropy in the velocity distribution, the line-of-sight velocity dispersion is related to the three-dimensional velocity dispersion by $\sigma=\sqrt{3}\sigma_\text{los}$.

A measurement of the LoS stellar velocity dispersion within a region of radius $r_0$ therefore provides an estimate of the total dynamical mass enclosed within that radius. More refined calculations -- typically based on the Jeans equation \cite{BinneyTremaine} -- are required to determine the coefficient $\mu$, which depends on the assumed stellar density profile, velocity dispersion profile, and velocity anisotropy.

In the case of dwarf galaxies, representative values of $\mu$ have been obtained under different assumptions. For instance, $\mu = 2.5$ at $r_0 = R_h$ was obtained by assuming a Plummer stellar profile and an isotropic and constant velocity dispersion \cite{Walker_2009}. In Ref.~\cite{Wolf}, $\mu = 4$ at $r_0 = R_h$ was found for a variety of stellar profiles, assuming a nearly flat velocity dispersion profile and constant anisotropy. This latter estimate is widely used in the literature, and we adopt it to infer the dynamical mass within the half-light radius of UFD galaxies,
\begin{equation}
    M_{1/2} = \frac{4 R_h \sigma_\text{los}^2}{G} \simeq 930\, M_\odot \left(\frac{R_h}{\text{pc}}\right)\left(\frac{\sigma_\text{los}}{\text{km}\,\text{s}^{-1}}\right)^2.
\end{equation}
Recent studies \cite{Splawska_2026}, however, emphasize the importance of tailoring the mass estimate to the specific galaxy under consideration in order to achieve optimal accuracy.

As will be illustrated later (see Table \ref{tab:data1}), applying the above estimate to UFDs typically yields masses exceeding the luminous mass by one to two (or more) orders of magnitude. To a good approximation, the mass $M_{1/2}$ can therefore be attributed entirely to dark matter. However, the DM density profile within $r_h$ remains uncertain. Indeed, in UFDs the number of stellar tracers (typically at most around a hundred) is often insufficient to robustly constrain the inner dark matter density profile. From a theoretical side, while pure dark matter simulations predict cuspy profiles (see e.g. \cite{NFW}), baryonic feedback processes may flatten the inner regions and produce cores (see e.g. \cite{Pontzen_2012}). Overall, theoretical predictions remain model-dependent, and observations suggest a diversity of inner density profiles across systems\footnote{Nevertheless, some observational studies disfavor strongly cored profiles in UFDs \cite{Zoutendijk_2021}, consistent with expectations for systems where the low stellar content limits the impact of baryonic feedback \cite{Brook_2015}.} \cite{Santos_2020}. 

Unlike the Galactic center, a key advantage of UFDs is that their dark matter content is inferred from the stellar velocity dispersion measured in the same region, making the estimate less sensitive to assumptions about the underlying profile. Because of our ignorance of the actual density profile in the systems under consideration, and for simplicity, we therefore adopt a uniform density profile within the half-light radius. We will, however, later verify that our results remain valid for non-uniform profiles (see Appendix \ref{app:non_uniform_pbh_capture}). We thus define the dark matter density
$\rho_\text{DM}=M_{1/2}/(4/3\pi r_h^3)$ which is determined directly from the two observables of interest: the half-light radius and the velocity dispersion of UFDs.

There are, however, two major drawbacks in the mass and DM content estimates of ultra-faint dwarf galaxies. The first is the assumption of equilibrium, which is required to apply the virial theorem or the steady-state Jeans equations. Indeed, there is evidence that some systems may have undergone recent tidal interactions with the Milky Way, for which equilibrium cannot be guaranteed (see e.g. \cite{Munoz_2010}). The second, and perhaps more significant, issue is that velocity dispersion measurements may be inflated by unresolved binary stars. While this effect is found to be relatively mild for larger dwarf spheroidal galaxies, it may substantially bias the inferred velocity dispersions of the faintest systems \cite{Minor_2010,Pianta_2022,gration_2025}. Removing binary contamination from spectroscopic samples typically requires multi-epoch observations, which are observationally expensive.

\section[Stellar mass function and effect of primordial black holes]{Stellar mass function and PBH effect}
\label{sec:IMF_and_PBHs}

\subsection{The stellar initial mass function}
\label{sec:IMF}

Ultra-faint dwarf galaxies are relics of the pre-ionization era. They host old and relatively simple stellar populations, whose stars formed over a short episode of star formation approximately $\sim 13$ Gyr ago before being rapidly quenched due to gas loss driven by reionization \cite{Sacchi_2021}. Consequently, UFDs contain metal-poor stellar populations with a very narrow age spread. Of this population, only stars with masses $M\lesssim0.8M_\odot$ -- i.e. those with lifetimes roughly exceeding the age of the Universe -- presently remain on the main sequence (barring complications
from binary evolution), while heavier stars have either entered the giant branch or have already turned into compact objects. Most UFDs are also not expected to exhibit mass segregation\footnote{Although see \cite{Errani_2025,Errani_2026} for a discussion of segregation in some extremely faint systems.}, implying that dynamical effects, such as possible tidal interactions with the Milky Way over their history, have not altered their mass function \cite{Gennaro_2018a}. Therefore, for low mass stars, the present-day stellar mass function (PDMF) is expected to be essentially the same as the mass function of stars at birth, i.e. the initial mass function (IMF).

As a key topic in stellar astrophysics, the IMF has been extensively studied over the past few decades (see e.g. the review \cite{Bastian2010}), since it provides important insights into the star formation process. Two common fitting functions used to describe the IMF are the broken power-law (BPL), and the log-normal (LN) distribution. The broken power-law is parameterized as follows,  
\begin{equation}
\dfrac{dN_i}{dM}(M,\alpha_1,\alpha_2)\propto
\begin{cases}
M^{\alpha_1} \text{ for }0.08\,M_\odot\le M<0.5\,M_\odot\\[5pt]
kM^{\alpha_2} \text{ for }M\ge0.5\,M_\odot,
\end{cases}
\label{eq:powerlaw}
\end{equation}
with the continuity constant $k = (0.5\,M_\odot)^{(\alpha_1 - \alpha_2)}$, where $\alpha_{1,2}$ are the two power-law exponents. For $\alpha_1 = -1.3$ and $\alpha_2 = -2.3$, one recovers the standard Kroupa IMF, which provides a good description of the Milky Way stellar mass function \cite{Kroupa}. Note that one could also treat the break mass as a free parameter. However $0.5\,M_\odot$ is the standard value, and current observations (see e.g. \cite{Gennaro_2018b}) show little deviation from this number in dwarf galaxies. The log-normal distribution is given by 
\begin{equation}
\dfrac{dN_i}{dM}(M,M_c,\sigma_{\text{LN}})\propto \dfrac{1}{M}\exp\left(-\dfrac{\left[\log_{10}(M/M_c)\right]^2}{2\sigma_{\text{LN}}^2}\right),
    \label{eq:LN}
\end{equation}
where $M_c$ is the characteristic mass and $\sigma_{\text{LN}}$ is the width of the distribution. The (single-star) Chabrier IMF, also commonly used to describe the Milky Way IMF, is obtained for $M_c = 0.08\,M_\odot$ and $\sigma_{\text{LN}} = 0.69$ \cite{Chabrier}.

With the Hubble Space Telescope and its ultra-deep photometric capabilities, stars in UFDs at distances of a few tens of kpc can be resolved individually, sometimes down to masses of $\sim 0.2\,M_\odot$. Multiple photometric studies of low-mass stars in these systems have therefore been carried out in the last two decades. Using the stellar luminosities measured in different color bands, the color–magnitude diagram (see Sec.~\ref{sec:CMDs} for a more detailed discussion) of many UFDs was obtained in order to study their chemical and dynamical properties (see e.g. \cite{Conn_2018,Filion_2020,Baumgardt_2022}). All of these works involved star counting in the observed galaxies (typically containing between a few hundred and a few thousand individually resolved stars). A fit of the stellar mass function in some UFDs was performed in \cite{Wyse_2002,Geha_2013,Gennaro_2018a,Gennaro_2018b,Filion_2022,Filion_2024}. Some systems are consistent with a Milky Way-like IMF, while others appear bottom-heavy, i.e. with a steeper slope and a larger fraction of low-mass stars, whereas others are instead found to be bottom-light. The universality of the initial mass function is therefore not established.
Recent and upcoming James Webb Space Telescope observations will extend our capabilities by allowing observations of stars at even lower masses, thereby further improving IMF constraints in UFDs \cite{Weisz_2023}.

\subsection{Effect of primordial black holes}

\subsubsection{Mean capture number and merit factor}

In the first chapter of this thesis, we showed that asteroid-mass primordial black holes, if they exist and constitute (part of) the dark matter, may be captured by stars at birth. The probability of PBH capture by a star is generally very small. It may only reach values of order one in exceptional environments that are both DM–dense and characterized by low velocity dispersion, such as ultra-faint dwarf galaxies (see Sec.~\ref{sec:ufd_mass}).

In the second chapter, we found that captured primordial black holes with masses $m \gtrsim 10^{21}\,\text{g}$ lead to the rapid destruction of their host stars. For lighter black holes, the situation remains less clear; nevertheless, we will assume that they also lead to stellar destruction on a finite timescale. Indeed, if the accretion rate remains comparable to the Bondi rate below this mass threshold (as indicated by very recent hydrodynamical simulations \cite{Cantiello_2026,Gottlieb_2026}), black holes with masses as low as $\sim 10^{17}\,\text{g}$ are expected to destroy their host stars on timescales shorter than the typical stellar ages in UFDs, i.e.\ $\sim 13\,\text{Gyr}$ (see Eq.~\eqref{eq:tau_acc_Bondi}). 

Importantly, the capture process of PBHs depends on the stellar mass; heavier stars are more likely to capture PBHs, and consequently to be destroyed. The capture rate is also independent of the PBH mass, as long as it remains broadly in the asteroid-mass range (see Eq.~\eqref{eq:Ncap_starforma}) and the effect of perturbers is neglected. Finally, the rate is proportional to the combination\footnote{In Chapter~\ref{chap:capture} we used the notation $\bar{v}$ for the relative velocity dispersion. In this chapter, it is related to the measured 3D velocity dispersion of UFDs as $\bar{v} = \sqrt{2}\sigma$, where the factor of $\sqrt{2}$ accounts for the relative motion.} $\rho_\text{DM}/\sigma^3$. Using the numerical computation of the capture rate from Sec.~~\ref{sec:captured_number_PBHs_numerical_sims}, we computed the mean number $\nu$ -- previously called $N_\text{trap}$ in Chapter~\ref{chap:capture} -- of PBHs captured by one star in $12.8\text{ Gyr}$, for various stellar masses and assuming an environment with $\rho_\text{DM}=100\text{ GeV}/\text{cm}^3$ and $\sigma=7/\sqrt{2}\text{ km}/\text{s}$. To this end, we rescaled the solar model \cite{Siessmodel} that was originally used to match the mass range of interest here.

The result is displayed as red dots in the left panel of Fig.~\ref{fig:capture_number}. The calculation was performed for PBHs of mass $m=10^{20}\text{ g}$, such that the effect of perturbers does not enter into account here (see Fig.~\ref{fig:cap_number_differentPBH}).
\begin{framedfigure}
	\includegraphics[width=\linewidth]{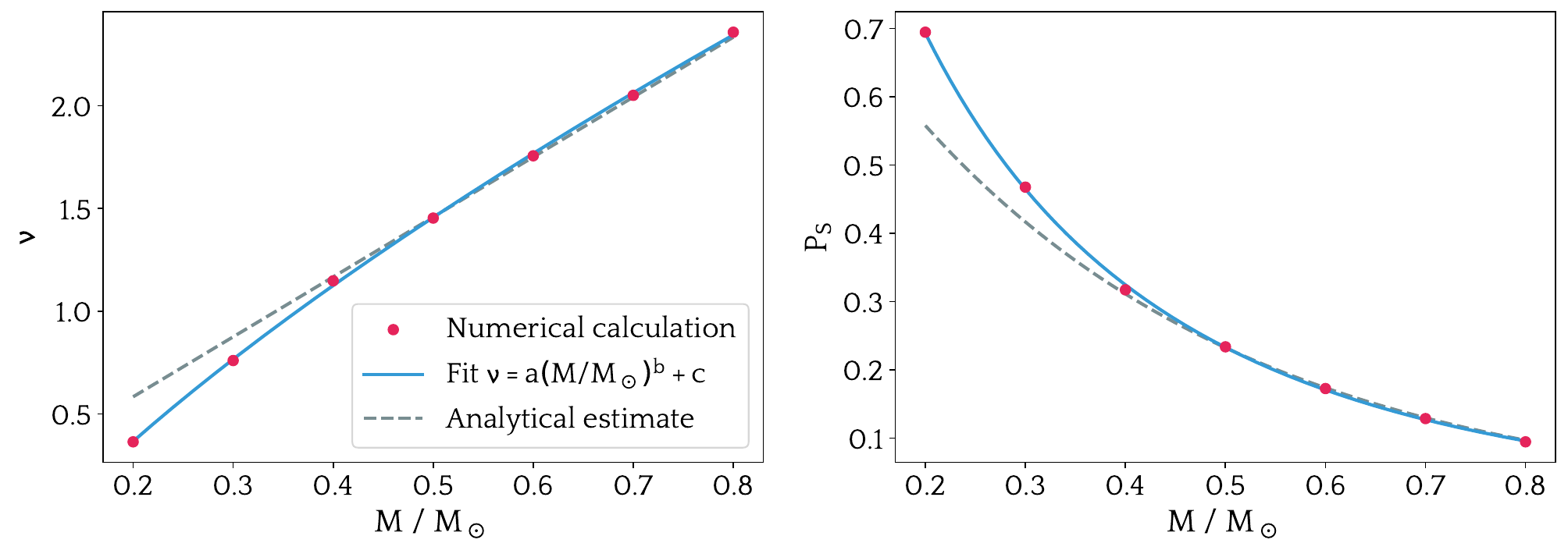}
	\caption{Left: Mean captured PBH number $\nu$, for the reference values of $\rho_\text{DM}=100\text{ GeV}/\text{cm}^3$ and $\sigma=7/\sqrt{2}\text{ km}/\text{s}$, as a function of the stellar mass $M$. This is analogous to Fig.~\ref{fig:cap_number_differentPBH}, but with the stellar mass varied instead of the PBH mass. Right: Associated surival probability $P_S$ of stars against destruction by PBHs.}
    \label{fig:capture_number}
\end{framedfigure}
As a comparison, we also used the simple analytical estimate \eqref{eq:Ncap_starforma}, shown as a dashed line, to compute $\nu$. This estimate does not take into account the exact stellar profile and the dependence on the penetration depth in the frictional energy loss. As one may see, the analytical estimate underestimates the mean number of captured PBHs for low stellar masses. We only considered stars in the range $\in[0.2,0.8]\,M_\odot$, corresponding to the resolved stellar population of UFD galaxies. For numerical efficiency and reproducibility, we fitted this numerical result with the function
\begin{equation}
    \nu(M)=a(M/M_\odot)^b+c
    \label{eq:mean_captured_number}
\end{equation}
with $a=3.8$, $b=0.69$ and $c=-0.88$.

The function $\nu(M)$ represents the mean number of PBHs captured under reference conditions: $f_\text{PBH}=1$, $\rho_\text{DM}=100\text{ GeV}/\text{cm}^3$ and $\sigma=7/\sqrt{2}\text{ km}/\text{s}$. The actual mean number of captured PBHs per star in a specific dwarf galaxy is
\begin{equation}
    \bar{\mathcal{N}}=f_\text{PBH}\times\eta\times\nu(M)
\end{equation}
where we introduced the 'merit factor' $\eta$, defined as 
\begin{equation}
    \eta=\left(\frac{\rho_\text{DM}}{100\text{ GeV}/\text{cm}^3}\right)\left(\frac{7\text{ km}/\text{s}}{\sqrt{2}\sigma}\right)^{3}
    \label{eq:merit_factor}
\end{equation}
which reflects the specific conditions in a given UFD, and consequently the tendency of stars in the system to capture PBHs. For a given  galaxy, $\rho_\text{DM}$ and $\sigma$ are obtained from observations as described in Sec.~\ref{sec:ufd_mass}.

Since $\nu(M)$ is independent of the PBH
mass in the interval $[10^{19},10^{21}]$ g (see Fig.~\ref{fig:cap_number_differentPBH}), these results apply not only to the case where all PBHs have the same mass, but also to any nonmonochromatic population of black holes whose masses lie between these two values.

An important assumption throughout this work is that dark matter and stars follow the same isotropic velocity distribution. Given that both stars and DM are collisionless and reside within the same gravitational potential, this assumption is reasonable. Moreover, what is relevant for our analysis is the flat, low-velocity region of the velocity distribution (see Eq.~\ref{eq:phase_space_max}), which is largely insensitive to the distribution’s tails that may differ between the two populations.

\subsubsection{Impact on the stellar mass function}

We assume that primordial black holes are randomly distributed in space, with no spatial correlations. Consequently, each capture event of a PBH by a star is independent, and the process can be described as Poissonian. The probability for a star to capture no black hole, and thus to survive, is therefore
\begin{equation}
    P_S(M,f_\text{PBH})=\exp(-\bar{\mathcal{N}})=\exp\left[-f_\text{PBH}\,\eta\,\nu(M)\right].
    \label{eq:surviprob}
\end{equation}
We displayed the survival probability, for $f_\text{PBH}=1$ and $\eta=1$, as a function of the stellar mass in the right panel of Fig.~\ref{fig:capture_number}. Note that the survival probability depends exponentially on $\eta$, and that $\eta$ and $f_\text{PBH}$ are completely degenerate parameters.

While Eq.~\eqref{eq:surviprob} assumes that both the DM and the stars in the UFD are uniformly distributed within the half-light radius, we computed in Appendix \ref{app:non_uniform_pbh_capture} the average survival probability for an UFD whose DM halo follows an NFW profile, with stars distributed according to a Plummer profile. We found that the average survival probability at any given mass is comparable to that of the uniform case. The smallness of the discrepancy arises from a compensation in the non-uniform scenario between the central region of the UFD, where more stars are destroyed, and the outer regions, where fewer stars are affected. Because the difference with the uniform case is marginal, we neglect these details in what follows.

In the presence of PBHs, we expect the stellar mass function in UFDs to evolve with time, as stars are being destroyed by PBHs. We assume that the stellar population in a given UFD is of a single age, i.e. isochrone. Given the fact that star formation in UFDs was quickly stopped because of reionization, and thanks to the linear dependence of $\nu$ on the time since star formation (see Eq.~\eqref{eq:Ncap_starforma}), this assumption is expected to be a good approximation for our purposes.
In this approximation, the present-day stellar mass function of an UFD must be given by the product of its IMF and the surviving probability, i.e.
\begin{equation}    \frac{dN}{dM}(M,\theta,f_\text{PBH})=\frac{dN_i}{dM}(M,\theta)\times P_S(M,f_\text{PBH}),
\label{eq:IMF_with_PBHs}
\end{equation}
where $\theta$ stands for the IMF parameters, i.e. $\{\alpha_1,\alpha_2\}$ for the BPL and $\{M_c,\sigma_\text{LN}\}$ for the LN distribution (see Sec.~\ref{sec:IMF}). Without the isochrone approximation, $P_S$ would have to be computed individually for each star, taking into account its age. We show as an example in Fig.~\ref{fig:IMFvsPDMF} how an initial Kroupa IMF \cite{Kroupa} is modified because of star destruction, assuming $f_\text{PBH}=1$ and $\eta=1$.
\begin{framedfigureSide}
	\includegraphics[width=\linewidth]{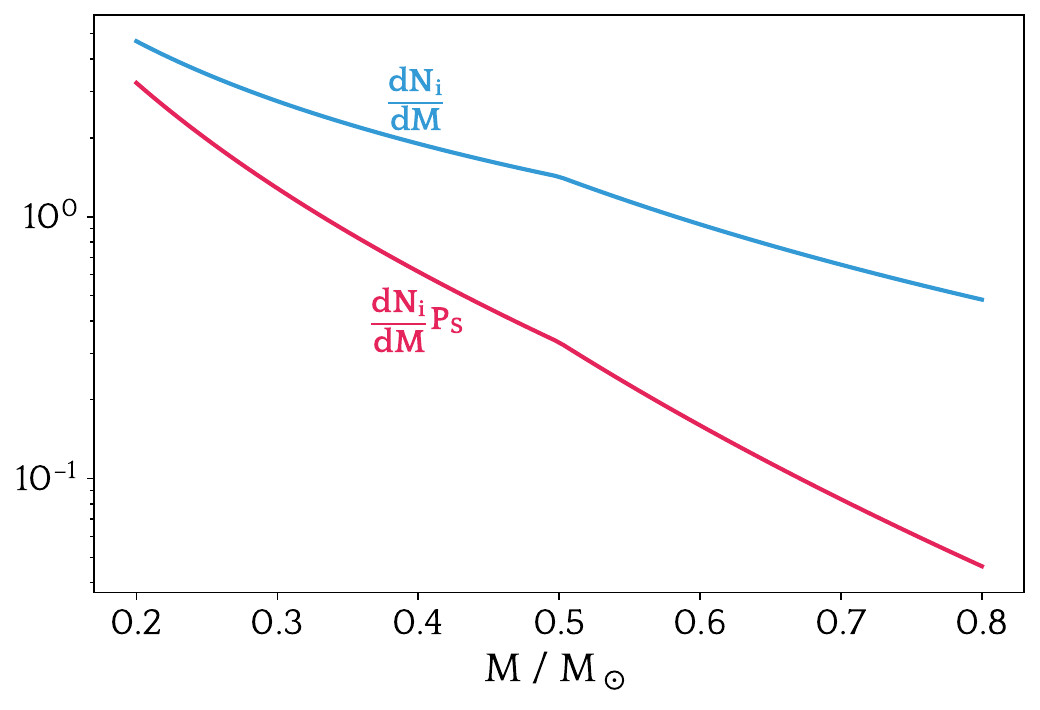}
    \tcblower
	\caption{In blue, the Kroupa IMF, showing the number of stars per mass interval. In red, the expected PDMF after PBHs have destroyed a fraction of the stars, predominantly the more massive ones. The $y$-axis scale is arbitrary.}
    \label{fig:IMFvsPDMF}
\end{framedfigureSide}
As one may observe, both low- and high-mass stars can be destroyed by PBHs. However, since PBHs preferentially destroy more massive stars, the PDMF becomes more bottom-heavy (i.e. more dominated by low-mass stars) than the IMF. We therefore expect UFDs with large merit factors to exhibit more bottom-heavy stellar mass functions than those with smaller merit factors. This is the observable we will test in the following sections.

\section{Hubble Space Telescope data analysis}
While we aim to probe PBHs through their effect on the stellar mass function of UFDs, it is not possible to directly measure the stellar masses in such systems. Instead, what is typically observed is the luminosity and color of stars, represented in the form of color–magnitude diagrams. In this section, we first introduce these diagrams, then describe our observational sample, explain how we generate mock CMDs to compare with the data, and finally present our Bayesian analysis method.

\subsection{Color-magnitude diagrams}
\label{sec:CMDs}
\subsubsection{Quick description}
\label{sec:quick_descri_CMDs}
Color–magnitude diagrams are the observational equivalent of Hertzsprung–Russell diagrams (HRDs). The latter are plots of luminosity (or absolute magnitude) versus color (or surface temperature) of stars at different epochs of their lifetime. An example is shown in Fig.~\ref{fig:HR_diag}.
\begin{framedfigureSide}
\includegraphics[width=\linewidth]{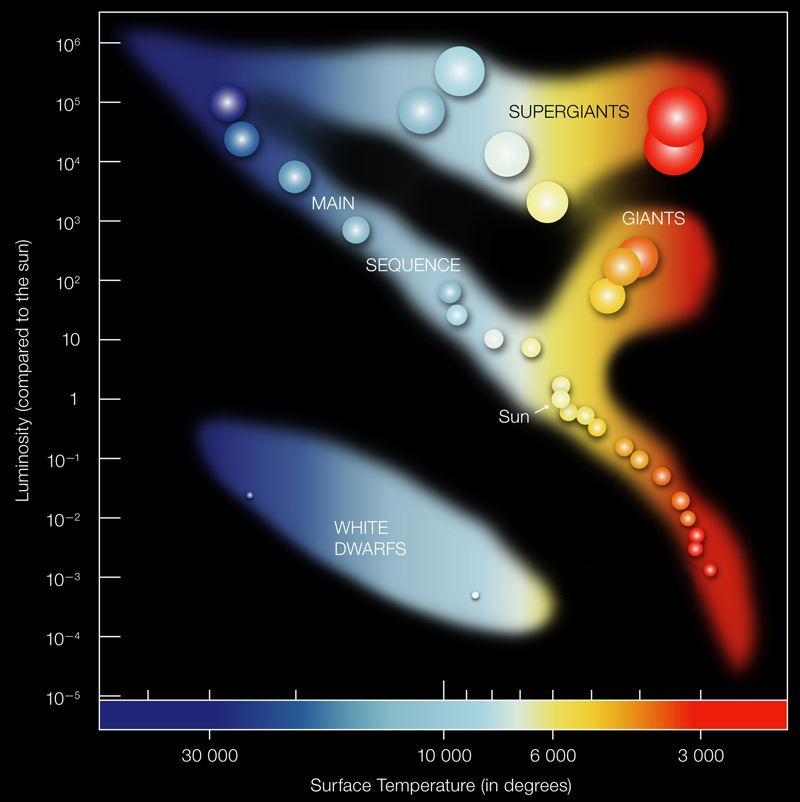}
\tcblower
\caption{An example Hertzsprung–Russell diagram illustrating how different stellar evolutionary phases appear in such a plot, taken from Ref.~\cite{chandra_HR}.}
\label{fig:HR_diag}
\end{framedfigureSide}

\noindent HRDs are fundamental tools in the study of stars, as they schematically represent their main evolutionary phases \cite{Pols}. The prominent diagonal band extending from the upper left to the lower right of Fig.~\ref{fig:HR_diag} is the main sequence. This phase corresponds to the longest-lived stage in a star’s lifetime, during which hydrogen is fused in its core (see Sec.~\ref{sec:nuclear}). After formation, stars rapidly settle onto this sequence, where their position is primarily determined by their mass and metallicity: more massive stars are hotter, bluer, and more luminous, while lower-mass stars are cooler, redder, and fainter.

Once core hydrogen is exhausted, stars evolve off the main sequence into the giant phases. During this stage, their radii and luminosities increase significantly, while their surface temperatures decrease. Eventually, if their initial mass is sufficiently low ($\lesssim 8\,M_\odot$), they shed their outer envelopes and end their evolution as white dwarfs, located in the lower-left region of the HRD. More massive stars, on the other hand, undergo core-collapse supernovae, leaving behind neutron stars or black holes.

When observing a stellar population, for instance in an ultra-faint dwarf galaxy, stellar luminosities are typically measured in different photometric passbands. The difference between magnitudes in bluer and redder bands defines the stellar color, allowing the population to be represented in the same observational plane as an HRD; this construction is referred to as a color–magnitude diagram. For a simple, isochronous population, stars are expected to populate the main sequence, with a higher number density toward the faint end than the bright end, while significantly fewer stars are found in giant phases, which are short-lived. White dwarfs are generally not observable in systems located at distances of several kiloparsecs due to their intrinsic faintness. 

An example CMD is shown in Fig.~\ref{fig:example_CMD}. This figure uses apparent magnitudes in the standard Hubble Space Telescope passbands F814W and F606W, centered roughly at $814$ nm (red - near infrared) and $606$ nm (green - yellow), respectively. The colors and sizes of the points are for schematic illustration only and are not to scale. The main sequence is clearly visible as the region of highest stellar density, forming a diagonal band across the diagram. At its upper end, the turn-off is apparent, corresponding to stars that have entered, or are about to enter, the giant phase. Outlying stars are most likely due to foreground contamination.
\begin{framedfigureSide}
	\includegraphics[width=\linewidth]{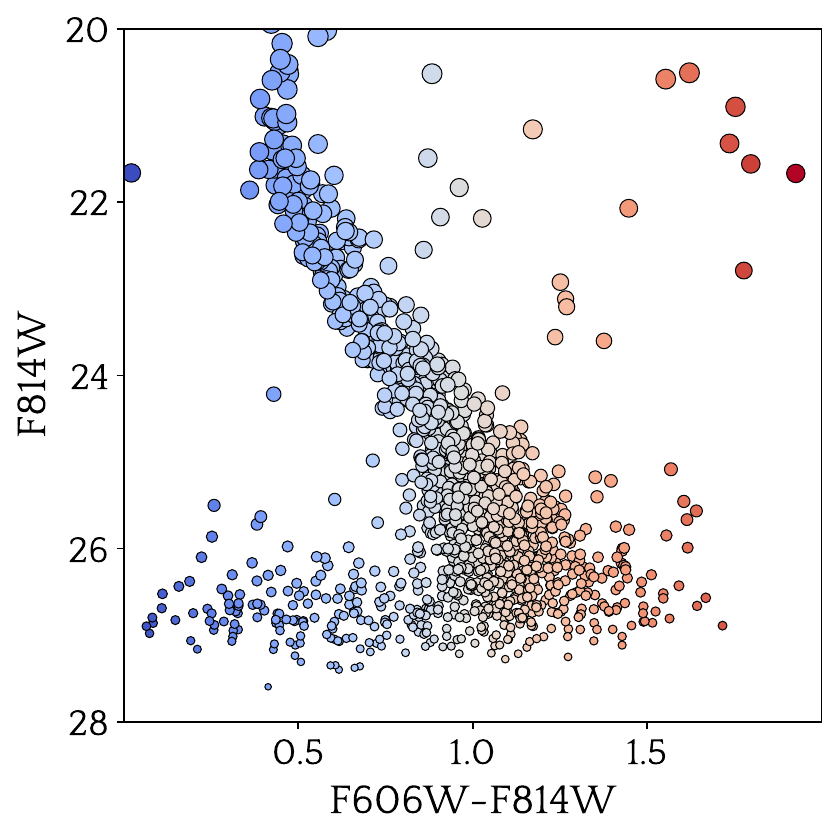}
    \tcblower
	\caption{An example color–magnitude diagram from observations of the ultra-faint dwarf galaxy Reticulum II (see Sec.~\ref{sec:three_gal}). The magnitudes are measured in the standard HST passbands F814W and F606W. Each point represents a star; their colors and sizes are for schematic illustration only and are not to scale.}
    \label{fig:example_CMD}
\end{framedfigureSide}

\noindent By comparing observed CMDs with theoretical stellar evolution models, one can infer key properties of a system, such as its age (see e.g. \cite{Jang_2014}). This comparison, however, requires careful treatment of several observational effects. The apparent magnitudes must first be corrected for the distance to the system. In addition, interstellar reddening alters the observed light, as dust along the line-of-sight absorbs part of the emission and re-emits it at longer wavelengths. Photometric uncertainties must also be taken into account; these are intrinsic to the observations and generally increase for fainter sources. Finally, near the detection limit of the instrument, incompleteness becomes significant: some stars may be missed and therefore absent from the CMD. Properly accounting for these effects is essential for a meaningful comparison between observations and models.

\subsubsection{Converting stellar masses into a CMD}
Because it is not possible to directly measure the mass of individual stars, yet the presence of PBHs is expected to affect the stellar mass function, we must translate a given stellar mass function into a predicted color–magnitude diagram. Comparing such predicted CMD (including the effect of stellar disruption by PBHs) with observed CMDs can then be used to constrain this DM candidate.

As predicted by stellar evolution models, a star’s luminosity and color depend not only on its mass, but also on its age and metallicity. A large number of stellar evolution simulations exist (see e.g. \cite{parsec,mist}), from which tabulated evolutionary tracks in the Hertzsprung–Russell diagram have been constructed for given values of the above parameters. In particular, we will use the Dartmouth Stellar Evolution Database \cite{Dotter_2008} isochrone models, which provide stellar magnitudes and colors at a given stellar age in various standard photometric passbands, including those used by the Hubble Space Telescope, as a function of mass and metallicity.

There is, however, another important effect that must be taken into account when converting a distribution of stellar masses into a CMD: unresolved binaries. Indeed, at the distance of UFDs, a significant fraction of binary systems cannot be resolved into individual components. As a result, their combined light is detected as a single source, corresponding to a single point in the CMD. Once this effect is included, the Dartmouth models will allow us to map stellar masses onto observable positions in the CMD. This in turn will enable forward modeling of the expected stellar populations in UFDs, both in the presence and absence of asteroid-mass PBHs.

\subsection{Reticulum II, Segue 1 and Triangulum II}
\label{sec:three_gal}
\subsubsection{Dynamical properties}

To test the effect of PBHs on the stellar mass function, we focus on three ultra-faint dwarf galaxies: Reticulum II, Segue 1, and Triangulum II. We adopt measurements of their projected half-light radii and line-of-sight velocity dispersions which result from different photometric and spectroscopic studies \cite{Munoz,Simon_2015,Simon_2011,Kirby}. Following the method described in Sec.~\ref{sec:ufd_mass}, we then infer the dark matter density in these systems from these quantities. Finally, we use Eq.~\eqref{eq:merit_factor} to compute the merit factors of these galaxies, which quantify the expected strength of the PBH effect in each case. The results are presented in Table~\ref{tab:data1}.

\begin{table}
\renewcommand{\arraystretch}{1.5}
\centering
\begin{tabular}{|c|c|c||c|c|}
\hline
 & $R_h$ [pc] & $\sigma_\text{los}$ [km/s] & $\rho_\text{DM}$ [$\text{GeV/cm}^3$] & $\bm{\eta}$ \\ \hline
Reticulum II & $51$ & $3.3$ & $15$ & $\bm{0.097}$ \\ \hline
Segue 1 & $24$ & $3.7$ & $85$ & $\bm{0.39}$ \\ \hline
Triangulum II & $16$ & $<3.4$ & $161$ & $\bm{0.95}$ \\ \hline
Refs. & \cite{Munoz} & \cite{Simon_2015,Simon_2011,Kirby} & / & / \\ \hline
\end{tabular}
\bigskip
\caption{\label{tab:data1}
The dynamical properties of dwarf galaxies used in our analysis. Left of the double line are observed quantities, while those on the right are inferred from these observations. Where only an upper limit on the LoS velocity dispersion is available, we conservatively use this limit as a value of $\sigma_\text{los}$.}
\end{table}

Using the derived merit factors, we show in Fig.~\ref{fig:surviprob_three_gal} the surival probability $P_S$ of stars in these systems, assuming $f_\text{PBH}=1$ (see Eq.~\eqref{eq:surviprob}).
\begin{framedfigureSide}
	\includegraphics[width=\linewidth]{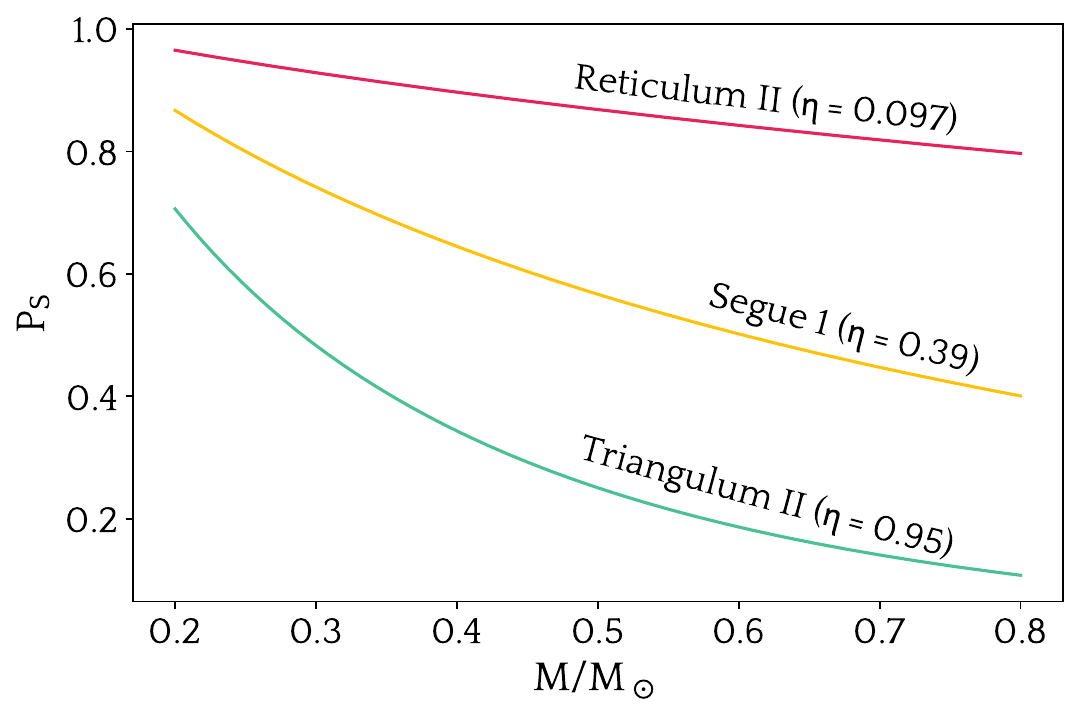}
    \tcblower
	\caption{Surival probability $P_S$ of stars against destruction by PBHs in Reticulum II, Segue 1 and Triangulum II, assuming $f_\text{PBH}=1$.}
    \label{fig:surviprob_three_gal}
\end{framedfigureSide}

Triangulum II is one of the densest UFDs, with one of the highest merit factors, and consequently the strongest expected effect of PBHs. Segue 1 is also relatively dense, and we therefore expect a milder effect in this system. Finally, in Reticulum II, the effect of PBHs is expected to be negligible. There exist many other Milky Way satellites. Among the confirmed UFDs, we identify three additional galaxies with merit factors above $0.35$: Tucana II, Draco II, and Grus I (see \cite{UFD}). There are also candidate systems that may be extremely dense, potentially exhibiting even larger merit factors than Triangulum II. However, these objects have not yet been firmly established as UFDs, and some may instead be stellar clusters with little DM content (see e.g. the ambiguous system DELVE 1 \cite{Mau_2020,Simon_2024}).

It is important to note, that due to their small sizes and the limited sensitivity of current spectroscopic observations, velocity dispersions in these systems are often inferred from only a small number of stars. In Reticulum II, 25 stars were used for this purpose; 71 in Segue 1; and only 13 in Triangulum II. Consequently, only an upper limit on the velocity dispersion could be established for the latter. Since the merit factor increases as the velocity dispersion decreases, we adopted this upper limit as a conservative estimate of $\sigma$.

\subsubsection{Photometric HST observations}
\begin{table}
\renewcommand{\arraystretch}{1.5}
\centering
\begin{tabular}{|c|c|c|c|c|c|c|}
\hline
 & $M_V$ & Distance [kpc] & $A_V$ & F814W$_\text{min}$ & F814W$_\text{max}$ & F606W$_\text{max}$ \\ \hline
Reticulum II & $-4.0$ & $31.6$ & $0.05$ & $21.00$ & $27.06$ & $28.02$ \\ \hline
Segue 1 & $-1.3$ & $22.9$ & $0.08$ & $20.50$ & $26.96$ & $27.80$ \\ \hline
Triangulum II & $-1.6$ & $28.4$ & $0.22$ & $20.90$ & $26.88$ & $27.70$ \\ \hline
Refs. & \cite{Munoz} & \cite{Mutlu_2018,Mcconachie_2012,Carlin_2017} & \cite{Schlafly_2011,Sacchi_2021} & \multicolumn{3}{c|}{\cite{Richstein_2024}} \\ \hline
\end{tabular}

\bigskip
\caption{\label{tab:data2}
The photometric properties of ultra-faint dwarf galaxies used in our analysis.}
\end{table}
We use photometric observations of the central regions of the UFD galaxies Reticulum II, Segue 1, and Triangulum II from the HST-ACS Treasury Program GO-14734 (PI: N. Kallivayalil) \cite{HST_GO14734}. Here, we summarize some relevant aspects of the data processing. However, a detailed description of this procedure is beyond the scope of this thesis; it is equivalent to that described in Refs.~\cite{Richstein_2024,Filion_2024}, to which the interested reader is referred.

The imaging data for each galaxy were taken in the F814W and F606W filters (i.e. passbands) of the ACS instrument with the Wide Field Channel. The exposures were then processed to only retain the starlike sources, removing most of the other light sources, which can be attributed to contaminants such as background galaxies or cosmic rays. Note that these remaining sources may be not only single stars, but also unresolved binary systems. Among the remaining sources in the field, it is important to identify the stars which are members of the targeted galaxy. To do this, we relied on the use of the Dartmouth Stellar Evolution Database \cite{Dotter_2008}, which provides isochrone models for the position of stars of various masses on the color-magnitude diagram for a given age and metallicity.

We generated a solar-scaled isochrone, i.e. with solar ratios of all chemical elements other than iron, for a $13$ Gyr old stellar population with a metallicity of $[\text{Fe}/\text{H}]=-2.5$, the lowest metallicity available in the Dartmouth Database and the closest to the mean metallicities measured in these galaxies (see Table \ref{tab:data3}). We then converted this isochrone, originally in absolute magnitude, to apparent magnitude by correcting for the distance and reddening based on the data compiled in Table \ref{tab:data2}. For the latter, we used the Spanish Virtual Observatory (SVO) filter-profile service \cite{Rodrigo2012SVO} to convert the V-band extinction values $A_V$ into extinction values for the F814W and F606W filters. The shifted isochrone is depicted in yellow on the CMDs in Fig.~\ref{fig:CMDs_threegal}.

Real sources deviate from this theoretical model due to various effects and are consequently spread around the isochrone curve. Following \cite{Filion_2024}, we therefore considered as likely member stars those sources that are bluer than the isochrone by less than 0.3 mag in color (i.e. on the left side
of the isochrone) or redder by less than 0.4 mag (i.e. on the right
side of the isochrone). The larger value on the red side was chosen to account for unresolved binary stars, which generate points
that are redder than single stars with the same total luminosity.

Furthermore, the effect of data completeness had to be accounted for. Artificial star tests were performed in Ref.~\cite{Richstein_2024} to estimate the $50\%$ completeness limits of the UFD observations used in this work. To minimize uncertainties in star counts, we restricted the likely member sources to those with magnitudes below (i.e. brighter than) these limits, denoted by $\text{F814W}_\text{max}$ and $\text{F606W}_\text{max}$. Additionally, we restricted the likely
members sample to stars that are expected to still be on the main
sequence, according to the Dartmouth model, which corresponds
to selecting stars with magnitudes above $\text{F814W}_\text{min}$. The values
of these limits can be found in Table \ref{tab:data2}.

We obtained samples containing 1108, 559, and 608 likely
member sources for Reticulum II, Segue 1, and Triangulum II,
respectively. We display in Fig.~\ref{fig:CMDs_threegal} the CMDs of
all the star-like sources of these three galaxies, alongside the theoretical
isochrone model that is used to identify the likely members stars
that lie within the colored regions on the plots. The resulting
catalogs of likely members are used in the following section
to study the stellar mass function and the possible presence of
asteroid-mass PBHs in these galaxies.

\begin{framedfigure}
    \centering

    \begin{minipage}{0.48\linewidth}
        \centering
        \includegraphics[width=\linewidth]{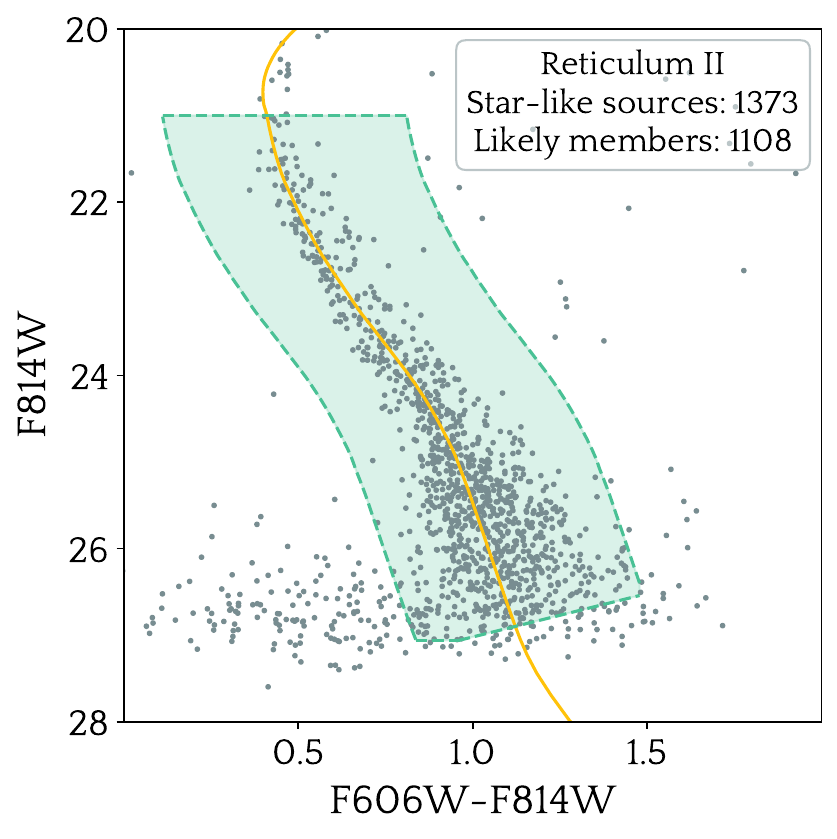}
    \end{minipage}
    \hfill
    \begin{minipage}{0.48\linewidth}
        \centering
        \includegraphics[width=\linewidth]{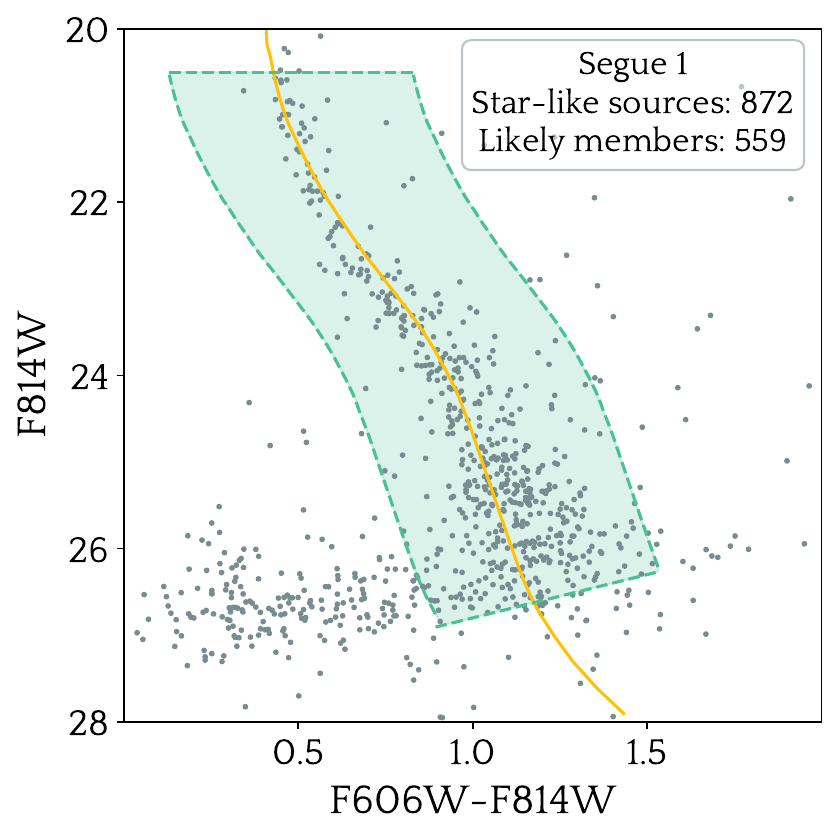}
    \end{minipage}

    \vspace{0.5cm}

    \begin{minipage}{0.48\linewidth}
        \centering
        \includegraphics[width=\linewidth]{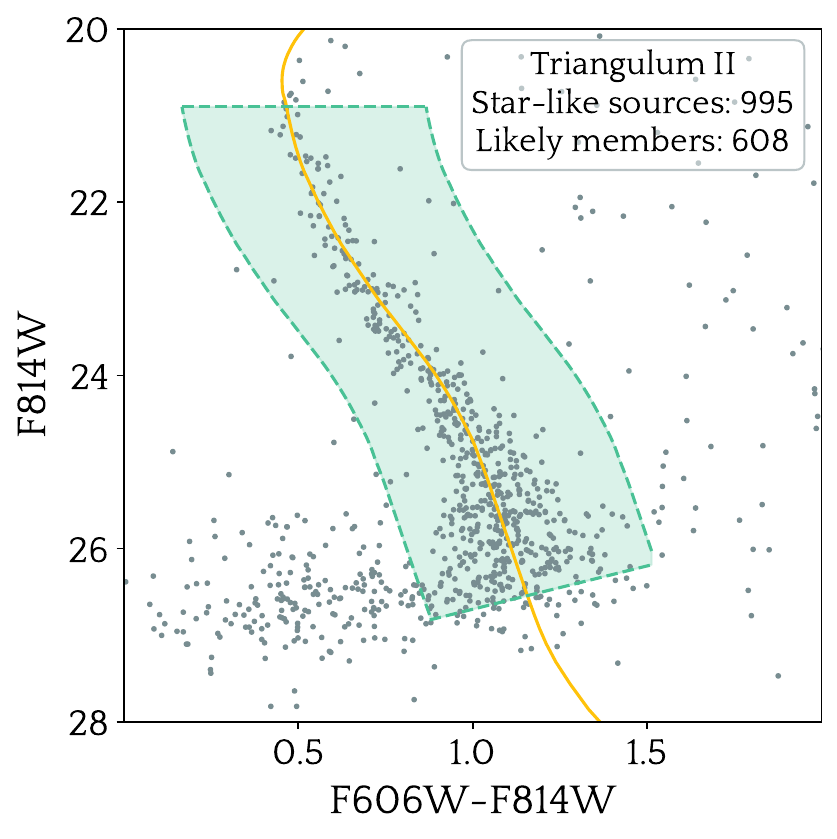}
    \end{minipage}

    \caption{Observed color–magnitude diagrams of the three UFDs Reticulum II, Segue 1, and Triangulum II. The isochrone theoretical curve used for data selection is shown as a yellow line. Likely member stars of these UFDs are enclosed within the green region.}
    \label{fig:CMDs_threegal}
\end{framedfigure}

\subsection{Generating mock CMDs}
\label{sec:synthetic_pop}
\begin{table}
\renewcommand{\arraystretch}{1.5}
\centering
\begin{tabular}{|c|c|c|c|c|c|}
\hline
[Fe/H] & Mean & Standard deviation & Minimum & Maximum & Refs. \\ \hline
Reticulum II & $-2.69$ & $0.35$ & $-3.50$ & $-2.00$ & \cite{Simon_2015} \\ \hline
Segue 1 & $-2.68$ & $0.90$ & $-3.50$ & $-1.40$ & \cite{Frebel_2014} \\ \hline
Triangulum II & $-3.08$ & $0.27$ & $-3.50$ & $-2.50$ & \cite{Buttry_2022} \\ \hline
\end{tabular}

\bigskip
\caption{\label{tab:data3}
The metallicity properties of dwarf galaxies used in our analysis.}
\end{table}

The observational data takes the form of color-magnitude diagrams, with each source (which can be either a single star or an unresolved binary system) providing a magnitude value in both the F606W and F814W passbands. However, the model present-day mass function from Sec. \ref{sec:IMF_and_PBHs} describes the distribution of stars as a function of their masses, not their magnitudes. Unfortunately, it is impossible to accurately recover stellar masses from the observed magnitudes, as one would need to know the metallicity of each individual star, identify which sources are in fact unresolved binaries, and know what is the photometric error associated with each measured magnitude. Instead, we use the ``forward modeling'' strategy, as described in \cite{Filion_2022}, which allows us to compare the real observed magnitude values with synthetic ones constructed from a model IMF.

To produce these mock observations, we first randomly generate masses according to the present-day mass function as given in Eq.~\eqref{eq:IMF_with_PBHs}. Note that this mass function takes into account the effect of PBHs, and depends on 3 parameters -- the two IMF parameters represented by $\theta$, and the PBH fraction $f_\text{PBH}$. A fourth parameter, the binary fraction\footnote{In this thesis, the binary fraction $f_b$ is defined as the ratio of the number of actual stars which are members of binary systems to the total number of stars. However, another convention has sometimes been used in previous IMF analyses (see e.g. \cite{Geha_2013}), with the binary fraction $f_g$ being defined as the fraction of sources in the sky that are, in fact, binaries and not single stars. This definition can be recovered using $f_g=f_b/(2-f_b)$.} $f_b$, is also specified and used to randomly pair some of these masses together, to account for unresolved binaries. We then draw a metallicity for each star from a truncated Gaussian distribution with mean, dispersion, and truncation points specified by the values in Table \ref{tab:data3}. We make sure that both stars in a given binary system are assigned the same metallicity. 

Using isochrone curves from the Dartmouth Stellar Evolution Database \cite{Dotter_2008}, each mass and metallicity combination is converted into absolute F814W and F606W magnitudes by interpolating the solar-scaled $13$~Gyr old isochrones. Note that for stars that were attributed a metallicity $\text{[Fe/H]}<-2.5$, we use the isochrone with the lowest available metallicity, i.e. $\text{[Fe/H]}=-2.5$. The total magnitude of a binary is obtained by summing the luminosities of both stars. Based on the distance and reddening measurements in Table \ref{tab:data2}, we then convert the absolute magnitudes into apparent magnitudes. We model the uncertainties on these parameters by adding a random Gaussian error, identical for all stars of a given population realization, with a width of $20\%$ on $A_V$ and $1$ kpc on the distance before converting the magnitudes. We also model the effects of photometric errors by generating a Gaussian noise for each source. The mean of this Gaussian noise is $0$, and its dispersion is obtained by fitting the magnitude-dependent errors measured in both bands for the real data. Finally, to model the incompleteness of the real data, we apply rejection sampling to remove some stars using the completeness values ($\text{F814W}_\text{max}$ and $\text{F606W}_\text{max}$) from Table \ref{tab:data2} and following the functional form described in Appendix C2 of \cite{El-Badry_2017}. We also apply the same magnitude cuts as those used for the real data.

While stars were initially generated with masses in the range $[0.1,1]\,M_\odot$, the application of magnitude cuts restricts the low-mass end to approximately the completeness limit and the high-mass end to $\lesssim 0.8\,M_\odot$. However, low-mass stars ($\lesssim0.15\,M_\odot$) could still avoid the magnitude cuts and remain in the sample, provided they are members of binary systems. The survival probability in Eq.~\eqref{eq:surviprob}, obtained from a fit for stars with masses in the range $[0.2, 0.8]\,M_\odot$, is therefore extrapolated down to masses between $0.1$ and $0.2\,M_\odot$. It is also worth noting that the input binary fraction $f_b$ may differ slightly from the final fraction observed in the mock dataset, as single and binary stars do not share the same magnitude distribution and thus have different probabilities of being excluded by the magnitude cuts.

Thus, the generated synthetic stellar populations depend on four parameters: the two IMF parameters $\theta$, the binary fraction $f_b$ and the fraction of PBHs $f_\text{PBH}$. We make sure that the mock datasets contain the same number of sources than the real observations which they are supposed to mimic. One can then create CMDs, similar to the ones in Fig.~\ref{fig:CMDs_threegal}, but for the mock datasets. Two examples are displayed on Fig.~\ref{fig:CMD_mockdata}.

\begin{framedfigure}
\includegraphics[width=\linewidth]{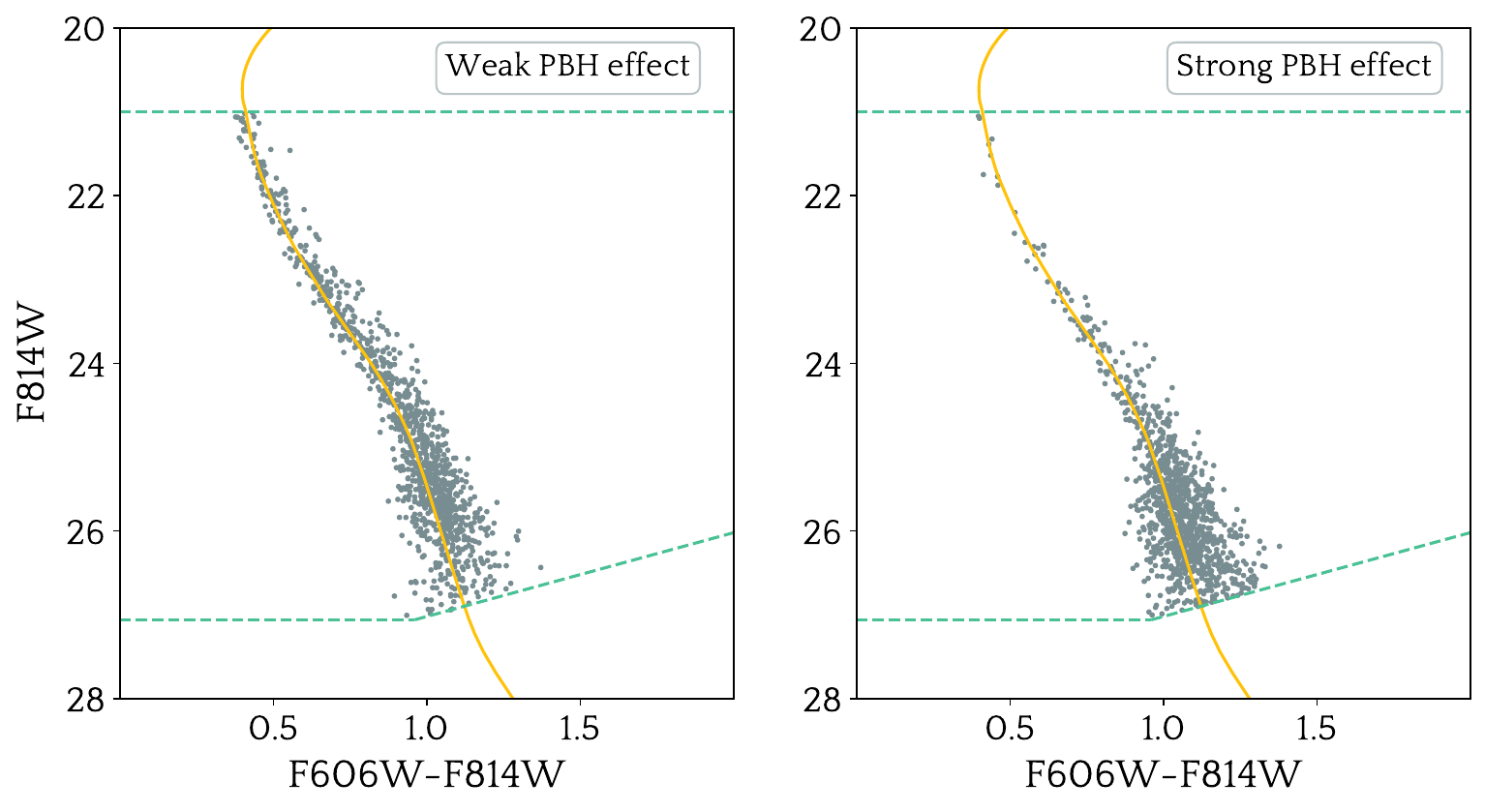}
\caption{\label{fig:CMD_mockdata} Color-magnitude diagrams of two mock datasets. The solid lines represents the Dartmouth isochrone for a population of $13$~Gyr old stars with metallicity $\text{[Fe/H]}=-2.5$, corrected for distance and extinction. The points correspond to the generated star-like sources. The left panel displays a mock population in which no PBH effect is included, while the right panel shows a population with the same total number of stars but in which the PBH effect is very strong; consequently, it exhibits a higher ratio of low- to high-mass stars.}
\end{framedfigure}

\subsection{Approximate Bayesian Computation}
\label{sec:bayesian_analysis}
To compare the real CMD of a given galaxy (Fig.~\ref{fig:CMDs_threegal}) with the synthetic CMDs like the ones shown in Fig.~\ref{fig:CMD_mockdata}, we divide the unbinned CMDs into square bins of the size $0.2$ mag. Both the observed and synthetic datasets are then represented as a list of $\mathcal{O}(100)$ values of (normalized) source counts within bins. We choose the Jensen-Shannon distance \cite{Lin_1991, Endres_2003} between the mock and real lists as our distance metric. It was checked in \cite{Filion_2022} and \cite{Filion_2024} that the usage of other bin sizes or distance metric\footnote{For example, an alternative distance metric is the sum of the absolute, bin-by-bin differences between the binned CMDs.} had no major impact on the results. 

With this setup we obtain, for each realization of the mock dataset with given input parameters $\{\theta,f_b,f_\text{PBH}\}$, a number -- the Jensen-Shannon distance -- indicating how close this mock dataset is to the real data. Because of the many random variables involved in the generation of mock datasets, this number fluctuates even at fixed model parameters. This same randomness, coupled with the non-trivial relation between the stellar mass/metallicity and the magnitude, makes the task of defining a likelihood function for the model populations in magnitude space difficult. We thus perform a likelihood-free Approximate Bayesian Computation (ABC), which aims to find the model parameters that minimize the average distance between a large sample of mock datasets and the real data.

To this end, we use the \texttt{Python} package pyABC \cite{schaelte2022pyabc} to perform an Approximate Bayesian Computation using a Sequential Monte Carlo scheme (ABCSMC). The workflow is the following. We choose a prior for each parameter (see Secs.~\ref{sec:ret2} and \ref{sec:seg1_and_tr2}) and sample from these priors, generating  $\mathcal{N}=1000$ parameter values and corresponding mock CMDs as described in Sec.~\ref{sec:synthetic_pop}. For each of them we calculate the associated Jensen-Shannon distance to the real data, thus getting an ensemble of $\mathcal{N}$ ``particles'' where each particle represents a point in the parameter space and its associated distance to the data. The 90\% quantile of smallest distances defines the acceptance threshold; 
particles above the threshold (10\% of the original number) are discarded. The remaining set is used to generate a new ensemble of $\mathcal{N}$ particles via importance sampling method, from which point the next iteration starts. We assume that the algorithm has reached convergence once three subsequent iterations have threshold values differing by less than $0.5\%$. We then run five additional steps, followed by one final step with an ensemble of $10\times\mathcal{N}$ particles, whose distribution in the parameter space is the posterior distribution we are looking for. In the analysis of Triangulum II (see Sec.~\ref{sec:seg1_and_tr2}), we instead used $250\times\mathcal{N}$ particles in the final step.

As a side note, to ensure that the algorithm works properly, we generated several synthetic CMDs and treated them as real data, aiming to recover the input parameters using the ABCSMC scheme. We tested populations ranging from 500 to 3000 stars, with various binary fractions, both the BPL and LN stellar mass function forms, and scenarios with and without the PBH effect. In all the tests the parameters $\{\theta,f_b,f_\text{PBH}\}$ used to generate the synthetic data were consistently recovered within their statistical uncertainties.

\section{Constraints on primordial black holes}
\subsection{Reticulum II: the control galaxy}
\label{sec:ret2}
We first turn to Reticulum II, a galaxy with low merit factor for which the effect of PBHs is expected to be negligible (see Fig.~\ref{fig:surviprob_three_gal}). Therefore, the present-day stellar mass function of this galaxy should be approximately equal to its initial mass function. We performed the ABCSMC analysis described in Sec.~\ref{sec:bayesian_analysis} for the two IMF parameters, the binary fraction, and the PBH fraction, with uniform priors $\alpha_{1,2}\in[-4.5,-0.05]$, $M_c\in[0.05,1]$, $\sigma_\text{LN}\in[0.25,1]$, $f_b\in[0,1]$ and $f_\text{PBH}\in[0,3]$. These ranges cover a broad spectrum around the typical values of these parameters reported in previous studies \cite{Geha_2013,Gennaro_2018a,Gennaro_2018b,Filion_2022,Filion_2024}.

The posterior distributions of the model parameters for both the BPL and the LN mass functions are shown in Fig.~\ref{fig:ret2}. The posterior distribution of $f_\text{PBH}$ is found to be roughly uniform across its allowed range and is therefore not constraining. This is the expected behavior for this parameter since it does not influence the model due to the low merit factor of Reticulum II. We also verified that performing the ABCSMC analysis with fixed $f_\text{PBH}=0$ yielded the same posterior distributions for the other parameters (see Appendix \ref{app:extra_plots}, Fig.~\ref{fig:ret2_noPBH}), thus confirming that the PBH impact on Reticulum II is negligible.

\begin{framedfigure}
\includegraphics[width=0.5\columnwidth]{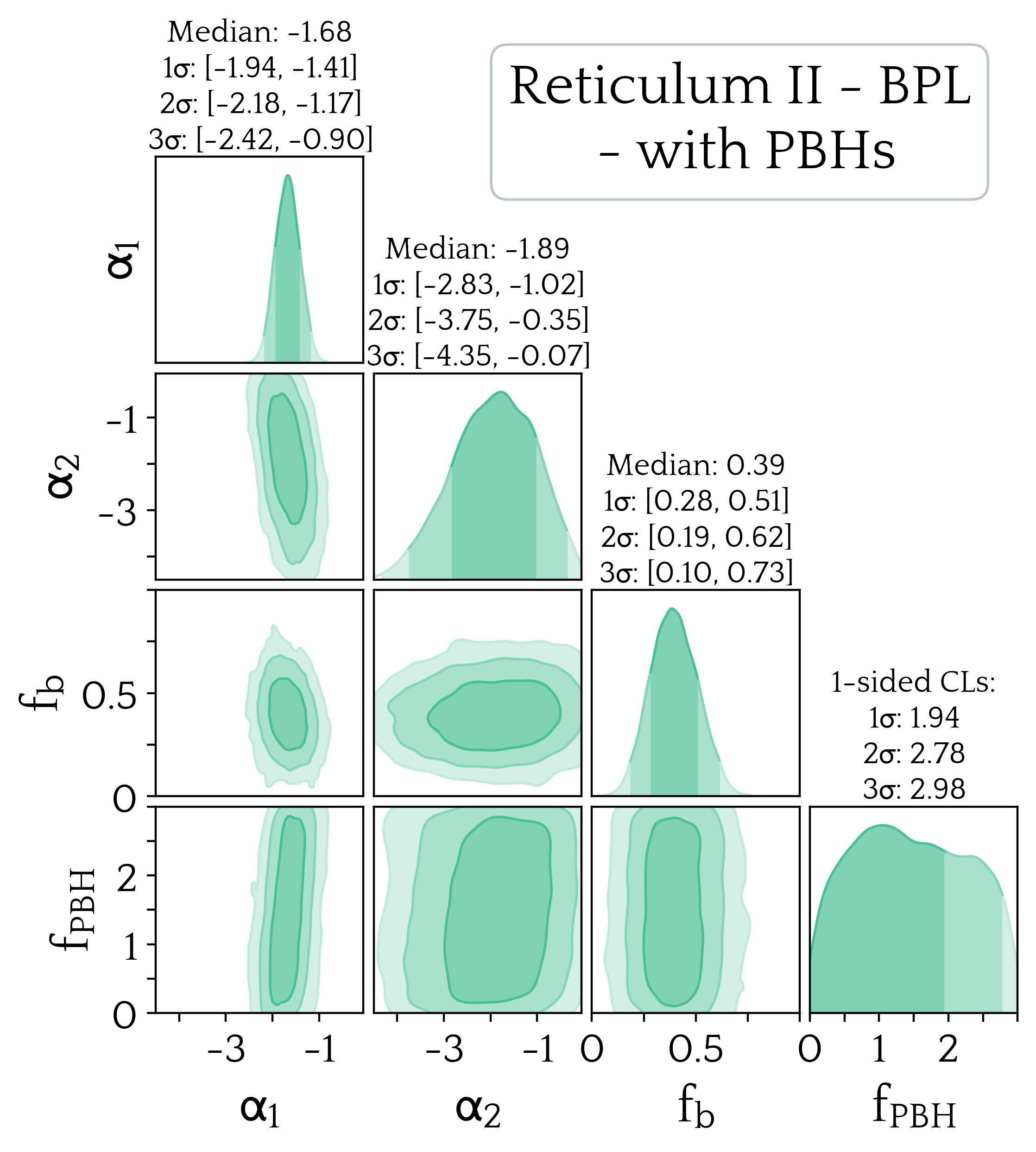}
\includegraphics[width=0.5\columnwidth]{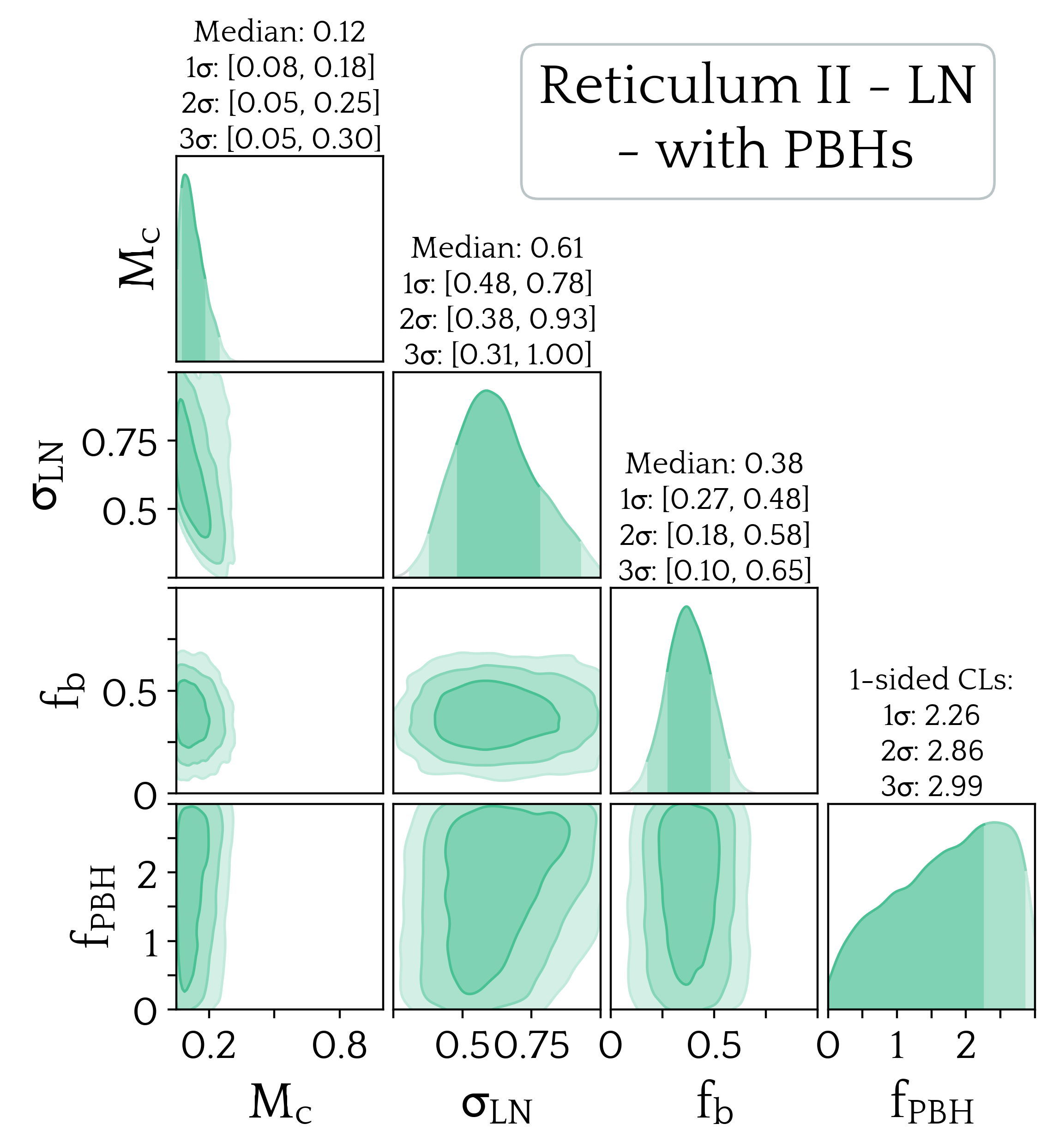}
\caption{\label{fig:ret2} Corner plots for the galaxy Reticulum II for two different initial mass functions: the broken power-law (left panel) and log-normal (right panel) distributions. The confidence intervals are centered on the median for all parameters except $f_\text{PBH}$, for which they are one-sided. Shaded regions correspond to $1\sigma$, $2\sigma$, and $3\sigma$ credible intervals, from darker to lighter shades. The results are independent of $f_\text{PBH}$ because of the low merit factor of Reticulum II.}
\end{framedfigure}

These results are consistent within $1\sigma$ with those obtained by \cite{Filion_2024}, with slightly tighter posteriors. One can see from these plots that the most constrained parameters are the low-mass slope $\alpha_1$ for the BPL and the characteristic mass $M_c$ for the LN initial mass function. This can be attributed to the fact that most stars in the samples have low masses, providing more data points to constrain these parameters, which are predominantly influenced by the low-mass data. 

Another notable observation is the near absence of correlation between the IMF parameters and the binary fraction. While the IMF parameters primarily determine the distribution of points in luminosity (i.e. along the vertical axis of the CMD), the binary fraction mainly influences how spread the data points are in color (i.e. along the horizontal axis of the CMD). Indeed, unresolved binaries are brighter than single stars of the same color; for example, a binary composed of two identical stars is $\sim 0.75$ mag brighter than either component alone (see Eq.~\eqref{eq:magnitude_def}). Because the main sequence is not vertical in the CMD (brighter stars are generally bluer), unresolved binaries therefore appear redder than single stars with the same total luminosity. Increasing the binary fraction is thus an efficient way to broaden the stellar distribution in colors.

Finally, note that modifying the isochrone model, the extinction, or the distance of the galaxy mainly results in theoretical curves that are shifted along the horizontal axis relative to those used here. We thus expect that among model parameters the binary fraction is most sensitive to the stellar population modeling. The other parameters should be fairly robust against systematic errors arising from the choice of isochrone. This concerns equally the PBH fraction whose main effect on the CMD is also along the vertical axis.

\subsection{Segue 1 and Triangulum II: the test galaxies}
\label{sec:seg1_and_tr2}
In the analysis of Reticulum II above, we used broad uniform priors for all parameters. However, there is, in general, no compelling reason to favor a flat prior over another function. Previous mass function analyses have explored other possibilities, such as logarithmic priors \cite{Gennaro_2018a}.  

For the particular question we address in this thesis, there is a well-motivated choice of prior. The three galaxies in our sample share several key properties: they have comparable ages, metallicities, and velocity dispersions, differing primarily in their inferred dark matter densities (see Tables~\ref{tab:data1} and \ref{tab:data3}). Although Reticulum II differs from the other two UFDs in that it hosts multiple r-process-enriched stars \cite{Ji_2016} and is likely a satellite of the Large Magellanic Cloud \cite{Patel_2020} rather than the Milky Way, all three galaxies exhibit similar star formation histories \cite{Sacchi_2021,Simon_2023}. There is thus no reason to expect substantial variations in the mass function among these three systems. This assumption can be tested by applying the analysis of Sec.~\ref{sec:ret2}, with uniform priors and with $f_\text{PBH}=0$, to the other two galaxies. The results are presented in Appendix, see Fig.~\ref{fig:tr2+sg1_BPL+LN_noPBH}. We found that, in the absence of PBHs, the inferred values of the IMF parameters are consistent within their statistical uncertainties among the three galaxies.

In contrast to other parameters, the merit factors (and, consequently, the expected effect of PBHs) in these galaxies differ significantly, being negligible in Reticulum II and substantial in Segue 1 and Triangulum II (see Table~\ref{tab:data1}). If PBH effects were sizeable, it would be difficult to explain the good agreement observed in the inferred IMF parameters among these three galaxies. Hence, the possibility to derive constraints on the PBH fraction $f_\text{PBH}$. 
This suggests the following ``control sample'' strategy: one may use the posterior distributions of the IMF parameters and binary fraction inferred from Reticulum II as priors when analysing Segue 1 and Triangulum II. 

Using these ``control sample'' priors for the three first parameters and uniform $f_\text{PBH}\in[0,3]$ -- which allows PBHs to make up to $300\%$ of the dark matter to conservatively avoid boundary effects on the tail of the posterior distribution -- we performed the ABCSMC analysis from Sec. \ref{sec:bayesian_analysis} for both Segue 1 and Triangulum II, and both parametrizations of the IMFs. The resulting posterior distributions are displayed in Fig.~\ref{fig:full_pdfs}. 

\begin{framedfigure}
    \centering

    \begin{subfigure}{0.48\linewidth}
        \centering
        \includegraphics[width=\linewidth]{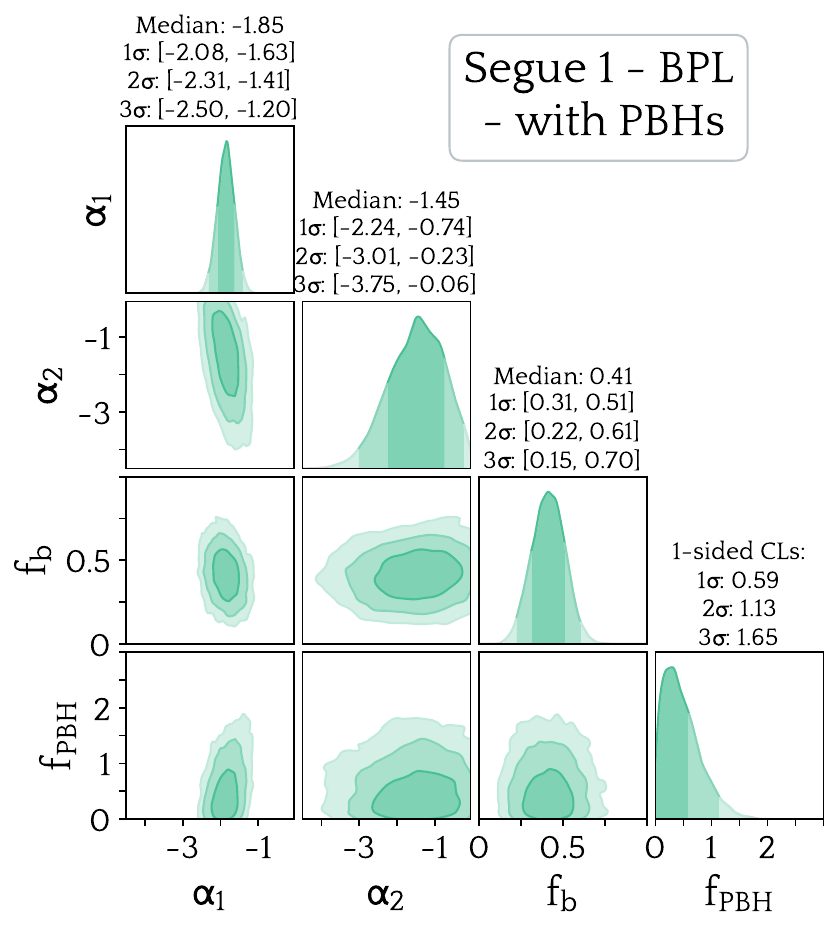}
    \end{subfigure}
    \hfill
    \begin{subfigure}{0.48\linewidth}
        \centering
        \includegraphics[width=\linewidth]{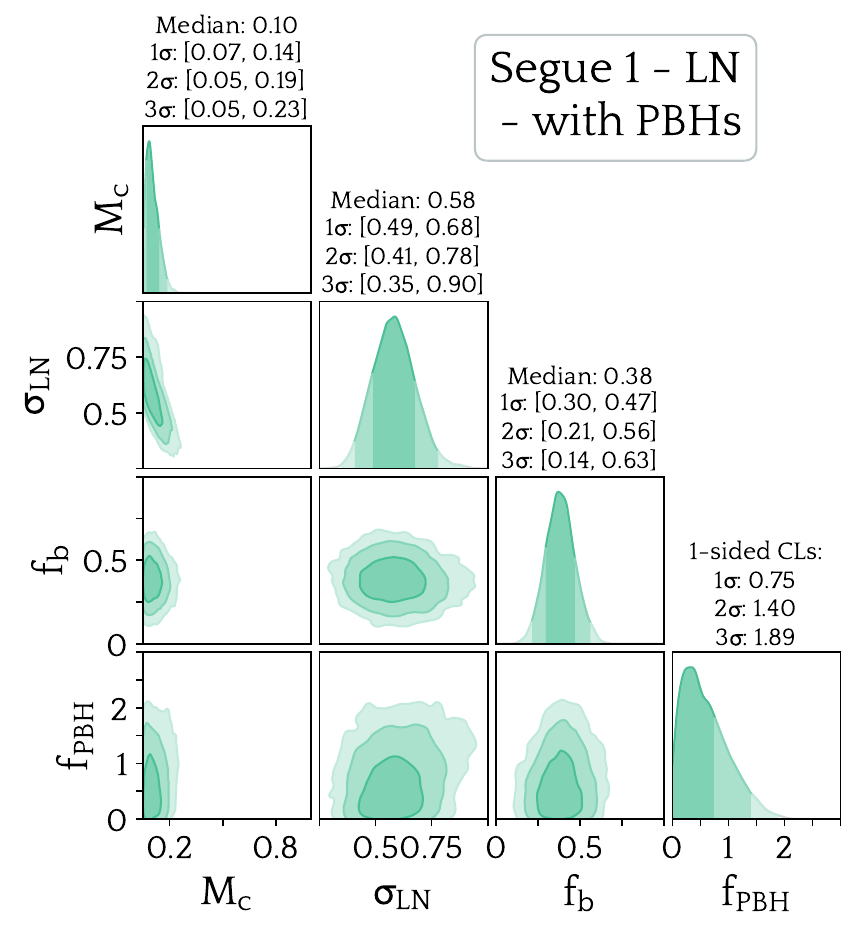}
    \end{subfigure}

    \vspace{0.5cm}

    \begin{subfigure}{0.48\linewidth}
        \centering
        \includegraphics[width=\linewidth]{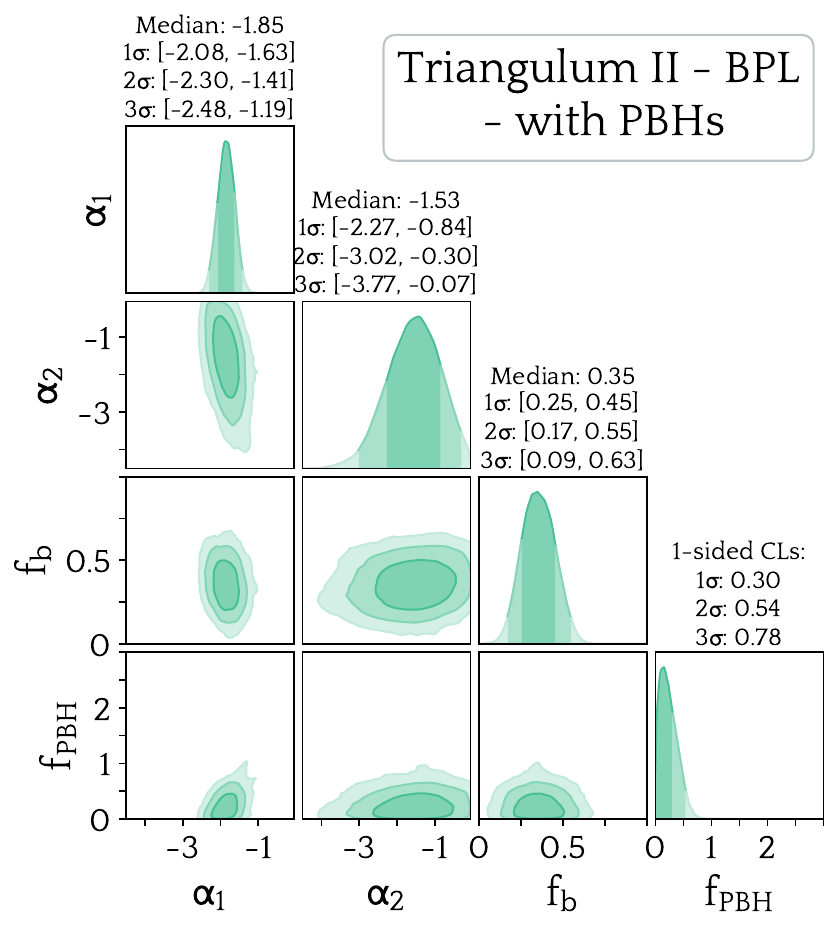}
    \end{subfigure}
    \hfill
    \begin{subfigure}{0.48\linewidth}
        \centering
        \includegraphics[width=\linewidth]{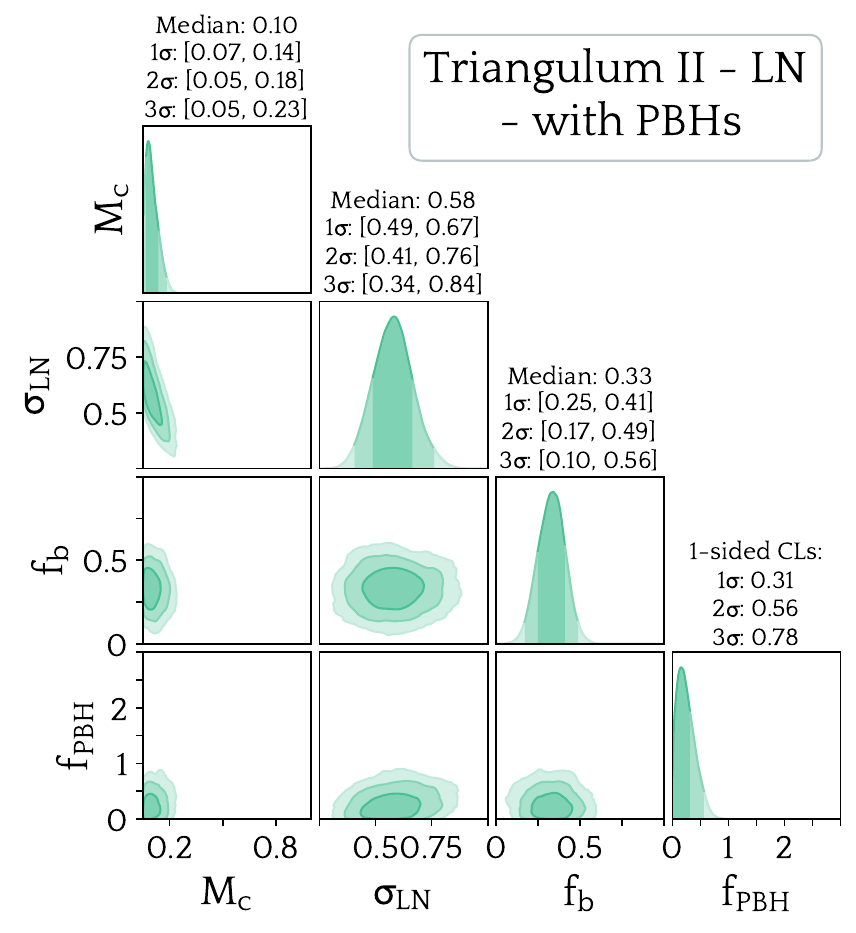}
    \end{subfigure}

    \caption{Corner plots for the galaxies Segue 1 (upper panels) and Triangulum II (lower panels), including PBH effects and assuming two different stellar initial mass functions: a broken power-law (left panels) and a log-normal distribution (right panels). The confidence intervals are centered on the median for all parameters except $f_\text{PBH}$, for which they are one-sided. Shaded regions correspond to $1\sigma$, $2\sigma$, and $3\sigma$ credible intervals, from darker to lighter shades.}
    \label{fig:full_pdfs}
\end{framedfigure}

We also show in Fig.~\ref{fig:tr2+sg1} the marginalized distributions for our parameter of interest $f_\text{PBH}$.
\begin{framedfigure}
\centering
\includegraphics[width=0.8\columnwidth]{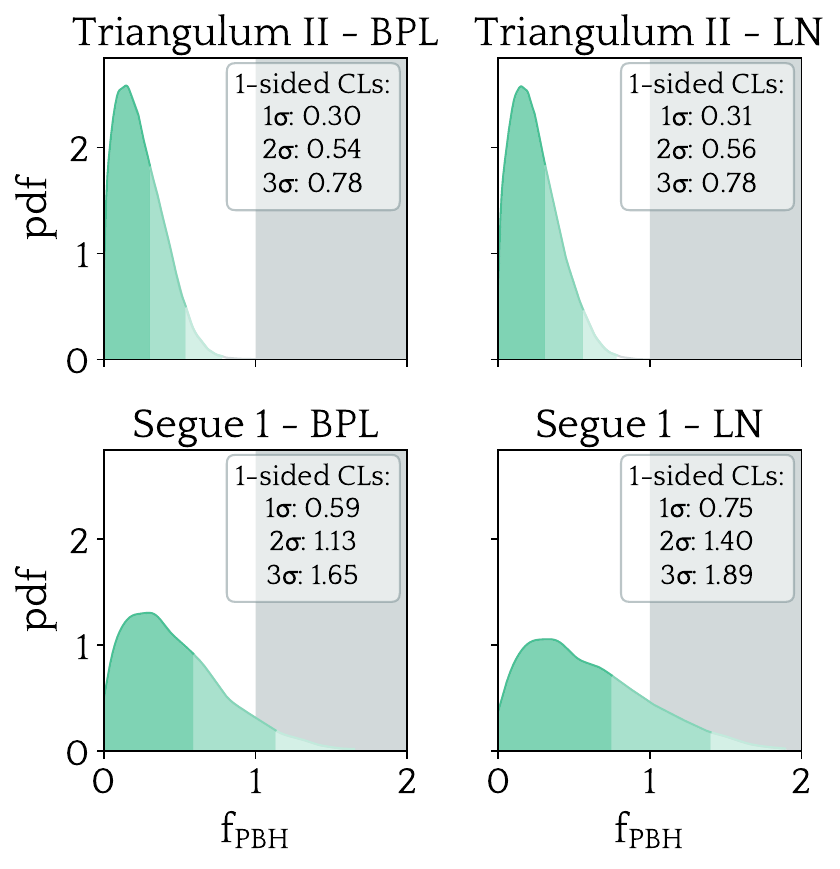}
\caption{\label{fig:tr2+sg1} Marginalized posterior probability density functions for the fraction of DM in PBHs,  $f_\text{PBH}$, for the galaxies Triangulum II (upper panels) and Segue 1 (lower panels), adopting the broken power-law (left panels) and log-normal (right panels) initial mass functions. One-sided $1\sigma$, $2\sigma$ and $3\sigma$ intervals are displayed with colors ranging from darker to lighter shades. The gray region corresponds to $f_\text{PBH}>1$.}
\end{framedfigure}

Using one-sided exclusion levels, one finds that for both forms of the stellar IMF, the galaxy Segue 1, for which the effect of PBHs is moderate, is not very constraining, as the value $f_\text{PBH}=1$ is excluded at the level of slightly less than $2\sigma$. In contrast, Triangulum II excludes PBHs as making more than $\sim 55\%$ ($\sim 78\%$) of the DM at a $2\sigma$ ($3\sigma$) confidence level. 
The value $f_\text{PBH}=1$ is excluded by Triangulum II at a $3.7\sigma$ ($4.1\sigma$) level for the BPL (LN) IMF. The results are overall quite similar for both IMFs, indicating that they are robust against the choice of the initial mass function law.

We also conducted the ABCSMC analysis using uniform priors for all parameters and found that $f_\text{PBH}\gtrsim 1.2$ was excluded at the $2\sigma$ level by Triangulum II in that case. This weaker exclusion can be attributed to the degeneracy between $\alpha_1$ (or $M_c$) and $f_\text{PBH}$. Uniform prior permits particularly high values of $\alpha_1\gtrsim-0.8$, which are not commonly observed. Such a shallow slope in the BPL IMF would result in an overabundance of high-mass stars in the synthetic populations. Consequently, a high value of $f_\text{PBH}$ would be  required to destroy these excess high-mass stars and reproduce the observed present-day mass function. The same effect can be found for unrealistically high values of $M_c\gtrsim 0.6$, which also overproduces high-mass stars. To illustrate the degeneracy between $f_\text{PBH}$ and $\alpha_1$ (or $M_c$) when uniform priors are used, we show in Appendix \ref{app:extra_plots} (Fig.~\ref{fig:f_degeneracy}) the corner plots for these parameters, for both Triangulum II and Segue 1. Again, we emphasize that the uniform priors are less motivated than the ``control sample'' priors we used in our analysis, which exclude these unrealistically high values of $\alpha_1$ and $M_c$.

Finally, we also performed an analysis using priors from a larger control sample. These new priors were obtained by combining the posterior distributions resulting from the analysis of Reticulum II and two other galaxies for which the data are available, and where the impact of PBHs is expected to be negligible, namely Ursa Major II and Boötes I \cite{Filion_2022,Filion_2024}. Although these galaxies are not as similar to our test galaxies as is Reticulum II, the priors obtained this way still exclude excessively high values of $\alpha_1$ and $M_c$, which resulted in $f_\text{PBH}=1$ being excluded at more than $3\sigma$ by Triangulum II. This demonstrates that our results are not solely due to using Reticulum II as a source of priors. 

\subsection{PBH capture and binary stars}
\label{sec:PBH_capture_and_binaries}

To obtain the results presented in the previous section, we have assumed that stars are isolated when it comes to PBH capture: while some stars were randomly paired into unresolved binaries to generate the mock CMDs (see Sec.~\ref{sec:synthetic_pop}), their masses were drawn from the present-day mass function, which incorporates PBH destruction effects while neglecting the possible influence of external perturbers. In other words, we have assumed that PBH capture occurs with the same probability in isolated stars and in stars belonging to binary systems. In reality, three-body interactions, which involve the primary star, its companion, and a PBH, could alter the trajectories of PBHs around the primary star. These interactions might cause some PBHs to be ejected from star-crossing orbits, while others could be drawn into such orbits. The net effect of companion stars is therefore not obvious and has not yet been quantified.

In the absence of a complete solution to the problem, the simplest approach is to disregard PBH capture in binary systems altogether. However, this assumption is overly conservative. The significant uncertainties in the binary fraction within UFDs ultimately prevent meaningful constraints from being placed on the PBH abundance. To make further progress, a more detailed investigation of the PBH capture process is required.

\subsubsection{Expression of \texorpdfstring{$\nu$}{TEXT} for single star}

The number of primordial black holes orbiting around a newly formed star with Keplerian periastron $r_{\text{min}}$ and apastron $r_ {\text{max}}$ is a known distribution $d\nu/(dr_\text{min}\,dr_\text{max})$ that was computed in Eq.~\eqref{eq:dN_bound_starforma}. In the absence of close external perturbers such as a binary companion, the PBHs that will end up trapped inside the star are the ones which \textit{(i)} have star-crossing orbits, i.e. $r_\text{min}<R$, and \textit{(ii)} lose enough energy due to the dynamical friction during each encounter with the star, so that their orbits become fully enclosed inside the latter in a time of order the age of stars in UFDs. This second condition was expressed in Eq.~\eqref{eq:rc_mergertime}, and requires the apastron of the PBH orbit to lie below the critical radius $r_T$ below which the inspiral takes more than $13\text{ Gyr}$, i.e. $r_\text{max} < r_T$.

Integrating $d\nu/(dr_\text{min}\,dr_\text{max})$ over $r_\text{min}$ and $r_\text{max}$ with the conditions \textit{(i)} and \textit{(ii)}, one finds Eq.~\eqref{eq:Ncap_starforma}, i.e. the mean number $\nu_\text{single}$ of PBHs that are captured by a single star in the absence of perturbers. As already pointed out, this number is independent of the PBH mass: while lighter black holes are more numerous at fixed $\rho_\text{DM}$, they experience less dynamical friction when colliding with the star and thus only the ones that start with smaller orbits end up captured. This also justifies why the survival probability formula \eqref{eq:surviprob} is valid in the range $m\in[10^{19},10^{21}]$ g without depending on the PBH mass.

\subsubsection{Conservative bound on \texorpdfstring{$\nu$}{TEXT} for binary stars}
When a nearby perturber, such as a companion star, is present, a conservative condition for the PBH to be captured is that the angular momentum imparted to the PBH by the perturber remains sufficiently small, ensuring the PBH's periastron stays within the primary star's radius during two successive crossings. Assuming that the perturber is static over this time and located at a distance $D\gg r_\text{max}$ from the primary star, this condition was derived in Eq.~\eqref{eq:rc_devi_static}, and requires the PBH apastron to be smaller than the critical radius for deflection $r_D$, i.e. $r_\text{max} < r_D$.

Extrapolating Eq.~\eqref{eq:rc_devi_static} to be valid for values of $D$ as small as $r_\text{max}$, and assuming conservatively that PBHs are not captured when $D<r_\text{max}$, one can obtain a lower bound on the number of PBHs that are captured by the primary star in the presence of a companion by integrating Eq. \eqref{eq:dN_bound_starforma} for \textit{(i)} $r_\text{min}<R$ and \textit{(ii)} $r_\text{max}<r_c=\min(r_T,r_D,D)$. Of course, the result will depend on the distance $D$ to the companion. Assuming that it is distributed according to some function $f(D)$ among the stellar binaries population, the conservative bound can then be obtained as
\begin{equation}
    \nu_\text{binary}=\int\limits_0^R\int\limits_0^\infty\int\limits_{r_\text{min}}^{r_c} \frac{d\nu}{dr_{\text{min}} dr_{\text{max}}} f(D) \,dr_\text{max}\,dD\,dr_\text{min}.
    \label{eq:nubinary}
\end{equation}

We infer the distribution $f(D)$ from measurements of binary orbital periods $P$ of nearby Sun-like stars, with spectral types ranging from F6 to K3, by \cite{Raghavan_2010}, who find a log-normal period distribution with $\log_{10} (P/\text{day})=5.03$ and $\sigma_{\log_{10}(P/\text{day})}=2.28$. 
Using Kepler's third law for circular orbits, the distribution of periods can be converted into the distribution of distances $D$, which also follows a log-normal distribution $f(D)$. 
While it is known that the close-binary fraction is higher for metal-poor solar-type stars, such as those in UFDs \cite{Moe2019, Wyse_2020}, in the absence of a measured orbital period distribution we simply adopt the results for local (primarily solar metallicity) binary systems.

Assuming Sun-like primary and companion stars, we computed the ratio $\nu_\text{binary}/\nu_\text{single}$ for various PBH masses\footnote{With Eq.~\eqref{eq:dN_bound_starforma} and a log-normal distribution for $f(D)$, Eq.~\eqref{eq:nubinary} can be computed analytically, resulting in a lengthy expression involving Erf and Erfc functions.}. It is displayed on Fig. \ref{fig:single_to_binary}. We checked that this result changed only slightly with the stellar masses and the primary star's radius.

\begin{framedfigureSide}
\includegraphics[width=\linewidth]{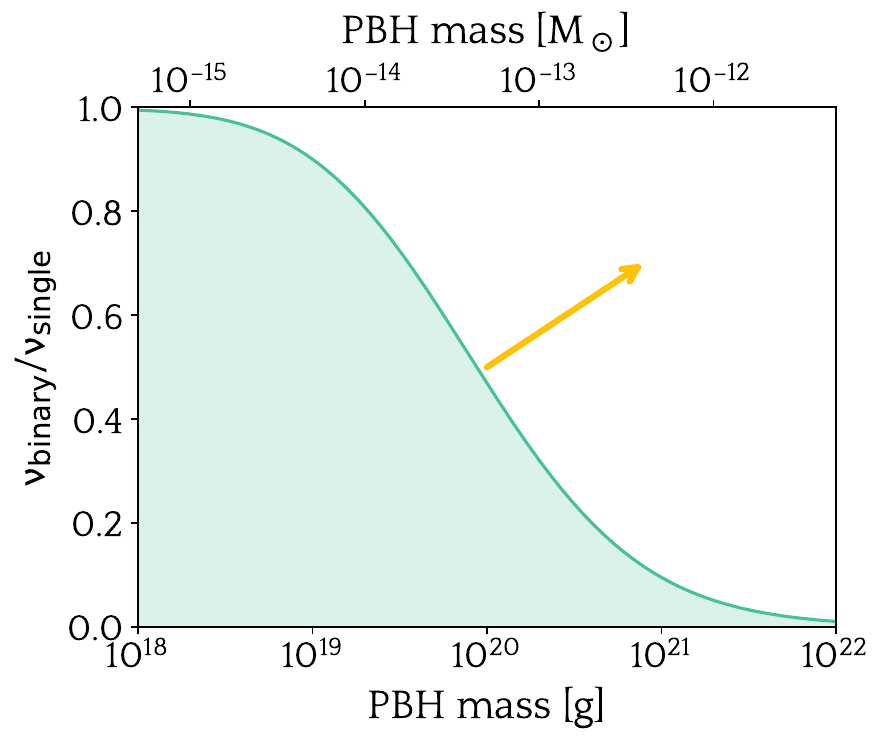}
\tcblower
\caption{\label{fig:single_to_binary} Ratio of the mean number of PBHs captured by stars in binary systems to the mean number captured by single stars, under the conservative assumptions described in the text. While the colored region represents a conservative estimate that cannot be reduced further, the arrow indicates that a more thorough analysis could potentially expand this region.}
\end{framedfigureSide}

One can see that lighter PBHs are less affected by the presence of binaries, because the condition that they lose their energy sufficiently quickly (Eq.~\eqref{eq:rc_mergertime}) implies that only the light PBHs with very small orbits, usually significantly smaller than the distance between the primary star and its companion, end up captured. For heavier PBHs, larger orbits are allowed, but these orbits are then perturbed and the PBHs may not end up being captured. However, we emphasize here that this result is a conservative \textit{lower bound} on the number of captured PBHs in binaries. To know what happens for large PBH masses, one would need to perform a full 3-body study.

We conclude from this calculation that most PBHs with masses $\lesssim 10^{19}$g are not affected by binary companions. Hence, we can safely use the expression \eqref{eq:mean_captured_number} for $\nu(M)$ up to this mass. Above this value, what happens remains unclear and will need to be studied in the future. Note however that at a mass of $\sim 10^{20}$g, a sizeable fraction of $\sim 50 \%$ of PBHs is still unaffected by companion stars.

\subsection{Constraints and discussion}
In Fig.~\ref{fig:constraints}, we present the constraints from Triangulum II (using the BPL mass function), as obtained in Sec.~\ref{sec:seg1_and_tr2}, on asteroid-mass primordial black holes around $10^{19} \text{ g}$, in a regime where the capture process is not affected by binary stars, as discussed in the previous section.

\begin{framedfigureSide}
\includegraphics[width=\columnwidth]{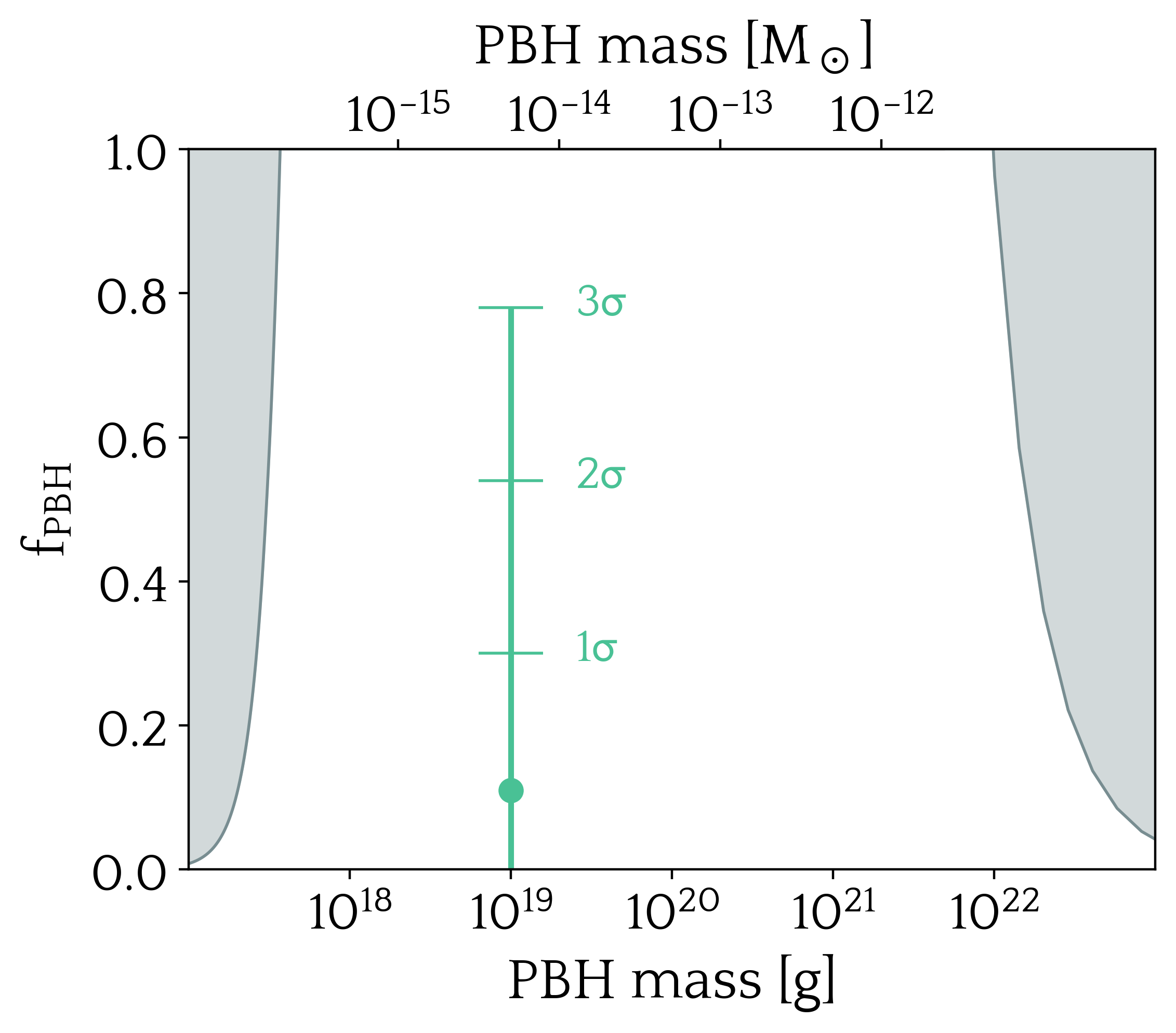}
\tcblower
\caption{Constraints on $10^{19}$g asteroid-mass primordial black holes. The dot corresponds to the maximum of the posterior distribution of $f_\text{PBH}$, whose value is consistent with $f_\text{PBH}=0$. To the left and the right, we show the existing constraints on PBHs arising from evaporation and microlensing, plotted using the data compiled in \cite{PBHbounds}.}
\label{fig:constraints}
\end{framedfigureSide}

Making use of the conservative estimate of $\nu_\text{binary}/\nu_\text{single}$ from Sec.~\ref{sec:PBH_capture_and_binaries}, we extend the constraints to higher PBH masses as follows. In the PBH capture model considered here, as indicated by Eq.~\eqref{eq:surviprob}, the parameter $f_\text{PBH}$ is completely degenerate with the mean number of captured PBHs $\nu$ given by Eq.~\eqref{eq:mean_captured_number}. Consequently, if $\nu$ is reduced by some factor, the posterior distribution of $f_\text{PBH}$ must be rescaled upward by the same factor to compensate. Taking into account the (conservative) reduction of PBH capture discussed in the previous section, the exclusion values of $f_\text{PBH}$ derived in our Bayesian analysis can therefore be rescaled, at a given PBH mass, as
\begin{equation}
f_\text{PBH} \rightarrow f_\text{PBH} \times \frac{\nu_\text{single}}{\nu_\text{binary}}(m),
\end{equation}
Since $\nu_\text{single}/\nu_\text{binary} > 1$ and increases with the PBH mass $m$, the resulting constraints become weaker at higher masses. These are shown in Fig.~\ref{fig:constraints_full}.

\begin{framedfigureSide}
	\includegraphics[width=\linewidth]{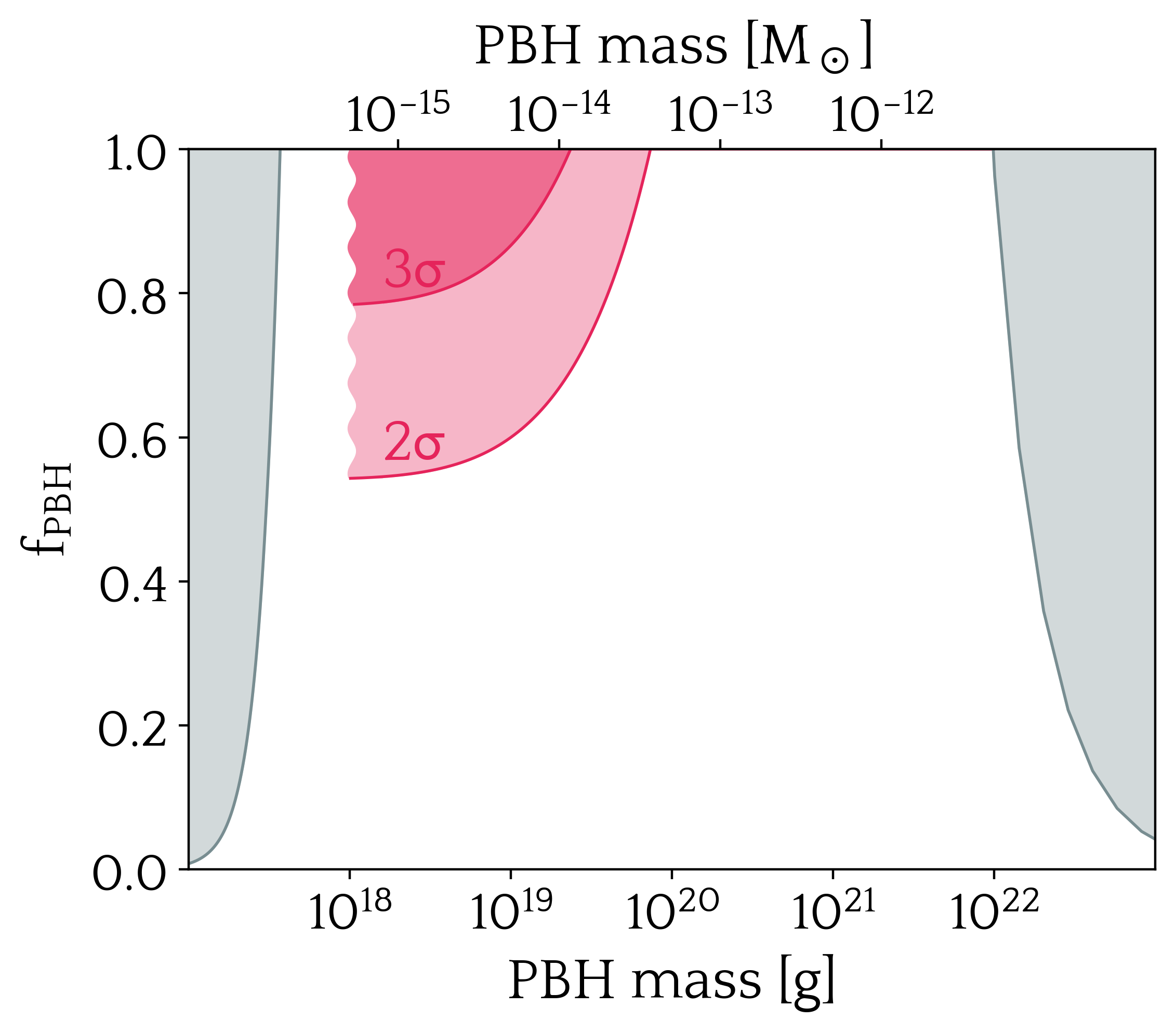}
    \tcblower
	\caption{Extended constraints on asteroid-mass primordial black holes between $\sim 10^{18}$ and $\sim 10^{20}$ g. The red-colored regions correspond to the $2\sigma$ (lighter) and $3\sigma$ (darker) excluded values of $f_\text{PBH}$. To the left and the right, we show the existing constraints on PBHs arising from evaporation and microlensing.}
    \label{fig:constraints_full}
\end{framedfigureSide}

Assuming that the mean number of captured PBHs remains approximately constant for $10^{18}\text{ g} \lesssim m \lesssim 10^{19}\text{ g}$, which is valid up to a $\sim 30\%$ correction (see Fig.~\ref{fig:cap_number_differentPBH}), we have also in this figure extended the constraints to lower PBH masses. However, below $\sim 10^{18}\text{ g}$, even the simple, optimistic Bondi accretion timescale reaches values $\gtrsim 10^9\text{ yr}$. As a result, the fate of stars hosting such low-mass black holes becomes even more uncertain than in the range $10^{18}\text{ g} \lesssim m \lesssim 10^{21}\text{ g}$ (see the associated discussion in Chapter \ref{chap:accretion}), and we do not extend the constraints further down.

While the current constraints are marginal and span a limited mass range, future theoretical and observational developments are expected to extend them, as will be discussed in Section \ref{sec:future_prospects}.

Importantly, the constraints presented here rely on several assumptions. While the primary one, i.e. that captured PBHs destroy their host stars on a finite timescale, has already been discussed, we also emphasize that our analysis is based on a comparison between different ultra-faint dwarf galaxies. In particular, we assume that all three galaxies in our sample share a similar initial stellar mass function. However, there is evidence that the IMF is not strictly universal \cite{Geha_2013}, and improved predictions for the IMF in these systems would strengthen our results.

\section{Chapter summary and results}

In this chapter, we have studied an observable consequence of the interaction between stars and asteroid-mass primordial black holes. The starting point is that more massive PBHs are more likely to be captured by stars than lighter ones (see Chapter~\ref{chap:capture}). If PBHs destroy stars following their capture (see Chapter~\ref{chap:accretion}), this implies that in environments where the capture probability approaches unity, such as ultra-faint dwarf galaxies, a depletion of high-mass stars should be observed.

We therefore turned our attention to these systems. We began by reviewing the currently observed population of Milky Way dwarf galaxies, and discussed how their dynamical mass, and hence their dark matter content, can be inferred from measurements of the velocity dispersion and half-light radius. We then described their stellar mass function and how it is affected in the presence of primordial black holes.

In particular, using the fact that all the stars in these systems are approximately of the same age, we derived the present-day stellar mass function of UFDs. It can be expressed as the product of the initial mass function and the probability that stars have survived destruction by PBHs since their formation, approximately $13\text{ Gyr}$ ago. This survival probability was obtained under the assumption that individual PBH capture events follow a Poisson process.

While PBHs affect the stellar mass function, this quantity is not directly observable in resolved stellar populations. Instead, photometric observations provide measurements of the luminosity and color of individual stars, typically represented in color-magnitude diagrams. After introducing these, we described the observational data used in our analysis, consisting of photometric observations of three UFDs: Reticulum II, Segue 1, and Triangulum II. Using stellar evolution models to generate isochrone curves that predict the locations of member stars in the observed CMDs, and accounting for observational effects such as reddening and data completeness, we identified likely members and constructed a clean dataset for analysis.

Using the same stellar evolution model, we also developed a method to generate mock color-magnitude diagrams. These synthetic observations depend on four parameters: two describing the initial mass function, one corresponding to the fraction of unresolved binary stars, and one representing the fraction of dark matter in the form of PBHs, which governs the impact of PBHs on the stellar population.

This framework therefore links the stellar mass function, where the effects of PBHs are predicted, to the directly observed quantities, namely CMDs. Using a Bayesian analysis, we inferred the parameters of the mock populations that best reproduce the observed data. To enhance the constraining power of our analysis, we adopted a comparative approach: the IMF parameters inferred from Reticulum II, where PBH effects are expected to be negligible, were used as priors in the analysis of the two other galaxies, where the PBH impact is expected to be significant.

Finally, using the posterior distribution obtained for $f_\text{PBH}$, together with the absence of the predicted PBH-induced signatures in the CMDs, we derived constraints on asteroid-mass PBHs, excluding them at the $2\sigma$ ($3\sigma$) level from constituting more than $55\%$ ($78\%$) of the DM in Triangulum II. We derived and employed a conservative lower bound on PBH capture in binary systems to extend these constraints up to $\sim 10^{20}\text{ g}$. Future dedicated studies of PBH capture in three-body systems may allow these constraints to be extended to higher masses.

%% file: conclusions.tex
\cleardoublepage
\refstepcounter{chapter} %
\chapter*{Conclusions}
\markboth{CONCLUSIONS}{}
\renewcommand{\thechapter}{C}
\setcounter{section}{0}
\setcounter{figure}{0}
\renewcommand{\thefigure}{\thechapter.\arabic{figure}}
\addcontentsline{toc}{chapter}{Conclusions}
\mtcaddchapter

\section{Work undertaken}
In this thesis, we have investigated in detail various aspects of the interplay between asteroid-mass primordial black holes and stars, which we briefly summarize here.

In the first chapter, we focused on the capture of PBHs by main-sequence stars. We considered two mechanisms for initial capture: capture during star formation and direct capture. While these processes had previously been studied in the context of compact objects, we extended them to main-sequence stars. In particular, for the star-formation channel, we went beyond earlier work by deriving a fully analytical description of the resulting distribution of bound particles.

We then examined the subsequent evolution of captured PBHs, primarily driven by dynamical friction. We computed the associated energy loss both analytically under simplifying assumptions, and numerically using a realistic solar profile, and derived the corresponding inspiral timescale for a PBH to sink to the stellar interior. We also investigated the role of external gravitational perturbers, such as neighboring stars, in the trapping process. We derived conditions for possible trapping within the star in two limiting regimes -- fast, impulsive perturbers and static perturbers -- and found consistent results: PBHs with initial orbital sizes $\gtrsim 10^4\text{ AU}$ are likely to be perturbed away from their host star and may therefore never become fully confined to it.

In contrast to neutron stars, we found that direct capture is inefficient for main-sequence stars: following the initial capture, PBHs are placed on unrealistically wide orbits that do not lead to trapping. However, in DM-dominated environments with low velocity dispersion, such as ultra-faint dwarf galaxies, the star formation mechanism, combined with subsequent dynamical friction energy losses, leads to an $\mathcal{O}(1)$ probability for a star to capture an asteroid-mass PBH.

To understand the fate of stars that have successfully trapped PBHs, we investigated, in the second part of this thesis, the accretion of stellar material onto small black holes. We began by rederiving the standard Bondi solution for a fluid with a polytropic equation of state. In addition, using a modified Henyey method that we implemented in \texttt{Python}, we solved the Bondi equations numerically, allowing us to follow the fluid properties across the entire flow rather than only in asymptotic regimes.

We then analyzed the microphysics of the plasma within the Bondi flow. Under typical stellar core conditions, we found that gas pressure dominates over radiation pressure throughout most of the flow, including a significant portion of the inner region. An analysis of the relevant microscopic processes (Coulomb and Compton scattering, as well as Bremsstrahlung) indicated that matter and radiation are generally in thermal equilibrium throughout the flow, with possible deviations only in the innermost regions for low-mass black holes.

Next, we studied energy transport and generation within the flow. Starting from the general energy conservation equation, we focused on photon diffusion and showed that this mechanism can transport a significant fraction of the energy and may affect the Bondi flow for PBH masses $\lesssim 10^{21}\text{ g}$. We also found that, in Sun-like stars, nuclear energy generation does not significantly affect Bondi accretion. However, its impact may become non-negligible for high black-hole masses in stars that are more massive and/or more metal-rich than the Sun.

In the intermediate mass range, the flow can be described by a thermal equation of state and remains close to adiabatic, thereby justifying the use of a polytropic EoS and supporting the validity of the Bondi framework in this regime. Extending the analysis to lower black hole masses would require incorporating energy diffusion and convection self-consistently, a challenging problem for which we have outlined the basic framework.

Finally, we discussed the late stages of black hole evolution. If processes such as nuclear energy generation within the Bondi region somehow significantly slow the accretion rate and prevent stellar destruction, they would instead lead to a luminosity exceeding that of the host star, producing a possibly observable signature. We also considered the impact of stellar rotation, showing that stationary accretion without angular momentum dissipation would quickly lead to unrealistically large black hole spins. However, if the black hole moves within the star, stellar angular momentum is instead transferred to its orbital motion, pushing the regime where rotation may prevent further BH growth to masses $\gtrsim 10^{29}\text{ g}$.

While we can conclude from our work that Bondi accretion applies for black holes accreting stars at $m\gtrsim 10^{21}\text{ g}$, more work is required to definitively conclude for lower masses. If the Bondi accretion rate is preserved, black holes down to $\sim 10^{17}\text{ g}$ would accrete stars in a cosmological timescale. The third chapter of this thesis builds on this assumption. Taking that all PBHs in the asteroid-mass range destroy their host stars once captured, we investigated the impact of such events on stellar populations in ultra-faint dwarf galaxies.

Our analysis begins with the observation that, when applying the results of the first chapter to stars of different masses, more massive stars are more likely to trap asteroid-mass PBHs and are therefore more likely to be destroyed. Assuming that all stars in a given UFD share approximately the same age, we derived the survival probability against PBH-induced destruction as a function of stellar mass.

After introducing the population of Milky Way dwarf galaxies and the method used to infer their masses from observations, we discussed the initial mass function in the faintest of these systems and how it may be altered by this process. A key challenge, however, is that stellar masses are not directly observed. Instead, photometric data provide color–magnitude diagrams, which must be interpreted through stellar evolution models.

We then focused on three ultra-faint dwarf galaxies spanning different expected PBH impacts: one with a weak effect, one with a moderate effect, and one where the effect should be strong. Using isochrones from stellar evolution models, we selected the relevant data and constructed the observed CMDs. We generated corresponding mock CMDs based on standard IMF parametrizations, including the effects of PBH-induced stellar destruction, and relying on the same stellar evolution models. Observational effects, such as photometric completeness and unresolved binaries, were also incorporated into the simulations.

We then performed a likelihood-free Bayesian analysis, minimizing a distance metric between simulated and observed CMDs. Our model depends on four parameters: two describing the IMF, the fraction of unresolved binary systems, and the PBH fraction of dark matter. By comparing the three galaxies, under the assumption that they all have the same initial mass function, we derived posterior distributions for these parameters.

Since no clear signature of stellar depletion is observed in systems where the effect should be most pronounced, these posteriors translate into constraints on primordial black holes with masses around $10^{19}\text{ g}$. Extending these constraints to higher PBH masses will require a more detailed treatment of capture in binary systems. As with any dark matter constraint, these results rely on underlying assumptions - the most important in this case being the finite timescale for stellar destruction.

\section{Future prospects}
\label{sec:future_prospects}

\begin{framedfigureSide}
    \includegraphics[width=\linewidth]{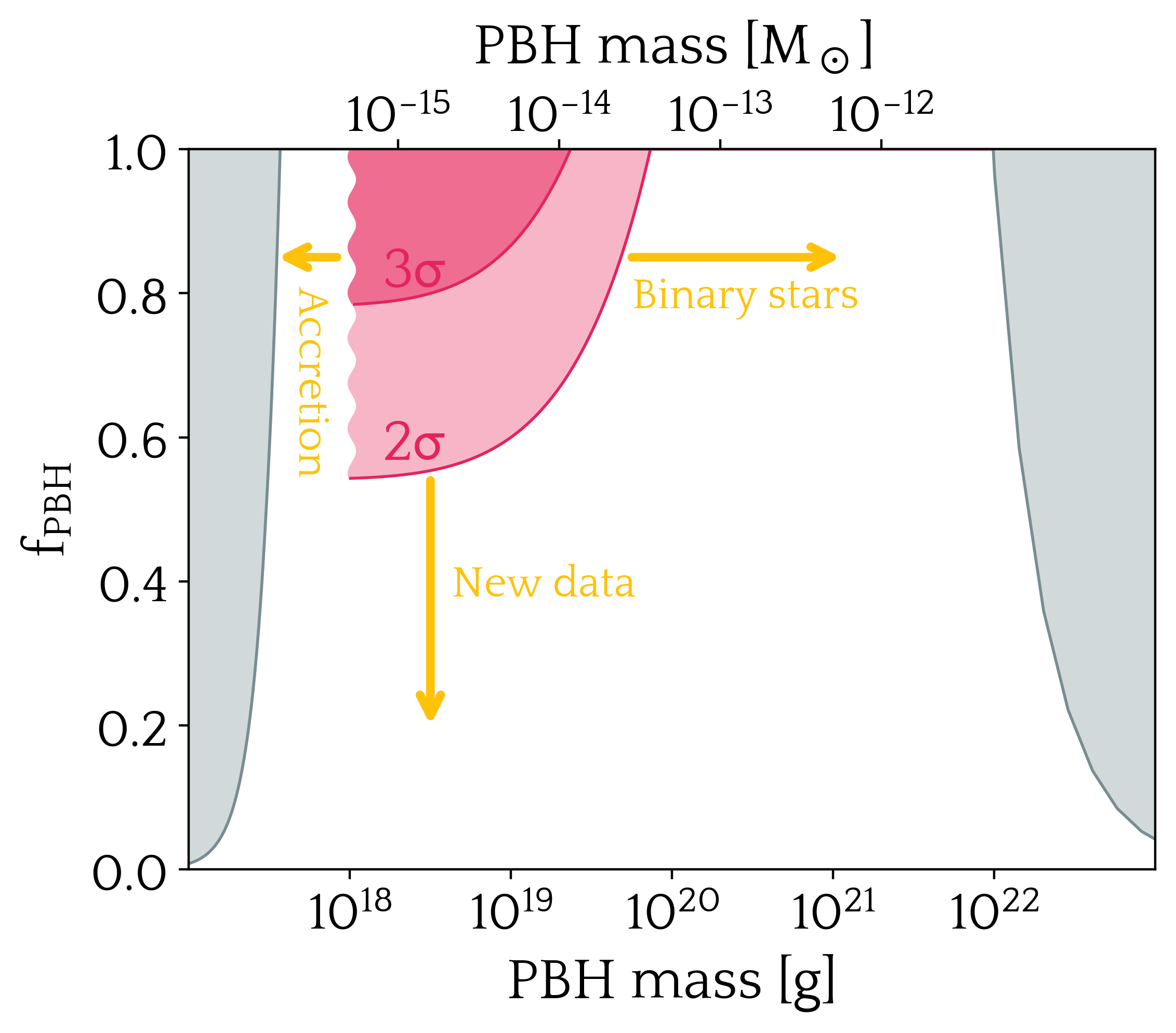}
    \tcblower
	\caption{Current bounds on asteroid-mass primordial black holes from this thesis, with indicative directions for possible future improvements.}
    \label{fig:my_constraints_full}
\end{framedfigureSide}

With this thesis, we have identified a new observable and explored a novel avenue to probe and constrain primordial black hole dark matter in the particularly challenging asteroid-mass window -- a range that has remained largely unconstrained for decades. Numerous improvements and future developments can build upon the results presented in each chapter of this work.

Concerning PBH capture, our current formalism applies only to single stars, whereas a significant fraction reside in binaries. We therefore adopted in this thesis a conservative estimate, restricting to configurations where the companion’s influence is negligible. In reality, binaries may affect capture at two stages: first, if they form late during protostellar contraction \cite{Tohline_2002,Kratter_2011}, potentially breaking the assumption of spherical, adiabatic collapse; and second, through gravitational perturbations on PBHs orbiting one component. Addressing this may require three-body simulations, where the stellar pair acts as an external potential for the PBH. The net effect is unclear: while some PBHs may be deflected away from star-crossing trajectories, others that would not initially intersect a star could be driven onto such paths. Although related studies of dark matter capture in binaries \cite{Brayeur_2012} suggest an enhancement of the capture rate, the PBH case is more complex, as successful trapping typically requires multiple passages through the same star. Such work would allow us to extend the present constraints to higher PBH masses (as indicated in Fig.~\ref{fig:my_constraints_full}), which are typically captured from wider orbits than lighter PBHs due to the stronger dynamical friction and associated energy loss they experience during stellar crossings.

A second issue that requires clarification, and has already been discussed in this thesis, concerns the accretion of main-sequence stars onto black holes with masses $\lesssim 10^{21}\text{ g}$. As shown in Sec.~\ref{sec:low_mass_acc}, both radiative and convective energy transport must be taken into account in this regime. While the inclusion of radiative transport is relatively straightforward under the assumption of a gray opacity, convection is considerably more challenging to model. A widely used framework in stellar astrophysics is mixing-length theory \cite{Kippenhahn_2013}, which has been extended to moving fluids in Ref.~\cite{Markovic_convection}. However, the inclusion of bulk motion renders the formalism cumbersome and difficult to apply in practice. Alternative prescriptions for convection exist, some of which may be more readily adapted to flowing media \cite{Kuhfuss_1986}. Finally, one may instead resort to full three-dimensional radiative hydrodynamics simulations, in which convection emerges self-consistently \cite{Kupka_2017}. In all cases, this problem will require substantial effort in computational stellar astrophysics. The results of such calculations would allow us to further test the current constraints, which rely on the finite-time accretion of stars, and potentially extend them to lower masses (as shown in Fig.~\ref{fig:my_constraints_full}). As already mentioned, recent preprints \cite{Cantiello_2026,Gottlieb_2026} presented general-relativistic magnetohydrodynamical simulations of stellar accretion onto small black holes, including both radiative and convective energy transport. They find only mild deviations from Bondi accretion at low BH masses, implying that black holes as light as $\sim 10^{17}\,\mathrm{g}$ can accrete their host stars within the age of the Universe, thereby reinforcing the conclusions of this thesis.

Beyond energy transport, another important aspect of accretion that has not been explored in this thesis is the dissipation of angular momentum. The roles of magnetic fields and viscosity in this process were investigated in Ref.~\cite{Markovic_rotation}. In addition, accretion disk models \cite{Pringle_1981}, as opposed to the spherical framework adopted in this work, may be relevant for improving our understanding of the final stages of accretion, as well as the potential observational signatures produced as stars are disrupted. 

Regarding the observational side, another area that deserves further investigation is the characterization of ultra-faint dwarf galaxies, which serve as the PBH testbed in this thesis. Future multi-object spectroscopic observations with current and upcoming facilities (e.g. \cite{via_project,Mosaic_ELT}) will enable measurements of the velocity dispersion in these systems with unprecedented precision, thereby improving our modeling of their dark matter content. In this work, we conservatively used the existing upper bound on the velocity dispersion of the ultra-faint dwarf Triangulum II to obtain our most stringent constraint. In the likely case where future measurements provide a well-defined interval for this quantity, the constraints are expected to improve (as shown in Fig.~\ref{fig:my_constraints_full}).

Beyond spectroscopy, advances in photometric surveys, particularly with the advent of the James Webb Space Telescope, will allow us to resolve even fainter stars in ultra-faint dwarf galaxies \cite{JWST}. In some MW satellites, stars down to masses below $\sim 0.08\,M_\odot$ may become individually observable \cite{Weisz_2023}, significantly increasing the number of stars in the corresponding color–magnitude diagrams and thereby improving stellar mass function measurements and the associated PBH constraints. These observations may also help better constrain the initial mass function of ultra-faint dwarf galaxies, providing a more solid foundation for modeling PBH effects.

Finally, new ultra-faint Milky Way satellites are discovered every year thanks to current and upcoming surveys (see e.g. \cite{Delve,Mutlu_Pakdil_2021}). Some of these newly identified systems may be even more DM-dominated than currently known ultra-faint dwarfs \cite{Mau_2020,Simon_2024}. If confirmed, they would provide unprecedented constraints on a range of dark matter candidates, including PBHs, notably through the mechanism studied in this thesis.

\section{Final words}

The study of the interaction between primordial black holes and stars has taken us through various domains, including stellar dynamics, fluid mechanics, and stellar population analysis, and is inherently multidisciplinary. Connecting such diverse topics in a coordinated effort to better understand this dark matter candidate has allowed us to lay the foundations of a new astrophysical observable of PBHs. Future efforts will enable us to further strengthen this observable, or to identify new ones, and ultimately to address the central question: what is dark matter made of? Only time will tell.

%% file: appendix.tex
\cleardoublepage
\chapter*{Appendices}
\markboth{APPENDICES}{}
\addcontentsline{toc}{chapter}{Appendices}

\mtcaddchapter %

\appendix
\setcounter{section}{0}
\renewcommand{\thesection}{\Alph{section}}

\numberwithin{equation}{section}
\numberwithin{figure}{section} %

\vfill
\begingroup
\hypersetup{linkcolor=black}
\minitoc
\endgroup

\clearpage

\section{Keplerian orbits}
\label{app:kepler}
We recall here the main results and some useful formulas of the Kepler problem, focusing on the case of a light point mass of mass $m$ orbiting a fixed, heavy object of mass $M$. The general two-body problem for arbitrary masses is equivalent when expressed in the center-of-mass frame. See e.g. \cite{LL1} for a textbook treatment.

\subsection{Main derivation and first law}
The equation of motion for the point mass $m$ is
\begin{equation}
    m\ddot{\boldsymbol{r}}=-\frac{GMm}{r^3}\boldsymbol{r}
\end{equation}
where $\boldsymbol{r}$ is the position vector pointing from the mass $M$ to the mass $m$. Decomposing in spherical coordinates, we find
\begin{align}
\begin{dcases}
\ddot{r}-r(\dot{\theta}^2+\dot{\phi}^2\sin^2\theta)=-\frac{GM}{r^2}\\[5pt]
2\dot{r}\dot{\theta}+r(\ddot{\theta}-\dot{\phi}^2\sin\theta\cos\theta)=0\\[5pt]
2\dot{\phi}(\dot{r}\sin\theta+r\dot{\theta}\cos\theta)+r\ddot{\phi}\sin\theta=0.
\end{dcases}
\end{align}
Because the force is radial, we expect the motion to be planar. We can then always choose the coordinate system such that the motion lies entirely in the plane of constant $\theta=\pi/2$. The second equation becomes trivially zero and the other two equations can be rewritten
\begin{align}
\begin{dcases}
\ddot{r}-r\dot{\phi}^2=-\frac{GM}{r^2}\\[5pt]
2\dot{r}\dot{\phi}+r\ddot{\phi}=0.
\end{dcases}
\end{align}
The second expression corresponds to the conservation of the (specific) angular momentum $\bm{L}$,
\begin{equation}
    2\dot{r}\dot{\phi}+r\ddot{\phi}=\frac{1}{r}\frac{d}{dt}(r^2\dot{\phi})=0\Longleftrightarrow L\equiv r^2\dot{\phi}=\text{const.},
    \label{eq:L_cons_app}
\end{equation}
while the first equation describes the radial motion of the light object and can be recast as
\begin{align}
    \ddot{r}-\frac{L^2}{r^3}=-\frac{GM}{r^2}.
    \label{eq:newmotion}
\end{align}
Multiplying this expression by $\dot{r}$, we find the equation for energy conservation %
\begin{align}
\begin{split}
    \frac{d}{dt}\left(\frac{1}{2}\dot{r}^2+\frac{1}{2}\frac{L^2}{r^2}-\frac{GM}{r}\right)=0\Longleftrightarrow E\equiv\frac{1}{2}\dot{r}^2+\frac{1}{2}\frac{L^2}{r^2}-\frac{GM}{r}=\text{const}.
    \label{eq:Keplerenergy}
\end{split}
\end{align}

Importantly, the angular momentum conservation \eqref{eq:L_cons_app} implies that 
$\dot{\phi}$ is either always positive (for $L>0$) or always negative (for $L<0$). 
Consequently, $\phi(t)$ is monotonic, and can be inverted to express the time as a function of the polar angle, $t \equiv t(\phi)$. One may thus regard $r$ as a function of $\phi$, i.e. $r \equiv r(\phi)$. Substituting $r = u^{-1}$ and applying the chain rule, we obtain
\begin{align}
\begin{split}
    \dot{r}&=-\frac{\dot u}{u^2}=-r^2\frac{du}{d\phi}\dot \phi=-L\frac{du}{d\phi}\\[5pt]
    \ddot{r}&=-L\frac{d^2u}{d\phi^2}\dot{\phi}=-u^2L^2\frac{d^2u}{d\phi^2}.
\end{split}
\end{align}
We can then rewrite Eq.~\eqref{eq:newmotion} as the Binet equation
\begin{equation}
    \frac{du^2}{d\phi^2}+u=\frac{GM}{L^2}
\end{equation}
whose general solution is
\begin{equation}
    u(\phi)=\frac{GM}{L^2}\left(1+c_1\cos\phi+c_2\sin\phi\right).
\end{equation}
This solution is periodic, and we may, without loss of generality, choose the
phase such that $u(\phi=\pi/2) = GM/L^{2}$, which implies $c_{2} = 0$. Going back to the variable $r$, and renaming $c_{1} \equiv e$, we obtain
\begin{equation}
    r(\phi)=\frac{L^2/GM}{1+e\cos\phi}.
\end{equation}
which corresponds to the equation of a conic with eccentricity $e$ and semi-major axis $a=(L^2/GM)/(1-e^2)$. For $0<e<1$, it describes an ellipse. The periastron $r_{\min}$ (closest distance between the light and heavy objects) and the apastron 
$r_{\max}$ (greatest distance) are respectively obtained for $\phi = 0$ and 
$\phi = \pi$,
\begin{align}
\begin{dcases}
    r_{\min}=r(\phi=0)=\frac{L^2/GM}{1+e}=a(1-e)\\[5pt]
    r_{\max}=r(\phi=\pi)=\frac{L^2/GM}{1-e}=a(1+e).
    \label{eq:rmin_+_rmax_defs}
\end{dcases}
\end{align}

The bound elliptic orbit can be equivalently described by the variables 
$(a,e)$, $(r_{\min},r_{\max})$, or $(E,L)$. The relation between the latter and the former is obtained by evaluating the energy conservation equation \eqref{eq:Keplerenergy} at both periastron and apastron, where $\dot r = 0$, and equating the results, which yields
\begin{subnumcases}{\label{eq:E_and_L_of_rmin_and_rmax}}
    E=-\frac{GM}{r_{\min}+r_{\max}}\label{eq:E_of_rm_rM}\\[5pt]
    L^2=\frac{2GMr_{\min}r_{\max}}{r_{\min}+r_{\max}}\label{eq:L_of_rm_rM}.
\end{subnumcases}
The above system can be inverted to obtain
\begin{subnumcases}{\label{eq:rmin_and_rmax_of_E_and_L}}
    r_\text{min}=\frac{-GM+\sqrt{G^2M^2+2EL^2}}{2E}\label{eq:rm_of_E_L}\\[5pt]
    r_\text{max}=\frac{-GM-\sqrt{G^2M^2+2EL^2}}{2E}\label{eq:rM_of_E_L}.
\end{subnumcases}
It also follows from Eq.~\eqref{eq:E_and_L_of_rmin_and_rmax} that
\begin{subnumcases}{\label{eq:E_and_L_of_a_and_e}}
    E=-\frac{GM}{2a}\label{eq:E_of_a}\\[5pt]
    L^2=GMa(1-e^2).\label{eq:L_of_e}
\end{subnumcases}
Note that, in the highly eccentric limit where $r_\text{min} \ll r_\text{max}$, the relations between $E$ and $r_\text{max}$, and between $L^2$ and $r_\text{min}$, become one-to-one, with $E = -GM / r_\text{max}$ and $L^2 = 2GM r_\text{min}$.

By combining Eqs.~\eqref{eq:Keplerenergy} and \eqref{eq:E_of_a}, one recovers the vis-viva equation, which we will also use in the main text:
\begin{equation}
v^2 = GM\left(\frac{2}{r} - \frac{1}{a}\right),
\label{eq::visviva}
\end{equation}
where $v^2 = \dot r^2 + L^2 / r^2$ is the squared speed of the orbiting object.

\subsection{Second and third laws}
We have shown above that the solution to the Kepler problem is an ellipse (for $0 < e < 1$), which corresponds to the first Kepler law of planetary motion. The two other laws can be straightforwardly derived. Let us consider the area swept out by the orbiting point mass 
in a small time $dt$, as illustrated in Fig.~\ref{fig:Kepler_motion}.
\begin{framedfigureSide}
\centering
\begin{tikzpicture}
\node[circle,draw=yellow!60,fill=yellow!30,inner sep=2.5mm] (a) at (0,0) {};
\node (b) at (8,0) {};
\node (d) at (7.88,1.39) {};
\draw (0,0)--(8,0);
\draw (0,0)--(7.88,1.39);
\draw (8,0) arc (0:10:8);
\node[circle,draw=gray!60,fill=gray!60,inner sep=2.5mm,scale=0.5] (c) at (7.97,0.7) {};
\draw[dotted,->] (7.88,1.39)--(7.6,3.36);
\draw pic["$d\phi$", draw=black, ->, angle eccentricity=1.15, angle radius=3cm] {angle=b--a--d};
\node[below] at (4,0) {$r$};
\end{tikzpicture}
\tcblower
\caption{Portion of ellipse drawn by the point mass orbiting a fixed object.}
\label{fig:Kepler_motion}
\end{framedfigureSide}
\noindent It can be approximated as a small triangle, whose area is given by $dA= 1/2\cdot r\cdot r\,d\phi$. The rate at which the area is swept is obtained by deriving
\begin{equation}
    \frac{dA}{dt}=\frac{1}{2}r^2\frac{d\phi}{dt}=\frac{L}{2},
\end{equation}
where we made use again of Eq.~\eqref{eq:L_cons_app}. Since angular momentum is conserved, this is precisely Kepler's second law: the area swept in a given time interval is always the same. Integrating each side of this equation with respect to time yields
\begin{equation}
    A\equiv\pi a^2\sqrt{1-e^2}=\frac{LT}{2}
    \label{eq:A_app}
\end{equation}
where the left-hand side is the total area of the ellipse, which we express in terms of semi-major axis and eccentricity, and $T$ is the orbital period. Using Eqs.~\eqref{eq:rmin_+_rmax_defs} and \eqref{eq:A_app}, we find Kepler's third law,
\begin{equation}
    T=2\pi \frac{a^{3/2}}{\sqrt{GM}}.
\end{equation}

\clearpage
\section{Adiabatic contraction}
\label{app:adiab_contra}
We describe here the emergence of a dark matter spike induced by the slow contraction of baryons during star formation. The environment is baryon-dominated, such that the self-gravity of the DM particles can be neglected. We also assume that DM particles are uniformly distributed in position space with density $n_\bullet$ and follow a Maxwell–Boltzmann distribution in velocity space with dispersion $\bar v$, so that their phase-space density is
\begin{equation}
    \mathcal{Q}=\left(\frac{3}{2\pi}\right)^{3/2}\frac{n_\bullet}{\bar v^3}\,\exp{\left(\frac{-3v^2}{2\bar v^2}\right)},
\end{equation}
which, in general, depends on both $\bm{r}$ and $\bm{v}$, but in the present scenario depends only on $v$.

The DM is embedded in the external baryonic potential $\Phi\equiv\Phi(r)$, which is assumed to be spherically symmetric. The specific energy of a given particle is thus $E=v^2/2+\Phi$ and one can rewrite
\begin{equation}
    \mathcal{Q}=\left(\frac{3}{2\pi}\right)^{3/2}\frac{n_\bullet}{\bar v^3}\,\exp{\left(\frac{-3(E-\Phi)}{\bar v^2}\right)},
    \label{eq:distrib_general}
\end{equation}
which in general may be written as a function of the specific energy $E$ and angular momentum $L$.

Let us consider two epochs $i$ and $f$, before and after the contraction. Because the gravitational force generated by the potential is always central, the angular momentum of the DM particles is conserved at all times, i.e. $L_i=L_f$. Liouville's theorem also implies that the phase-space density is conserved, i.e. $\mathcal{Q}_i(E_i,L_i)=\mathcal{Q}_f(E_f,L_f)$. Finally, if the contraction happens on a timescale way longer than the dynamical timescale, the process is approximately adiabatic and a third conserved quantity is the radial action, defined as \cite{LL1,BinneyTremaine} 
\begin{equation}
    J_r=\frac{1}{\pi}\int_{r_\text{min}}^{r_\text{max}}|\dot r|\,dr= \frac{1}{\pi}\int_{r_\text{min}}^{r_\text{max}}\sqrt{2(E-\Phi)-L^2/r^2}\,dr.
    \label{eq:radial_action}
\end{equation}

For simplicity, we assume that the initial baryonic distribution is a large, uniform sphere of mass $M$ and radius $R$, generating the potential
\begin{equation}
\Phi(r)=-\frac{GM}{2R^3}\left(3R^2-r^2\right).
\label{eq:pot_cloud}
\end{equation}
The energy of a particle in this potential can be written as
\begin{subequations}
\begin{align}
        E&=\frac{1}{2}\left(\dot r^2+\frac{L^2}{r^2}\right)-\frac{GM}{2R^3}(3R^2-r^2)\\[5pt]
        &=\frac{L^2}{2r_\text{min}^2}-\frac{GM}{2R^3}(3R^2-r_\text{min}^2)\label{eq:E_cloud_rmin}\\[5pt]
        &=\frac{L^2}{2r_\text{max}^2}-\frac{GM}{2R^3}(3R^2-r_\text{max}^2),\label{eq:E_cloud_rmax}
\end{align}
\end{subequations}
where the expressions are evaluated at the periastron and apastron, where the radial velocity vanishes. Taking the difference between Eqs.~\eqref{eq:E_cloud_rmin} and \eqref{eq:E_cloud_rmax} yields
\begin{equation}
    L^2=\frac{GM}{R^3}r_\text{min}^2r_\text{max}^2,
    \label{eq:AM_cloud}
\end{equation}
which can be substituted back into either expression to obtain
\begin{equation}
    E=-\frac{GM}{2R^3}(3R^2-r_\text{min}^2-r_\text{max}^2).
    \label{eq:E_cloud}
\end{equation}
Using Eqs.~\eqref{eq:pot_cloud}, \eqref{eq:AM_cloud}, and \eqref{eq:E_cloud}, the radial action \eqref{eq:radial_action} for the uniform cloud can then be computed, yielding
\begin{equation}
    J_{r}=\frac{1}{4}\sqrt{\frac{GM}{R^3}}(r_\text{max}-r_\text{min})^2=\frac{3}{4}\sqrt{GMR}+\frac{1}{2}\sqrt{\frac{R^3}{GM}}E-\frac{1}{2}L.
\end{equation}

Once the star has formed at the end of the contraction, the potential (outside of it) reduces to that of a point mass,
\begin{equation}
\Phi(r) = -\frac{GM}{r},
\label{eq:pot_pointmass}
\end{equation}
and, using the relations between energy, angular momentum, and the periastron and apastron (Eq.~\eqref{eq:E_and_L_of_rmin_and_rmax}) for bound Keplerian orbits, the radial action can be written as
\begin{equation}
J_r = \sqrt{2GM}\left(\frac{r_\text{min} + r_\text{max} - 2\sqrt{r_\text{min}r_\text{max}}}{2\sqrt{r_\text{min} + r_\text{max}}}\right)
= \frac{GM}{\sqrt{-2E}} - L.
\end{equation}

Equating the radial actions before and after contraction yields a relation between the initial energy $E_i$ and angular momentum $L_i$, and their final counterparts $(E_f, L_f)$. Further imposing conservation of angular momentum, $L_i = L_f$, we may write the initial energy as
\begin{equation}
E_i=-\frac{GM}{R}\left(\frac{3}{2}+\frac{L_f}{\sqrt{GMR}}-\sqrt{\frac{2GM}{R}}\frac{1}{\sqrt{-E_f}}\right).
\label{eq:Energyrelation}
\end{equation}

The final phase-space density of DM, expressed in terms of the final energy and angular momentum of the particles, follows from inserting the expressions for $\Phi$ (\ref{eq:pot_cloud}, evaluated at epoch $i$) and $E_i$ \eqref{eq:Energyrelation} into Eq.~\eqref{eq:distrib_general}, yielding
\begin{align}
    \begin{split}
        \mathcal{Q}_f(E_f,L_f)&=\mathcal{Q}_i(E_i,L_i)=\left(\frac{3}{2\pi}\right)^{3/2}\frac{n_\bullet}{\bar v^3}\,\exp{\left(\frac{-3(E_i-\Phi_i)}{\bar v^2}\right)}\\[5pt]
         &=\left(\frac{3}{2\pi}\right)^{3/2}\frac{n_\bullet}{\bar v^3}\,\exp{\left[\left(\frac{3GM}{R\bar v^2}\right)\left(\frac{L_f}{\sqrt{GMR}}-\sqrt{\frac{2GM}{R}}\frac{1}{\sqrt{-E_f}}+\frac{1}{2}\frac{r_i^2}{R^2}\right)\right]}.
         \label{eq:phasespace}
    \end{split}
\end{align}
If the initial cloud is sufficiently extended, the factor $3GM/(R\bar v^2)$ remains small. Under realistic conditions, prestellar cores typically have sizes of a few thousand astronomical units, leading to
\begin{equation}
\frac{3GM}{R\bar v^2} \simeq 1.3\times10^{-2}\left(\frac{M}{M_\odot}\right)\left(\frac{4300\text{ AU}}{R}\right)\left(\frac{7\text{ km/s}}{\bar v}\right)^2 \ll 1,
\end{equation}
where $4300\text{ AU}$ is adopted as a reference size for a solar-mass progenitor cloud \cite{Kirk_2005,Tyniakov2013SF} and $7\text{ km}/\text{s}$ is a typical value of the velocity dispersion in ultra-faint dwarf galaxies (see Table \ref{tab:data1}). Therefore, as long as we have
\begin{equation}
    \left(\frac{L_f}{\sqrt{GMR}}-\sqrt{\frac{2GM}{R}}\frac{1}{\sqrt{-E_f}}+\frac{1}{2}\frac{r_i^2}{R^2}\right)\sim\mathcal{O}(1),
    \label{eq:terms_o1}
\end{equation}
then the exponential in Eq.~\eqref{eq:phasespace} can be neglected and one finds
\begin{equation}
    \mathcal{Q}\simeq\left(\frac{3}{2\pi}\right)^{3/2}\frac{n_\bullet}{\bar v^3},
    \label{eq:phase_space_max_app}
\end{equation}
in agreement with Eq.~\eqref{eq:phase_space_max}.

If we restrict to trajectories fully embedded within the initial cloud (i.e. $r_i$, $r_\text{min}$, and $r_\text{max} < R$), each term in Eq.~\eqref{eq:terms_o1} remains of order unity. The angular momentum is bounded by $\sqrt{2GMR}$, so the first term is at most $\sqrt{2}$. The maximum initial energy for such bound trajectories is $E_i = -GM/R$ (corresponding to a particle at rest at the cloud boundary), and since $E_f < E_i$, the second term is bounded by $-\sqrt{2GM/R}/\sqrt{GM/R} = -\sqrt{2}$. Finally, since $r_i < R$, the last term is bounded by $1/2$. As a result, all contributions in the exponent are at most $\mathcal{O}(1)$ for bound trajectories within the cloud, thereby confirming the validity of Eq.~\eqref{eq:terms_o1}.

As a side note, one may compute the total number density of particles bound to the star after the contraction as
\begin{equation} n_{\bullet,\text{bound}}(r)=4\pi\int_0^{\sqrt{2GM/r}}v^2\mathcal{Q}dv=\frac{4\pi}{3}\mathcal{Q}\left(\frac{2GM}{r}\right)^{3/2},
\end{equation}
with $\mathcal{Q}$ given by Eq.~\eqref{eq:phase_space_max_app}.

\clearpage
\section{Asymptotics of the Bondi solution}
\label{app:Bondi_asymptotics}
We analyze here the asymptotic behaviors of the Bondi solution. We will make use of the two quantities conserved in the Bondi flow (see Eq.~\eqref{eq:mdot+E_conserv}), that is 
\begin{subnumcases}{}
	4\pi r^2 \rho v = \dot M=4\pi\lambda r_B^2\rho_\infty a_\infty,\label{eq:mdot_appendix}\\[5pt]
	\frac{v^2}{2} - \frac{GM}{r} + \frac{a^2}{\Gamma - 1} = E = \frac{a_\infty^2}{\Gamma - 1}\label{eq:E_appendix},
\end{subnumcases}
where we have defined $r_B=Gm/a_\infty^2$. We also recall that for a polytropic equation of state, $P=K\rho^\Gamma$ and $a^2=\Gamma P/\rho$, such that $(a/a_\infty)^2 = (\rho/\rho_\infty)^{\Gamma-1}$. If the fluid follows the ideal gas law, then $\Gamma=5/3$ and $a^2=5k_BT/(3\mu m_p)$. If it follows the Stefan-Boltzmann law, then $\Gamma=4/3$ and $a^2=16\sigma_BT^4/(9c\rho)$.
\subsection{$r\gg r_B$}
At large radii, the gravitational potential of the black hole is barely felt, such that all quantities except the velocity are constant at leading order. The behavior of the velocity follows directly from Eq.~\eqref{eq:mdot_appendix}, which gives $v/a_\infty\simeq\lambda(r/r_B)^{-2}$. Using Eq.~\eqref{eq:E_appendix}, the first-order correction to $a$ can then be computed. The correction for $\rho$ follows from its scaling with $a$, and that for $P$ from its scaling with $\rho$. Finally, the correction for $T$ can be obtained straightforwardly from the other corrections once the equation of state is specified, either as the ideal gas law or the Stefan--Boltzmann law. Altogether we find
\begin{subnumcases}{\label{eq:sol_bondi_outer}}
	\frac{v}{a_\infty}\simeq\lambda\left(\frac{r}{r_B}\right)^{-2}\\[5pt]
	\frac{\rho}{\rho_\infty}\simeq1+\left(\frac{r}{r_B}\right)^{-1}\\[5pt]
    \frac{a}{a_\infty}\simeq 1+\frac{\Gamma-1}{2}\left(\frac{r}{r_B}\right)^{-1}\\[5pt]
    \frac{P}{P_\infty}\simeq 1+\Gamma\left(\frac{r}{r_B}\right)^{-1}\\[5pt]
    \frac{T}{T_\infty}\simeq 1+(\Gamma-1)\left(\frac{r}{r_B}\right)^{-1}\text{ (if ideal gas law)}\label{eq:scaling_T_Bondi_large_r}\\[5pt]
    \frac{T}{T_\infty}\simeq 1+\frac{\Gamma}{4}\left(\frac{r}{r_B}\right)^{-1}\hspace{0.4cm}\text{ (if Stefan law).}
\end{subnumcases}

\subsection{$r\ll r_B$}
Let us first consider the case $1\leq\Gamma<5/3$. The transonic point is nonzero, and below this radius most of the gravitational energy is converted into kinetic energy as fluid elements fall toward the black hole. The velocity therefore approaches free fall, $v\simeq\sqrt{2GM/r}$. The leading order behavior of $\rho$ then follows from Eq.~\eqref{eq:mdot_appendix}, while the scalings of $a$ and $P$ follow from their scalings with $\rho$. The behavior of $T$ can again be obtained once an equation of state is specified. Thus, for $1\leq\Gamma<5/3$ and at leading order,
\begin{subnumcases}{}
	\frac{v}{a_\infty}\simeq \sqrt{2}\left(\frac{r}{r_B}\right)^{-1/2}\\[5pt]
	\frac{\rho}{\rho_\infty}\simeq\frac{\lambda}{\sqrt{2}}\left(\frac{r}{r_B}\right)^{-3/2}\\[5pt]
    \frac{a}{a_\infty}\simeq \left(\frac{\lambda}{\sqrt{2}}\right)^{(\Gamma-1)/2}\left(\frac{r}{r_B}\right)^{-3(\Gamma-1)/4}\\[5pt]
    \frac{P}{P_\infty}\simeq \left(\frac{\lambda}{\sqrt{2}}\right)^{\Gamma}\left(\frac{r}{r_B}\right)^{-3\Gamma/2}\\[5pt]
    \frac{T}{T_\infty}\simeq\left(\frac{\lambda}{\sqrt{2}}\right)^{\Gamma-1}\left(\frac{r}{r_B}\right)^{-3(\Gamma-1)/2}\text{ (if ideal gas law)}\\[5pt]
    \frac{T}{T_\infty}\simeq\left(\frac{\lambda}{\sqrt{2}}\right)^{\Gamma/4}\left(\frac{r}{r_B}\right)^{-3\Gamma/8}\hspace{0.7cm}\text{ (if Stefan law).}
\end{subnumcases}

In the special case $\Gamma=5/3$, there is no transonic point, the fluid pressure slows down the flow even at small radii, and the velocity and sound speed grow to the same value, $a\simeq v\gg a_\infty$. Eq.~\eqref{eq:E_appendix} then implies $v\simeq a\simeq \sqrt{GM/2r}$. The density growth again follows from Eq.~\eqref{eq:mdot_appendix}, and the pressure and temperature follow in the same way as before. In this case, the only physically meaningful equation of state for the temperature is the ideal gas law. We thus obtain, for $\Gamma=5/3$ and at leading order,
\begin{subnumcases}{\label{eq:sol_5/3_inner}}
	\frac{v}{a_\infty}\simeq \frac{a}{a_\infty}\simeq \frac{\sqrt{2}}{2}\left(\frac{r}{r_B}\right)^{-1/2}\\[5pt]
	\frac{\rho}{\rho_\infty}\simeq\frac{\sqrt{2}}{4}\left(\frac{r}{r_B}\right)^{-3/2}\\[5pt]
    \frac{P}{P_\infty}\simeq\frac{\sqrt{2}}{8}\left(\frac{r}{r_B}\right)^{-5/2}\\[5pt]
    \frac{T}{T_\infty}\simeq \frac{1}{2}\left(\frac{r}{r_B}\right)^{-1} \hspace{0.5cm}\text{ (if ideal gas law).}
\end{subnumcases}
\clearpage
\section[PBH capture in a non-uniform background]{Capture in a non-uniform background}
\label{app:non_uniform_pbh_capture}
In this appendix, we compute the survival probability of stars against destruction by captured PBHs in dwarf galaxies with non-uniform dark matter and stellar profiles.

We assume that the dark matter follows a cuspy Navarro–Frenk–White profile \cite{NFW},
\begin{equation}
\rho_\text{DM}(r)\propto\frac{1}{\left(r/r_\text{DM}\right)\left(1+r/r_\text{DM}\right)^2},
\end{equation}
where $r_\text{DM}$ is the characteristic dark matter scale radius. The stellar distribution is modeled with a cored Plummer profile \cite{Plummer_1911},
\begin{equation}
n_\ast(r)\propto\frac{1}{\left(1+r^2/r_\ast^2\right)^{5/2}},
\end{equation}
where $r_\ast$ is the characteristic stellar scale radius, which, for a Plummer profile, coincides with the projected half-light radius $R_h$ \cite{BinneyTremaine}.

The survival probability at a given position $r$ in the galaxy can be generalized from Eq.~\eqref{eq:surviprob} as
\begin{equation}
    P_S(r,M)=\exp\left[-f_\text{PBH}\,\eta(r)\,\nu(M)\right],
\end{equation}
where $\nu(M)$ is still given by Eq.~\eqref{eq:mean_captured_number}, and the merit factor is now promoted to a function of radius,
\begin{equation}
    \eta(r)=\bar \eta\times\frac{\rho_\text{DM}(r)}{\bar{\rho}_\text{DM}}.
\end{equation}
Here, $\bar\eta$ is as defined in Eq.~\eqref{eq:merit_factor}, i.e. the average merit factor for a galaxy with mean dark matter density $\bar{\rho}_\text{DM}=M_{1/2}/(4\pi r_h^3/3)$. The dark matter density profile $\rho_\text{DM}(r)$ is normalized such that $4\pi\int_0^{r_h}\rho_\text{DM}(r)\,r^2\,dr=M_{1/2}$, where $M_{1/2}$ is inferred observationally using the mass estimator described in Sec.~\ref{sec:ufd_mass}.

The average survival probability is obtained by averaging over all stars within the observed region, i.e. within the half-light radius,
\begin{equation}
    \left\langle P_S(M)\right\rangle=\frac{\int_0^{r_h}P_S(r,M)\,n_\ast(r)\,r^2\,dr}{\int_0^{r_h}n_\ast(r)\,r^2\,dr}.
    \label{eq:average_surviprob}
\end{equation}

As long as $r_h\ll r_\text{DM}$ -- as expected for an UFD deeply embedded within its host halo -- the result is independent of $r_\text{DM}$. This is because the region of interest lies deep within the inner cusp, where $\rho_\text{DM}(r)\propto 1/r$, and is always normalized to the same enclosed mass $M_{1/2}$. We compare the average survival probability \eqref{eq:average_surviprob} with that obtained under the assumption of uniform DM and stellar profiles \eqref{eq:surviprob}, for $f_\text{PBH}=1$ and $\bar{\eta}=1$, in Fig.~\ref{fig:compa_surviprob}.
\begin{framedfigureSide}
	\includegraphics[width=\linewidth]{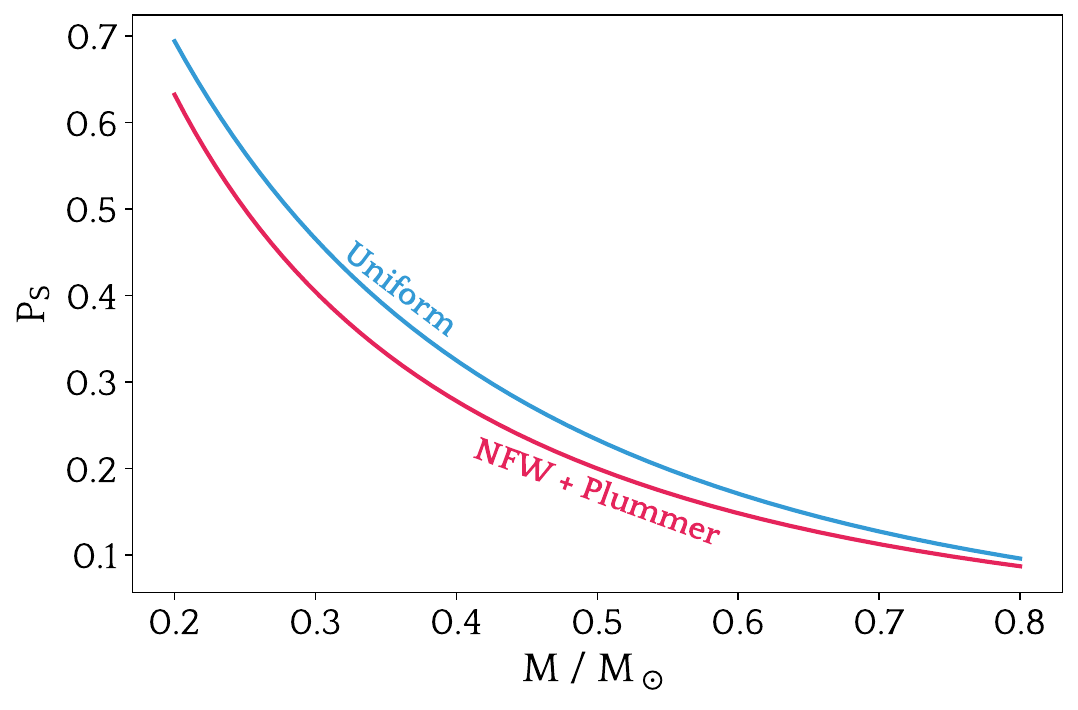}
    \tcblower
	\caption{Survival probability $P_S$ of stars against destruction by PBHs, assuming either uniform DM and stellar distributions within $r_h$ (blue) or non-uniform profiles (red).}
    \label{fig:compa_surviprob}
\end{framedfigureSide}
We find that the difference between the two cases is tiny. This discrepancy is small because, in the non-uniform case, stars in the very center of the UFD, which are highly likely to be destroyed, are compensated by those in the outer regions, where the destruction probability is small. We have also verified that this difference remains negligible when $r_\text{DM} \sim r_h$.

Finally, note that PBH capture occurs at star formation (see Chapter~\ref{chap:capture}), and that the subsequent chaotic dynamics within a UFD cannot be reliably traced over $\sim 13$ Gyr. As a result, we expect efficient mixing of stars originating at different radii, preventing the use of mass segregation, arising from preferential PBH capture in the central regions, as a probe of the star-destruction effect.
\clearpage
\section{Additional plots for Chapter 3}
\label{app:extra_plots}
\begin{framedfigure}
\includegraphics[width=0.5\columnwidth]{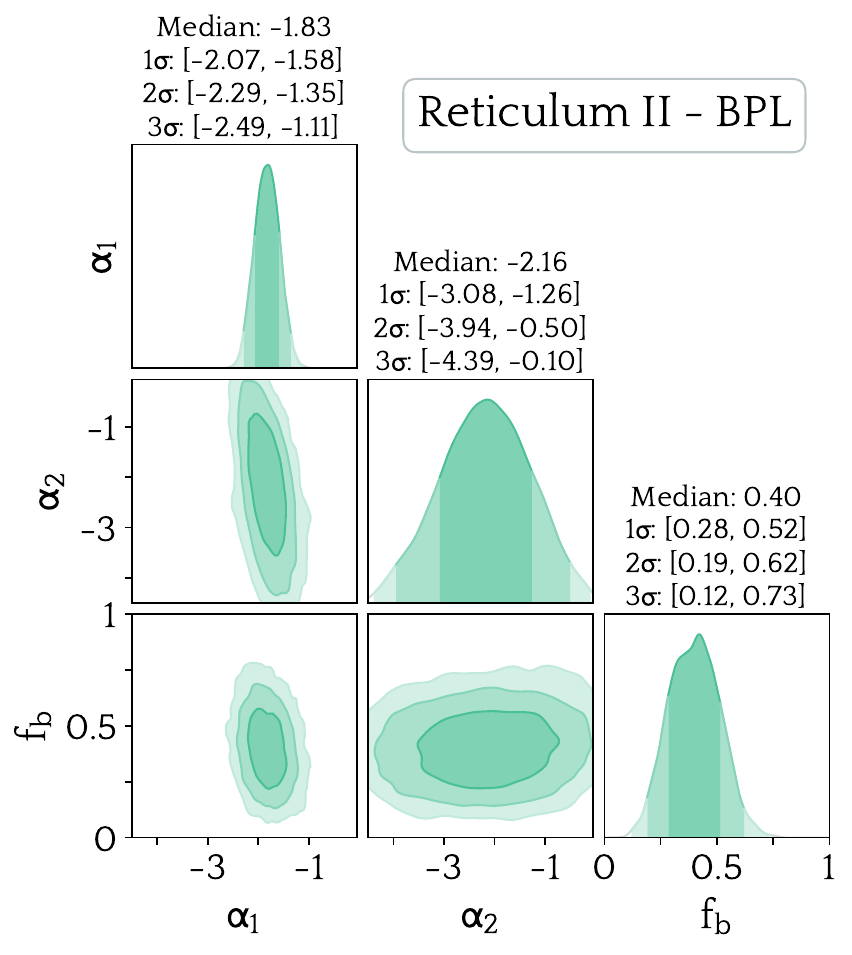}
\includegraphics[width=0.5\columnwidth]{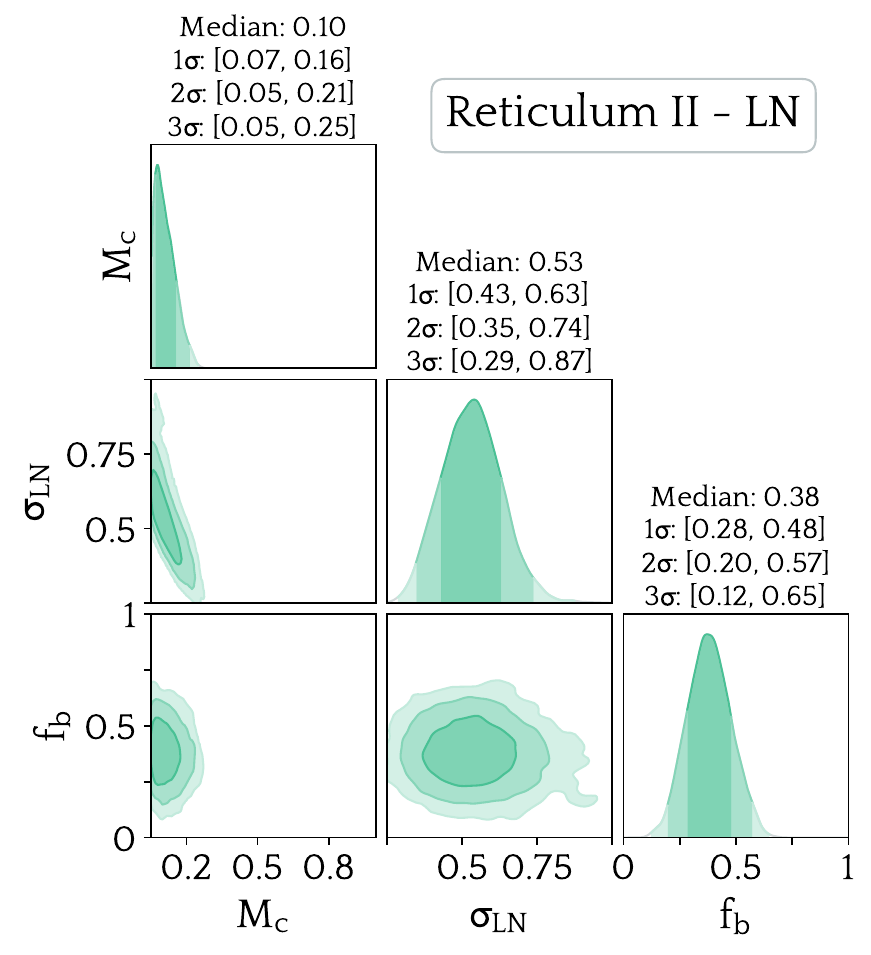}
\caption{\label{fig:ret2_noPBH} Corner plots for the galaxy Reticulum II for two different initial mass functions: the broken power-law (left panel) and log-normal (right panel) distributions, assuming $f_\text{PBH}=0$. The confidence intervals are centered on the median for all parameters. Shaded regions correspond to $1\sigma$, $2\sigma$, and $3\sigma$ credible intervals, from darker to lighter shades.}
\end{framedfigure}
\begin{framedfigure}
\includegraphics[width=0.5\columnwidth]{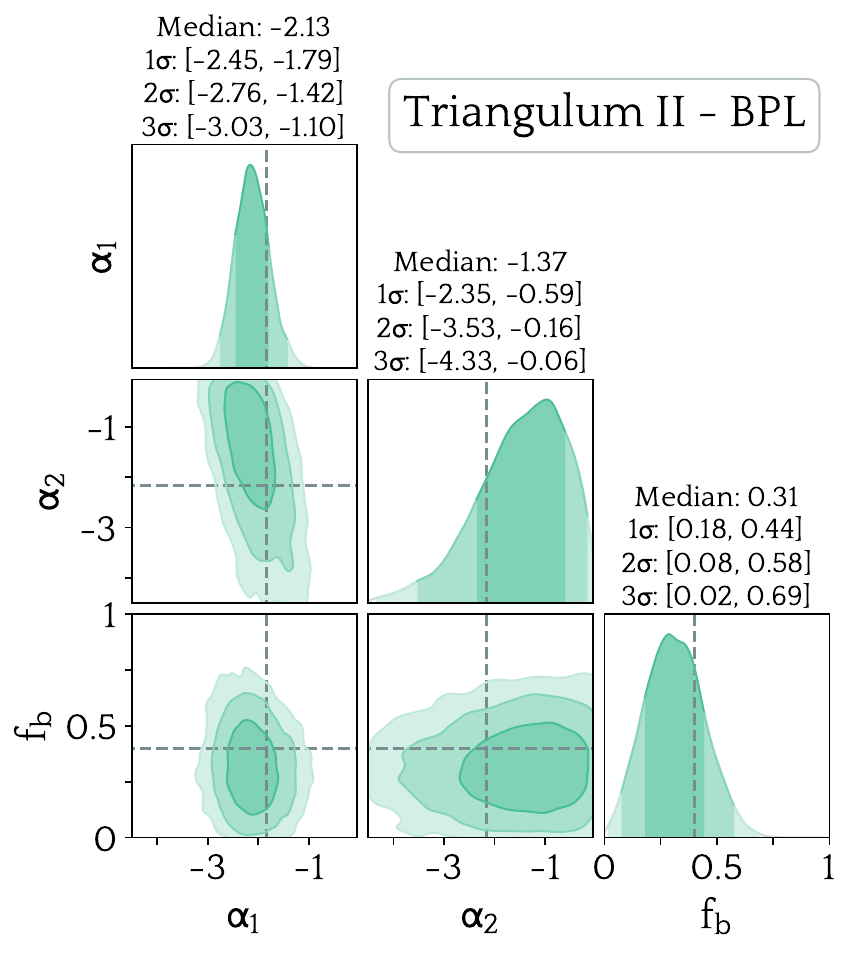}
\includegraphics[width=0.5\columnwidth]{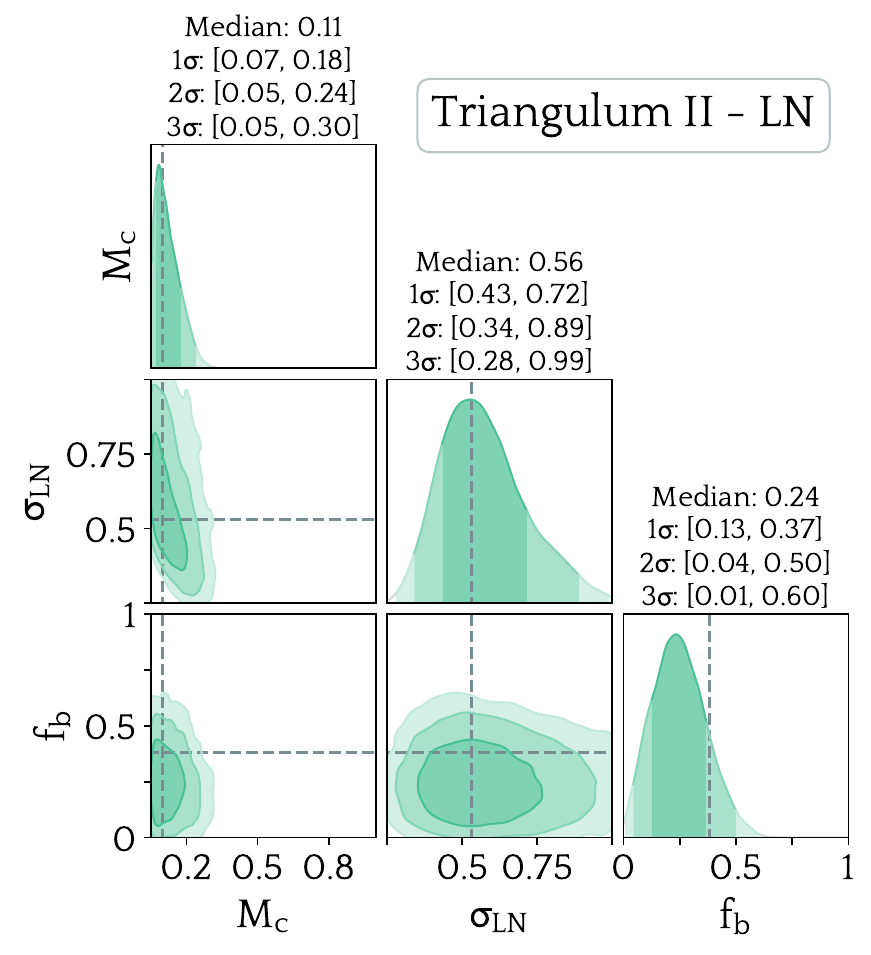}
\includegraphics[width=0.5\columnwidth]{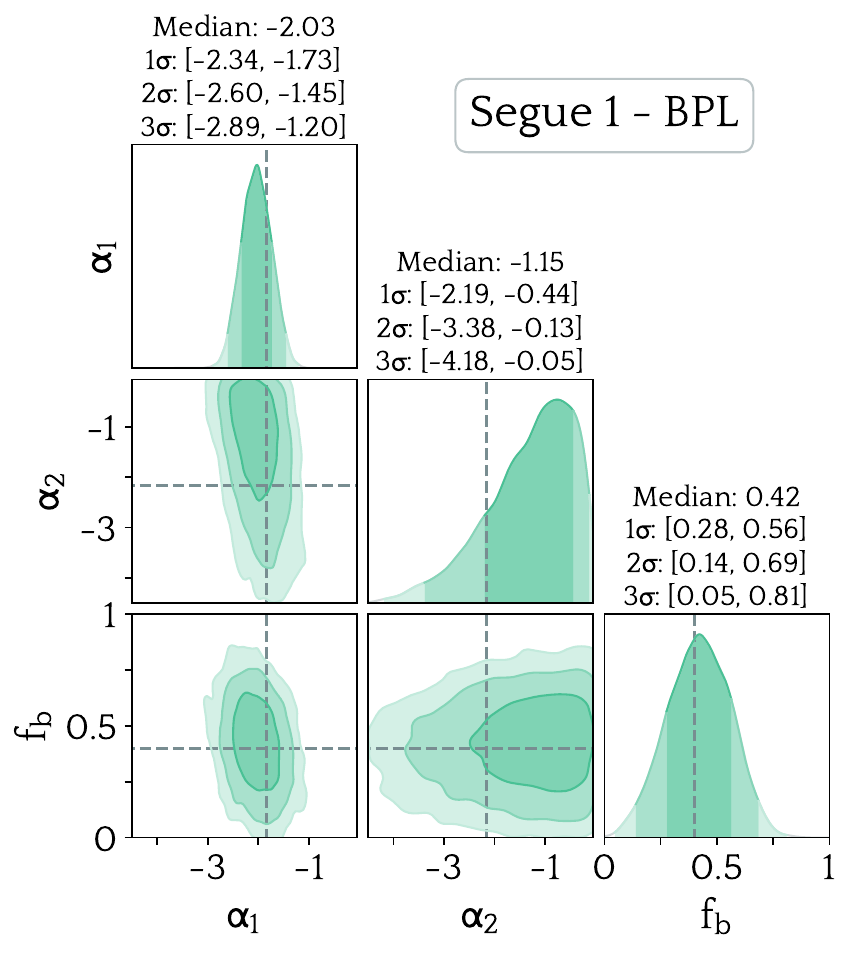}
\includegraphics[width=0.5\columnwidth]{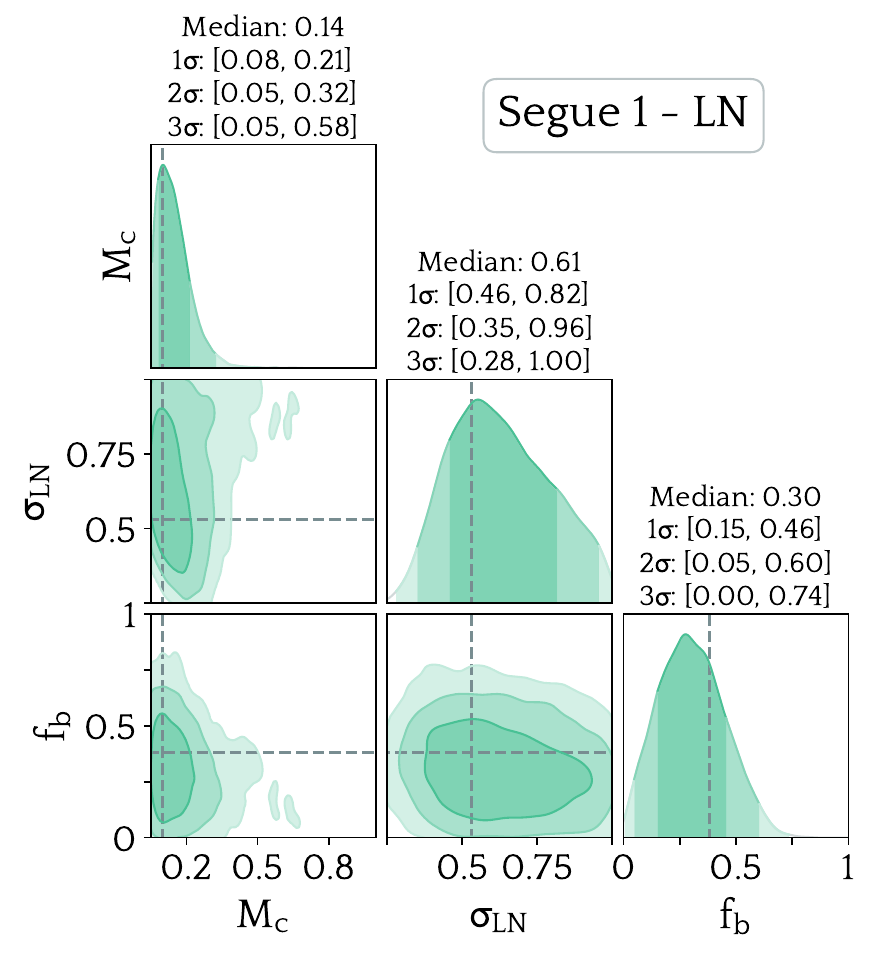}
\caption{\label{fig:tr2+sg1_BPL+LN_noPBH} Corner plots for the galaxies Triangulum II (upper panels) and Segue 1 (lower panels), with no PBH effect $(f_\text{PBH}=0)$ and for two different initial mass functions: the broken power-law (left panels) and log-normal (right panels) distributions. The confidence levels, centered on the median, are represented by $1\sigma$, $2\sigma$, and $3\sigma$ intervals, with colors ranging from darker to lighter shades. For easier comparison with Reticulum II (see Fig.~\ref{fig:ret2_noPBH}), we show the median values of the parameters inferred for that galaxy as dashed lines.}
\end{framedfigure}
\begin{framedfigure}
\centering
\includegraphics[width=0.8\columnwidth]{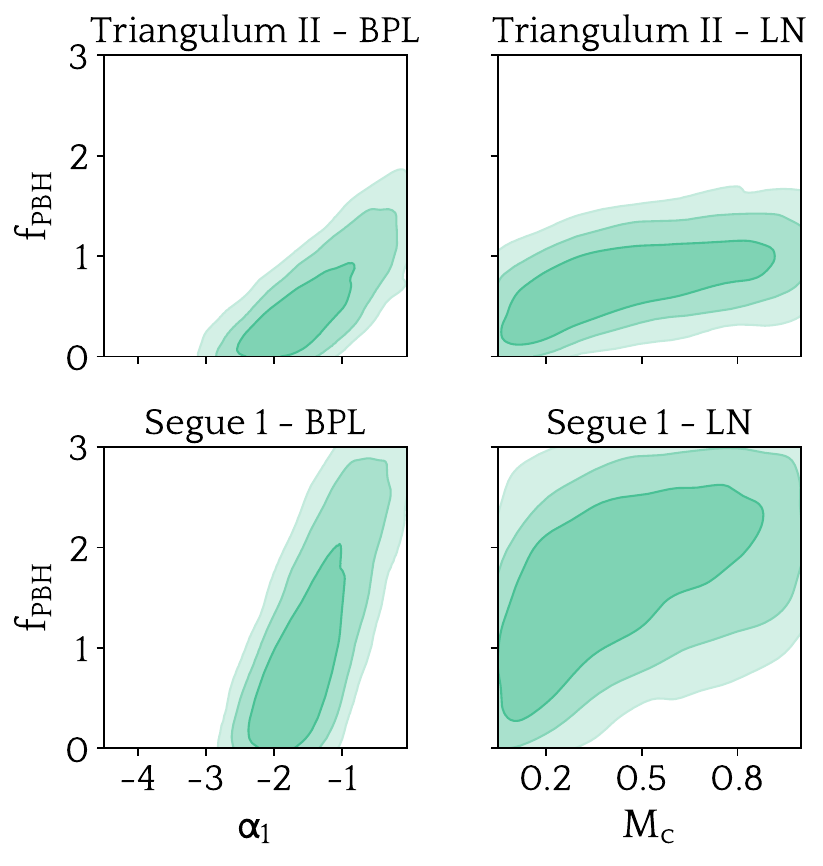}
\caption{\label{fig:f_degeneracy} Corner plots for the parameters $f_\text{PBH}$ versus $\alpha_1$ (BPL, left panels) and $f_\text{PBH}$ versus $M_c$ (LN, right panels), for the galaxies Triangulum II (upper panels) and Segue 1 (lower panels), with PBH effect and uniform priors. The confidence levels are represented by $1\sigma$, $2\sigma$, and $3\sigma$ intervals, with colors ranging from darker to lighter shades.}
\end{framedfigure}